# The Tuning Of N→B Dative Interactions With Hydrocarbon Cages – A Theoretical Study

Damian G. Allis, Ph.D.
Information Technology Services
Syracuse University
820 Comstock Ave, Syracuse, NY 13244
damian@somewhereville.com

Dedicated to Prof. James T. Spencer of Syracuse University on his promotion to Professor Emeritus.

## Abstract

The strength of nitrogen→boron (N→B) dative bonds is predicted to be tunable by their incorporation into the small, saturated hydrocarbon cages bicyclo[1.1.1]pentane, tricyclo[$2.2.1.0^{2,6}$]heptane (nortricyclane), cubane, bicyclo[2.2.2]octane, adamantane, and dodecahedrane. The ωB97X-D/def2-TZVP level of theory is tested for basis set convergence and validated against available experimental data and DLPNO-CCSD(T)/def2-TZVP energies, then used to survey all 49 pairings of the six cage amines and $NH_3$ with the six cage boranes and $BH_3$. Binding energies span 99–212 kJ/mol (134–212 kJ/mol for the 36 cage–cage pairs) by DLPNO-CCSD(T). The cages provide a wide range of initial boron pyramidalization, and the energy needed to reorganize the boron on binding varies about twofold (28.6 to 62.0 kJ/mol). This reorganization energy is found to correlate only weakly with binding strength. The hydride affinity of each free borane cage, a measure of its Lewis acidity, instead follows its mean binding energy across the six cage amines closely. The nortricyclane-based borane, one of three believed to be previously unreported, is the most Lewis acidic of the six, combining a nearly empty acceptor orbital with the least repulsive cage framework. Its adduct with 1-azacubane is the strongest of the series, with a binding enthalpy 45% of that of the equivalent cubyl–nortricyclyl C–C bond and 57% of that of the 1,1'-biadamantane cage-linking C–C bond.

## Introduction

The two-electron donor→acceptor dative bond[1,2] and its prototypical nitrogen→boron (N→B) dative bond adducts are now more than a century into their theoretical assessment, experimental demonstrations of formation and tunability in organic molecular complexes,[3,4] and applications across molecular and solid-state chemistry.[5,6] Theoretical studies have, to date, included bond energy and enthalpy calculations, charge decomposition analysis (CDA),[7] natural bond orbital (NBO) analysis,[8] and energy decomposition analysis with natural orbitals for chemical valence (EDA-NOCV).[9] The interpretation of the dative bond has also been a point of contention in the form of disagreements as to whether the dative “arrow” describes a physically distinct bond or is merely a bookkeeping convention.[10–14] The fine points of this debate aside, the isoelectronic/isostructural nature of C–H and N, and the isostructural but electron-deficient (or orbital-rich) exchange of C–H with B, make the potential inclusion of dative interaction pairs as direct replacements for $sp^3$ carbon pairs a matter of synthetic design and effort,[15–17] providing a means for a strong and selective type of interaction to enforce molecular conformations or, with a single pairing, dimerization into unique and potentially valuable molecular complexes.

The opportunity for point-replacements of C–H pairs with N/B also means the potential to engineer rigid and otherwise nonpolar building blocks with exceptionally directional and structurally localized interactions.[18] This includes the classical demonstration of the 1-boraadamantane synthesis[19] and subsequent N→B adduct with 1-azaadamantane,[20] the theorized potential for entire molecular solids based on the tetra-bridgehead bora- and aza-adamantane variants,[21–23] or potential future patterning of graphane or diamondoid surfaces for highly selective coupling, as might be made available by advancements in, for example, positionally controlled mechanosynthesis.[24–28] Intramolecular dative bonding within hydrocarbon cages, and the potential for these systems to break their internal dative bonds and instead form extended linear dative chains through intermolecular dative bonding, have both been considered previously in theoretical and synthetic work on 1-aza-5-boratricyclo[3.3.3.$0^{1,5}$]undecane and related cages.[29–31] The demonstrated applications span broadly for such a localized interaction, including for dynamic-covalent supramolecular assembly (N→B cages, macrocycles, polymers),[6,32] frustrated-Lewis-pair small-molecule activation for potential catalysis,[33–36] atrane/transannular fixed-distance dative bond configurations,[37,38] and switchable molecular complexes whose stability responds to solvent or an electric field.[39,40] Beyond the use of this pairing in small molecules, N→B/C–C isosterism in a more covalent context allows for the incorporation of large local dipoles into small molecules (such as in 1,2-azaborine[41]), and is the basis for the accessibility of borazine,[42] hexagonal boron nitride, and similar isostructural materials, each with notable differences in their electronic structure and chemistry from their all-carbon counterparts.

The model system for N→B dative bonding is ammonia borane, $H_3N→BH_3$, having been the focus of decades of study both as a small dative adduct and as a potential high-density hydrogen storage material.[5] Its structure is well known in the gas phase[43] and in its crystal form,[44] and its binding energy has been measured and computed many times. Reported association energies vary with the quantity under consideration. The electronic binding energy $D_e$ is −129.4 kJ/mol (DLPNO-CCSD(T), this work), and a CCSD(T) value with zero-point correction is −108 kJ/mol.[45] Reported association enthalpies at 298 K include −113.8 kJ/mol from experiment,[5] −113 and −116 kJ/mol from calculation,[46] and an estimate of −130 ± 4 kJ/mol from the enthalpies of the methylated amine–boranes.[14] A fourth measure is the *frozen-fragment interaction energy*, which excludes the cost of $BH_3$ and $NH_3$ pyramidalization in the final complex, instead only accounting for the resulting dative bond (−184 kJ/mol at CCSD(T)/CBS).[47] Energy decomposition describes an electrostatically dominated bond with a donation term of nearly equal size, but in the presence of large Pauli repulsion.[48] The N→B bond is found to be unusually soft and the most anharmonic mode in the molecule.[49] Its computed gas-phase frequency (644 $cm^{-1}$)[49] also lies some 150 $cm^{-1}$ below the solid-state value: a gas/crystal discrepancy that took three decades to reconcile.[50] In the solid state, the sensitivity of dative bonding to the local environment is made pronounced in $H_3N→BH_3$ by the reduction in N–B distance and concomitant blue-shifting of the N–B stretching mode due to the dihydrogen bonding network formed upon crystallization.[51]

As a basis for exploring molecular complex design, the 1-azaadamantane→1-boraadamantane ($C_9H_{15}N→BC_9H_{15}$) adduct first reported by Bubnov[20,52] incorporates two key features that might drive broader exploration of similar systems – a single, strong dative interaction placed into molecular frameworks otherwise governed by van der Waals interactions, and the cage-enforced pyramidalization of the dative acceptor atom (boron) due to the carbon framework. With the isostructural and isoelectronic nitrogen dative donors sharing both structural and electronic similarities with C–H fragments, the key to exploring the variety of energies available among dative interactions in organic molecules would be expected to be found primarily in the “empty” boron orbital. In this context, the dative bond energy can be understood as the balance of (a) the cost of rehybridizing the boron (acceptor) from its native $sp^2$ (empty p-orbital) geometry to a more $sp^3$-like configuration (*reorganization*) and (b) the donor–acceptor interaction that exceeds that first energetic cost, making the complex itself energetically net-favorable. For $BH_3$, the energetic cost of pyramidalization is 51–60 kJ/mol across three reports (activation strain,[53] ETS-NOCV for both fragments,[48] and a review value[54]), while the same process for $BF_3$ is in the range of 86–93 kJ/mol.[53,54]

Improvements to the strength of a given dative bond can partly come from incorporating the energetically unfavorable boron rehybridization strain (*reorganization energy*) during synthesis and prior to the dative bond formation. The 1-boraadamantane cage is one such example of using the rigidity of a carbon framework, and the energy introduced into the synthesis of the cage itself, to induce and enforce the persistent rehybridization, which would be expected to strengthen any formed dative bond. In 1-boraadamantane ($C_9H_{15}B$) and a previously proposed 1-borabicyclo[2.2.2]octane ($C_7H_{13}B$),[4] the cage holds boron partly pyramidalized before any base approaches: the free bicyclic borane is already 10.7° out of plane, and binding roughly doubles that angle. Quinuclidine is calculated (this work) to bind 1-boraadamantane ($C_7H_{13}N{\rightarrow}BC_9H_{15}$) with a $D_e$ of −137.7 kJ/mol and 1-borabicyclo[2.2.2]octane ($C_7H_{13}N{\rightarrow}BC_7H_{13}$) with −148.5 kJ/mol, as compared to −97.1 kJ/mol for the unconstrained trialkylborane $BMe_3$ (DLPNO-CCSD(T)/def2-TZVP, **Table S1**). Lower boron reorganization accounts for about 26 kJ/mol of each difference. The cage therefore yields a stronger apparent Lewis acid. The experimental history for such cage-constrained dative bonds is small but germane to the focus of the presented study, comprising the thermochemistry of trimethylboron–quinuclidine ($C_7H_{13}N{\rightarrow}BMe_3$),[3] the crystal structures of 1-boraadamantane complexes with 1-azaadamantane ($C_9H_{15}N{\rightarrow}BC_9H_{15}$),[20] the synthesis of 9-boratriptycene and formation of several dative complexes,[55] and the combined crystallographic and computational study of pyridine and quinuclidine adducts of 1-boraadamantane,[4] which proposed the N→B fragment as a polar isostere (otherwise equivalent in shape and electron count) of C–C, making it, in that context, a key reference for the work presented here.

The tuning of a dative interaction based on the use of the adamantane or bicyclo[2.2.2]octane cage frameworks, otherwise nonpolar molecules, informs how these strong, directed dative interactions might be used specifically for their modularity where larger molecular complexes might be functionalized with given N/B–cage pairings. In this way, a hydrocarbon cage, the constrained geometry around the boron from the underlying cage bonds themselves, and the remaining weaker noncovalent interactions between the cages provide the means to tailor a given interaction strength. Several small, symmetric hydrocarbon cages exist that have served or might serve as synthetic targets for both boron and nitrogen incorporation to make such dative adducts (**Figure 1**). The six cages considered here are bicyclo[1.1.1]pentane, nortricyclane, cubane, bicyclo[2.2.2]octane, adamantane, and dodecahedrane. Their systematic names and any previous reports of their aza and bora forms are given in **Table 1**; to our knowledge, the bicyclo[1.1.1]pentane, nortricyclane, and dodecahedrane boranes have not been reported. Among this series, all but the bicyclo[2.2.2]octane pair retain $C_{3v}$ symmetry upon replacement of certain C–H fragments with either N or B (the bicyclo[2.2.2]octane pair relaxes to $C_3$ through a twist of the cage). Besides reducing computational cost, imposing that symmetry lets the barrier to rotation around the N→B bond, a further tunable property, be computed precisely from symmetry-constrained minima and maxima.

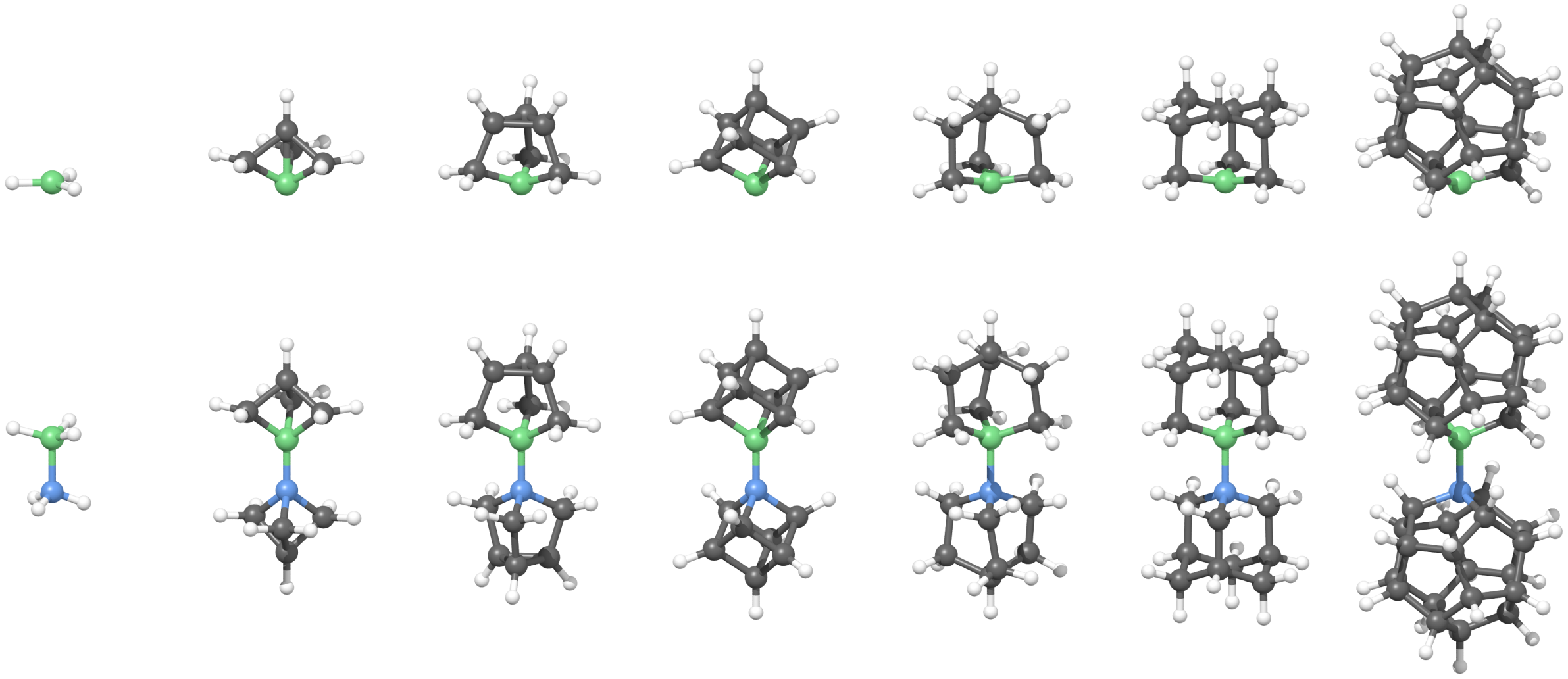

**Figure 1.** Boron-containing acceptors (top) and their corresponding nitrogen-incorporated isostructural cage adducts at their energetic minima (ωB97X-D/def2-TZVP). From left, $H_3N{\rightarrow}BH_3$, then the pairs based on bicyclo[1.1.1]pentane ($C_4H_7N{\rightarrow}BC_4H_7$), nortricyclane ($C_6H_9N{\rightarrow}BC_6H_9$), cubane ($C_7H_7N{\rightarrow}BC_7H_7$), bicyclo[2.2.2]octane ($C_7H_{13}N{\rightarrow}BC_7H_{13}$), adamantane ($C_9H_{15}N{\rightarrow}BC_9H_{15}$), and dodecahedrane ($C_{19}H_{19}N{\rightarrow}BC_{19}H_{19}$). Color scheme throughout: boron = green, nitrogen = blue, carbon = gray, hydrogen = white.

The understanding of dative bond strength tuning through choice of cage would seem to fall directly on the predicted extent of boron pyramidalization due to the cage framework, but these cages are able to act on the electronic structure of the boron in ways beyond simple cage strain. This study serves to model the behavior in these complexes to explore where these dependencies lie, beginning with a methodological assessment to determine an adequate level of theory to apply to broader dative surveys, including property convergence with basis set and comparison against available experimental/theoretical and new DLPNO-CCSD(T) electronic binding energies.[56,57] As an important extension of this theoretical assessment, the energetic and structural data available for similarly sized dative complexes are computed at the same level of theory and compared in the same way. The density functional ωB97X-D is used throughout, chosen both for its broad performance and because popular hybrid functionals without dispersion are known to fail for dative N→B bonds.[58] The ωB97X-D/def2-TZVP level of theory will be shown to be an excellent compromise of speed and accuracy. This level is compared with the available experimental structures (crystal N→B distances of the cage complexes to within 0.014 Å) and with five gas-phase association enthalpies (mean absolute error about 9 kJ/mol). Relative energies within the series are more reliable, as shown by the agreement with DLPNO-CCSD(T). The study then turns to the combinatorial survey to assess the range of tunability of this interaction.

**Table 1**. Systematic (von Baeyer) and short names of the six amine and six borane cages. The hydrocarbon ring numbering is fixed first and the heteroatom then takes the lowest available locant. The nitrogen or boron of the nortricyclane cages is at the apex, position 4, opposite the cyclopropane ring. The last column reports what literature exists for each molecule (or a reported derivative).

| ***Parent cage*** | ***Formula*** | ***Systematic name*** | ***Short name*** | ***Previously reported*** |
| --- | --- | --- | --- | --- |
| *Bicyclo[1.1.1]pentane*[59] | $C_4H_7N$ | 1-azabicyclo[1.1.1]pentane | — | No (CAS 34743-91-4 only) |
| *Nortricyclane*[60] | $C_6H_9N$ | 4-azatricyclo[2.2.1.$0^{2,6}$]heptane | 4-azanortricyclane | Derivative synthesized[61] |
| *Cubane*[62] | $C_7H_7N$ | 1-azapentacyclo[4.2.0.$0^{2,5}$.$0^{3,8}$.$0^{4,7}$]octane | 1-azacubane | Calculated only[63,64] |
| *Bicyclo[2.2.2]octane* | $C_7H_{13}N$ | 1-azabicyclo[2.2.2]octane | quinuclidine | Synthesized[65] |
| *Adamantane*[66] | $C_9H_{15}N$ | 1-azatricyclo[3.3.1.$1^{3,7}$]decane | 1-azaadamantane | Synthesized[15] |
| *Dodecahedrane*[67] | $C_{19}H_{19}N$ | 1-azaundecacyclo[9.9.0.$0^{2,9}$.$0^{3,7}$.$0^{4,20}$.$0^{5,18}$.$0^{6,16}$.$0^{8,15}$.$0^{10,14}$.$0^{12,19}$.$0^{13,17}$]icosane | 1-azadodecahedrane | Calculated only[68] |
| *Bicyclo[1.1.1]pentane* | $C_4H_7B$ | 1-borabicyclo[1.1.1]pentane | — | No |
| *Nortricyclane* | $C_6H_9B$ | 4-boratricyclo[2.2.1.$0^{2,6}$]heptane | 4-boranortricyclane | No |
| *Cubane* | $C_7H_7B$ | 1-borapentacyclo[4.2.0.$0^{2,5}$.$0^{3,8}$.$0^{4,7}$]octane | 1-boracubane | Calculated only[33] |
| *Bicyclo[2.2.2]octane* | $C_7H_{13}B$ | 1-borabicyclo[2.2.2]octane | — | Calculated only[4] |
| *Adamantane* | $C_9H_{15}B$ | 1-boratricyclo[3.3.1.$1^{3,7}$]decane | 1-boraadamantane | Synthesized[19] |
| *Dodecahedrane* | $C_{19}H_{19}B$ | 1-boraundecacyclo[9.9.0.$0^{2,9}$.$0^{3,7}$.$0^{4,20}$.$0^{5,18}$.$0^{6,16}$.$0^{8,15}$.$0^{10,14}$.$0^{12,19}$.$0^{13,17}$]icosane | 1-boradodecahedrane | No |

# Methods

Geometry optimizations, normal mode analyses, counterpoise-corrected basis set superposition error (BSSE) energies,[69] gauge-invariant atomic orbital (GIAO)[70–72] NMR calculations (including all-electron MP2 GIAO shieldings[73,74] with the pcSseg-2[75] basis set using the ωB97X-D/def2-TZVP geometries), anharmonic normal mode corrections using second-order vibrational perturbation theory (VPT2),[76–78] and NBO calculations (with NBO 3.1[79]) were performed with the Gaussian 09 Rev. D.01 program.[80] All Gaussian 09 calculations used the “ultrafine” integration grid (a pruned grid with 99 radial shells and 590 angular points per shell). The SCF was converged to $10^{-8}$ in the RMS density matrix and to $10^{-6}$ in both the maximum density-matrix change and the energy (hartree). Geometries of the 7×7 and basis-set series were optimized with the “verytight” criteria (maximum force $2 \times 10^{-6}$, RMS force $1 \times 10^{-6}$, maximum displacement $6 \times 10^{-6}$, and RMS displacement $4 \times 10^{-6}$, in atomic units), except for seventeen of the 49 complexes, most of their eclipsed structures, the free $C_7H_{13}N$, $C_9H_{15}N$, $C_7H_{13}B$ and $C_9H_{15}B$ cages, and a few structures of the basis-set series, which used the default criteria ($4.5 \times 10^{-4}$, $3.0 \times 10^{-4}$, $1.8 \times 10^{-3}$, and $1.2 \times 10^{-3}$). Nearly all other structures (literature comparisons, hydride adducts, dimers, transition states and reference molecules) also used the default criteria. For $C_9H_{15}N{\rightarrow}BC_9H_{15}$ and $C_{19}H_{19}N{\rightarrow}BC_{19}H_{19}$, optimized both ways, the choice changes the energy by 0.02 kJ/mol or less and the N–B distance by less than 0.001 Å. Stationary points were characterized by harmonic frequency analysis, except $C_{19}H_{19}N→BC_{19}H_{19}$ at def2-QZVP and the bridged $C_{19}H_{19}B$ dimer. The long-range corrected hybrid density functional ωB97X-D[81] and the def2 family of basis sets (SVP, SV(P), TZV, TZVP, TZVPP, QZVP)[82] were used throughout, with the addition of M06-2X[83] and ωB97M-V[84] for DFT comparison. The value of ωB97X-D as a density functional for analysis is not only demonstrable across general thermochemistry benchmarks,[85] but has also been demonstrated specifically for NBO and other property predictions across N–B bonding (albeit predominantly in a covalent context, but also against B3LYP and M06-2X).[86] Thermal corrections were obtained from the ωB97X-D harmonic frequencies at 298.15 K and 1 atm in the rigid-rotor/harmonic-oscillator (RRHO) approximation; free energies are additionally reported with the Grimme quasi-RRHO treatment of the vibrational entropy (modes below $ω_0 = 100$ $cm^{-1}$ interpolated toward free rotors; enthalpies are left at RRHO).[87]

Domain-based local pair natural orbital DLPNO-CCSD(T)[56,57,88] calculations (TightPNO settings, frozen-core) with the def2-TZVP basis set (and def2-QZVP for the basis set comparisons) and noncovalent energy decomposition using symmetry-adapted perturbation theory (SAPT0)[89] were performed with Psi4 1.11[90] and include the def2 auxiliary (density-fitting) sets (def2-universal-JKFIT[91] for SCF, def2-TZVP-RI[92] and def2-QZVP-RI[93] for correlation; see the SI for all thresholds). Dissociation to radical ions was assessed from adiabatic amine ionization energies and borane electron affinities (unrestricted ωB97X-D/def2-TZVP optimizations of the ions, including wavefunction stability tests), with def2-TZVPD[94] single points (Psi4 basis set library; counterpoise-corrected for the complexes) at the def2-TZVP geometries. The N–B bond stiffness is reported as the relaxed (compliance) force constant $k_c = 1/C_{BN}$, where $C_{BN} = b^T H^+ b$ is the compliance of the N–B distance obtained from the generalized inverse of the Cartesian Hessian (translations and rotations projected out; b is the Wilson B-matrix row of *r*(N–B)).[95–97] Unlike the frequency of any single normal mode, $k_c$ is independent of how the N–B stretch mixes with the cage modes, equaling the curvature of the energy along *r*(N–B) with all other coordinates relaxed.

SAPT0 calculations were performed with the jun-cc-pVDZ[98] basis set on the ωB97X-D/def2-TZVP geometries. For the six isostructural cage pairs, the larger jun-cc-pVTZ basis set shifts the SAPT0 totals uniformly by −28 to −31 kJ/mol, mostly in dispersion, without changing their order. The SAPT0 induction was further split into polarization and charge transfer (SAPT0-CT), the charge transfer being the difference between the induction computed in the dimer-centered and in the monomer-centered basis sets,[99] and, for the $NH_3$ adducts at a common N–B distance, the SAPT0 exchange was partitioned over the atoms of the borane by functional-group SAPT (F-SAPT0).[100] Counterpoise-corrected DLPNO energies are reported as the ½-CP average.[101] SAPT2+ and SAPT2+δMP2 calculations with the aug-cc-pVDZ basis set were performed on five isostructural cage pairs (all but $C_{19}H_{19}N→BC_{19}H_{19}$), with aug-cc-pVTZ calculations up to SAPT2+(3)δMP2 on $C_4H_7N→BC_4H_7$ and $C_6H_9N→BC_6H_9$ (**Table S2**).

The interaction energies were also decomposed with the sobEDA method,[102] using Multiwfn (version 2026.12.11)[103,104] and Gaussian 16 Rev. A.03[105] output, at the B3LYP-D3(BJ)/def2-TZVP level (ultrafine grid) on the ωB97X-D/def2-TZVP adduct geometries. Each fragment was computed as a closed-shell species, frozen at its geometry in the adduct and in the full basis set of the adduct, so that every term is counterpoise-corrected. In this approach, the electrostatic, exchange and DFT correlation terms are the changes in these energies when the unrelaxed fragment densities are superimposed. Pauli repulsion is the energy rise on orthogonalizing the occupied fragment orbitals and is reported together with exchange as exchange-repulsion. The orbital term is the energy lowering as the orthogonalized wavefunction relaxes to self-consistency and contains both polarization and charge transfer. The dispersion term is the D3(BJ) contribution.[106,107] The five terms sum to the counterpoise-corrected B3LYP-D3(BJ) interaction energy. The B3LYP[108–110] density functional was used in place of ωB97X-D because sobEDA requires separate exchange and correlation energies, which Gaussian does not provide for range-separated functionals. Although B3LYP without a dispersion correction is known to describe dative N–B bonds poorly,[58] the sobEDA totals differ from the DLPNO-CCSD(T) interaction energies by 5.9 kJ/mol on average (12.2 kJ/mol at most, $r = 0.98$), comparable to counterpoise-corrected ωB97X-D (3.9 and 10.3 kJ/mol, $r = 0.99$). Without the D3(BJ) term, B3LYP under-binds by 51 kJ/mol on average and the correlation falls to $r = 0.77$.

Claude Opus 5.4–5.6 (Anthropic)[111] were used to write and run analysis scripts, compile tables, draft and/or edit text, and assist with project management. All results and text were checked and revised by the author, who takes full responsibility for the content. Images were generated with POV-Ray 3.7.[112]

On terminology: The term “dative” is used as described by Haaland: each complex dissociates most favorably into its closed-shell amine and borane.[14] As discussed below, the natural Lewis structure of every complex contains a single, strongly polarized two-center σ(N–B) (78–84% on N) interaction, whose Wiberg index (0.52–0.69 at TZVP) follows from that polarization. Absolute NBO magnitudes are found to be basis-set dependent[113] and, accordingly, are interpreted based on the calculated trends with the same basis set.[114,115] Additionally, N→B charge transfer, $q_{\mathrm{CT}}$, is defined as the total natural population analysis (NPA) charge of the amine fragment in the complex. For a neutral complex formed from two neutral fragments, this equals the negative of the NPA charge of the borane fragment and the charge transferred from donor to acceptor on complexation. $q_{\mathrm{CT}}$ is reported as a positive quantity in units of the elementary charge e. Atomic charges $q(\mathrm{B})$ and $q(\mathrm{N})$ are signed NPA charges in the complex, and $\Delta q(\mathrm{B})$ and $\Delta q(\mathrm{N})$ are their changes relative to the isolated, relaxed fragments.

# Results

The def2-family assessment that establishes TZVP for broader surveys is performed against both QZVP calculations for all isostructural cage pairs (to determine where adequate convergence of experimental observables occurs) and then against published data on systems relevant to this study. While this interaction is well known, the available experimental and theoretical work specific to hydrocarbon-incorporated dative bonding is limited. Binding energies and geometries exist together for only a few systems, with the relevant structural data originating largely from diffraction experiments. Due to the relative softness of the dative interaction, comparison of crystallographic measurements and vacuum-phase predictions would be expected to provide only an indirect measure of theoretical quality. Even the rigid, nonpolar dodecahedrane cage is found to deform due to crystal packing in a manner sufficient to observe $I_h \rightarrow T_h$ vibrational splitting in its solid,[116] demonstrating that the interactions in the crystal cell of even high-symmetry nonpolar cage hydrocarbons are still enough to potentially influence the quality of agreements (packing influences then compounded by the internal dipole alignments of the dative complexes). The high symmetries of these dative pairs also lend themselves to broad, resource-intensive methodological assessments to identify theory levels that balance predictive accuracy and cost, reducing similar needs in future studies of larger complexes.

The method assessment is presented stepwise, beginning with the basis set convergence of the computed quantities that define the “observables” of immediate interest upon synthesis: (1) the equilibrium N–B distance, (2) the dative binding energy, electronic ($D_{\mathrm{e}}$) and at 298 K ($\Delta H_{298}$), (3) rotational barriers between symmetric minima (as obtained from $C_{3v}$-constrained eclipsed configurations for available cases), and (4) the dipole moment. Whereas these predictions are found to converge well with TZVP against QZVP standards, the NBO analysis reveals a lack of such convergence, instead clustering among the SVP/SV(P) and TZV/TZVP/TZVPP sets in line with known basis set partitioning dependencies in NBO calculations. This basis set dependence is found to be addressable, and the trends toward QZVP values recoverable, from the use of smaller basis set geometries and single-point calculations with QZVP to obtain QZVP-quality NBO and binding energy predictions, providing an additional means to improved estimates of select properties at a greatly reduced computational cost. With a “workhorse” level of theory, ωB97X-D/def2-TZVP, identified from the survey, an additional assessment against DLPNO-CCSD(T) energies is performed, followed by a B/N structural and bond enthalpy analysis across relevant published data. Finally, the full survey of all cage pair combinations is presented. Tabulations of all raw data are provided as Supporting Information, consolidating the presentation here to key trends and select details in support of the ωB97X-D/def2-TZVP choice for the larger survey.

# Geometries, Binding Energies, And Dipole Moments

The key “observables” predictions for the isostructural dative complexes are provided in **Table S3**, with their associated trends relative to the QZVP optimization products summarized in **Figure 2**. The divergence of the SVP, SV(P), and TZV predictions across all calculations flags their general inability to approach the QZVP values, with TZVP marking the clear beginning of basis set convergence of the selected properties, providing generally excellent agreement with both TZVPP and QZVP. TZVPP roughly doubles the CPU time of the TZVP optimization and frequency calculations for nearly identical predictions. For the cage pairs, both basis sets are within 3% (and often far closer) of the QZVP values, whereas QZVP itself takes 15–78 times the CPU time of TZVP. As is presented below, obtaining effectively identical QZVP-quality results for select properties can also be accomplished from single-point energy calculations on the TZVP geometries at, again, considerable reduction in CPU time.

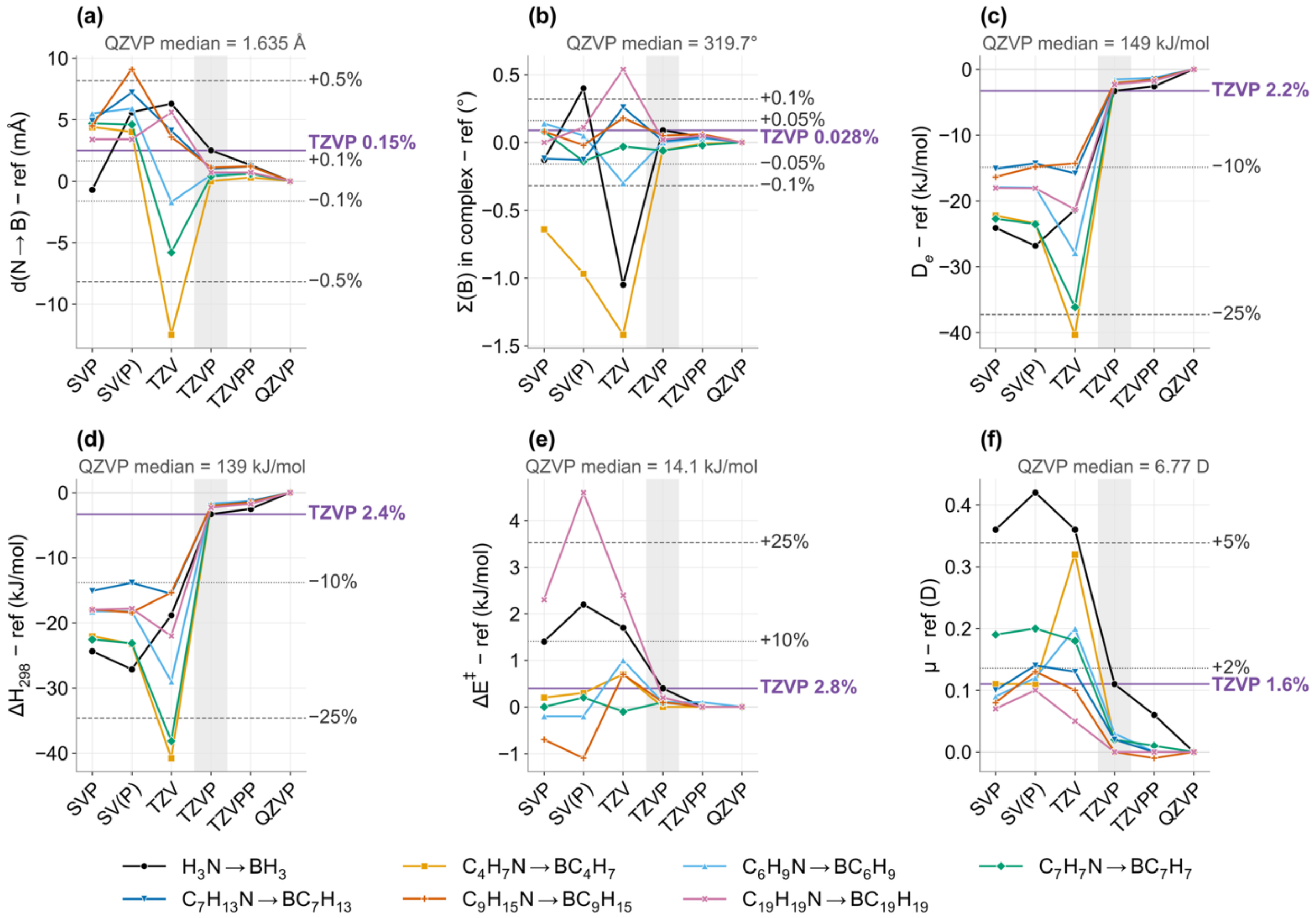

**Figure 2.** Each computed property shown as its deviation from QZVP across the def2 series for the seven staggered isostructural minima: (a) $d$(N–B) in mÅ, (b) Σ(B), the sum of the three C–B–C (H–B–H) bond angles in the optimized complexes, (c) $D_e$, (d) $\Delta H_{298}$, (e) the torsional barrier $\Delta E^{\ddagger}$ and (f) the dipole moment μ. The dotted and dashed lines sit at ±p% of the median QZVP value across the complexes (the median is printed at the top right of each panel). The solid purple line marks the worst TZVP deviation, labeled with its percentage: 0.15% ($d$(N–B)), 0.03% (Σ(B)), 2.2% ($D_e$), 2.4% ($\Delta H_{298}$), 2.8% ($\Delta E^{\ddagger}$) and 1.6% (μ), all of the median. The counterpoise correction falls from 16–21 kJ/mol at SVP to 2.9–4.4 kJ/mol at TZVP (at most 3.2% of $D_e$) and 0.7 kJ/mol at QZVP. The $C_{19}H_{19}N \rightarrow BC_{19}H_{19}$ QZVP $\Delta H_{298}$ and $\Delta E^{\ddagger}$ points are estimates (**Table S3**).

The electronic binding energy, $D_e$, is used as the basis set convergence measure because the thermal correction ($\Delta H_{298} - D_e$) is essentially basis-independent, changing by ≤ 0.13 kJ/mol from TZVP to QZVP for the six complexes with QZVP frequencies. The $D_e$ values and their percent differences from QZVP are provided in **Table 2**. The TZV and TZVP energy differences mark the clear divide in convergence across the def2 series, with the poorest TZV energy prediction ($C_4H_7N \rightarrow BC_4H_7$, −189.2 kJ/mol) over-bound by 40 kJ/mol versus the QZVP benchmark (whereas the TZVP energy differs by less than 3 kJ/mol for this complex). Again, recovery of QZVP-quality energies can be had from single-point calculations on the TZVP geometries (“QZVP//TZVP”, **Table 2**).

The rotational barriers about the N→B bond are the energies of the first-order saddle point eclipsed conformers (one imaginary frequency for the N→B rotation) about the $C_{3v}$-symmetric staggered minima. Of the 49 complexes, 35 have this specific transition state, with $\Delta E^{\ddagger}$ = 4.9–102.5 kJ/mol at the ωB97X-D/def2-TZVP level (provided in **Table S4**). The $C_3$-symmetric $C_7H_{13}N$ amine and $C_7H_{13}B$ borane combinations (13) are excluded from the rotational analysis due to no symmetry constraint being imposable, while the $C_{19}H_{19}N \rightarrow BC_6H_9$ eclipsed starting structure relaxes to a minimum within 0.2 kJ/mol of the staggered minimum, leaving no defined barrier. The barrier is also converged with basis set by TZVP (TZVP → QZVP changes $\Delta E^{\ddagger}$ by ≤ 0.4 kJ/mol) and DLPNO-CCSD(T)/def2-TZVP single points reproduce the DFT barriers to within 2.6 kJ/mol (**Table S5**). The eclipsed geometries for the complexes also contain elongated N→B bonds due to nearest-neighbor repulsions by 0.017–0.065 Å for 28 of the 35 pairs, but by 0.067–0.152 Å for six pairs involving $C_{19}H_{19}N/B$ or $C_9H_{15}N/B$ cages. The extreme case is $C_{19}H_{19}N \rightarrow BC_{19}H_{19}$, the stiffest rotor at $\Delta E^{\ddagger}$ 102.5 kJ/mol (105.1 kJ/mol at DLPNO-CCSD(T), **Table S5**) and the pair for which the eclipsed conformation results in a N→B bond elongation from 1.635 to 1.878 Å, making its transition state both rotation and bond-stretching.

**Table 2**. ωB97X-D electronic binding energies ($D_e$, kJ/mol) of the symmetric dative pairs by basis set, ordered by TZVP binding strength. In parentheses, $100 \times (D_e - D_e\text{,QZVP})/|D_e\text{,QZVP}|$.

| ***Complex*** | ***SVP*** | ***SV(P)*** | ***TZV*** | ***TZVP*** | ***TZVPP*** | ***QZVP*** | ***QZVP//TZVP*** |
|---|---|---|---|---|---|---|---|
| $C_6H_9N \rightarrow BC_6H_9$ | −217.1 | −217.2 | −227.1 | −200.7 | −200.5 | −199.2 | −199.2 |
| | (−9.0%) | (−9.0%) | (−14.0%) | (−0.8%) | (−0.7%) | | (0.0%) |
| $C_{19}H_{19}N \rightarrow BC_{19}H_{19}$ | −196.5 | −196.5 | −199.7 | −180.8 | −180.2 | −178.4 | −178.7 |
| | (−10.1%) | (−10.1%) | (−11.9%) | (−1.3%) | (−1.0%) | | (−0.1%) |
| $C_7H_7N \rightarrow BC_7H_7$ | −200.2 | −201.0 | −213.6 | −179.6 | −179.1 | −177.5 | −177.5 |
| | (−12.8%) | (−13.2%) | (−20.3%) | (−1.2%) | (−0.9%) | | (0.0%) |
| $C_4H_7N \rightarrow BC_4H_7$ | −171.1 | −172.3 | −189.2 | −151.0 | −150.6 | −148.9 | −148.9 |
| | (−14.9%) | (−15.7%) | (−27.1%) | (−1.4%) | (−1.1%) | | (0.0%) |
| $C_7H_{13}N \rightarrow BC_7H_{13}$ | −158.7 | −157.9 | −159.4 | −145.8 | −145.1 | −143.6 | −143.6 |
| | (−10.5%) | (−10.0%) | (−11.0%) | (−1.5%) | (−1.0%) | | (0.0%) |
| $C_9H_{15}N \rightarrow BC_9H_{15}$ | −151.0 | −149.4 | −148.9 | −136.7 | −136.1 | −134.6 | −134.6 |
| | (−12.2%) | (−11.0%) | (−10.6%) | (−1.6%) | (−1.2%) | | (0.0%) |
| $H_3N \rightarrow BH_3$ | −156.6 | −159.3 | −153.8 | −135.8 | −135.1 | −132.5 | −132.5 |
| | (−18.2%) | (−20.2%) | (−16.1%) | (−2.5%) | (−2.0%) | | (0.0%) |

## $^{11}B$ NMR And Solvent Sensitivity

The $^{11}B$ chemical shifts are provided as reference in **Tables S6–S8**. Chemical shifts at the ωB97X-D/def2-TZVP level reproduce the measured $^{11}B$ resonances of the pyridine and quinuclidine adducts of 1-boraadamantane (2-P and 2-Q, respectively) and of pyridine→trimethylborane (3-P), measured at −4.5, −4.4 and −0.2 ppm in $CDCl_3$,[4] with a uniform offset of −3.7 to −4.0 ppm, and the differences between them to within 0.5 ppm. With this consistency, the cage-pair NMR calculations are reported, and treated, as predictions for any synthetic effort. Across the series, complexation shifts the $^{11}B$ resonance upfield by 30–110 ppm. The size of this change depends largely on the borane: it is smallest for the two most pyramidal free boranes (30–36 ppm for $C_4H_7B$ and 62–69 ppm for $C_7H_7B$) and 86–104 ppm for the other four cages, while changing the amine moves it by at most 10.3 ppm for the cage boranes and 15 ppm for $BH_3$. The predicted chemical shifts run from −17 to −23 ppm for the 1-borabicyclo[1.1.1]pentane complexes to +11 to +21 ppm for the 1-boradodecahedrane complexes (level-of-theory comparisons against MP2/pcSseg-2 are given in **Table S9**).

Implicit solvation was modeled with SMD (Solvation Model based on Density)[117] single points in toluene and acetonitrile at the gas-phase geometries (**Table S10**). $H_3N \rightarrow BH_3$ is bound more strongly by 24 kJ/mol in toluene and by 42 kJ/mol in acetonitrile. The cage pairs, whose hydrocarbon frames surround the dative bond, respond less, and the response falls with increasing cage size. In toluene, the change ranges from 14.7 kJ/mol stronger ($C_4H_7N \rightarrow BC_4H_7$) to 3.8 kJ/mol weaker ($C_{19}H_{19}N \rightarrow BC_{19}H_{19}$), with only four pairs, all containing a $C_{19}H_{19}$ cage, bound more weakly than in the gas phase. In acetonitrile, binding strengthens by 13–20 kJ/mol for the three small boranes ($C_4H_7B$, $C_6H_9B$, $C_7H_7B$) and by less than 10 kJ/mol for the three larger ones, and re-optimization in acetonitrile changes $D_e$ by at most 0.8 kJ/mol. Acetonitrile itself is calculated to bind all six cage boranes ($\Delta E$ = −57 to −111 kJ/mol), so in that solvent the amine must displace a bound nitrile, which the implicit model does not describe.

# Natural Bond Orbital Analysis

Convergence of NBO properties is not observed by QZVP, instead clustering based on the number of s/p sets across the def2 subfamilies (SV(P)/SVP, TZV/TZVP/TZVPP, QZVP). All NBO properties change in magnitude with basis set choice, but only $\Delta q(\mathrm{N})$, the change in charge on complexation of the nitrogen, changes sign, slightly negative at SV(P)/SVP in eight structures and positive from TZVP through QZVP in all 13 structures (the six staggered/eclipsed pair $C_{3v}$ complexes and the $C_3$ $C_7H_{13}N/B$ complex), and at TZV in all but staggered dodecahedrane (−0.002 *e*). The lack of NBO convergence is deemed a minor issue due to the known basis set sensitivity of the partitioning schemes,[113,118] with the consistency of trends in NBO properties across the same basis set for a structure series the proper data to consider. That said, the benefit of applying larger basis sets to optimized geometries for the improvement of other electronic structure properties warrants consideration of the same type here to determine how well TZVP is a structural basis for, specifically, subsequent QZVP single-point calculations. These results are provided in **Table S11**, with select trends visualized in **Figure 3**.

The division of the NBO trends is defined by the s/p basis function sets and not by the presence of polarization functions:[119,120] for B and N, SV(P) and SVP with [3s2p], TZV, TZVP and TZVPP with [5s3p], and QZVP with [7s4p]. The addition of polarization functions (SV(P) → SVP, TZV → TZVP → TZVPP) moves the Wiberg Bond Index[121] (WBI) by at most 0.014, while changing the s/p set moves it by 0.05–0.13 (from double- to triple-ζ, upwards) and 0.02–0.06 (from triple- to quadruple-ζ, downwards) for these isostructural pairs. These trends are due to the WBI and the natural population analysis (NPA) charges being built from the density in the natural atomic orbital (NAO) basis, where almost all density sits in the natural minimal basis (1s for H; 1s, 2s and 2p for B, C and N) for each atom. Polarization functions are relegated to the Rydberg NAOs, which hold only 0.13% (SV(P)), 0.17% (SVP), 0.07% (TZV), 0.13% (TZVP), 0.14% (TZVPP) and 0.18% (QZVP) of the electrons in $H_3N \rightarrow BH_3$, contributing almost nothing to the description. This is also why TZVP is effectively identical to TZVPP for every NBO property and, because polarization functions demonstrably change the binding energies but leave the WBI values nearly unchanged, why TZV tracks TZVP and TZVPP closely for the WBI and NPA charges despite its poor suggested performance among the “observables” properties.

The changes from TZV/TZVP/TZVPP to QZVP are of concern only if both trends and magnitudes of NBO predictions are deemed key to understanding the bonding behavior in these systems. Many NBO descriptors at TZVP are 10–30% different from QZVP (WBI 10%, $q_{\mathrm{CT}}$ 10%, the natural charges on boron ($q(\mathrm{B})$) 25% and nitrogen ($q(\mathrm{N})$) 30%, and the sum of the second-order perturbation energies of all donor NBOs with the $\sigma^*$(N–B) antibond, $E^{(2)}(\sigma)$, 26%), while others are very close (%N, the polarization of the σ(N–B) bonding NBO toward nitrogen, at 2.6%, %s(B), the percentage s character of boron natural hybrid orbital in that σ(N–B) bond, at 3.3%, and σ(N–B) occupancy at 0.45%). There are many large relative differences across the NBO descriptors despite 0.03–2.8% TZVP differences from QZVP for key property predictions discussed above. Without value convergence from TZVP to QZVP, it cannot be demonstrated that QZVP is itself a limit to test convergence against (in as much as a basis set limit would be expected to exist for such partitioned quantities). As discussed in the context of recovering select properties from single-point calculations on lower-level optimizations, any value in obtaining a best-estimate set of NBO predictions across the def2 series can exploit the fact that the basis set is found to be far more important than the geometry of converged def2 structures. A QZVP single point on the TZVP geometry reproduces the NBO predictions of all QZVP optimizations. For the $C_6H_9N/B$ pair, a TZVP single point on the SVP geometry recovers the TZVP-optimized WBI to 0.004 and $q(\mathrm{B})$ to 0.01 *e*. Additionally, changing the basis from SVP to TZVP on the SVP geometry changes $q(\mathrm{B})$ by 0.335 *e*, while changing the geometry from SVP to TZVP at the TZVP basis changes it by only 0.007 *e*.

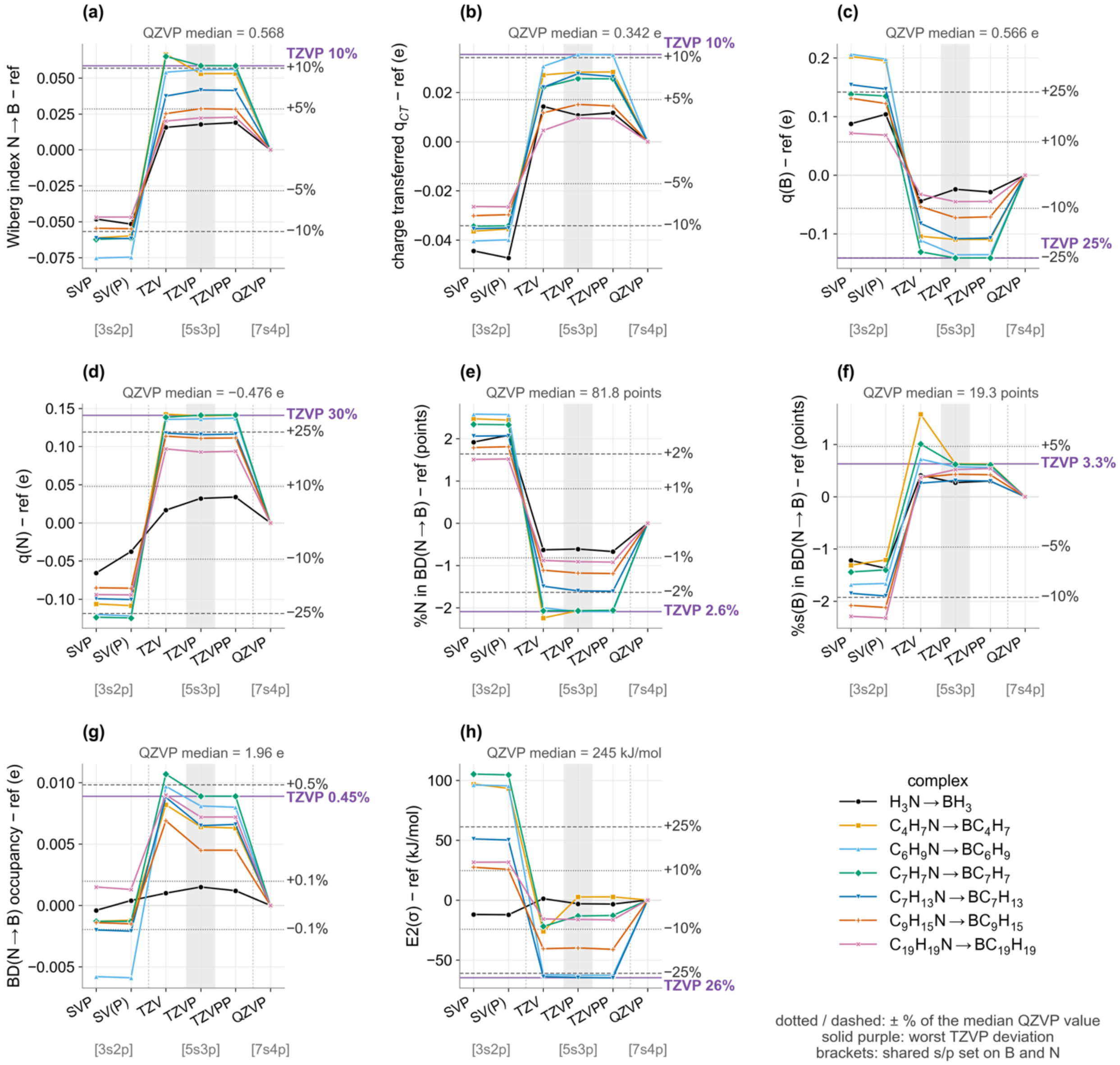

**Figure 3.** Eight NBO descriptors shown as their deviations from QZVP across the def2 series for the seven staggered minima. (a) Wiberg bond index, (b) $q_{CT}$, (c) $q$(B), (d) $q$(N), (e) %N in BD(N–B), (f) %s(B), (g) BD(N–B) occupancy, (h) $E^{(2)}(\sigma)$. Maximum |TZVP − TZVPP| differences: WBI at 0.0012, %N at 0.06 points, %s(B) at 0.03, $q$(B) at 0.005 ($H_3N \rightarrow BH_3$; ≤0.0014 for the cages), $q$(N) at 0.002, $E^{(2)}(\sigma)$ at 1.2 kJ/mol. WBI value alone does not distinguish dative from “polar covalent,” but values far below 1.0 in these complexes reflect strong polarization of the σ(N–B) bond orbital toward N.

Trends in NBO properties are in line with previous reports[86] and, despite some larger percent differences for $q$(N) and $q$(B), largely carry over to the larger basis set (Spearman $\rho \geq 0.9$ between TZVP and QZVP over the seven staggered pairs). The exception is $E^{(2)}(\sigma)$, whose order among the six cage pairs is not preserved ($\rho = -0.03$). For all pairs, NBO localizes a two-center σ(N–B) bond orbital, not an $n_N \rightarrow n^*_B$ donation. Relevant descriptors for the dative interaction are bond occupancy, polarization, and hybridization. $E^{(2)}(\sigma)$ instead measures mainly delocalization of the cage C–C bonds into σ*(N–B) (52–84% of the total in the symmetric cage pairs at TZVP). With WBIs between 0.49 and 0.68 over all 13 structures at TZVP, the bond description for all is also consistent with a strongly polarized, donor-dominated bond (for reference, 0.08 ($H_3N \cdots BH_3$ at 3.00 Å), 0.87 (90°-twisted $H_2N–BH_2$, σ only), 1.05 (ethane C–C) and 1.25 (planar $H_2N=BH_2$), all at the ωB97X-D/def2-TZVP level), with the bond orbital 78 to 84% on the nitrogen (TZVP; 80–85% QZVP). The NPA places −0.22 *e* on the boron in $H_3N→BH_3$ and flips the sign in the cages across a range of +0.33 to +0.82 *e* (TZVP). The dodecahedrane ($C_{19}H_{19}N/B$) frame has the most positive and, with cubane ($C_7H_7N/B$) and nortricyclane ($C_6H_9N/B$), among the most s-rich boron atoms ($q$(B) = +0.82 *e* at TZVP, +0.87 *e* at QZVP, %s at 20.7–21.3 in the staggered conformer) in the series.

On complexation, every boron becomes more negative ($Δq$(B) −0.17 to −0.54 *e* at TZVP) and every nitrogen slightly more positive ($Δq$(N) +0.01 to +0.24 *e*), consistent with N→B donation of 0.32 to 0.39 *e* at TZVP to the borane fragment ($q_{CT}$). Across the entire basis set series, $q_{CT}$ varies by 0.04–0.08 *e* (12–25%), but its order across the pairs is nearly unchanged, making it a useful metric for comparison: SV(P)/SVP at 0.28 to 0.34 *e*, the TZV/TZVP/TZVPP series spans 0.32 to 0.39 *e*, and QZVP reduces to 0.31 to 0.38 *e*. The $q_{CT}$ trends contrast with the $E^{(2)}(σ)$ values, which are the most erratic NBO descriptor across the basis series and should be treated as the most qualitative measure in these systems. Even within the [5s3p] group the $C_4H_7N/B$ pair is irregular: TZV gives 408 kJ/mol against 437 kJ/mol at TZVP (7% lower), where other cages agree to within 0.5% (except $C_7H_7N/B$ at 4%). Between the s/p groups the differences are larger: SVP overestimates $E^{(2)}(σ)$ relative to TZVP by 1.2–1.85× in the cages (most for $C_6H_9N/B$, 347 vs. 188 kJ/mol; 531 vs. 437 kJ/mol for the $C_4H_7N/B$ pair), while it underestimates it for $H_3N→BH_3$ (16.5 vs. 25.4 kJ/mol).

# Normal Mode Analyses

Unlike binding energies and NBO descriptors, vibrational frequencies cannot be improved with single-point calculations: they depend on the geometry and must be calculated at a minimum of the same level of theory. They are therefore a key determinant in the choice of TZVP as the smallest basis set for the broader survey. Both in terms of N–B stretch mode energies and in terms of the number of modes in which the N–B stretch contributes (*participation ratio*), TZVP marks the point in the series where results are nearly identical to QZVP for the six complexes with QZVP frequencies ($C_{19}H_{19}N→BC_{19}H_{19}$ against TZVPP, **Table 3**, **Figure 4**, **Table S12**) at, again, a tiny fraction of the wall-time cost. Anharmonic corrections adjust the placements of the N–B fundamentals but also reveal complications in attempting to reduce the sampling space of harmonic mode corrections in these cage systems by way of VPT2. The results from this initial effort are presented and discussed in the SI.

The $H_3N→BH_3$ N–B stretch is the most localized mode in this series at 669 $cm^{−1}$ (TZVP), containing 85–89% of the total N–B stretch contribution to the normal modes of the complex at every basis (87% at TZVP). Among the cages, the N–B stretch couples into cage skeleton breathing and C–C/C–B/C–N skeletal modes, spreading over 3.6–7.2 normal modes at TZVP and with the most prominent N–B mode containing only 21–47% of the total N–B contributions to the normal modes. Localization decreases in the cages as $C_4H_7N/B$, $C_{19}H_{19}N/B$ and $C_7H_7N/B$ (45–47%) → $C_9H_{15}N/B$ (34%, over 5.7 modes) → $C_6H_9N/B$ (28% at TZVP, 46% at SVP) → $C_7H_{13}N/B$ (21%, over 7.2 modes). The N–B bond stiffness order at TZVP (**Table 3**): $C_7H_7N/B$ 2.96 > $C_6H_9N/B$ 2.64 ≈ $C_4H_7N/B$ 2.62 > $C_{19}H_{19}N/B$ 2.06 > $H_3N→BH_3$ 1.80 > $C_7H_{13}N/B$ 1.67 > $C_9H_{15}N/B$ 1.50 mdyn/Å, is converged at TZVP against QZVP (within 1.3% for the six staggered QZVP normal mode analyses), follows N–B bond length in a Badger-type relation[122]: $r$ = −0.98 between $k_c$ and $d$(N–B) over the seven pairs (−0.99 over the six cages), and correlates only weakly with the binding energy. The strongest symmetric binder combination, $C_6H_9N/B$ (−200.7 kJ/mol at ωB97X-D/TZVP), is not the stiffest bond ($C_7H_7N/B$), and $C_{19}H_{19}N/B$ is predicted to bind as strongly as $C_7H_7N/B$ (−180.8 vs. −179.6 kJ/mol) despite a 30% softer bond. Over the seven symmetric pairs, stiffness and binding energy are found to be only loosely related ($r = −0.70$, $n = 7$), in keeping with the “deep well, soft bond” picture of the dative bond, with the long-bonded cages $C_9H_{15}N/B$ ($k_c$ 1.50 mdyn/Å, N–B 1.698 Å, $D_e$ −134.1 kJ/mol; −136.7 kJ/mol at ωB97X-D/TZVP) and $C_7H_{13}N/B$ ($k_c$ 1.67 mdyn/Å, N–B 1.671 Å, $D_e$ −148.5 kJ/mol; −145.8 kJ/mol at ωB97X-D/TZVP) 17% and 7%, respectively, softer than $H_3N→BH_3$ ($k_c$ 1.80, N–B 1.647 Å, $D_e$ −129.4 kJ/mol from ½-CP DLPNO-CCSD(T)) despite binding as or more strongly.

**Table 3.** The predominant N–B stretching mode across the cage pair series, as well as the number of modes across which the N–B stretching motion is a contributor. For each basis: mode (share) = frequency ($cm^{-1}$) of the normal mode carrying the largest share of the N–B stretch, with that share $c_k$ in parentheses; PR = *participation ratio*, the effective number of normal modes the N–B stretch is spread over (1 = a pure local mode). $k_c$ = relaxed (compliance) force constant of the N–B bond (mdyn/Å), at TZVP and QZVP (“T / Q”).

| Complex | SVP mode | SVP PR | SV(P) mode | SV(P) PR | TZV mode | TZV PR | TZVP mode | TZVP PR | TZVPP mode | TZVPP PR | QZVP mode | QZVP PR | $k_c$ T / Q |
|---|---|---|---|---|---|---|---|---|---|---|---|---|---|
| $H_3N \rightarrow BH_3$ | 679 (0.85) | 1.4 | 668 (0.86) | 1.4 | 685 (0.89) | 1.3 | 669 (0.87) | 1.3 | 671 (0.86) | 1.3 | 672 (0.86) | 1.3 | 1.80 / 1.83 |
| $C_4H_7N \rightarrow BC_4H_7$ | 1270 (0.42) | 4.1 | 1272 (0.43) | 4.0 | 1291 (0.50) | 3.3 | 1259 (0.47) | 3.6 | 1259 (0.47) | 3.6 | 1260 (0.47) | 3.6 | 2.62 / 2.61 |
| $C_6H_9N \rightarrow BC_6H_9$ | 1113 (0.46) | 3.9 | 1114 (0.45) | 4.1 | 1118 (0.41) | 4.3 | 1112 (0.28) | 5.7 | 1112 (0.29) | 5.7 | 1112 (0.28) | 5.7 | 2.64 / 2.64 |
| $C_7H_7N \rightarrow BC_7H_7$ | 1202 (0.44) | 3.9 | 1205 (0.45) | 3.8 | 1211 (0.38) | 3.7 | 1196 (0.45) | 4.0 | 1196 (0.45) | 4.0 | 1195 (0.45) | 4.0 | 2.96 / 2.95 |
| $C_7H_{13}N \rightarrow BC_7H_{13}$[a] | 1047 (0.21) | 7.8 | 852 (0.18) | 9.3 | 845 (0.32) | 5.8 | 846 (0.21) | 7.2 | 846 (0.22) | 7.3 | 1048 (0.21) | 7.3 | 1.67 / 1.67 |
| $C_9H_{15}N \rightarrow BC_9H_{15}$ | 749 (0.35) | 5.6 | 747 (0.38) | 5.2 | 824 (0.21) | 7.1 | 747 (0.34) | 5.7 | 747 (0.34) | 5.7 | 746 (0.34) | 5.7 | 1.50 / 1.50 |
| $C_{19}H_{19}N \rightarrow BC_{19}H_{19}$ | 924 (0.47) | 4.1 | 926 (0.47) | 4.1 | 928 (0.46) | 4.3 | 920 (0.47) | 4.1 | 920 (0.47) | 4.2 | —[b] | —[b] | 2.06 / —[b] |

a. For $C_7H_{13}N \rightarrow BC_7H_{13}$, the N–B stretch is shared almost equally between two modes near 846 and 1048 $cm^{-1}$, each carrying a share of about 0.21. The mode with the larger share changes from basis to basis: 1047 (SVP), 852 (SV(P)), 845 (TZV), 846 (TZVP and TZVPP; at TZVP 0.213 against 0.213 for the 1048 $cm^{-1}$ mode) and 1048 $cm^{-1}$ (QZVP). The apparent ~200 $cm^{-1}$ jump is a swap between two near-equal modes. Followed across bases, the 1048 $cm^{-1}$ mode is converged: 1047–1052 $cm^{-1}$ at every basis, 1048 $cm^{-1}$ at both TZVP and QZVP, with a share of 0.212–0.214 from TZVP up (**Table S12**). This is the convention of **Figure 4**, where an open marker means the followed mode is not the largest-share mode for that basis set.

b. QZVP normal mode analyses of the dodecahedrane cage pair are computationally demanding despite the $C_{3v}$ symmetry of its conformation and not reported as part of this study. TZVPP results are used as the reference in **Figure 4**.

## ωB97X-D vs. DLPNO-CCSD(T)

The reliability of the ωB97X-D/def2-TZVP bond energy predictions is additionally tested against half-counterpoise-corrected (½-CP) DLPNO-CCSD(T)/def2-TZVP energies[101] on the ωB97X-D/def2-TZVP geometries and is summarized in **Table 4**. The ½-CP choice was tested at def2-QZVP (**Table S13**). For $NH_3$ adducts of five of the six cage boranes, the def2-TZVP ½-CP interaction energies agree with the def2-QZVP values to within 0.5 kJ/mol, and for four isostructural cage pairs to within 3.2 kJ/mol. For these nine complexes the def2-TZVP ½-CP value lies between the uncorrected and fully corrected def2-QZVP energies. Except for the highly strained $C_4H_7N/B$ cage pair (at −10.1 kJ/mol), cage agreement is within 5.3 kJ/mol at a small fraction of the DLPNO wall-time cost. The ωB97X-D/TZVP level over-binds every pair except $C_7H_{13}N \rightarrow BC_7H_{13}$ (+2.7 kJ/mol), while with QZVP it under-binds $C_7H_{13}N \rightarrow BC_7H_{13}$ (+4.9 kJ/mol), $C_6H_9N \rightarrow BC_6H_9$ (+0.9 kJ/mol) and $C_{19}H_{19}N \rightarrow BC_{19}H_{19}$ (+0.1 kJ/mol).

**Table 4**. ωB97X-D vs. DLPNO-CCSD(T) $D_e$ for the isostructural cage pairs (in kJ/mol). All with the ωB97X-D/def2-TZVP geometries except the QZVP column. CP $D_e$ = uncorrected + BSSE; best estimate = uncorrected + BSSE/2. “TZVP − best” and “QZVP − best” are ωB97X-D (uncorrected) minus the DLPNO best estimate: negative = ωB97X-D over-binds. The QZVP BSSE is 0.7 kJ/mol for every pair (not computed for $C_{19}H_{19}N \rightarrow BC_{19}H_{19}$). $T_1$ (coupled-cluster singles diagnostic) is the largest value among the complex and its fragments; all are ≤ 0.013 (single-reference; 0.02 = threshold for multireference character).

| Complex | TZVP $D_e$ | BSSE | CP $D_e$ | QZVP $D_e$ | DLPNO $D_e$ | DLPNO BSSE | DLPNO CP | DLPNO (½-CP) | TZVP − best | QZVP − best | $T_1$ |
|---|---|---|---|---|---|---|---|---|---|---|---|
| $C_6H_9N \rightarrow BC_6H_9$ | −200.7 | 2.9 | −197.8 | −199.2 | −210.5 | 20.9 | −189.6 | −200.1 | −0.7 | +0.9 | 0.0103 |
| $C_{19}H_{19}N \rightarrow BC_{19}H_{19}$ | −180.8 | 3.8 | −176.9 | −178.4 | −190.7 | 24.3 | −166.4 | −178.5 | −2.2 | +0.1 | 0.0108 |
| $C_7H_7N \rightarrow BC_7H_7$ | −179.6 | 3.1 | −176.4 | −177.5 | −183.4 | 18.3 | −165.1 | −174.2 | −5.3 | −3.3 | 0.0128 |
| $C_4H_7N \rightarrow BC_4H_7$ | −151.0 | 3.2 | −147.9 | −148.9 | −149.7 | 17.6 | −132.1 | −140.9 | −10.1 | −8.0 | 0.0117 |
| $C_7H_{13}N \rightarrow BC_7H_{13}$ | −145.8 | 3.1 | −142.8 | −143.6 | −160.0 | 22.9 | −137.1 | −148.5 | +2.7 | +4.9 | 0.0105 |
| $C_9H_{15}N \rightarrow BC_9H_{15}$ | −136.7 | 3.1 | −133.6 | −134.6 | −145.1 | 21.9 | −123.2 | −134.1 | −2.6 | −0.5 | 0.0107 |
| $H_3N \rightarrow BH_3$ | −135.8 | 4.4 | −131.4 | −132.5 | −135.9 | 13.0 | −122.9 | −129.4 | −6.4 | −3.1 | 0.0084 |

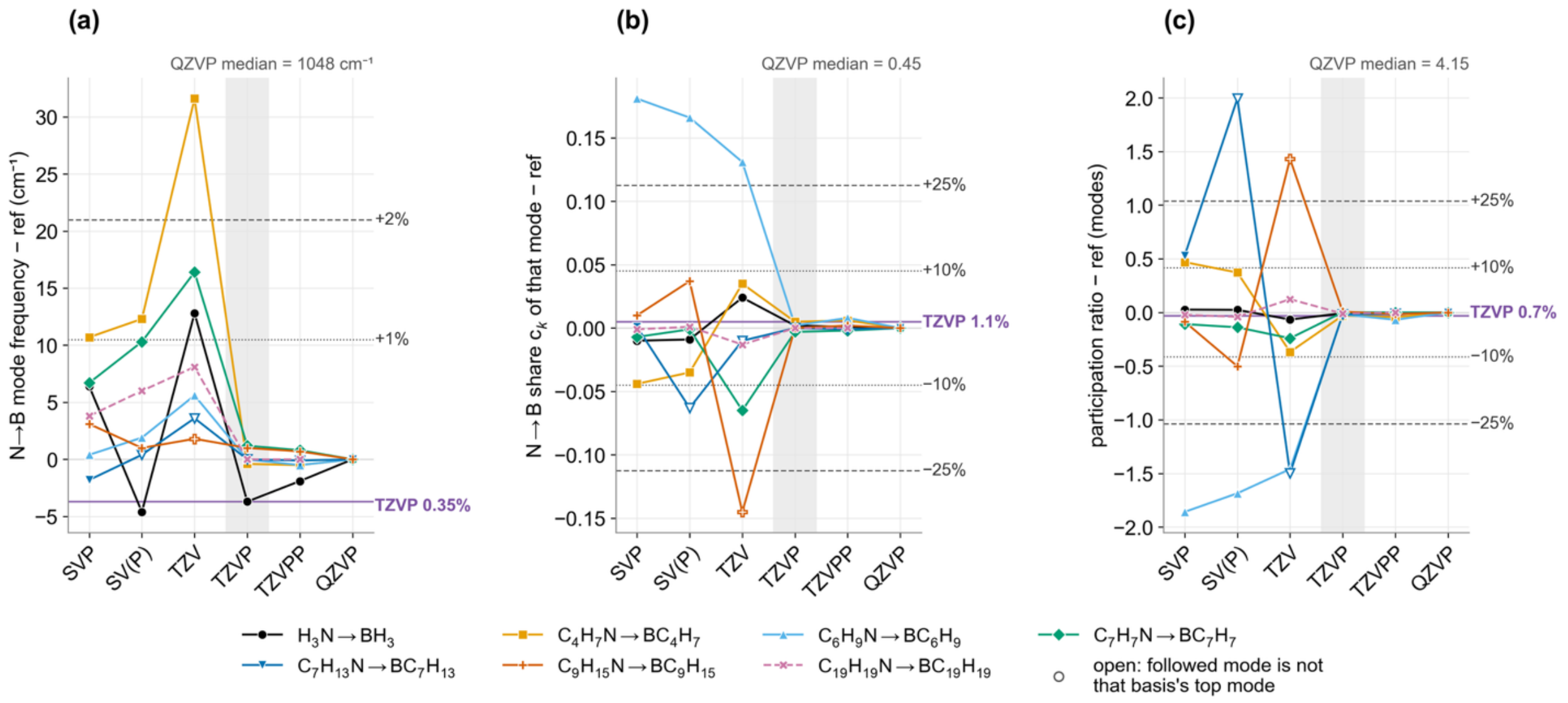

**Figure 4.** Basis-set convergence of the N–B stretching vibration for the seven staggered complexes (ωB97X-D, def2 series), shown as deviations from the QZVP value. (a) Frequency of the normal mode carrying the largest share of the N–B stretch. (b) The N→B share of the mode in (a), $c_k = (u \cdot Q_k)^2$, where u is the normalized mass-weighted N–B stretch vector and $Q_k$ the mass-weighted normal mode. (c) *Participation ratio*, $PR = 1/\Sigma c_k^2$, the effective number of normal modes over which the N–B stretch is distributed. The QZVP mode is followed across the basis series by frequency among the three largest-share modes of each basis. Open markers indicate a basis in which the followed mode is not the mode with the largest share. The gray band marks the TZVP basis set position. Dotted and dashed lines mark ±p% of the median QZVP value across the complexes (given above each panel: 1048 $cm^{-1}$, 0.45 and 4.15). The solid purple line marks the largest TZVP deviation: 0.35%, 1.1% and 0.7%. $C_{19}H_{19}N \rightarrow BC_{19}H_{19}$ is referenced to TZVPP (no QZVP frequencies).

# Comparisons With Existing Theory And Experiment

The selection process for ωB97X-D/def2-TZVP for the broader survey ends with comparisons to existing data, for which only a small set of structures are available, reported over a range of almost 80 years and, for select observables, only available from crystallography. To expand the opportunity for comparisons, a number of these additional dative complexes have been subjected to TZVP and QZVP calculations. The complete survey of crystallographic and gas-phase distances is summarized in **Table 5**. The cage complexes and pyridine→$BMe_3$ agree with experiment to within 0.014 Å, despite the noted softness of the dative contact and the expected influence of crystal packing. The expected exceptions are crystalline $H_3N \rightarrow BH_3$, where dative and strong dihydrogen bonding combine to shorten the N→B distance by 0.06–0.08 Å from its gas-phase value, and crystalline $H_3N \rightarrow BF_3$, which is 0.10 Å shorter than the calculated gas-phase distance. $Me_3N \rightarrow BMe_3$ is the one gas-phase exception: its microwave distance, derived with assumed methyl-group geometries, is 0.047 Å shorter than calculated. Neglecting crystal packing, the change in energy required to shift gas-phase distances to crystal distances can be estimated trivially from rigid donor shifts (**Table 6**). Rigid compression scans of $H_3N \rightarrow BH_3$ and $H_3N \rightarrow BF_3$ give soft force constants, $k$ ≈ 2.2–2.5 mdyn/Å at ωB97X-D/def2-TZVP and 2.1–3.2 mdyn/Å at DLPNO-CCSD(T)/def2-TZVP. These exceed the relaxed constant (1.80 mdyn/Å for $H_3N \rightarrow BH_3$) because the other coordinates cannot respond as *r*(N–B) changes. The resulting energy increases are small for these two adducts (1.8 to 7.0 kJ/mol) and negligible for the larger hydrocarbon cage combinations.

Finally, available complexation energies are summarized in **Table 7**. Excluding $H_3N \rightarrow BF_3$ (discussed below), three of the TZVP enthalpies differ from experiment by more than 10 kJ/mol: 2-P (13.4 kJ/mol too strong), $Me_3N \rightarrow BMe_3$ (10.7 kJ/mol too weak) and 3-P (10.1 kJ/mol too weak). For quinuclidine→$BMe_3$, DLPNO-CCSD(T) reproduces the reported gas-phase association enthalpy (−83.4 ± 4.2 kJ/mol[3]), while ωB97X-D under-binds by 5.3 kJ/mol at TZVP (8.0 kJ/mol at QZVP). The computed $\Delta H$ difference between 298 and 373 K for

quinuclidine→$BMe_3$ is only 0.4 kJ/mol and the same difference for pyridine→$BMe_3$ at its measured 368–413 K range is 0.5–0.8 kJ/mol from 298 K, making the temperature difference not a significant contributor. The error is, instead, attributable to the functional and its treatment of $BMe_3$, with ωB97X-D under-binding every $BMe_3$ adduct relative to DLPNO by 3.5–8.2 kJ/mol at TZVP (4.8–10.0 kJ/mol at QZVP). Fragment decomposition of the TZVP electronic difference (+5.8 kJ/mol) splits this value into three terms, with two being overestimated preparation energies, +2.1 kJ/mol for pyramidalizing $BMe_3$ and +3.4 kJ/mol for the $sp^3$ amine nitrogen, and the third a very small interaction term difference (+0.3 kJ/mol). $H_3N→BF_3$ has the largest deviation of all (+18.5 to +23.8 kJ/mol across ωB97X-D/TZVP, ωB97X-D/QZVP and DLPNO-CCSD(T)), but it is excluded from the MAE because the −100.4 kJ/mol tabulated by Plumley and Evanseck[46] is not matched by their own high-level calculations (−82.0 and −84.5 kJ/mol), both of which lie 0.1–7.9 kJ/mol stronger than calculated here.

**Table 5**. Available relevant experimental N–B dative bond distances and their TZVP/QZVP theoretical predictions.

| ***Complex*** | ***Experiment (Å)*** | ***TZVP/QZVP (Å)*** | ***Δ (TZVP − Exp)*** | ***Notes*** |
| ---: | :---: | :---: | :---: | :---: |
| *pyridine→1-boraadamantane (2-P)* | 1.638(2), X-ray[4] | 1.633 / 1.632 | −0.005 | |
| *quinuclidine→1-boraadamantane (2-Q)* | 1.673(3), X-ray, 153 K[4] | 1.687 / 1.686 | +0.014 | B3LYP 1.712, MP2 1.678[4] |
| *3,5-dimethylazaadamantane→1-boraadamantane* | 1.690(3), X-ray, 153 K[20] | 1.700 (TZVP) | +0.010 | |
| *pyridine→$BMe_3$ (3-P)* | 1.664(2), X-ray[4] | 1.678 / 1.677 | +0.014 | |
| $H_3N→BH_3$ | 1.658 gas, microwave $r_s$ (1.6576)[43] | 1.647 / 1.645 | −0.011 | $r_s$ (substitution, exp.) vs. computed $r_e$ |
| *$H_3N→BH_3$, crystal* | 1.58(2) neutron, 200 K[44]; 1.597 X-ray[123] | (gas 1.647) | — | |
| $H_3N→BF_3$ | 1.578(1), X-ray[124] | 1.682 / 1.683 | (+0.104) | flat $BF_3$–N potential, crystal field |
| $Me_3N→BMe_3$ | 1.698, microwave[125] | 1.745 / 1.744 | +0.047 | |

**Table 6.** Gas-phase (computed) to crystal (experimental) N–B distance changes and the rigid-donor-shift energies associated with the gas-phase changes in those distances (with the def2-TZVP basis set).

| ***Complex*** | ***r(N–B) gas → crystal (Å)*** | ***ωB97X-D (kJ/mol)*** | ***DLPNO (kJ/mol)*** |
| ---: | :---: | :---: | :---: |
| *$H_3N→BH_3$ (X-ray)* | 1.647 → 1.597 | +1.78 | +2.41 |
| *$H_3N→BH_3$ (neutron, 200 K)* | 1.647 → 1.580 | +3.31 | +4.22 |
| $H_3N→BF_3$ | 1.682 → 1.578 | +7.03 | +6.68 |
| *pyridine→1-boraadamantane (2-P)* | 1.633 → 1.638 | +0.02 | +0.01 |
| *pyridine→$BMe_3$ (3-P)* | 1.678 → 1.664 | +0.12 | +0.09 |
| *quinuclidine→1-boraadamantane (2-Q)* | 1.687 → 1.673 | +0.13 | +0.03 |
| *3,5-dimethylazaadamantane→1-boraadamantane* | 1.700 → 1.690 | +0.07 | +0.00 |

For pyridine→1-boraadamantane (2-P), ωB97X-D and DLPNO-CCSD(T) agree with each other to within 0.2 kJ/mol for QZVP, and both give an association enthalpy about 12 kJ/mol stronger than the experimental −95.0 ± 2.9 kJ/mol. The experimental value was not measured directly in the gas phase, but instead derived from a thermochemical cycle of four calorimetric measurements: complex formation in pyridine solution, dissolution of the crystalline complex, and the sublimation enthalpies of 1-boraadamantane and of the complex.[126] The agreement between the two methods is consistent with accumulated error in the thermochemical cycle being the possible source of the difference, although an error common to both, such as the harmonic treatment itself, cannot be excluded.

The directly measured gas-phase enthalpies reveal the potential size of the reference error. DLPNO-CCSD(T) reproduces the quinuclidine→$BMe_3$ value within its uncertainty, but falls outside the reported error bars for 3-P (6.6 kJ/mol too weak) and, more narrowly, for $Me_3N→BMe_3$ (−71.2 kJ/mol against −73.7 ± 0.8 kJ/mol[127]). ωB97X-D under-binds $Me_3N→BMe_3$ by 10.7 kJ/mol at TZVP (12.5 kJ/mol at QZVP), consistent with its under-binding of the other $BMe_3$ adducts. Given the known sensitivity of $BMe_3$ adducts to the functional, the $\Delta H$ underestimate for 3-P and overestimate for 2-P by ωB97X-D deserve attention in broader theoretical work.

**Table 7**. Available experimental gas-phase association enthalpy measurements and calculated ωB97X-D and DLPNO-CCSD(T) values (with def2-TZVP, energies in kJ/mol and calculations at 298 K). Mean absolute errors, excluding $H_3N{\rightarrow}BF_3$ ($n = 5$): ωB97X-D 9.0 kJ/mol at QZVP, 8.8 kJ/mol at TZVP, 4.7 kJ/mol with DLPNO.

| *Complex* | *Experiment* | *ωB97X-D<br>ΔH TZVP (Δ)* | *ωB97X-D<br>ΔH QZVP (Δ)* | *DLPNO<br>½-CP ΔH (Δ)* |
| ---: | :---: | :---: | :---: | :---: |
| $Me_3N{\rightarrow}BMe_3$ | −73.7 ± 0.8[127] | −63.0 (+10.7) | −61.2 (+12.5) | −71.2 (+2.6) |
| $H_3N{\rightarrow}BH_3$ | −113.8[5] | −118.3 (−4.5) | −115.0 (−1.2) | −111.9 (+1.9) |
| *quinuclidine*→$BMe_3$ | −83.4 ± 4.2, 373 K[3] | −78.1 (+5.3) | −75.4 (+8.0) | −83.9 (−0.5) |
| *pyridine→1-boraadamantane (2-P)* | −95.0 ± 2.9[126] | −108.4 (−13.4) | −106.7 (−11.7) | −106.8 (−11.8) |
| $H_3N{\rightarrow}BF_3$ | −100.4[46] | −81.9 (+18.5) | −76.6 (+23.8) | −80.4 (+20.0) |
| *pyridine*→$BMe_3$ *(3-P)* | −71.1 ± 0.8, 368–413 K[128] | −61.0 (+10.1) | −59.7 (+11.4) | −64.5 (+6.6) |

# The Dative Cage Pair Matrix

Upon the determination of def2-TZVP as an excellent balance in the property prediction of the symmetric cage pairs, the larger dative binding analysis is performed across all 49 N–B pairs and under the same use of $C_{3v}$ symmetry constraints (as applicable) to obtain rotational barriers. The dataset for this analysis is significant and available as Supporting Information. The consistency in binding energies and ordering is additionally demonstrated for all 49 pairs with ωB97M-V (available in Psi4) and M06-2X, which reproduce the DLPNO-CCSD(T) ordering with Spearman $\rho = 0.993$ and 0.970 and mean absolute differences of 4.4 and 3.6 kJ/mol, respectively (**Figure S1**, **Table S14**). Noteworthy trends and select predictions among the dative interaction pairs are reported below, with further analysis presented in the Discussion.

## N–B Bond Lengths And Structure Trends

The N–B bond lengths range from 1.536 Å ($C_7H_7N/B$) to 1.698 Å ($C_9H_{15}N/B$), bounded by isostructural cage pairs (the simple $H_3N{\rightarrow}BH_3$ resides toward the longer end at 1.647 Å). The strained amines result in the shortest bonds among the combinations ($C_7H_7N$: 1.536–1.583 Å and $C_4H_7N$: 1.545–1.589 Å), leaving the larger cages to produce the longest bonds. The bond length is found to be a poor predictor of $D_e$ ($r = +0.37$ over the 36 cage pairs by DLPNO, +0.40 over all 49 by DLPNO and +0.47 by ωB97X-D). The shortest bond, $C_7H_7N{\rightarrow}BC_7H_7$, is only the $14^{th}$ strongest in the series. The $C_9H_{15}N{\rightarrow}BH_3$ bond (1.625 Å, −177.3 kJ/mol) binds more strongly than $C_4H_7N{\rightarrow}BC_4H_7$ (1.561 Å, −140.9 kJ/mol) despite being 0.06 Å longer. The extremely compact $C_4H_7B$ is additionally unique in that the boron of the free molecule lies only 1.615 Å from the opposite bridgehead carbon, with amine binding leading to elongation of this interaction (1.80–1.81 Å). The original cage pairing of the experimental series, $C_9H_{15}N{\rightarrow}BC_9H_{15}$, does pair the longest bond with the weakest bond across the entire cage pair series. This is not deemed to be only an issue of close $H{\cdots}H$ cage-pair contacts, as 14 pairs have inter-cage $H{\cdots}H$ < 2.4 Å, with 12 of these containing six such contacts; two cage pairs produce even closer contacts than $C_9H_{15}N{\rightarrow}BC_9H_{15}$ (2.133 Å): $C_{19}H_{19}N{\rightarrow}BC_9H_{15}$ at 2.124 Å and $C_{19}H_{19}N{\rightarrow}BC_7H_{13}$ at 2.125 Å. No borane except $C_{19}H_{19}B$ binds its own amine most strongly, and that preference is only 2.0 kJ/mol (over $C_7H_7N$).

## Binding Energy Ranges

As to the consistency across the two key methods used for energy assessments, ωB97X-D/def2-TZVP and DLPNO rank the 49 pairs almost identically (Spearman $\rho = 0.986$, MAD 3.8 kJ/mol). We treat differences below about 4 kJ/mol, the scatter between the two methods, as ties in the energy rankings. The largest gaps in this trend occur among the $C_4H_7B$ complexes, with ωB97X-D over-binding every pair by 8.5 kJ/mol on average (over the DLPNO results) and by up to 10.2 kJ/mol. A similar gap in the isodesmic boron-site strain of $C_4H_7B$ (21.2 kJ/mol with ωB97X-D and 12.4 kJ/mol with DLPNO-CCSD(T), **Table S15**) suggests that the difference originates in the borane rather than in the N→B contact.

The six strongest binding combinations all contain the nortricyclane borane ($C_6H_9B$; −200.1 to −212.3 kJ/mol), with the weakest of the six being the isostructural nortricyclane pair itself (**Figure 5**). The predicted weakest binding combination among the cage–cage pairs is, interestingly, the original adamantane-based $C_9H_{15}N \rightarrow BC_9H_{15}$ adduct at −134.1 kJ/mol. The binding maximum among the entire series, $C_7H_7N \rightarrow BC_6H_9$, has a DLPNO $D_e$ (−212.3 kJ/mol) that is 2.15× that of the weakest combination ($H_3N \rightarrow BC_4H_7$, −98.8 kJ/mol; 2.0× by ωB97X-D, for which $H_3N \rightarrow BC_9H_{15}$ is the weakest at −105.4 kJ/mol). Its $\Delta H_{298}$ (−203.4 kJ/mol, identical at both levels since the two $D_e$ values agree to 0.03 kJ/mol) is 45% of the equivalent cubyl–nortricyclyl C–C bond (456.3 kJ/mol) and 57% of an inter-cage 1,1'-biadamantane C–C bond ($D_{298}$ = 357.4 kJ/mol at the ωB97X-D/def2-TZVP level).

Despite the high relative strength of this bond, it still falls under the dative description based on comparison of the dative neutral dissociation products ($C_7H_7N \rightarrow BC_6H_9 \rightarrow C_7H_7N + BC_6H_9$, 209.2 kJ/mol) vs. charged species ($C_7H_7N \rightarrow BC_6H_9 \rightarrow C_7H_7N\bullet^{+} + BC_6H_9\bullet^{-}$, 978.4 kJ/mol), as summarized for the complete series at the ωB97X-D/def2-TZVPD[94]//ωB97X-D/def2-TZVP level of theory in **Tables S16** and **S17**. The weakest combination overall, $H_3N \rightarrow BC_4H_7$, contains the model amine rather than a cage amine. Its charge transfer (0.42 *e*) and Wiberg bond index (0.65) are not lower than those of the cage-amine adducts of $C_4H_7B$ (0.38 *e* and 0.58–0.65), yet its interaction energy is 52–69 kJ/mol weaker. By SAPT0 (**Table S18**), the cage amines gain 75–90 kJ/mol in electrostatics, 32–65 kJ/mol in induction and 31–55 kJ/mol in dispersion, which together outweigh their 75–103 kJ/mol of additional exchange repulsion.

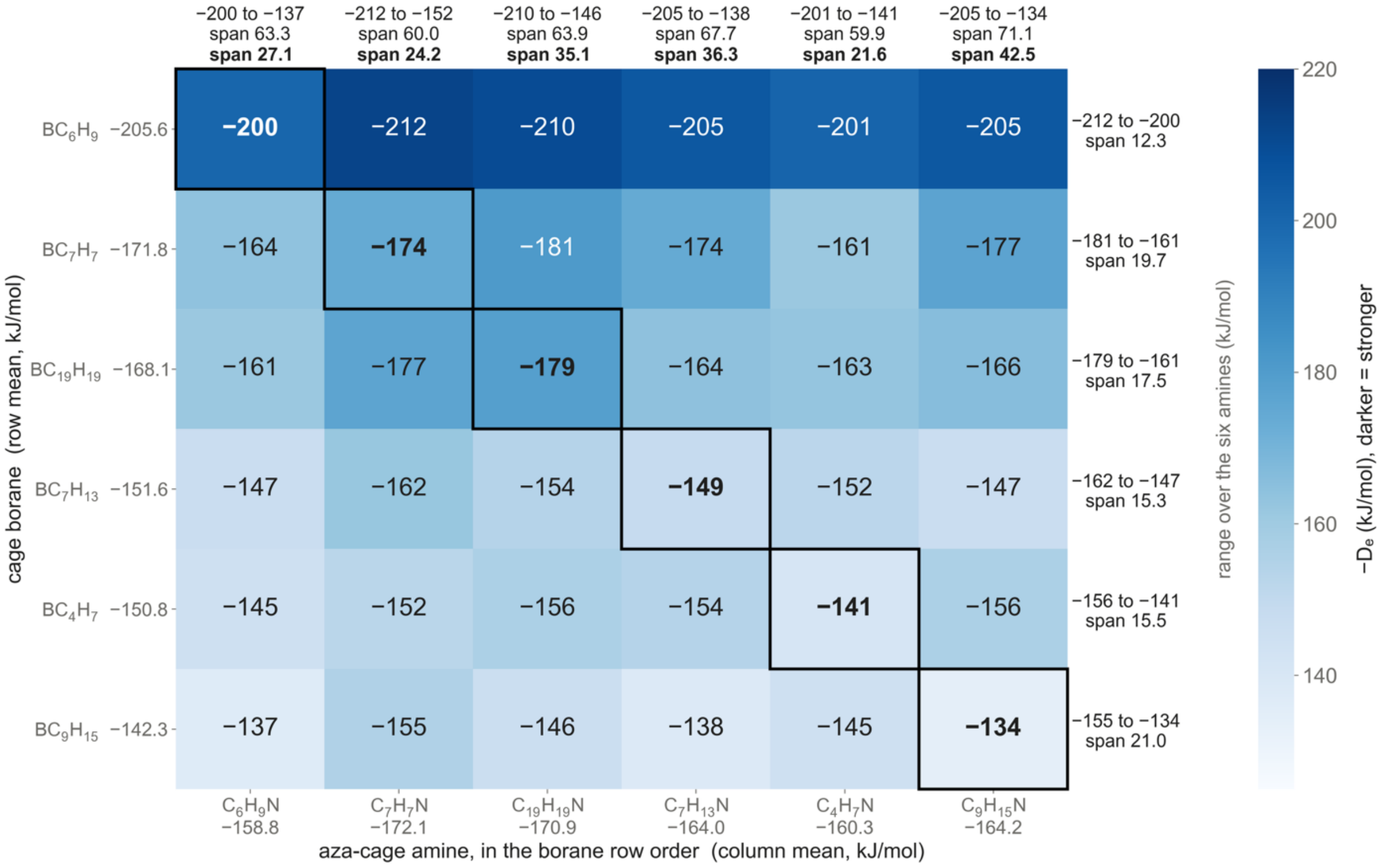

**Figure 5.** $D_e$ for the 36 cage pairs, with amines as columns and boranes as rows. The range for each row and column, as well as $D_e$ span, is provided at top and right (DLPNO-CCSD(T)/def2-TZVP, ½-CP). Darker squares mark stronger binding; bold marks the isostructural cage pairs along the diagonal. The span of the amine series without the $BC_6H_9$ cage (third row in bold at image top) is shown to highlight the reduction upon its exclusion. Column means are over the six cage boranes (**Table 8** also includes $BH_3$).

Finally, association remains strongly favorable in free energy, with $\Delta G_{298}$ from −67 to −150 kJ/mol for the 36 cage pairs (gas phase, 1 atm, quasi-RRHO, **Table S4**). Even the weakest corresponds to an equilibrium constant of about $5 \times 10^{11}$, so these bonds would be effectively irreversible at room temperature relative to the separated monomers.

$NH_3$ is the weakest amine for every borane, and six of the seven $NH_3$ pairs are the six weakest in the series (−98.8 to −129.4, $H_3N \rightarrow BH_3$ included). The exception to this binding trend is $H_3N \rightarrow BC_6H_9$ at −156.4 kJ/mol, which is stronger than 16 of the 36 cage–cage pairs. The NBO analyses indicate that the empty orbital in the $BC_6H_9$ cage boron, in its adduct geometry, is least-populated among all the bora-cages at 0.108 *e*, less than half that of the $C_7H_7B$ cage. The $BC_6H_9$ cage in its adduct geometry is also the only below-zero cage LUMO (−0.14 eV against +0.13 to +0.49) in the series (**Table S19**). Across the six cages, greater framework donation into p(B) accompanies a weaker interaction with $NH_3$ ($r = +0.73$ between the adduct-geometry LP*(B) occupancy and $E_{int}$, $n = 6$, $p = 0.10$; +0.97 without $BC_6H_9$, **Table S19**). $BC_6H_9$ interacts about 39 kJ/mol more strongly than the trend of the other five cages predicts, so its low occupancy accounts for only part of its strength. The reduced donation is also consistent with $C_6H_9B$ having the lowest SAPT0 exchange of the six cages at a fixed N–B distance (**Table S20**).

Central to the discussion is the value of cage selection in tuning the interaction strength of a given dative bond. As summarized in **Table 8**, the choice of borane across the 7×7 series has a much larger influence on the binding energy than the choice of amine. Whereas the borane averages spread over 63 kJ/mol, the six cage amines lie within just 13 kJ/mol (excluding the $NH_3$, which is 42 kJ/mol behind the second weakest choice). In contrast, the placement of the $BH_3$ is noteworthy here considering the expected benefits from cage-induced reorganization. The caging of the boron in a hydrocarbon frame is not found to be a singular advantage in this design assessment. The $BH_3$ is second only to $C_6H_9B$, level with the cubane borane (1.5 kJ/mol apart) and 5.2 kJ/mol ahead of the dodecahedrane borane. The quinuclidine, bicyclo[1.1.1]pentane and adamantane borane analogues are all weaker than $BH_3$ by an appreciable 22–31 kJ/mol on average.

**Table 8.** Average $D_e$ by borane and by amine (DLPNO and ωB97X-D/TZVP, in kJ/mol). Each borane is averaged over the six cage amines (excluding $NH_3$), and each amine over the seven boranes (including $BH_3$).

| ***Rank*** | ***Borane*** | ***DLPNO*** | ***ωB97X-D/TZVP*** | ***Amine*** | ***DLPNO*** | ***ωB97X-D/TZVP*** |
|---|---|---|---|---|---|---|
| *1* | $C_6H_9B$ | −205.6 | −204.4 | $C_7H_7N$ | −173.0 | −177.4 |
| *2* | $BH_3$ | −173.3 | −178.4 | $C_{19}H_{19}N$ | −171.2 | −173.5 |
| *3* | $C_7H_7B$ | −171.8 | −176.0 | $C_9H_{15}N$ | −166.0 | −168.1 |
| *4* | $C_{19}H_{19}B$ | −168.1 | −169.8 | $C_7H_{13}N$ | −165.6 | −165.5 |
| *5* | $C_7H_{13}B$ | −151.6 | −152.7 | $C_4H_7N$ | −161.4 | −166.8 |
| *6* | $C_4H_7B$ | −150.8 | −159.3 | $C_6H_9N$ | −160.2 | −165.4 |
| *7* | $C_9H_{15}B$ | −142.3 | −145.6 | $NH_3$ | −118.6 | −121.4 |

# Discussion

## Cage Binding Energies, Excluding $BH_3$ And $NH_3$

The inclusion of $H_3N \rightarrow BH_3$ in the full assessment is for historical purposes as well as for grounding the accuracy of the calculations against the most well-studied N–B dative interaction. That said, both the amine and the borane are of a distinctly different class of molecule than the hydrocarbon cage family that is the focus of this theoretical work. As shown specifically for $NH_3$ (**Table 8**), their inclusion as part of generating trends in the behavior of dative cage products significantly skews some analyses to the detriment of understanding how the cage choice affects dative bonding interactions in what are larger molecules capable of significant further chemical modifications to tune dative behavior. The discussion below focuses on the cage systems, with $BH_3$ and $NH_3$ used only as references.

$C_6H_9B$ (the nortricyclane derivative) is the clear outlier in terms of binding energy across the series, with two additional lower tiers of binding energy ranges dividing largely into $C_7H_7B$ and $C_{19}H_{19}B$, and then $C_7H_{13}B$, $C_4H_7B$, and $C_9H_{15}B$. These tiers hold strongly to the choice of borane, overlapping by only about 1 kJ/mol: the weakest pair of the upper tier ($C_6H_9N \rightarrow BC_{19}H_{19}$, −161.0 kJ/mol) against the strongest of the lower ($C_7H_7N \rightarrow BC_7H_{13}$, −162.1 kJ/mol). For a given borane (**Figure 5, rows**), the range of binding energies across all six amines is narrow at 12.3 kJ/mol at the minimum and 21.0 kJ/mol at the maximum. For a given choice of amine, however, the choice of borane spans 59.9 to 71.1 kJ/mol, ranges that are uniquely influenced by the strong binding energies of $C_6H_9B$. With $C_6H_9B$ excluded, the choice of borane still has the greater influence, spanning 21.6–42.5 kJ/mol for a given amine against 15.3–21.0 kJ/mol for the choice of amine with a given borane. The full range of binding energies falls from 78 to 47 kJ/mol with the exclusion of $C_6H_9B$. The binding energies are also close to additive, meaning that each cage contributes nearly the same amount irrespective of the choice of dative partner. The mean binding energy plus one fixed contribution per borane and one per amine reproduces the 36 cage pairs to 3.7 kJ/mol RMS (largest deviation 7.3 kJ/mol, **Table S21**). The borane and the amine can therefore be chosen nearly independently, with the borane contributions spanning 63 kJ/mol and the amine contributions 13 kJ/mol.

## Boron Pyramidalization

The formation of the N→B bond converts a “more trigonal” boron into a “more tetrahedral” boron, with the sum of the three C–B–C angles, $\Sigma(B)$, a simple measure of this geometric change. The starting points that constitute “more trigonal” for any such dative interaction vary based on the framework covalently bound to the boron. $C_9H_{15}B$ and $C_7H_{13}B$ hold their uncoordinated boron close to planar ($\Sigma$ = 349.7° and 349.8°), with $C_{19}H_{19}B$ slightly less so (343.6°), $C_6H_9B$ close to the tetrahedral value (331.4°), and $C_7H_7B$ and $C_4H_7B$ far below a tetrahedral ideal (291.9° and 290.4°, against 328.4° for an ideal tetrahedron). Upon formation of the dative bond, $\Sigma(B)$ falls by a similar amount in all 36 pairs (24.0 ± 1.8°), but the boron height above its three carbon neighbors rises by 0.16 Å for $C_7H_7B$ and 0.27 Å for $C_7H_{13}B$, so the more pyramidal cages move less (**Figure 6, Table S22**). The cage therefore establishes the extent of the trigonal start for the boron, and binding to an amine then closes the three C–B–C angles by a similar total in every cage.

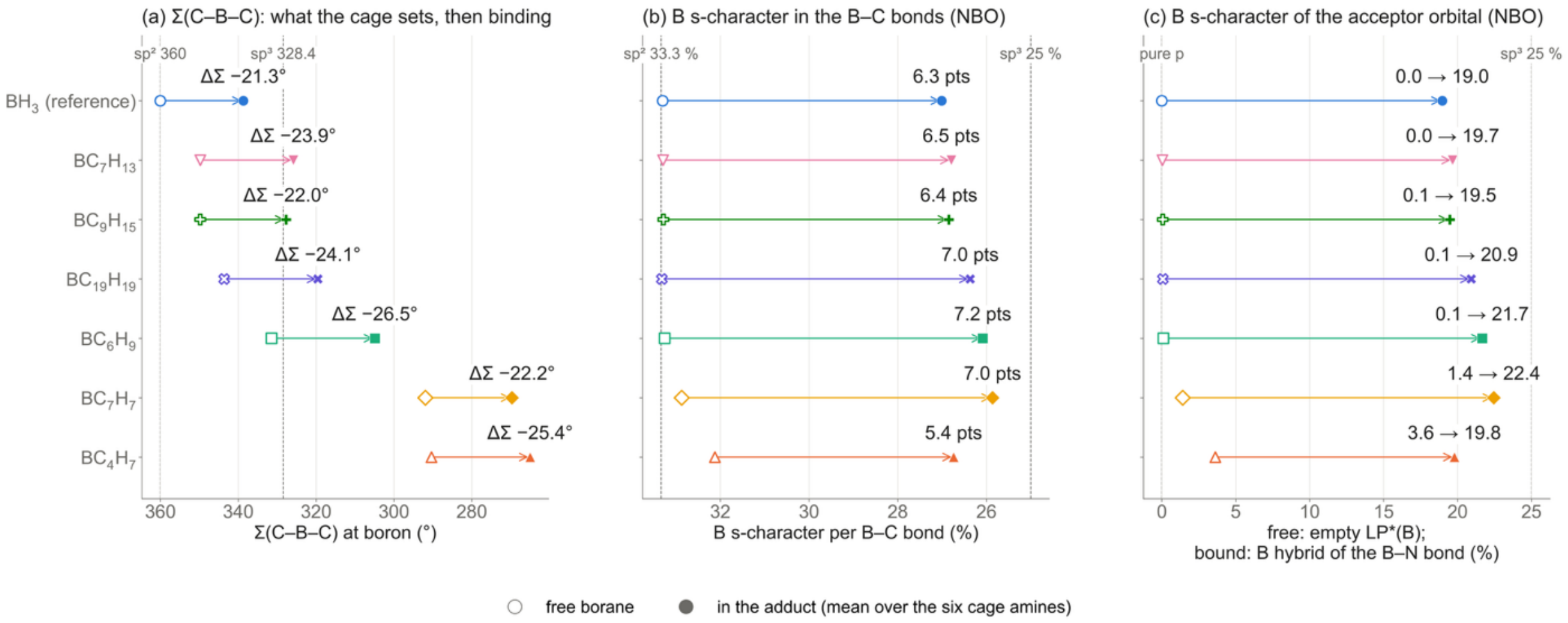

**Figure 6**. Free borane (open) → adduct (filled) structural and select NBO changes upon dative bond formation. (a) boron Σ(C–B–C), with the planar (360°) and tetrahedral (328.4°) limits marked. (b) B s-character in the three B–C bond hybrids (NBO; $sp^2$ 33.3%, $sp^3$ 25%). (c) B s-character of the acceptor orbital: the empty LP*(B) in the free borane, the boron hybrid of the N–B bond in the adduct.

From the NBO analysis, it becomes possible to quantify the extent to which the starting pyramidalization of the boron atoms is not, in an electronic sense, rehybridization. In the free $C_9H_{15}B$, $C_7H_{13}B$, $C_{19}H_{19}B$, and $C_6H_9B$ boranes, the B–C hybrids stay $sp^2$-like and the empty acceptor orbital is essentially pure p. In the highly distorted $C_7H_7B$ and $C_4H_7B$, only 1–4% s character is placed in this p orbital, and the strained C–C bonds of those two cages donate 0.29–0.33 *e* into the boron p orbital (only 0.14–0.17 *e* is donated from the C–C bonds for the others). The binding of the amine leads to rehybridization toward $sp^3$ and is found to be similar across the entire series: the boron s-character of the B–C bonds falls by 5.4–7.2 percentage points, and that of the acceptor orbital rises to 19.5–22.4% (**Figure 6b,c**). Distorting each free borane to its adduct geometry also lowers its LUMO energy by 0.7–1.2 eV for the cages and 0.5 eV for $BH_3$ (**Figure 7, Table S19**), with $C_6H_9B$ ending with the lowest LUMO of the six cages (−0.14 eV, against +0.13 to +0.49 eV). In contrast, the amines change much less. A tertiary bridgehead nitrogen is already pyramidal, and Σ(N) changes by less than 6° on binding for five of the six amines. $C_{19}H_{19}N$, the least pyramidal (336.0° free), is the exception, with a decrease of 8–11°. This asymmetry is a defining structural characteristic of the cage dative bond: most of the geometric change that occurs during bond formation is at the boron.

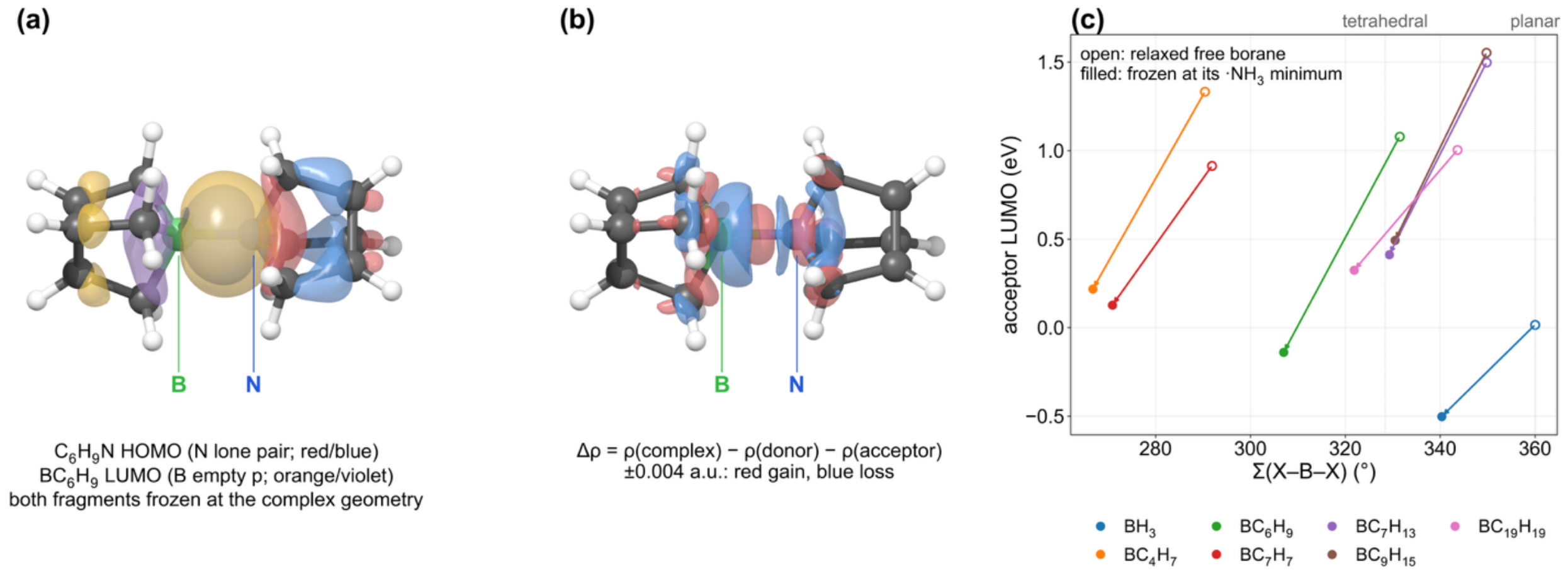

**Figure 7**. Orbital and density picture of N→B dative bond formation at the ωB97X-D/def2-TZVP level. (a) The two frontier orbitals of $C_6H_9N$→$BC_6H_9$ (staggered $C_{3v}$ minimum, *r*(N→B) = 1.591 Å), each computed for its fragment frozen at the complex geometry: the donor HOMO, the nitrogen lone pair (red/blue), and the acceptor LUMO, the empty boron p orbital (orange/violet), both at ±0.05 a.u. (b) Density difference Δρ = ρ(complex) − ρ($C_6H_9N$) − ρ($BC_6H_9$), with both fragments frozen at the complex geometry, at ±0.004 a.u. (red: gain; blue: loss). Density is lost from the nitrogen lone-pair region and gained in the N→B bond region, peaking about 40% of the way from B to N. Because the fragments are frozen at the complex geometry, Δρ contains both donation and Pauli-repulsion rearrangement. (c) Acceptor LUMO energy against boron pyramidalization, Σ(X–B–X), for the seven boranes. Each arrow runs from the relaxed free borane (open circle) to the same borane frozen at its geometry in the $NH_3$ adduct (filled circle). Dotted lines mark the tetrahedral (328.4°) and planar (360°) limits. Pyramidalization lowers every acceptor LUMO by 0.5–1.2 eV. The cage boranes $BC_4H_7$ and $BC_7H_7$ are already strongly pyramidalized when free (Σ ≈ 290°) but still drop by 0.8–1.1 eV on reaching their bound geometries. See **Table S19** for the full series.

## Reorganization And Preorganization

The binding energy $D_e$ is the sum of the interaction energy between the two fragments frozen at their geometries in the adduct ($E_{int}$) and the cost of distorting each free fragment to that geometry (the *reorganization energy*, $\Delta E_{prep}$). Reorganization follows the same asymmetry between boron and nitrogen as the geometric changes (**Figure 8**, with every pair in **Figure S2**). Amine reorganization is small and nearly constant at 2.3–7.1 kJ/mol (on average, the $C_{19}H_{19}N$ is the most expensive at 6.5 kJ/mol, with the $C_7H_7N$ amine average only 2.5 kJ/mol). Borane reorganization, however, is about twelve times larger and varies about twofold across the cages: 28.6 kJ/mol ($C_7H_7B$), 47.1 kJ/mol ($C_4H_7B$), 49.3 kJ/mol ($C_{19}H_{19}B$), 50.0 kJ/mol ($C_6H_9B$), 61.0 kJ/mol ($C_7H_{13}B$) and 62.0 kJ/mol ($C_9H_{15}B$), with the range across choice of amine at most ±7 kJ/mol for each boron cage. The three C–B–C angles close by a similar total in every cage, so this variation follows instead how far the boron moves out of the plane of its three carbon neighbors (0.16–0.27 Å; $r = +0.87$, $n = 6$, $p = 0.02$). The inherent stiffness of the cages is also significant contributor. A defining pair for this is $C_4H_7B$ and $C_7H_7B$, which start almost equally pyramidal and involve their boron atoms moving by similar amounts on binding (0.18 and 0.16 Å), yet $C_4H_7B$ requires nearly 20 kJ/mol more to reorganize (**Table S22**).

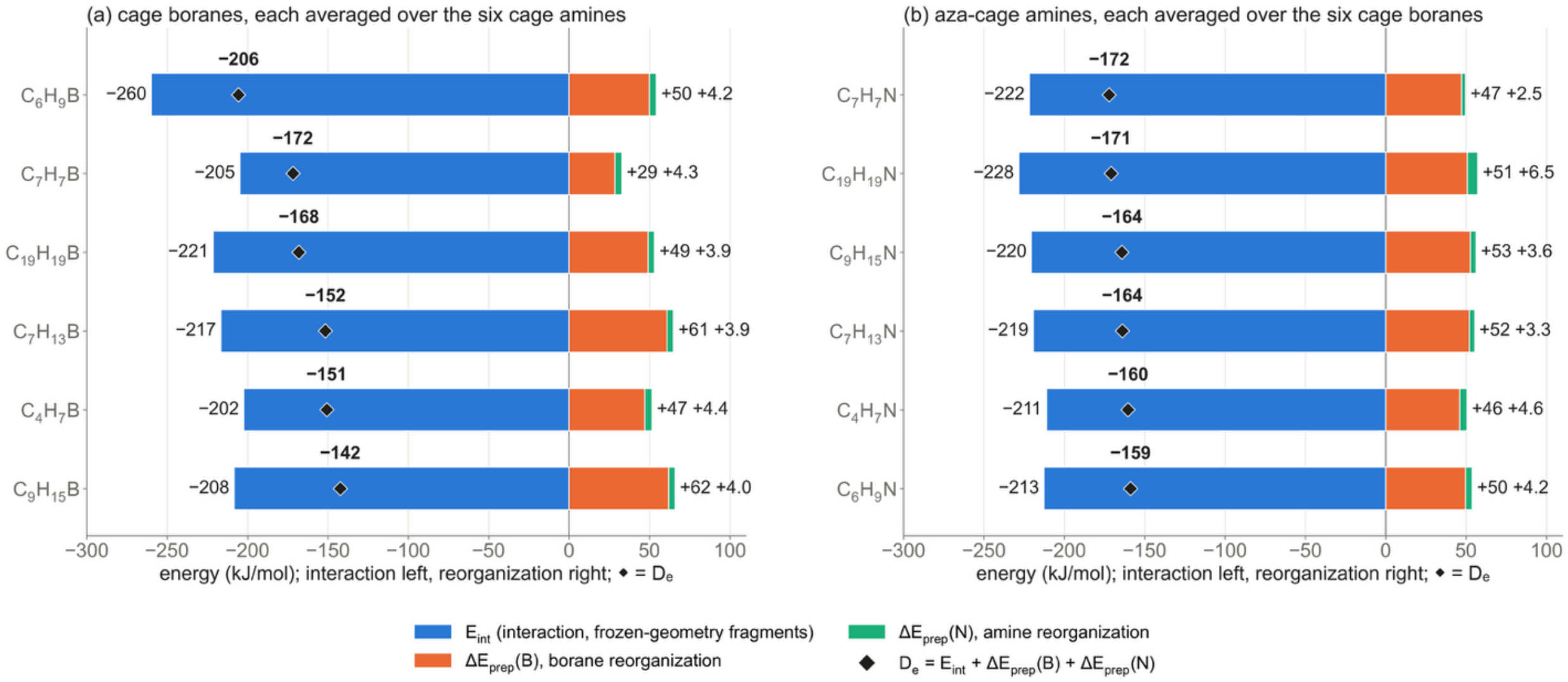

**Figure 8**. The composition of $D_e$ from DLPNO-CCSD(T) (½-CP, with rows ordered by $D_e$). Per-cage averages: (a) each cage borane over the six cage amines, (b) each aza-cage amine over the six cage boranes. The interaction energies move to the left, the two reorganization costs are stacked together on the right, ◆ marks $D_e$.

In host–guest chemistry, *preorganization* is the concept that a receptor already shaped for its partner through some structural or electronic means pays less of a reorganizational energy cost on binding, therefore binding more strongly.[129] The six cage boranes in this study test this concept at the level of individual bonds. Geometric preorganization does predict the reorganization term: the more a cage pre-pyramidalizes the boron, the less the boron costs to prepare ($r = +0.81$ between the free-borane $\Sigma(B)$ and the mean $\Delta E_{prep}(B)$, $n = 6$, $p = 0.05$). Cubane, whose boron moves the least on binding, is the easiest to reorganize (28.6 kJ/mol, less than half of the 62.0 kJ/mol adamantane value). Preorganization does not, however, predict the binding energy across the full series. $\Delta E_{prep}(B)$ correlates only weakly with the mean $D_e$ ($r = +0.38$, $n = 6$, $p = 0.46$), because $C_6H_9B$ binds most strongly at an intermediate reorganization cost (50.0 kJ/mol). Among the other five boranes, a lower cost does accompany stronger binding ($r = +0.80$, $n = 5$, $p = 0.10$). $C_7H_7B$, with the lowest cost, shares second place in $D_e$ with $C_{19}H_{19}B$ (−171.8 and −168.1 kJ/mol), whereas $C_4H_7B$, equally pyramidal, ranks fifth (−150.8 kJ/mol). The interaction energy is found to vary more than the reorganization energy, spanning 76 kJ/mol over the 36 pairs (−192.6 to −268.6 kJ/mol), against 40 kJ/mol for the total reorganization (32.0–71.8 kJ/mol). The order of the boranes therefore cannot be understood from preorganization alone, instigating the study of these interactions through energy decomposition.

# Dative Interactions With SAPT And sobEDA

Two decompositions of the interaction energy were used, and then compared, to understand the relative contributions to the binding in these complexes. SAPT0 describes the interaction as a perturbation of two separate fragments, and is best suited to weak interactions.[102,130] The N→B bond is not “weak” in this sense and initial comparisons to DLPNO-CCSD(T) energy calculations and rankings showed significant disagreements between them. In the 36 cage pairs, the SAPT0 exchange alone is 2.1–3.7 times the DLPNO-CCSD(T) interaction energy, so that the total energy becomes a small difference between very large terms (**Tables S18** and **S23**). SAPT0/jun-cc-pVDZ calculations over-bind every cage pair by 40–99 kJ/mol over DLPNO-CCSD(T), and the error is found to increase with the exchange repulsion ($r = -0.98$, **Figure S3**). It averages 81–93 kJ/mol for the two most pyramidal boranes, $C_4H_7B$ and $C_7H_7B$, but only 47–55 kJ/mol for the other four, which moves these two cages from the weakest interaction energies of the series to second and third. The cause is largely the treatment of electron correlation. With the δHF correction included, SAPT0 equals the Hartree–Fock interaction energy plus second-order dispersion. Averaged over the amines, the dispersion term is similar for all six boranes (−119 to −139 kJ/mol), whereas the correlation contribution implied by DLPNO-CCSD(T) is much smaller for $C_4H_7B$ and $C_7H_7B$ (−41 to −44 kJ/mol) than for the others (−70 to −84 kJ/mol). Further highlighting the importance of electron correlation, SAPT2+δMP2/aug-cc-pVDZ is within 8 kJ/mol of DLPNO-CCSD(T) for the five pairs tested (**Table S2**). This assessment serves as a cautionary tale against ranking strong dative bonds by their SAPT0 totals when the acceptors differ in pyramidalization.

sobEDA instead builds the complex from the frozen fragment densities and then relaxes the wavefunction to self-consistency, so it does not require that the interaction being analyzed be only weak. Its totals, which equal the counterpoise-corrected B3LYP-D3(BJ) interaction energies, follow DLPNO-CCSD(T) closely ($r = 0.98$, mean absolute difference 5.9 kJ/mol), and it is used here instead of SAPT0 to compare the cages (**Figure 9**, **Table S24; the SAPT0 results are provided in Tables S18 and S23 for comparison).** On average, the decomposition breaks down into −472 kJ/mol of electrostatics, −399 kJ/mol of orbital interaction (polarization and charge transfer together), −64 kJ/mol of DFT correlation and −45 kJ/mol of dispersion, opposed by +767 kJ/mol of exchange-repulsion. How an interaction energy is divided is a matter of definition, and the terms of the SAPT0/sobEDA methods should not be compared as absolute values. Their trends, however, agree. Across the 36 pairs, the SAPT0 electrostatics, exchange and induction each correlate with the corresponding sobEDA term at $r = 0.99$. In light of this agreement, the individual SAPT0 terms are used below where sobEDA was not applied: for the $NH_3$ adducts at a fixed N–B distance and for the F-SAPT0 partition over the atoms of the borane. The SAPT0 charge-transfer energies depend on the basis set and are treated as qualitative. Both methods divide the cages into the same three groups, as presented below.

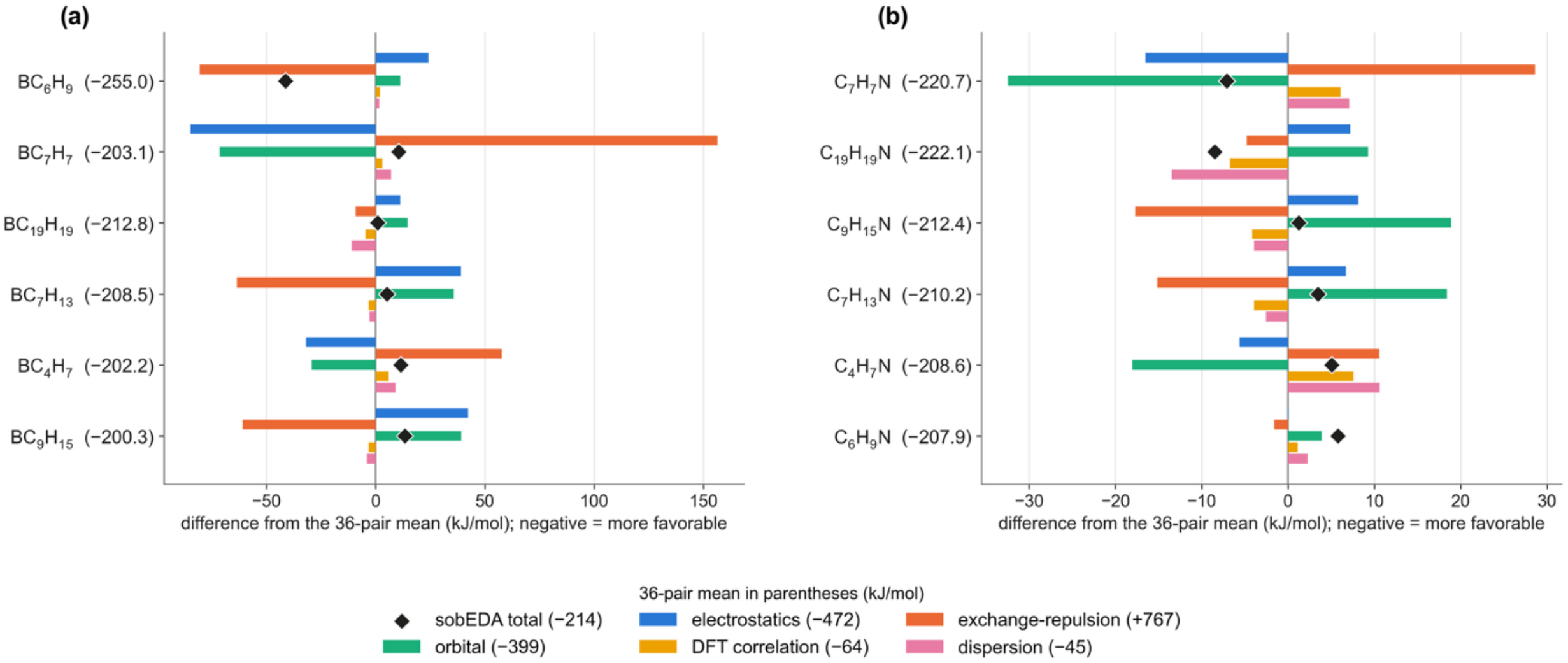

**Figure 9**. The sobEDA decomposition by cage (B3LYP-D3(BJ)/def2-TZVP, counterpoise-corrected; data in **Table S24**). (a) Each cage borane averaged over the six cage amines; (b) each aza-cage amine averaged over the six cage boranes. Bars and ◆ (the sobEDA total) are each relative to their 36-pair mean, given in the legend; the mean sobEDA total for each cage is in parentheses after its label.

1. **$C_7H_7B$ and $C_4H_7B$: high attraction and high repulsion**. These two strongly pyramidal boranes form the shortest bonds on average (1.569 and 1.586 Å). They have the largest electrostatic (−557 and −504 kJ/mol) and orbital (−470 and −428 kJ/mol) attraction of the series, but also the largest exchange-repulsion (+924 and +825 kJ/mol), which cancels 80–82% of their attraction. For the $NH_3$ adducts at a common 1.630 Å, they still contain the highest SAPT0 exchange and induction (**Table S20**), so this is a property of the boranes and not only of their shorter bonds. Their interaction energies are the weakest of the series by DLPNO-CCSD(T) (−204.8 and −202.3 kJ/mol), although $C_9H_{15}B$ (−208.3 kJ/mol) lies within about 6 kJ/mol. $C_7H_7B$ nevertheless shares second place in $D_e$ with $C_{19}H_{19}B$.

2. **$C_9H_{15}B$, $C_7H_{13}B$ and $C_{19}H_{19}B$: moderate attraction and moderate repulsion**. The boron in these cages is closer to planar and its acceptor orbital nearly empty. Electrostatics (−430 to −461 kJ/mol), orbital attraction (−359 to −384 kJ/mol) and exchange-repulsion (+704 to +758 kJ/mol) are all smaller than in the first group, and 77–78% of the attraction is canceled. All three hold α-hydrogens close to the nitrogen. In the $NH_3$ adducts they lie at 1.630 Å, six lie within 3 Å for $C_9H_{15}B$ and $C_7H_{13}B$ and three lie at 2.75 Å for $C_{19}H_{19}B$. Dodecahedrane is also the most dispersive cage on both sides of the bond (−56 kJ/mol as the borane and −59 kJ/mol as the amine, D3(BJ) term), and the seven most dispersive pairs all employ this cage.

3. **$C_6H_9B$: an empty boron behind a low-repulsion framework**. The nortricyclane borane keeps a nearly empty acceptor orbital, like those of the second group (0.169 *e* in the free boron p orbital), but presents less repulsion. This is clearest at a fixed distance. In the $NH_3$ adducts at 1.630 Å, its SAPT0 exchange (486 kJ/mol) is close to that of $H_3N{\rightarrow}BH_3$ (482 kJ/mol) and well below those of the other cages (538–593 kJ/mol, **Table S20**), and its α-hydrogens lie 3.13 Å from the nitrogen, with none inside 3 Å. Along the N–B scans, its exchange is 87–109 kJ/mol below that of the adamantane pair between 1.60 and 1.78 Å (**Table S25**). F-SAPT0 places most of the exchange difference in the framework rather than on the boron: against $C_7H_{13}B$ at 1.630 Å, 28.8 of the 51.8 kJ/mol lower exchange is on the three α-carbons, 10.4 kJ/mol on the rest of the cage, 6.7 kJ/mol on the α-hydrogens, and 6.0 kJ/mol on boron. This is not explained simply by the distance as the α-carbons of $C_7H_7B$ and $C_4H_7B$ are farther from the nitrogen (2.89–2.90 Å, against 2.76 Å for $C_6H_9B$ and 2.64–2.65 Å for $C_9H_{15}B$ and $C_7H_{13}B$), yet carry the most α-carbon exchange (234–237 kJ/mol, against 191 kJ/mol for $C_6H_9B$ and 220–224 kJ/mol for the others). The comparison suggests that the density the B–C bonds present to the incoming lone pair matters as well as the distance.

In the cage–cage adducts, this lower repulsion allows for shorter bonds (1.593 Å on average, against 1.635 and 1.646 Å for $C_7H_{13}B$ and $C_9H_{15}B$). Even at the shorter distance, the mean sobEDA exchange-repulsion of $C_6H_9B$ is 17–20 kJ/mol lower than for those two boranes, while its electrostatic attraction is 15–18 kJ/mol larger and its orbital attraction 24–28 kJ/mol larger. The exchange-repulsion for $C_6H_9B$ is the lowest of the six on average (+687 kJ/mol), though $C_9H_{15}B$ is lower with $C_9H_{15}N$ and $C_7H_{13}N$, where its bonds are longer. The share of the attraction canceled by repulsion is the lowest for all six amines (73% on average, against 77–82% for the other boranes). $C_6H_9B$ has the strongest mean interaction and binding energies, by 39 and 34 kJ/mol. No single sobEDA term follows the order of the interaction energies across the six boranes ($|r| \leq 0.58$, $n = 6$), so a property that combines all of them is needed.

## Dative Cage Trends And Lewis Acidity

The three groups describe each borane as it sits in its cage–cage adducts. A donor without a cage shows how much of this order belongs to the borane alone. Lewis acidity is used here in the thermodynamic sense, as the enthalpy released when a borane binds a common reference base with all species relaxed. With hydride as that base, the hydride affinity is $-\Delta H_{298}$ for $BR_3 + H^- \rightarrow [HBR_3]^-$ (ωB97X-D/def2-TZVP, **Table S26**). The mean $D_e$ of the six boranes follows their hydride affinities closely ($r = -0.996$, both by DFT), and the relation holds without $C_6H_9B$ ($r = -0.99$, $n = 5$), although hydride offers no cage–cage contact. A line fitted to the six boranes also predicts the mean $D_e$ of 1-boranorbornane ($C_6H_{11}B$, the $C_6H_9B$ framework with its cyclopropane ring opened), which was not used in the fit: −171.8 kJ/mol predicted and −173.8 kJ/mol calculated.

The Lewis acidity predictions do not follow the pyramidalization. $C_7H_7B$ and $C_4H_7B$ are equally pyramidal (Σ(B) = 291.9° and 290.4°), but their hydride affinities differ by 21 kJ/mol. $C_7H_7B$ and $C_{19}H_{19}B$ differ by 52° in Σ(B), but by only 10 kJ/mol in hydride affinity. The Σ(B) describes only the angles at boron and, in context, is found to be too limiting a metric for understanding the overall behavior of the borane cages. The shape of the cage also sets how stiff the boron site is, how much B–C bond density faces the donor, where the α-hydrogens sit, and whether strained C–C bonds donate into the acceptor orbital. The hydride affinity becomes a useful umbrella descriptor of sorts, as it includes the reorganization cost at the boron on binding, while not being specific to how the other cage contributions account for the dative interaction strengths, such as with $C_7H_7B$ through a low cost of distorting to its hydride-bound geometry (72 kJ/mol, against 99 kJ/mol for $C_4H_7B$) and $C_6H_9B$ through an interaction with hydride that is 43 kJ/mol stronger than that of $C_4H_7B$ (**Figure S4**, **Table S26**).

The nortricyclane-based $C_6H_9B$ is the strongest acceptor among the saturated cages, but not among pyramidal boranes in general. 9-Boratriptycene[55] has the bicyclo[2.2.2]octane skeleton of $C_7H_{13}B$ with benzo bridges in place of the ethano bridges, and its hydride affinity is 164 kJ/mol higher (508.8 against 344.9 kJ/mol), more than twice the 67 kJ/mol spanned by the six saturated cages. This difference is found to be electronic rather than geometric. With $NH_3$, the boron reorganization energies of 9-boratriptycene, $C_7H_{13}B$ and $C_6H_9B$ are similar (46.5, 49.9 and 42.6 kJ/mol at the DLPNO level), whereas the interaction energies are not (−238.7, −160.9 and −199.2 kJ/mol). The aryl rings of 9-boratriptycene are held where their π electrons cannot reach the boron p orbital, which holds 0.098 *e*, against 0.165–0.169 *e* in the two saturated cages, where C–C and C–H bonds donate into it. $B(C_6F_5)_3$, with a comparable hydride affinity (519.5 kJ/mol), is planar and owes its acidity to the electron-withdrawing fluorinated substituents. The saturated, non-functionalized cages have neither advantage, so their differences reflect only the changes brought about by the different carbon frameworks. The advantage of 9-boratriptycene over $C_6H_9B$ is also found to depend on the donor: large at 38 kJ/mol for $NH_3$ and 49 kJ/mol for 1-azacubane, but 20 kJ/mol for $C_6H_9N$ and only 8–10 kJ/mol for $C_7H_{13}N$ and $C_9H_{15}N$ (ωB97X-D/def2-TZVP). Part of this, however, is due to simple steric complementarity, as the α-$CH_2$ hydrogens of $C_6H_9N$ and $C_7H_{13}N$ come within about 2.0 Å of those of the triptycene.

The strength of a cage N→B bond follows the Lewis acidity of the borane, and the cage controls that acidity through more than the pyramidalization angle of the boron. Pre-pyramidalization lowers the boron reorganization cost, but in the two smallest cages strained C–C bonds also donate into the acceptor orbital and raise the repulsion. A framework whose B–C bonds and α-hydrogens present little density toward the approaching lone pair of the amine lowers the repulsion without that penalty. $C_6H_9B$ combines an empty acceptor orbital with such a framework, and is predicted to be the most Lewis acidic borane of the six.

# On The Synthesis Of $C_6H_9B$

A *theoretical* proposal for an unreported molecular candidate, especially one of such a small size as to appear as a gap in the exploration of main group hydrocarbon cage chemistry, cannot alone confirm or refute synthetic viability. Aspects of its synthesis and degradation can, however, be considered. $C_6H_9B$ contains the largest boron-site strain in the bora-cage series (118 kJ/mol) and its boron is linked to a cyclopropane ring through three $CH_2$ groups. The calculations reported in the binding assessment indicate that $C_6H_9B$ is a minimum, but that alone is not an indication that the structure resists rearrangement, dimerization, or unexpected chemistry from solvent coordination.

An initial assessment of the reactivity of $C_6H_9B$ (rearrangement, dimerization, solvent coordination and hydrolysis) is provided in the SI (**Figures S5–S13, Tables S27–S30**). Free $C_6H_9B$ is predicted to resist the one unimolecular rearrangement examined ($\Delta G^{\ddagger}$ = 275 kJ/mol, **Figure S5**) but not dimerization by B–C bond exchange ($\Delta G$ = −180 kJ/mol, **Figure S6**), which leaves each boron bonded to carbons of both cages. No electronic barrier to dimerization was found. In a scan of the B–B distance from 4.4 to 1.8 Å, every point lies below two separate boranes, and the energy reaches −169 kJ/mol at 2.0 Å. In the gas phase, all six cage amines reverse the dimerization of $C_6H_9B$ and $C_7H_{13}B$ ($\Delta G$ = −97.5 and −104.2 kJ/mol with $C_6H_9N$), but not that of $C_4H_7B$ or $C_7H_7B$ (77.0 and 179.7 kJ/mol). Based on the theoretical assessment, the direct $C_6H_9B$ adducts, rather than the free borane, are considered the more realistic targets to pursue.

As an additional point of comparison and demonstration of the contribution of the cage geometries to the behavior of these systems, $C_6H_9B$ was compared with 1-boranorbornane ($C_6H_{11}B$), which has the same framework but with one C–C bond of the cyclopropane ring replaced by two C–H bonds. Opening the ring weakens binding by 27–33 kJ/mol for $NH_3$ and five cage amines at the DLPNO level (**Figure S14**). Averaged over the five cage amines, this brings $C_6H_{11}B$ to −174 kJ/mol, close to $C_7H_7B$ (−170 kJ/mol), which shares second place among the six cage boranes with $C_{19}H_{19}B$. The exceptional binding of $C_6H_9B$ therefore depends to a significant extent on its cyclopropane ring.

The preparation of 9-boratriptycene suggests a strategy for a $C_6H_9B$ synthesis. Its cage is assembled as a four-coordinate tetraaryl borate, from which the borane is released only in the final step and captured as an adduct.[55] The same principle should favor $C_6H_9B$, whose hydride affinity exceeds that of $BMe_3$ by 127 kJ/mol, comparable to its boron-site strain (118 kJ/mol), indicating that most of this strain is relieved when boron becomes four-coordinate. The release step is less likely to transfer. 9-Boratriptycene is freed by protodeboronation with a strong acid, whereas 1-boraadamantane loses a cage B–C bond to methanol at room temperature,[19] and $C_6H_9B$ is predicted to be opened by water ($\Delta G^{\ddagger}$ = 68 kJ/mol from its water adduct, **Figure S12**). 9-Boratriptycene was itself isolated as its diethyl ether adduct.[55] Base exchange from a weakly bound ether adduct, as established for 1-boraadamantane,[19] is therefore the more plausible route to the amine adducts.

## The Cost/Benefit Of Dative Bonds As Structural Components

While all aspects of the complex can be argued as contributing some fraction to the overall binding of these dative cage combinations, the key question from a molecular design perspective is whether there is a single or limited number of adjustable parameters that hold some high level of responsibility for the predicted trends. Under a simple model of dative bonding, a boron atom would be subjected to reorganization within a cage by the geometry of the underlying framework. The greater the cage-enforced pyramidalization of the boron to accept a given nitrogen lone pair coordination, the stronger the dative bond would be expected to be.

The results from the computational assessment of these systems indicate that, across these cages, the borane establishes the bond strength and the starting pyramidalization alone is not a useful predictor. The cages themselves are providing more tuning to the dative interaction than just the structural imposition of a given pyramidalization, but these different factors still converge on not dissimilar energies for many combinations. That said, their combined effect is captured by one calculated property of the free borane, its hydride affinity ($r = -0.996$ with the mean $D_e$, **Table S26**), although none of the geometric parameters examined can provide that value singularly. There is a very practical concern behind this in the context of the design of dative pairs for the energetic stabilization they do or do not provide for a given application, especially considering some boron-containing cages are expected to be nontrivial in their syntheses (the isodesmic boron-site strain is predicted to be 21–118 kJ/mol across the six cages; **Table S15**). For instance, in terms of a design selection focused only on binding energy, there is great overlap among $C_4H_7B$ (which might have been expected to be an excellent binder based on a simplistic model of boron pyramidalization, but whose synthetic challenge lies in the bicyclo[1.1.1]pentane framework itself rather than in the boron site, which is predicted to be the least strained of the six; **Table S15**), $C_9H_{15}B$, and $C_7H_{13}B$ combinations, of which only $C_9H_{15}B$ has synthetic precedent. A second tier of binding energies is afforded by $C_7H_7B$ and $C_{19}H_{19}B$, for which the cost/benefit assessment of cage strain and functionalization potential vs. synthetic sequence and precedent is to be had. The $C_6H_9B$ borane is unique in the series in achieving a 34 kJ/mol increase in binding energy across similarly sized dative complexes, at the price of the largest boron-site strain in the series (118 kJ/mol, **Table S15**). As a design issue secondary to interaction strength, the cage choice strongly affects the rotational barrier, which is independent of the binding strength ($r = -0.05$ over the 24 cage pairs with a defined barrier, **Table S4**) and varies from nearly free rotation (7.0 kJ/mol, $C_4H_7N \rightarrow BC_4H_7$) to very slow rotation at room temperature (102.5 kJ/mol, $C_{19}H_{19}N \rightarrow BC_{19}H_{19}$).

# Conclusions

This study explored the variation in dative bond energies and other structural and electronic properties that can come from using small, symmetric hydrocarbon cages, where the symmetric cage pairs might serve as interesting experimental targets in their own right or where these frameworks might instead serve as functional groups to be incorporated into larger molecules to capitalize on the tunability of the dative interaction for supramolecular or nanoscale design. To date, experimental characterization of cage-constrained N→B bonds is limited to 1-boraadamantane and its adducts and to the exceptional binding case of 9-boratriptycene, and few have been analyzed by NBO or SAPT to further understand the electronic structure of their adducts or how the tuning of dative bond characteristics might be informed by the predictions obtained by those analyses. Of the bora-cages other than 1-boraadamantane, 1-boracubane and 1-borabicyclo[2.2.2]octane have been examined only by calculation, and those based on bicyclo[1.1.1]pentane, nortricyclane and dodecahedrane, with their N→B adducts, are believed to be reported here for the first time. For cases of supramolecular or materials design where the key factor is the strength of the interaction between the components, identifying molecules that can incorporate small dative cage frameworks would appear to offer a means to engineer specific interaction energies into new structures. The ωB97X-D/def2-TZVP level is found to be an excellent theory level for exploring dative interactions across the series based on comparison with available experimental data and against DLPNO single-point assessments of electronic binding energy. It reproduces the available cage crystal distances to within 0.014 Å and the DLPNO-CCSD(T) binding energies of all 49 pairs with a mean absolute difference of 3.8 kJ/mol, with the largest deviations for the $C_4H_7B$ adducts (over-bound by 8.5 kJ/mol on average).

With the understanding that some of these cages are considerable synthetic undertakings, there is an aspirational quality to proposing dative adducts from some of them in a purely theoretical context. Each of the proposed cages is itself an unmodified parent that, through selective pendant group addition, additional skeletal cage modification, and other positional modifications, offers the means to further tune dative interaction strength and behavior based on changes to the local environment of the B/N, enhancements of dispersion interaction contributions to the overall cage-pair interaction strength, or incorporation of polar or steric functional groups and their pairings to instead synergistically optimize noncovalent interactions for potential applications. Across the six cages, binding strength follows the hydride affinity of the borane rather than the energy needed to reorganize it. The $C_6H_9B$ borane, not believed to be previously reported despite its small size and the simplicity of its design, is the most Lewis acidic of the six, combining a nearly empty acceptor orbital with the least repulsive cage framework. Its adduct with 1-azacubane achieves 45% of the binding enthalpy of the equivalent cubyl–nortricyclyl C–C bond.

# Acknowledgments

Aspects of this study began with and continued after a presentation at the 2002 Foresight Conference, Palo Alto, CA (https://foresight.org/), for which discussions with James T. Spencer, K. Eric Drexler, Robert A. Freitas Jr., David R. Forrest, and Ralph C. Merkle were most insightful. Claude Opus 5.4–5.6 (Anthropic) were used to write and run analysis scripts, compile tables, draft and/or edit text, and assist with project management, as described in the Methods. Support from the National Science Foundation (CHE1048703 and CHE1229345), Syracuse University, and the Syracuse University HTC Campus Grid (NSF award ACI1341006) is gratefully acknowledged, as is Eric Sedore (Associate Vice President for Information Technology and Chief Technology Officer) of Syracuse University.

# Conflict Of Interest

None.

# Data Availability

Optimized geometries and total energies of the amines, boranes and their 49 adducts at the ωB97X-D/def2-TZVP level of theory are provided in the Supporting Information. Those of the other structures are available from the author on request.

# Supporting Information

## DLPNO-CCSD(T) Thresholds (Psi4)

**Psi4:** program option “TightPNO” convergence settings, corresponding to a pair natural orbital (PNO) occupation-number cutoff T_CUT_PNO of $10^{-7}$ and a differential-overlap cutoff T_CUT_DO of $5 \times 10^{-3}$. The remaining thresholds were as follows: pair prescreening T_CUT_PAIRS at $10^{-5}$, with semicanonical MP2 pair and PNO cutoffs T_CUT_PAIRS_MP2 and T_CUT_PNO_MP2 of $10^{-6}$ and $10^{-9}$; prescreening thresholds T_CUT_PRE of $10^{-7}$ and T_CUT_DO_PRE of $3 \times 10^{-2}$; a Mulliken-charge domain cutoff T_CUT_MKN of $10^{-3}$ and a pair differential-overlap cutoff (T_CUT_DO_IJ) of $10^{-5}$; localized molecular orbital (LMO) and projected atomic orbital (PAO) coefficient truncations T_CUT_CLMO and T_CUT_CPAO of $10^{-4}$; overlap and Fock-matrix sparsity cutoffs S_CUT and F_CUT of $10^{-8}$ and $10^{-5}$. The iterative (T) correction used a triples natural orbital cutoff T_CUT_TNO of $10^{-9}$, triples differential-overlap and Mulliken-charge domain cutoffs T_CUT_DO_TRIPLES and T_CUT_MKN_TRIPLES of $10^{-2}$, and a weak-triples cutoff T_CUT_TRIPLES_WEAK of $10^{-8}$.

## $H_3N \rightarrow BH_3$ Dipole Moment

Among the trends summarized in **Figure 2**, the dative complex least converged is the simple $H_3N \rightarrow BH_3$ itself, with its poorest agreement in the form of predicted dipole moment. The ability to recover the $H_3N \rightarrow BH_3$ def2-QZVP results from single-point calculations on the def2-TZVP geometries indicates the issue lies with the basis set and not the predicted geometries. Close proximity of the H atoms in $H_3N \rightarrow BH_3$ compared to the hydrocarbon cages and the considerable increase in basis functions from def2-TZVP [3s1p] ($\mu - \mu(\text{QZVP}) = +0.111$ D) to TZVPP [3s2p1d] ($\mu - \mu(\text{QZVP}) = +0.060$ D) to QZVP [4s3p2d1f] account for some portion of this difference from the cage trends. Starting from the TZVP-to-QZVP gap of 0.111 D on the staggered geometry, the dipole moment prediction from mixing def2-QZVP H atoms with def2-TZVP B and N atoms leads to a dipole moment only +0.03 D larger than the full def2-QZVP treatment (74% recovery from 144 additional basis functions). The reverse, with QZVP on B/N and TZVP on H, yields an only 0.02 D larger dipole moment (84% recovery from 52 additional basis functions), leaving the remaining < 25% of the gap to the description of the B–H and N–H bonds themselves. Even in this worst case the TZVP dipole is within 2.1% of its own QZVP value, whereas the cage pairs are all within 0.5%.

## Anharmonic Corrections

Anharmonic corrections adjust the placements of the N–B fundamentals but also reveal complications in attempting to reduce the sampling space of harmonic mode corrections in these cage systems by way of VPT2. The N–B fundamental in $H_3N \rightarrow BH_3$ lies 30–51 $cm^{-1}$ below the harmonic value: −44.5 $cm^{-1}$ at TZVP for a final prediction of 624 $cm^{-1}$, that against the CCSD(T)-F12 VPT2 gas-phase value of 644 $cm^{-1}$.[49] The polarized triple-$\zeta$ mode shifts scatter for reasons not attributable to mode mixing. $C_4H_7N/B$ has an identical harmonic N–B mode at TZVP and TZVPP (1259.6 vs. 1259.5 $cm^{-1}$, share 0.47 both, spread over 3.6 modes both), yet the shift is −27.3 at TZVP and only −4.4 at TZVPP. For $C_7H_7N/B$, this shift is −31.3 → −14.6 at TZVP → TZVPP with an unchanged mode. For $C_4H_7N/B$ at TZVP under the VPT2 treatment, selecting only the N–B mode gives −10.2 $cm^{-1}$, four modes −16.7 $cm^{-1}$, and eight modes −18.8 $cm^{-1}$, whereas the full treatment produces −27.3 $cm^{-1}$. This trend provides additional demonstration of the delocalization of the N–B stretch in the cage pairs, although the corrections themselves are generally small. Across the cage size ladder, there is no prediction of N–B anharmonicity increasing due to the choice of cage, with the demonstrated basis set sensitivity across modes and the delocalization of the N–B stretch across multiple modes requiring complete treatment of the complexes if an exacting correction is desired. The anharmonic ZPE correction sums over every mode, which makes it less sensitive to choice of basis set than any single fundamental mode. For the three cage complexes with full VPT2 treatments ($C_4H_7N \rightarrow BC_4H_7$, $C_7H_7N \rightarrow BC_7H_7$ and $C_7H_{13}N \rightarrow BC_7H_{13}$), the correction is −1.1 to −1.9% of the harmonic ZPE (−6 to −12 kJ/mol per complex), compared with −1.1 to −2.8% across basis sets for $H_3N \rightarrow BH_3$. With only three cages addressed through full VPT2 treatments, extrapolation of a more general cage-size trend is not performed here.

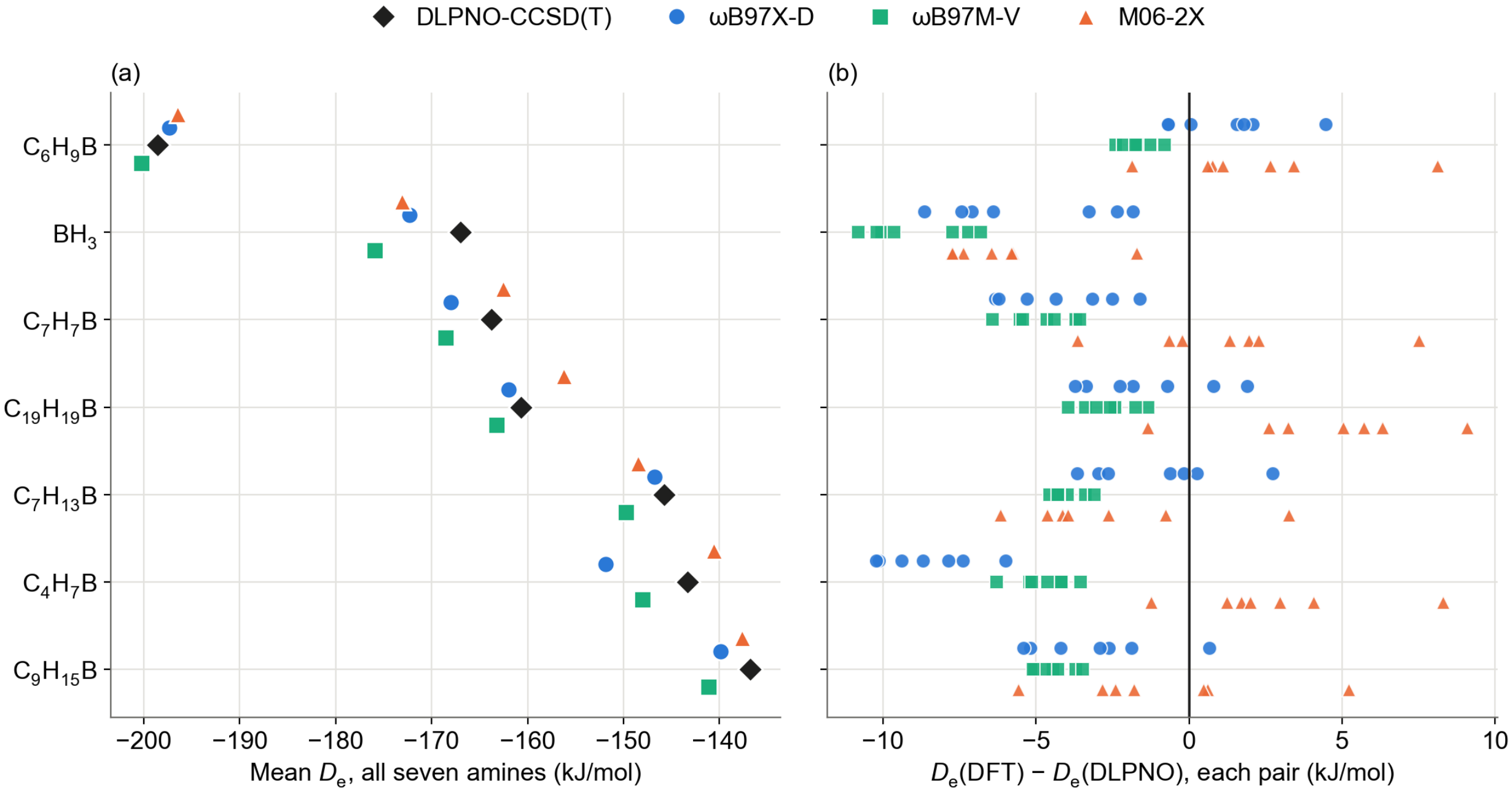

**Figure S1**. Comparison of three density functionals with DLPNO-CCSD(T) for all 49 pairs. (a) Mean $D_e$ of each borane over all seven amines. (b) Difference from DLPNO-CCSD(T) for each pair; negative values are over-binding by the functional. DLPNO-CCSD(T) values are half-counterpoise corrected; the DFT values are not. All use the def2-TZVP basis set at the ωB97X-D/def2-TZVP geometries.

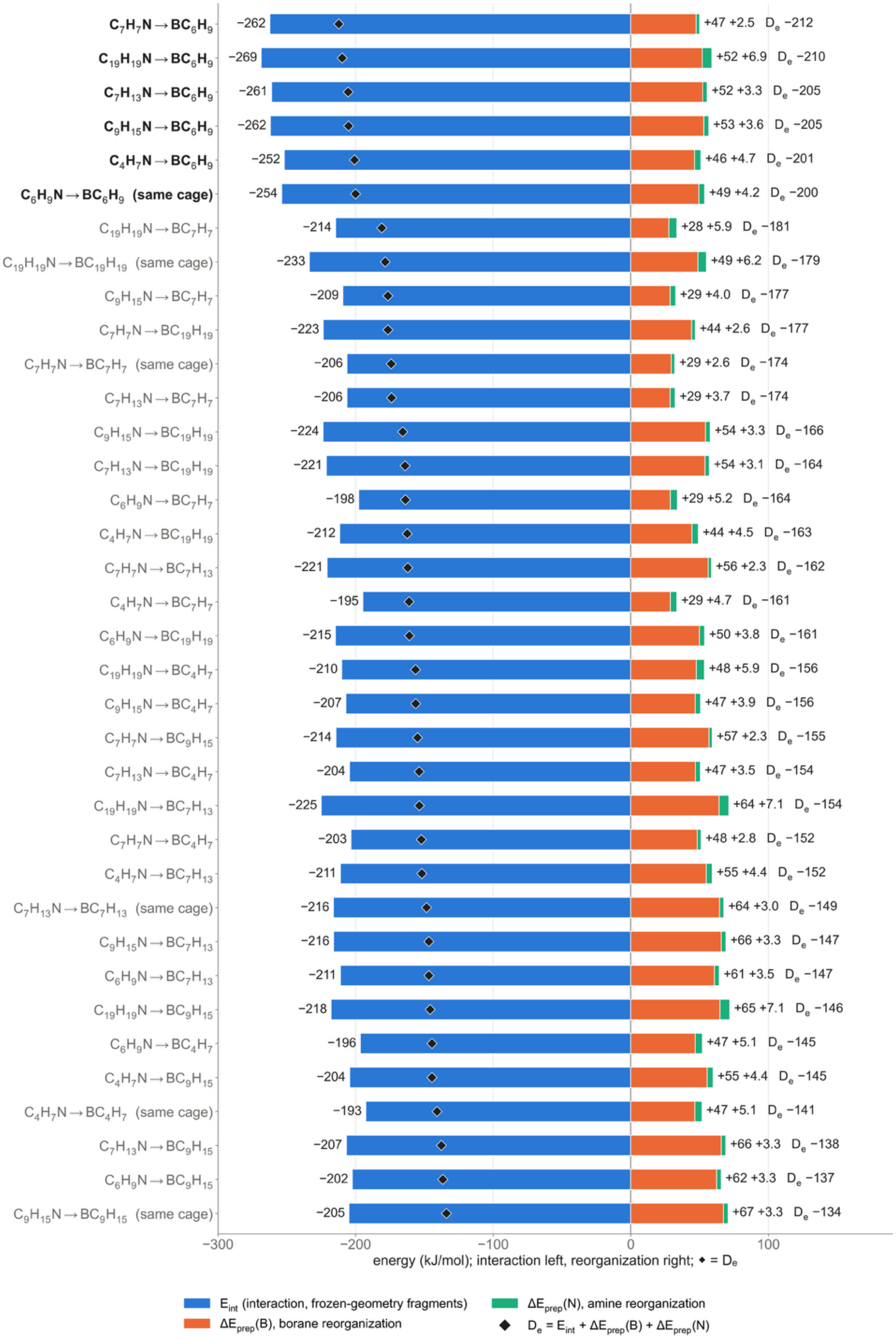

**Figure S2.** The composition of $D_e$ for all 36 cage pairs from DLPNO-CCSD(T)/def2-TZVP (half-counterpoise, kJ/mol), with the strongest $D_e$ at top. The interaction energy $E_{int}$ (from frozen-geometry fragments) is to the left; the borane and amine reorganization energies $ΔE_{prep}(B)$ and $ΔE_{prep}(N)$ are stacked to the right; ◆ = $D_e = E_{int} + ΔE_{prep}(B) + ΔE_{prep}(N)$. Pairs are labeled by donor→acceptor; $BC_6H_9$ pairs are in bold. **Figure 8** shows the per-cage averages.

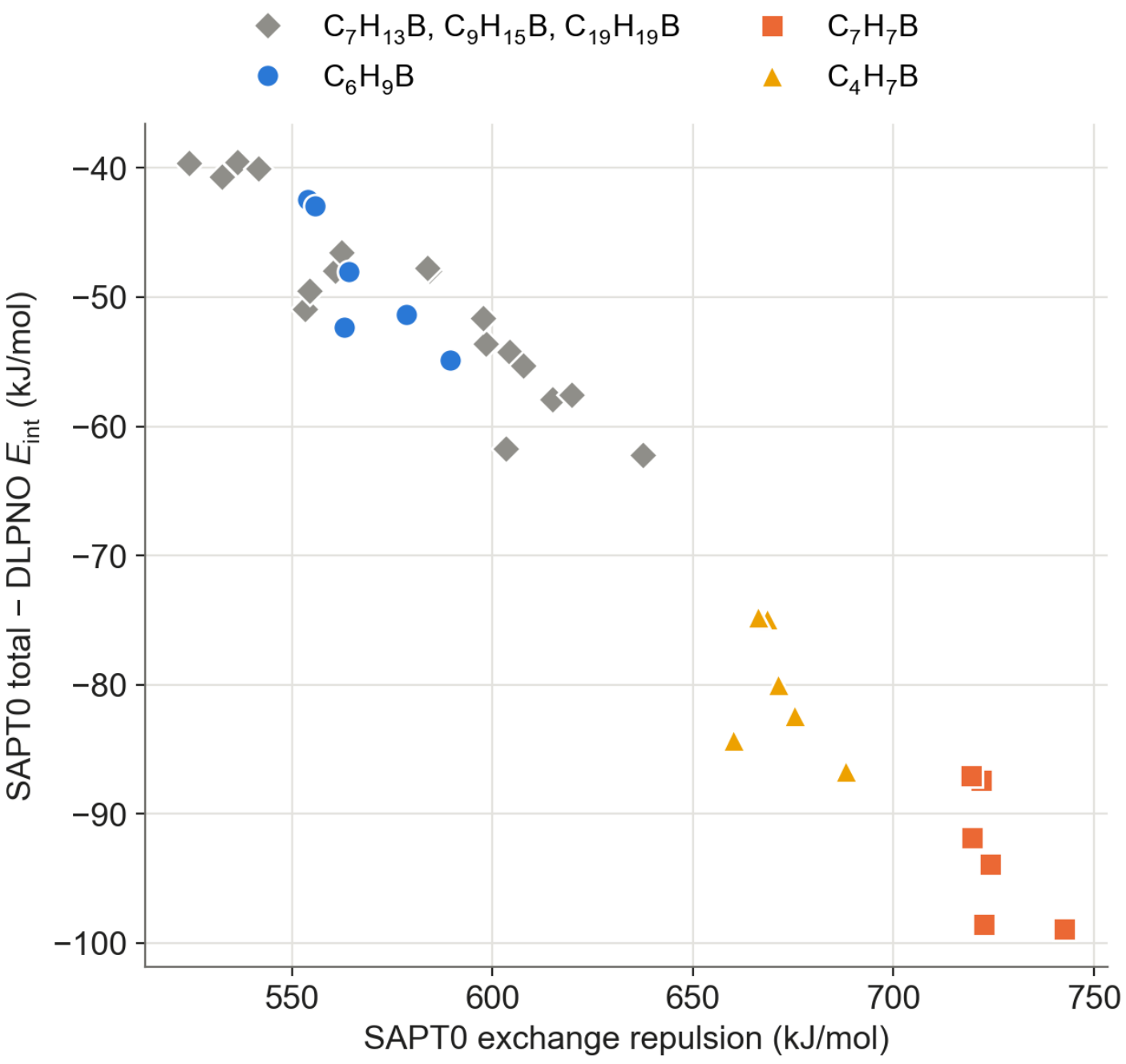

**Figure S3**. The error of the SAPT0/jun-cc-pVDZ interaction energies, relative to DLPNO-CCSD(T)/def2-TZVP (half-counterpoise), against the SAPT0 exchange repulsions for the 36 cage pairs ($r = -0.98$).

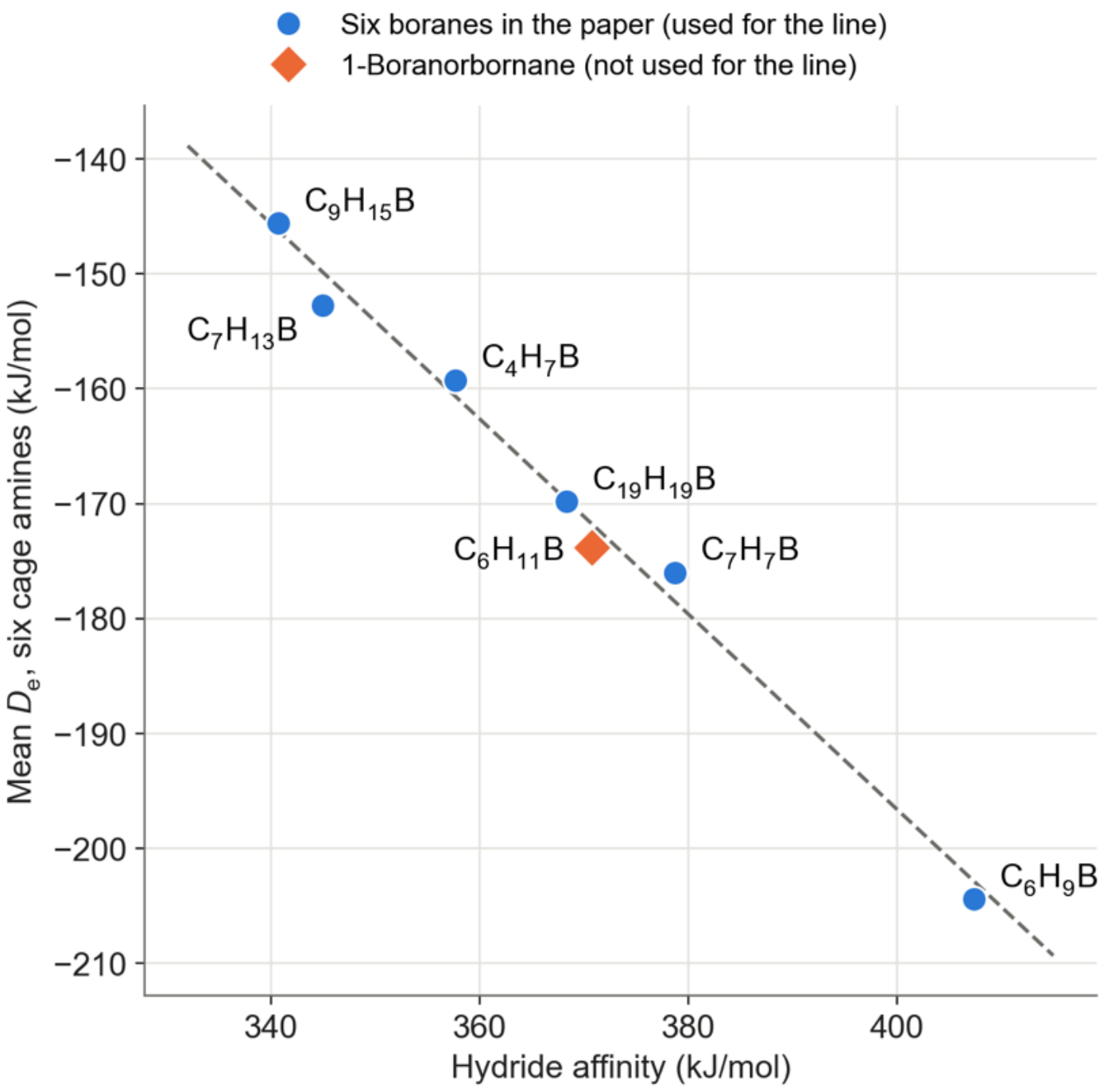

**Figure S4**. Mean $D_e$ over the six cage amines against the hydride affinity of the free borane (ωB97X-D/def2-TZVP). The line is fitted to the six cage boranes; the test molecule 1-boranorbornane ($C_6H_{11}B$) was not used in the fit.

# On The Synthesis Of $C_6H_9B$

An initial analysis of $C_6H_9B$ synthetic viability and its behavior with respect to select other cages is summarized below. This work provides a small collection of calculations deemed immediately relevant to understanding the potential reactivity of $C_6H_9B$ and is by no means exhaustive.

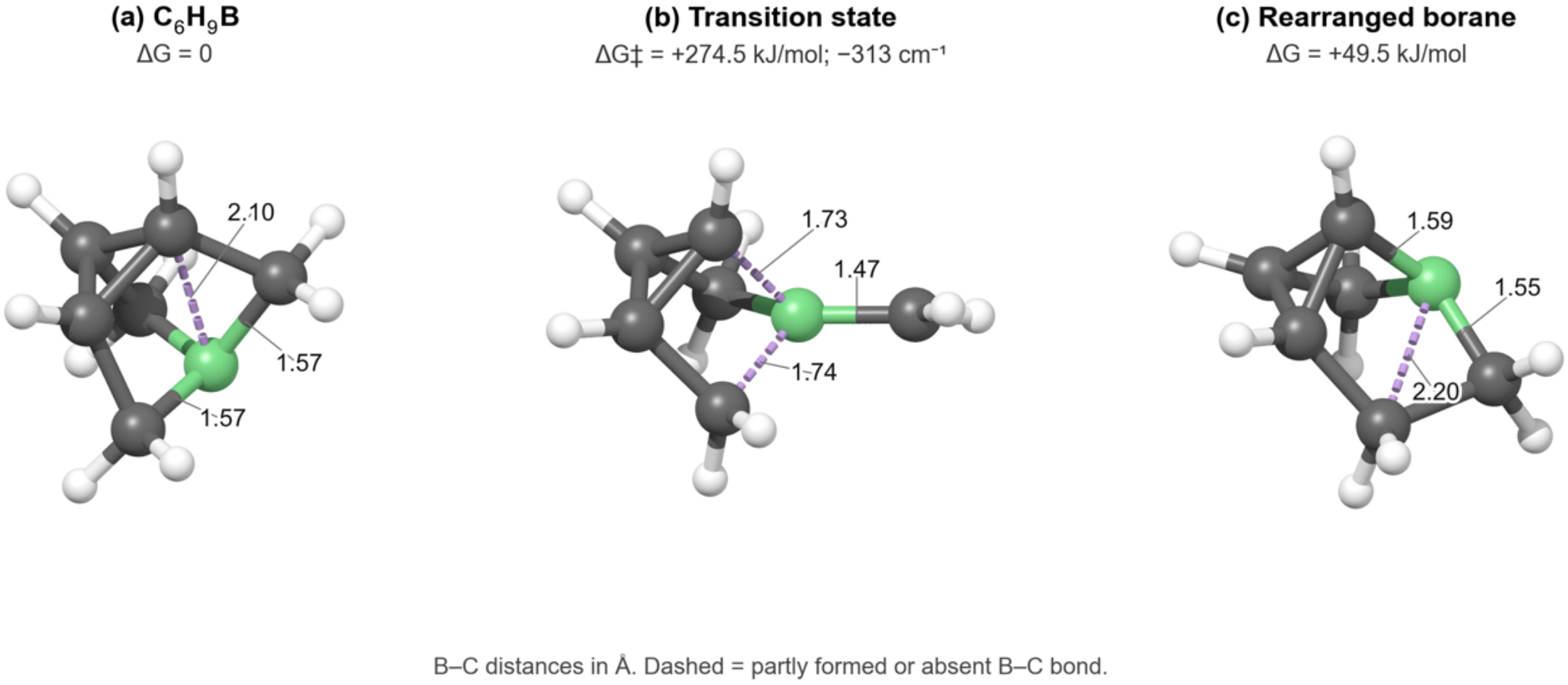

**Figure S5**. $C_6H_9B$ intramolecular bond exchange rearrangement. (a) Optimized geometry and rearrangement B–C pair (2.10 Å). At the transition state (b), the bridging $CH_2$ displaces as a short $B=CH_2$ unit (1.47 Å). Its bond to the cage carbon breaks (1.54 → 2.78 Å), and it reattaches to a neighboring $CH_2$ (1.58 Å in the product), while boron bonds to the cyclopropane ring cage carbon the $CH_2$ was displaced from ($\Delta G^{\ddagger}$ 274.5 kJ/mol; DLPNO $\Delta E^{\ddagger}$ 278.3 kJ/mol). The exchange product (c) is 49.5 kJ/mol less stable than $C_6H_9B$.

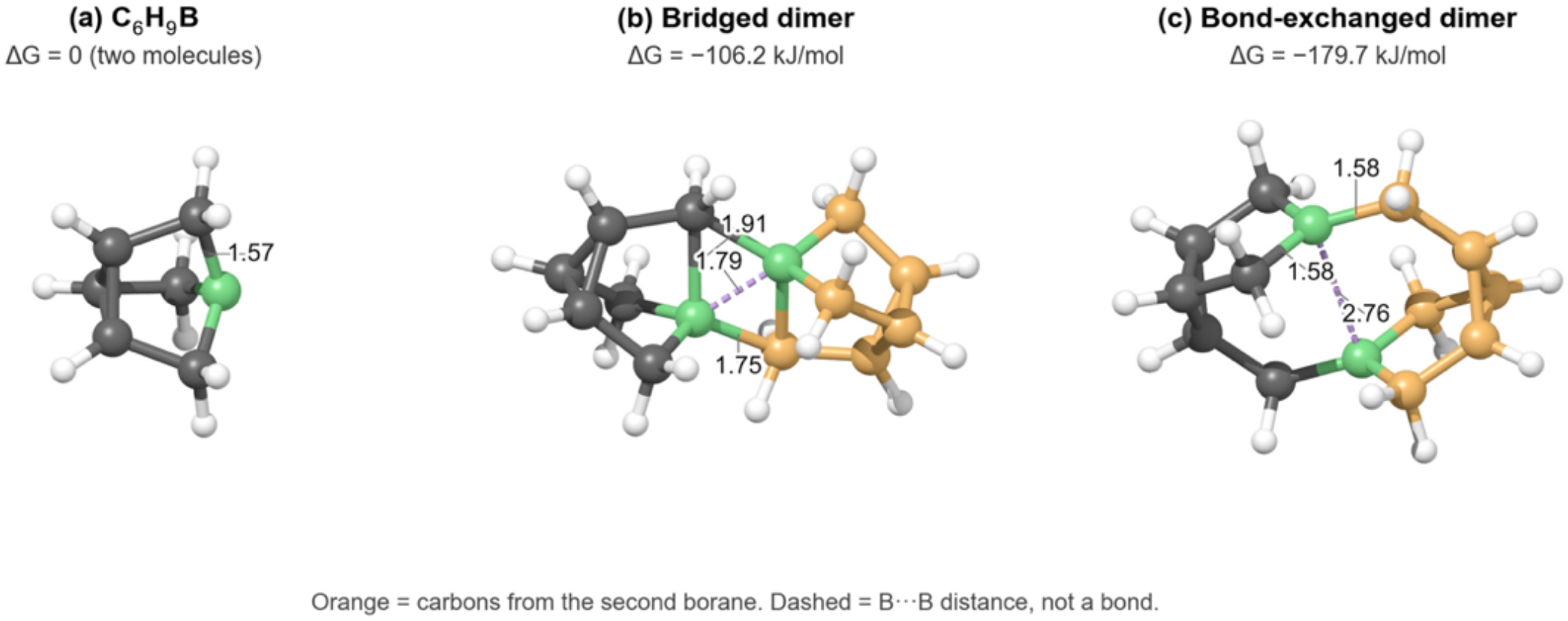

**Figure S6**. Potential dimerization pathway of $C_6H_9B$. (b) A bridged dimer forms first, opening to (c) a bond-exchanged, covalently-linked dimer pair in which each boron ends up bonded to carbons from both cages.

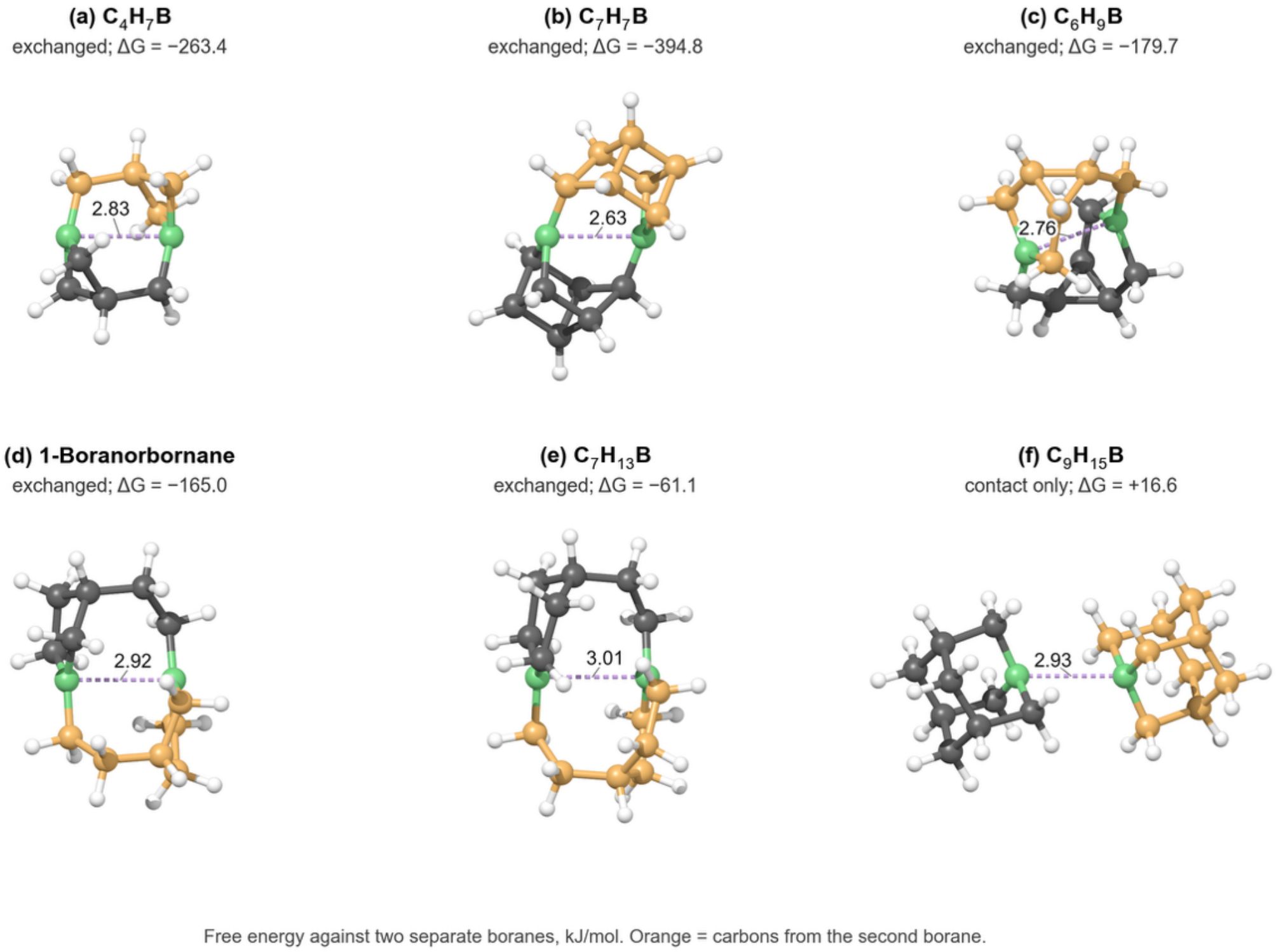

**Figure S7**. The most stable dimerization products from the proposed cages with a computed free energy (ωB97X-D/def2-TZVP). No bridged dimer was found for $C_4H_7B$ or $C_7H_7B$; both starting structures relaxed to the exchanged form.

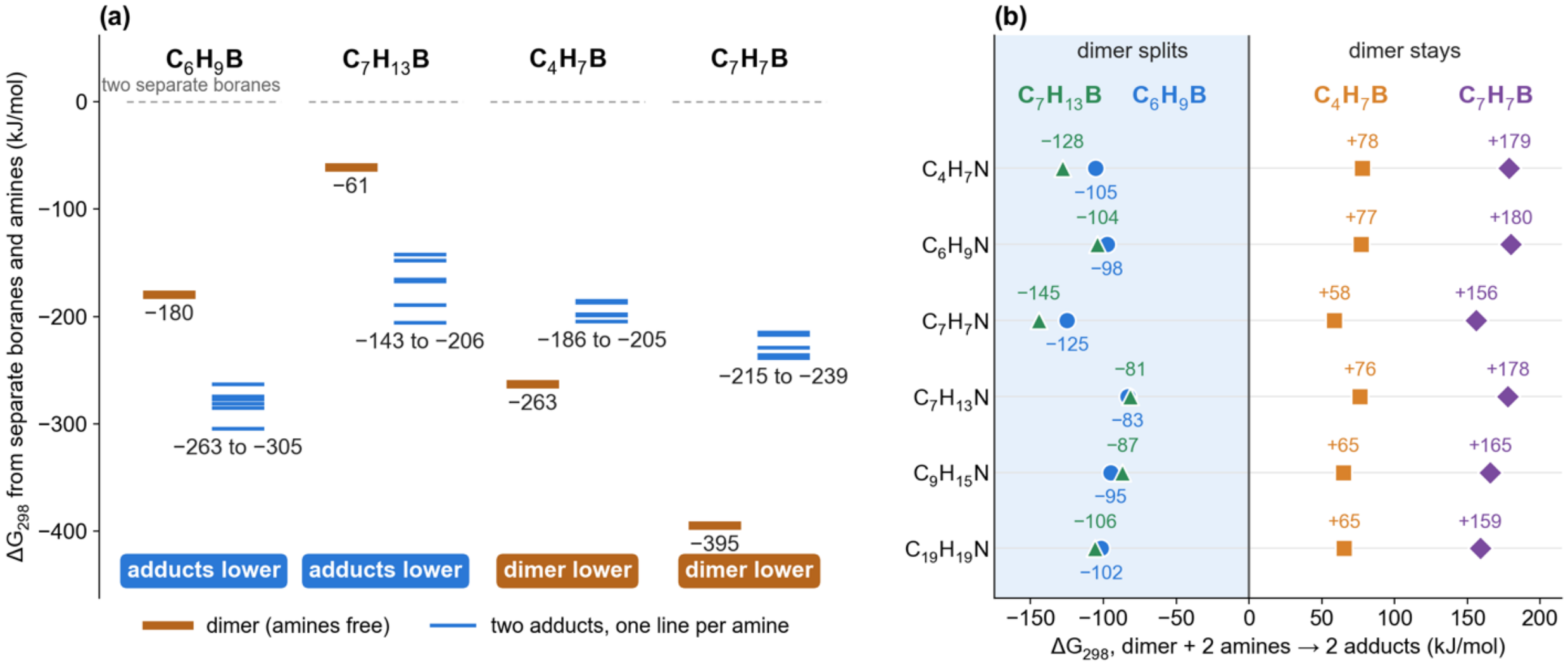

**Figure S8.** Dimerization of four cage boranes against adduct formation. (a) The free energy of each borane dimer and of two adducts, relative to two separate boranes and two separate amines. Each blue line is one of the six cage amines. (b) The free energy of dimer + 2 amines → 2 adducts; negative values mean that the amine splits the dimer. Conditions: ωB97X-D/def2-TZVP, gas phase, 298 K, 1 atm.

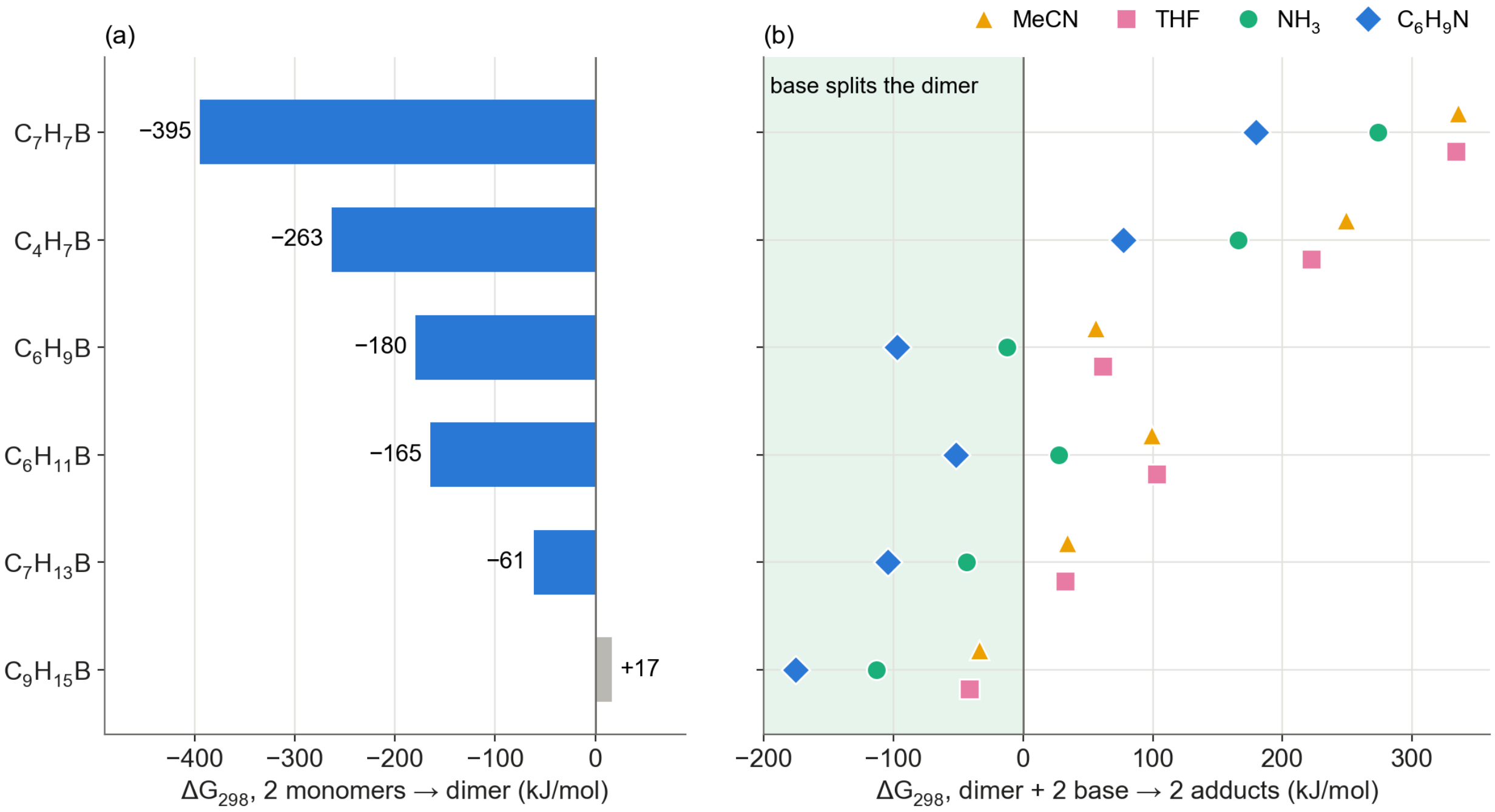

**Figure S9**. (a) The free energy change of pairing two isostructural borane cages (ωB97X-D/def2-TZVP). (b) The free energy change for two bases turning the isostructural dimer pair into two dative adducts (green = prediction of dative adduct formation).

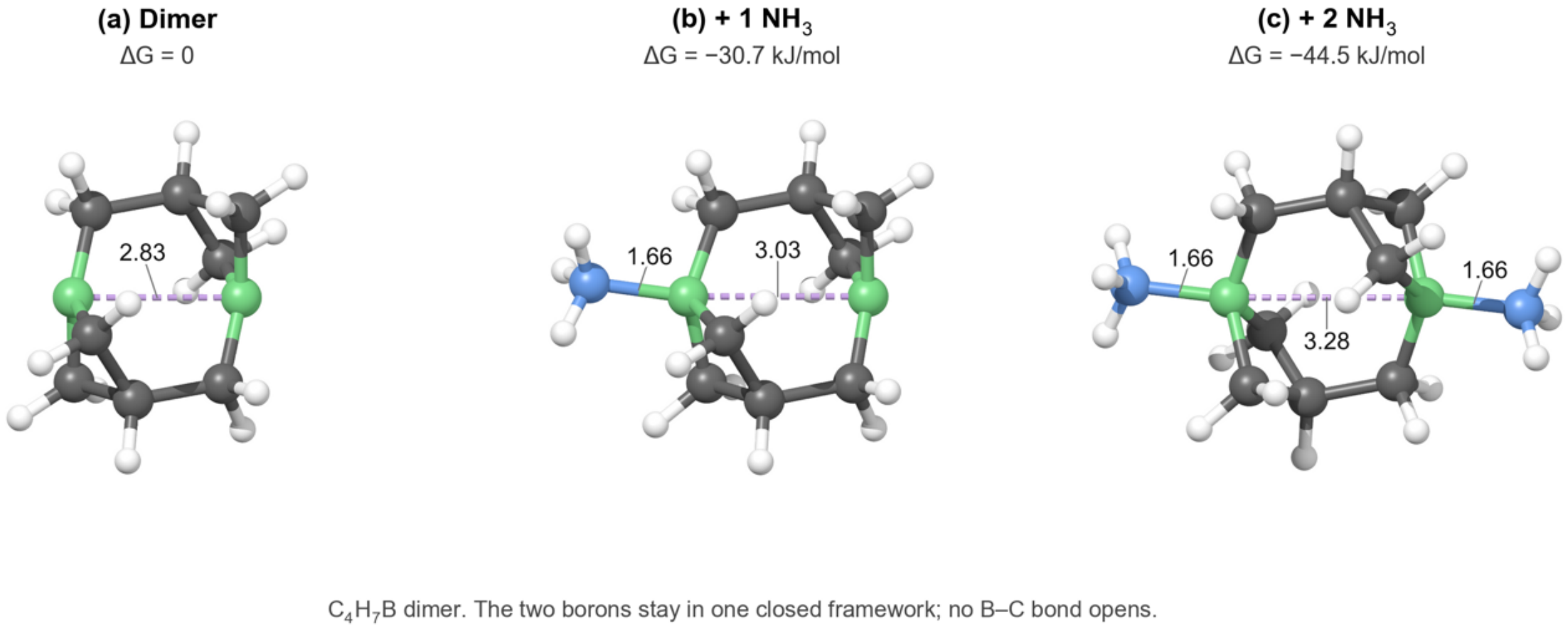

**Figure S10**. The free energy change of $NH_3$ dative adduct formation with the $C_4H_7B$ dimer. $NH_3$ is not predicted to open the $C_4H_7B$ dimer.

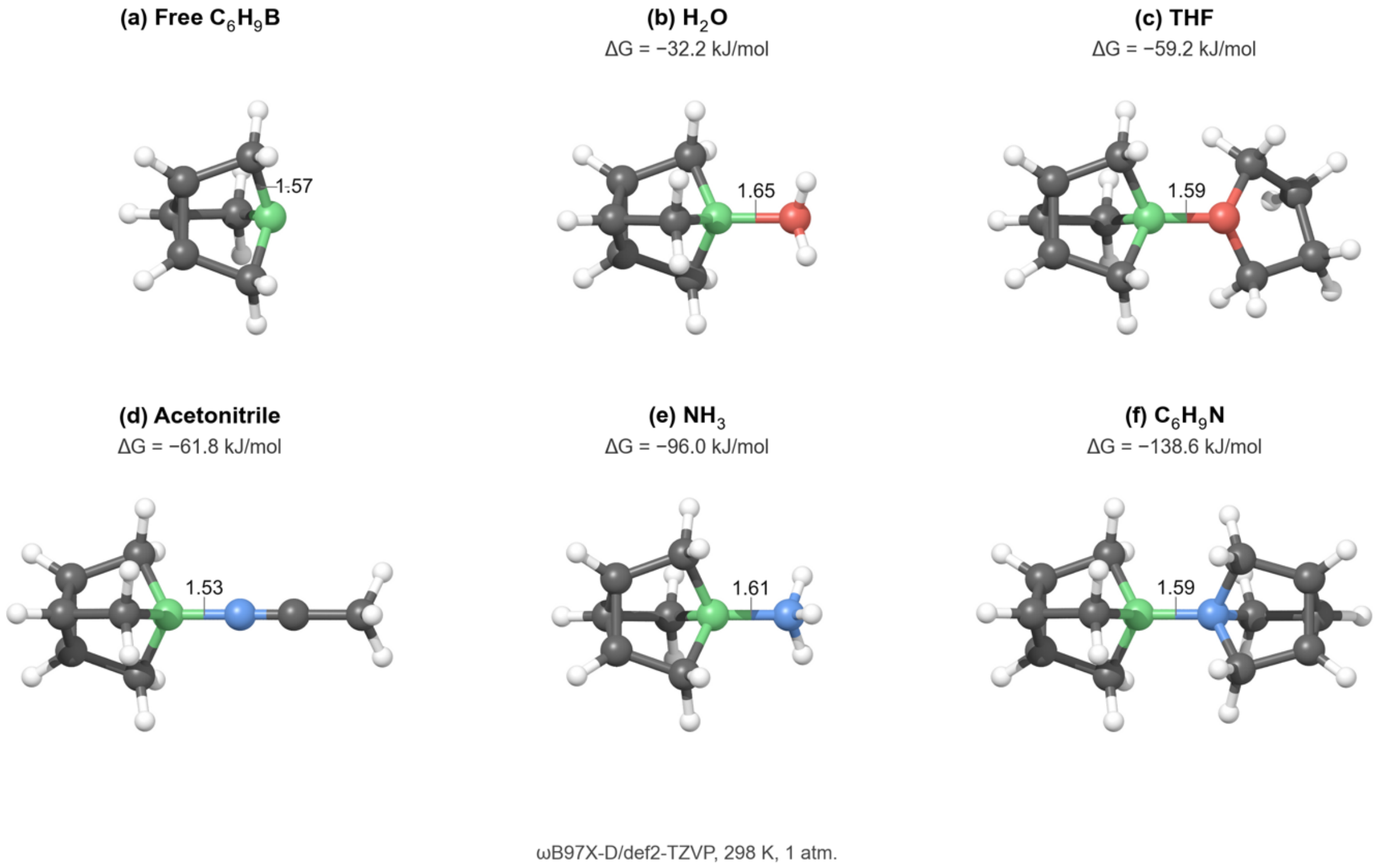

**Figure S11**. Model solvent and amine binding geometries. While all bind, amines are found to bind more strongly across the series.

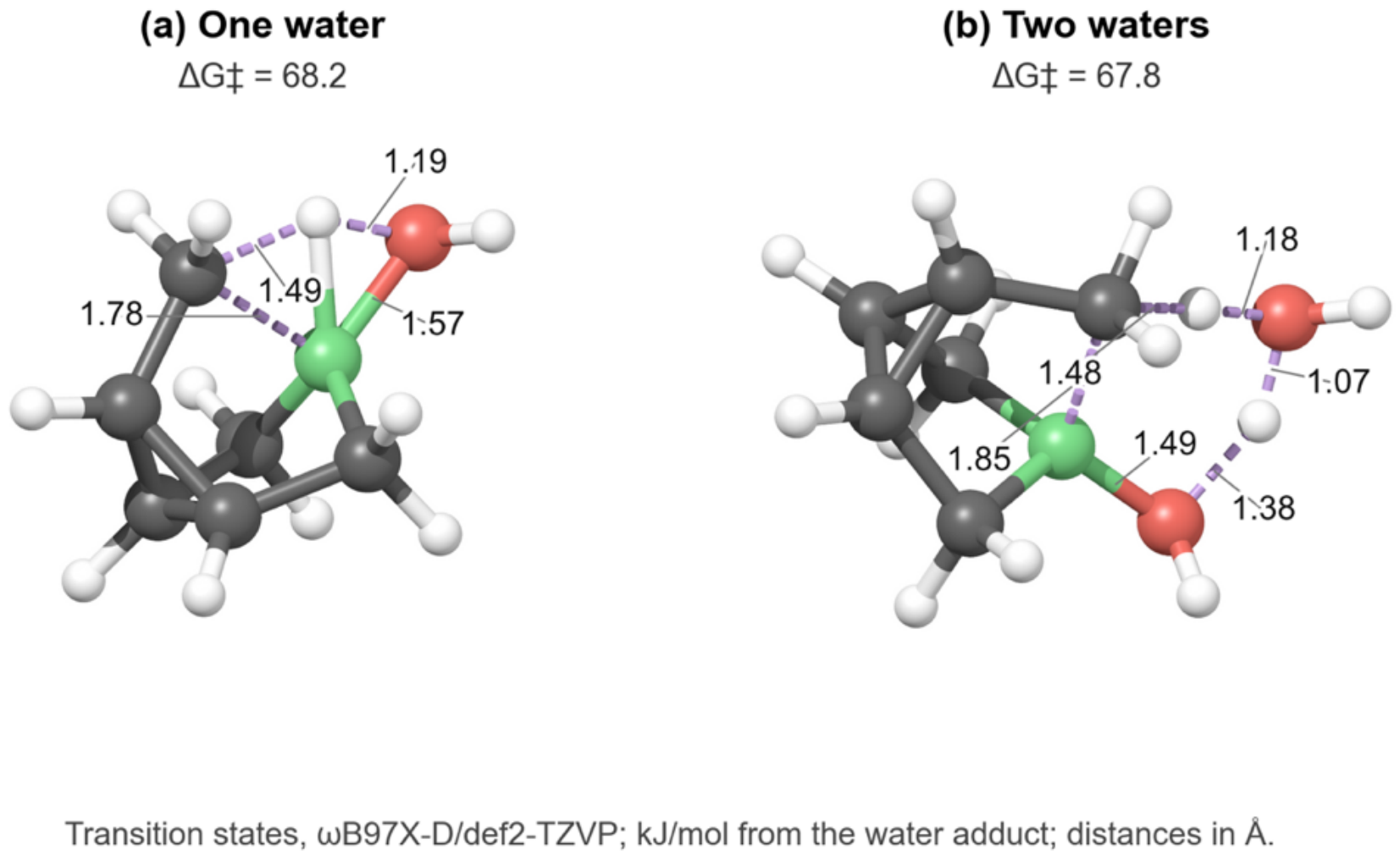

**Figure S12**. Hydrolysis transition state searches for one (a) and two (b) water molecules. Each has one imaginary mode involving a proton moving from water to a cage carbon while the associated B–C bond opens. Free-energy barriers (kJ/mol) are measured from the water adduct, plus one free water in (b). From the two-water complex, the barrier in (b) is 82.9 kJ/mol (ωB97X-D/def2-TZVP). DLPNO-CCSD(T)/def2-TZVP single points change the electronic barrier from 76.0 to 82.0 kJ/mol in (a) and, from the two-water complex, from 90.1 to 91.7 kJ/mol in (b).

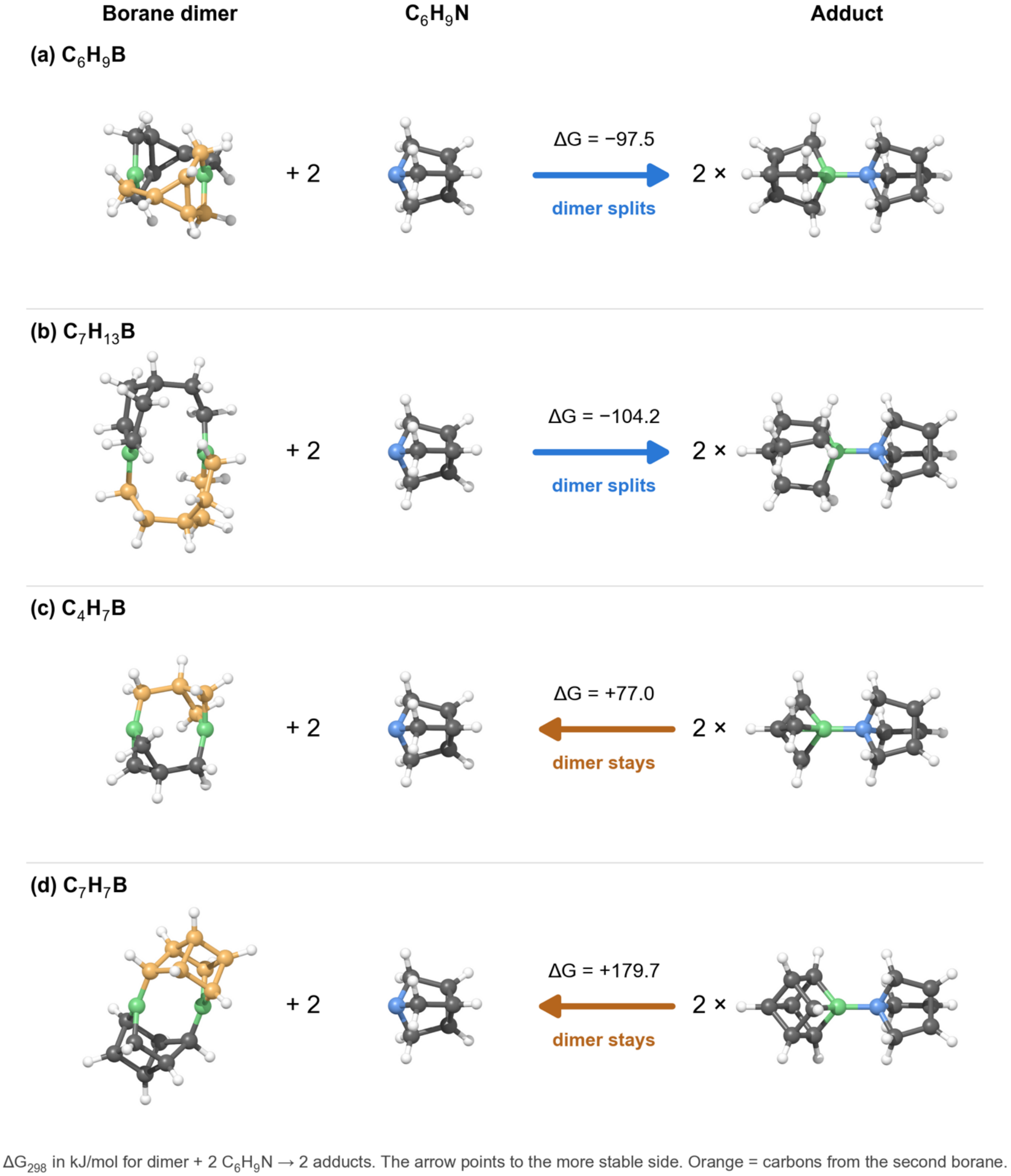

**Figure S13.** Splitting of the borane dimers by $C_6H_9N$. (a) $C_6H_9B$, (b) $C_7H_{13}B$, (c) $C_4H_7B$, (d) $C_7H_7B$. Arrows point to the more stable side. $\Delta G_{298}$ in kJ/mol, ωB97X-D/def2-TZVP, gas phase, 1 atm. Boron is green and nitrogen blue; orange marks the carbons of the second borane. The raw data is provided in **Table S27**.

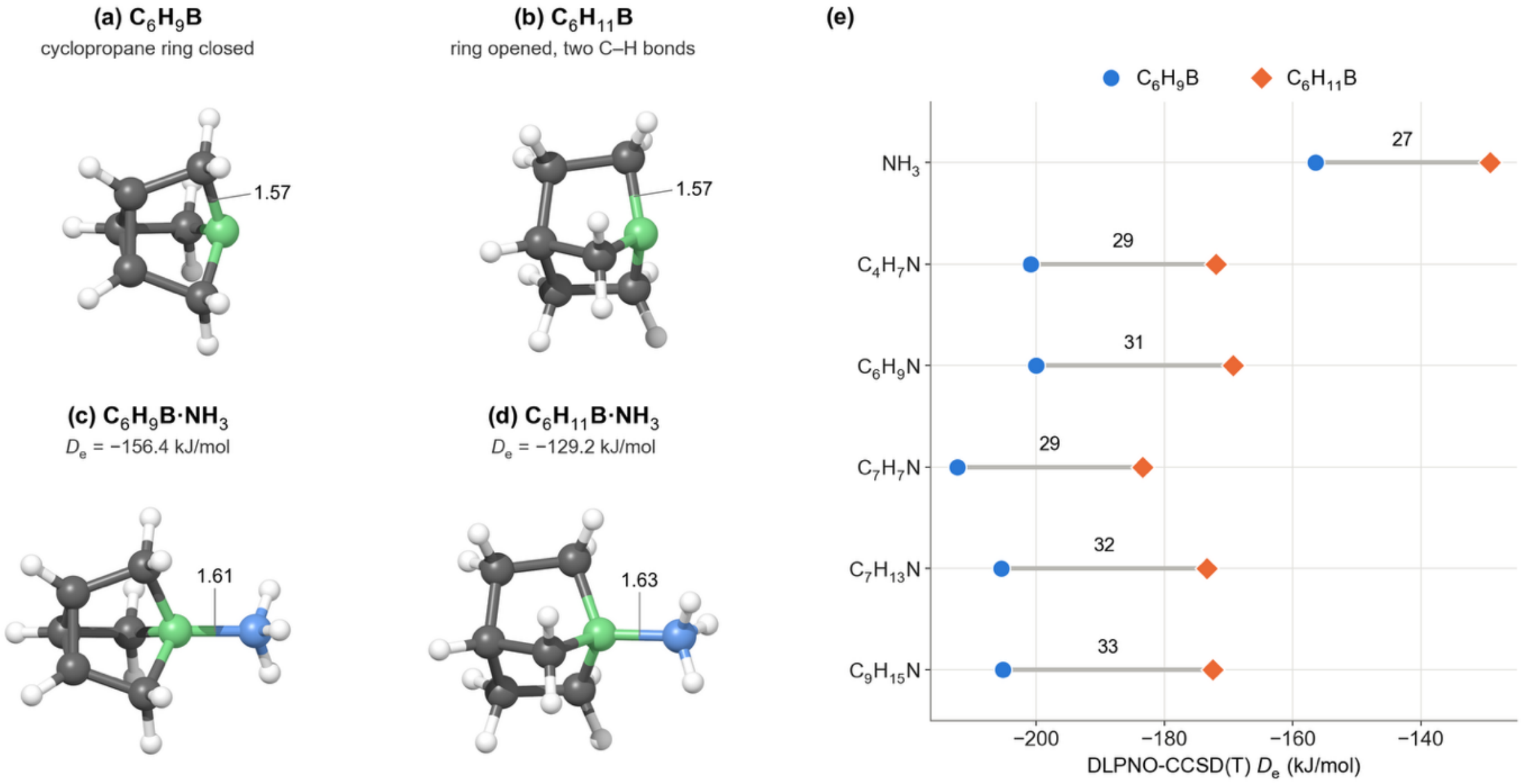

**Figure S14**. Modeling the effect of the cyclopropane ring on dative binding. (a) $C_6H_9B$ and (b) 1-boranorbornane, $C_6H_{11}B$, with (c, d) their $NH_3$ adducts. Distances are in Å (B–C in (a) and (b), N–B in (c) and (d)). (e) $D_e$ of the two boranes with $NH_3$ and five cage amines; the numbers are binding energy differences in kJ/mol. Method: DLPNO-CCSD(T)/def2-TZVP, half-counterpoise, at the ωB97X-D/def2-TZVP geometries.

**Table S1**. Quinuclidine ($C_7H_{13}N$) adducts of $BH_3$, two caged trialkylboranes, and $BMe_3$. DLPNO-CCSD(T)/def2-TZVP half-counterpoise energies at the ωB97X-D/def2-TZVP geometries (kJ/mol). $\Delta E$(borane) and $\Delta E$(amine) are the costs of distorting each relaxed fragment to its geometry in the adduct; $D_e = \Delta E(\text{borane}) + \Delta E(\text{amine}) + E_{int}$. Σ(B) is the sum of the three angles at boron that exclude nitrogen (360° = planar). H⋯H is the shortest contact between the two fragments, with the number under 2.4 Å in parentheses. Sums may differ by 0.1 from rounding. The weaker binding of $BMe_3$ reflects the energy needed to move its three methyl groups out of the trigonal plane, a reorganization cost that the cages partly account for in their syntheses. $BH_3$ binds quinuclidine with a $D_e$ of −175.3 kJ/mol, against −129.4 kJ/mol for $NH_3$. $BH_3$ and $NH_3$ are included as references and are excluded from the discussion of the cages.

| ***Borane*** | ***r(N–B) (Å)*** | ***Σ(B) (°)*** | ***H⋯H (Å)*** | ***ΔE(borane)*** | ***ΔE(amine)*** | $E_{int}$ | $D_e$ |
| ---: | :---: | :---: | :---: | :---: | :---: | :---: | :---: |
| $BH_3$ | 1.626 | 338.4 | 2.43 (0) | 63.0 | 2.7 | −241.0 | −175.3 |
| *1-Borabicyclo[2.2.2]octane* ($C_7H_{13}B$) | 1.671 | 324.7 | 2.20 (6) | 64.5 | 3.0 | −216.0 | −148.5 |
| *1-Boraadamantane* ($C_9H_{15}B$) | 1.687 | 326.8 | 2.20 (6) | 65.7 | 3.3 | −206.7 | −137.7 |
| $BMe_3$ | 1.722 | 334.0 | 2.18 (6) | 91.2 | 3.0 | −191.2 | −97.1 |

**Table S2.** SAPT level and basis set (“Level”) against the DLPNO-CCSD(T) interaction energy (isostructural cage pairs). SAPT decomposition (in kJ/mol) of the six isostructural cage pairs at their ωB97X-D/def2-TZVP minima at increasing SAPT level and basis set (Psi4). “Elst” = electrostatics, “Exch” = exchange-repulsion, “Ind” = polarization, “Disp” = charge-transfer and dispersion. Ind includes δHF where it is defined in the theory level. $E_{\text{int}}$(DLPNO) is the DLPNO-CCSD(T)/def2-TZVP half-counterpoise interaction energy (frozen fragments at the complex geometry); “SAPT − DLPNO” negative = SAPT over-binds. A dash marks a component not printed separately at that level.

| ***Complex*** | ***Level*** | ***Elst*** | ***Exch*** | ***Ind*** | ***Disp*** | ***Total*** | $E_{int}$ ***(DLPNO)*** | ***SAPT − DLPNO*** |
|---|---|---|---|---|---|---|---|---|
| $C_4H_7N→BC_4H_7$ | SAPT0/jun-cc-pVDZ (**Table S18**) | −494.7 | 675.4 | −341.3 | −114.4 | −274.9 | −192.6 | −82.4 |
| $C_4H_7N→BC_4H_7$ | SAPT0/jun-cc-pVTZ | −488.5 | 668.7 | −350.2 | −133.6 | −303.5 | −192.6 | −110.9 |
| $C_4H_7N→BC_4H_7$ | SAPT0/aug-cc-pVDZ | −491.4 | 672.8 | −344.4 | −123.3 | −286.3 | −192.6 | −93.7 |
| $C_4H_7N→BC_4H_7$ | SAPT2/aug-cc-pVDZ | — | — | — | — | −285.6 | −192.6 | −93.1 |
| $C_4H_7N→BC_4H_7$ | SAPT2+/aug-cc-pVDZ | −521.0 | 738.5 | −379.9 | −124.4 | −286.7 | −192.6 | −94.1 |
| $C_4H_7N→BC_4H_7$ | SAPT2+δMP2/aug-cc-pVDZ | −521.0 | 738.5 | −278.3 | −124.4 | −185.1 | −192.6 | +7.4 |
| $C_4H_7N→BC_4H_7$ | SAPT0/aug-cc-pVTZ | — | — | — | — | −305.9 | −192.6 | −113.4 |
| $C_4H_7N→BC_4H_7$ | SAPT2+/aug-cc-pVTZ | — | — | — | — | −300.6 | −192.6 | −108.1 |
| $C_4H_7N→BC_4H_7$ | SAPT2+δMP2/aug-cc-pVTZ | — | — | — | — | −202.1 | −192.6 | −9.5 |
| $C_4H_7N→BC_4H_7$ | SAPT2+(3)/aug-cc-pVTZ | — | — | — | — | −276.4 | −192.6 | −83.9 |
| $C_4H_7N→BC_4H_7$ | SAPT2+(3)δMP2/aug-cc-pVTZ | −492.4 | 722.7 | −278.1 | −130.1 | −177.9 | −192.6 | +14.6 |
| $C_7H_7N→BC_7H_7$ | SAPT0/jun-cc-pVDZ (**Table S18**) | −540.0 | 742.5 | −377.4 | −130.2 | −305.1 | −206.2 | −98.9 |
| $C_7H_7N→BC_7H_7$ | SAPT0/jun-cc-pVTZ | −535.2 | 738.3 | −387.1 | −151.6 | −335.6 | −206.2 | −129.4 |
| $C_7H_7N→BC_7H_7$ | SAPT0/aug-cc-pVDZ | −536.6 | 740.8 | −381.3 | −139.9 | −317.0 | −206.2 | −110.8 |
| $C_7H_7N→BC_7H_7$ | SAPT2/aug-cc-pVDZ | — | — | — | — | −332.0 | −206.2 | −125.8 |
| $C_7H_7N→BC_7H_7$ | SAPT2+/aug-cc-pVDZ | −585.0 | 824.2 | −431.3 | −143.7 | −335.8 | −206.2 | −129.6 |
| $C_7H_7N→BC_7H_7$ | SAPT2+δMP2/aug-cc-pVDZ | −585.0 | 824.2 | −297.9 | −143.7 | −202.4 | −206.2 | +3.8 |
| $C_6H_9N→BC_6H_9$ | SAPT0/jun-cc-pVDZ (**Table S18**) | −453.7 | 564.3 | −298.3 | −114.0 | −301.7 | −253.6 | −48.0 |
| $C_6H_9N→BC_6H_9$ | SAPT0/jun-cc-pVTZ | −447.3 | 559.1 | −306.9 | −135.0 | −330.1 | −253.6 | −76.4 |
| $C_6H_9N→BC_6H_9$ | SAPT0/aug-cc-pVDZ | −451.7 | 563.4 | −302.1 | −125.7 | −316.2 | −253.6 | −62.5 |
| $C_6H_9N→BC_6H_9$ | SAPT2/aug-cc-pVDZ | — | — | — | — | −303.7 | −253.6 | −50.0 |
| $C_6H_9N→BC_6H_9$ | SAPT2+/aug-cc-pVDZ | −469.7 | 621.1 | −329.5 | −127.0 | −305.0 | −253.6 | −51.4 |
| $C_6H_9N→BC_6H_9$ | SAPT2+δMP2/aug-cc-pVDZ | −469.7 | 621.1 | −274.2 | −127.0 | −249.7 | −253.6 | +3.9 |
| $C_6H_9N→BC_6H_9$ | SAPT0/aug-cc-pVTZ | — | — | — | — | −333.2 | −253.6 | −79.6 |
| $C_6H_9N→BC_6H_9$ | SAPT2+/aug-cc-pVTZ | — | — | — | — | −319.7 | −253.6 | −66.0 |
| $C_6H_9N→BC_6H_9$ | SAPT2+δMP2/aug-cc-pVTZ | — | — | — | — | −265.3 | −253.6 | −11.7 |
| $C_6H_9N→BC_6H_9$ | SAPT2+(3)/aug-cc-pVTZ | — | — | — | — | −302.3 | −253.6 | −48.6 |
| $C_6H_9N→BC_6H_9$ | SAPT2+(3)δMP2/aug-cc-pVTZ | −447.7 | 605.3 | −272.9 | −132.6 | −247.9 | −253.6 | +5.7 |
| $C_7H_{13}N→BC_7H_{13}$ | SAPT0/jun-cc-pVDZ (**Table S18**) | −415.4 | 541.7 | −258.8 | −123.5 | −256.1 | −216.0 | −40.0 |
| $C_7H_{13}N→BC_7H_{13}$ | SAPT0/jun-cc-pVTZ | −410.6 | 538.0 | −265.9 | −147.3 | −285.8 | −216.0 | −69.8 |
| $C_7H_{13}N→BC_7H_{13}$ | SAPT0/aug-cc-pVDZ | — | — | — | — | −273.4 | −216.0 | −57.3 |
| $C_7H_{13}N→BC_7H_{13}$ | SAPT2/aug-cc-pVDZ | — | — | — | — | −264.9 | −216.0 | −48.8 |
| $C_7H_{13}N→BC_7H_{13}$ | SAPT2+/aug-cc-pVDZ | — | — | — | — | −267.4 | −216.0 | −51.4 |
| $C_7H_{13}N→BC_7H_{13}$ | SAPT2+δMP2/aug-cc-pVDZ | −444.5 | 605.8 | −235.1 | −140.7 | −214.5 | −216.0 | +1.6 |
| $C_9H_{15}N→BC_9H_{15}$ | SAPT0/jun-cc-pVDZ (**Table S18**) | −396.6 | 524.3 | −248.1 | −124.0 | −244.3 | −204.7 | −39.6 |
| $C_9H_{15}N→BC_9H_{15}$ | SAPT0/jun-cc-pVTZ | −392.6 | 520.9 | −254.5 | −147.1 | −273.3 | −204.7 | −68.5 |
| $C_9H_{15}N→BC_9H_{15}$ | SAPT0/aug-cc-pVDZ | — | — | — | — | −261.4 | −204.7 | −56.7 |
| $C_9H_{15}N→BC_9H_{15}$ | SAPT2/aug-cc-pVDZ | — | — | — | — | −251.6 | −204.7 | −46.8 |
| $C_9H_{15}N→BC_9H_{15}$ | SAPT2+/aug-cc-pVDZ | — | — | — | — | −255.6 | −204.7 | −50.9 |
| $C_9H_{15}N→BC_9H_{15}$ | SAPT2+δMP2/aug-cc-pVDZ | −426.8 | 590.1 | −226.5 | −142.4 | −205.6 | −204.7 | −0.9 |
| $C_{19}H_{19}N→BC_{19}H_{19}$ | SAPT0/jun-cc-pVDZ (**Table S18**) | −448.5 | 603.3 | −285.3 | −164.7 | −295.2 | −233.5 | −61.7 |
| $C_{19}H_{19}N→BC_{19}H_{19}$ | SAPT0/jun-cc-pVTZ | −444.2 | 600.1 | −292.2 | −188.4 | −324.7 | −233.5 | −91.2 |

**Table S3.** Basis-set convergence of the “observables” at the staggered minima. $d(N→B)$ is the N→B bond length, Σ(B) the sum of the three C–B–C (H–B–H) angles at boron in the complex, $D_e$ the electronic binding energy against relaxed fragments (not counterpoise-corrected), $ΔH_{298}$ the binding enthalpy at 298.15 K, $ΔE^‡$ the torsional barrier (eclipsed − staggered, electronic), µ the dipole moment, and BSSE the counterpoise correction to $D_e$. **Figure 2** plots each property as its deviation from the QZVP row. The TZVP values come from the basis-set series and can differ from those in **Table S4**, which come from separate calculations of the same minima, by up to 0.1 kJ/mol (0.6 kJ/mol for $ΔH_{298}$ of $C_7H_{13}N→BC_7H_{13}$, whose frequencies in **Table S4** were calculated without symmetry).

| Complex | Basis | d(N→B) (Å) | Σ(B) (°) | $D_e$ (kJ/mol) | $ΔH_{298}$ (kJ/mol) | $ΔE^‡$ (kJ/mol) | µ (D) | BSSE (kJ/mol) |
|---|---|---|---|---|---|---|---|---|
| $H_3N→BH_3$ | SVP | 1.6442 | 340.11 | −156.57 | −139.33 | 9.7 | 5.74 | 20.8 |
| | SV(P) | 1.6505 | 340.64 | −159.28 | −142.13 | 10.5 | 5.80 | 20.8 |
| | TZV | 1.6512 | 339.19 | −153.80 | −133.80 | 10.0 | 5.74 | 13.6 |
| | TZVP | 1.6474 | 340.33 | −135.77 | −118.28 | 8.7 | 5.49 | 4.4 |
| | TZVPP | 1.6462 | 340.28 | −135.06 | −117.49 | 8.3 | 5.44 | 3.4 |
| | QZVP | 1.6449 | 340.24 | −132.47 | −114.98 | 8.3 | 5.38 | 0.7 |
| $C_4H_7N→BC_4H_7$ | SVP | 1.5657 | 264.63 | −171.13 | −160.58 | 7.1 | 7.25 | 16.5 |
| | SV(P) | 1.5653 | 264.30 | −172.34 | −161.80 | 7.2 | 7.25 | 17.0 |
| | TZV | 1.5488 | 263.85 | −189.24 | −179.33 | 7.6 | 7.46 | 17.7 |
| | TZVP | 1.5613 | 265.21 | −151.04 | −140.67 | 6.9 | 7.16 | 3.2 |
| | TZVPP | 1.5616 | 265.26 | −150.58 | −140.21 | 6.9 | 7.14 | 2.8 |
| | QZVP | 1.5613 | 265.27 | −148.91 | −138.53 | 6.9 | 7.14 | 0.7 |
| $C_6H_9N→BC_6H_9$ | SVP | 1.5960 | 305.21 | −217.11 | −207.44 | 13.8 | 6.86 | 17.6 |
| | SV(P) | 1.5964 | 305.12 | −217.19 | −207.44 | 13.8 | 6.89 | 18.0 |
| | TZV | 1.5888 | 304.77 | −227.11 | −218.24 | 15.0 | 6.97 | 14.1 |
| | TZVP | 1.5910 | 305.07 | −200.75 | −190.87 | 14.1 | 6.80 | 2.9 |
| | TZVPP | 1.5911 | 305.10 | −200.50 | −190.54 | 14.1 | 6.77 | 2.6 |
| | QZVP | 1.5905 | 305.07 | −199.20 | −189.20 | 14.0 | 6.77 | 0.7 |
| $C_7H_7N→BC_7H_7$ | SVP | 1.5399 | 269.47 | −200.20 | −189.70 | 14.2 | 7.76 | 18.3 |
| | SV(P) | 1.5398 | 269.25 | −201.00 | −190.29 | 14.4 | 7.77 | 18.7 |
| | TZV | 1.5294 | 269.36 | −213.59 | −205.31 | 14.1 | 7.75 | 20.5 |
| | TZVP | 1.5356 | 269.33 | −179.58 | −169.16 | 14.3 | 7.59 | 3.1 |
| | TZVPP | 1.5358 | 269.37 | −179.08 | −168.66 | 14.2 | 7.58 | 2.8 |
| | QZVP | 1.5352 | 269.39 | −177.49 | −167.15 | 14.2 | 7.57 | 0.7 |
| $C_7H_{13}N→BC_7H_{13}$ [a] | SVP | 1.6754 | 324.61 | −158.70 | −148.32 | — | 6.13 | 16.9 |
| | SV(P) | 1.6777 | 324.60 | −157.90 | −147.07 | — | 6.17 | 17.4 |
| | TZV | 1.6746 | 324.99 | −159.41 | −148.78 | — | 6.16 | 9.1 |
| | TZVP | 1.6715 | 324.74 | −145.81 | −135.31 | — | 6.05 | 3.1 |
| | TZVPP | 1.6717 | 324.77 | −145.06 | −134.56 | — | 6.03 | 2.6 |
| | QZVP | 1.6705 | 324.73 | −143.59 | −133.22 | — | 6.03 | 0.7 |
| $C_9H_{15}N→BC_9H_{15}$ | SVP | 1.7017 | 326.45 | −150.96 | −140.79 | 26.3 | 6.19 | 16.7 |
| | SV(P) | 1.7063 | 326.35 | −149.41 | −141.21 | 25.9 | 6.24 | 17.2 |
| | TZV | 1.7008 | 326.55 | −148.91 | −138.16 | 27.7 | 6.21 | 8.6 |
| | TZVP | 1.6983 | 326.42 | −136.73 | −124.85 | 27.1 | 6.11 | 3.1 |
| | TZVPP | 1.6984 | 326.43 | −136.15 | −124.31 | 27.0 | 6.10 | 2.6 |
| | QZVP | 1.6972 | 326.37 | −134.60 | −122.80 | 27.0 | 6.11 | 0.7 |
| $C_{19}H_{19}N→BC_{19}H_{19}$ [b] | SVP | 1.6383 | 319.69 | −196.48 | −183.68 | 104.6 | 7.37 | 18.9 |
| | SV(P) | 1.6383 | 319.80 | −196.52 | −183.51 | 106.9 | 7.40 | 19.7 |
| | TZV | 1.6405 | 320.23 | −199.74 | −187.74 | 104.7 | 7.35 | 14.6 |
| | TZVP | 1.6356 | 319.71 | −180.75 | −167.99 | 102.5 | 7.30 | 3.8 |
| | TZVPP | 1.6356 | 319.74 | −180.20 | −167.44 | 102.3 | 7.30 | 3.4 |
| | QZVP [b] | 1.6349 | 319.69 | −178.45 | −165.69 | 102.3 | 7.30 | — |

a. $C_7H_{13}N→BC_7H_{13}$ has no eclipsed conformer, so no torsional barrier is defined.

b. QZVP $ΔH_{298}$ = QZVP $D_e$ + TZVP thermal correction (+12.76 kJ/mol); $ΔE^‡$ from the eclipsed QZVP optimization (energy converged to about 0.05 kJ/mol).

**Table S4.** The 7×7 series: structure, dipole moment, thermochemistry and rotational barrier. All 49 complexes of the 7×7 series at their staggered ωB97X-D/def2-TZVP minima ($C_7H_{13}N \rightarrow BH_3$ and $C_7H_{13}N \rightarrow BC_4H_7$ are the original minima; the other five $C_7H_{13}N$ complexes are re-optimized minima), grouped by acceptor. ωB97X-D/def2-TZVP, energies in kJ/mol, uncorrected for BSSE. *d*(N–B) in Å; Σ(B), Σ(N) the sums of the three C–B–C (H–B–H) and C–N–C (H–N–H) angles in the complex (360° planar, 328.4° tetrahedral); μ the dipole moment (D). $\Delta E = D_e$, the electronic association energy; $\Delta H$ and $\Delta G$ at 298.15 K and 1 atm (RRHO); $\Delta G$(qRRHO) with Grimme's quasi-RRHO entropy for modes below 100 $cm^{-1}$.[87] $\Delta E^{\ddagger}(ecl) = E(eclipsed) - E(staggered)$, the electronic barrier to rotation about N–B, where the eclipsed structure is a transition state (one imaginary frequency).

| Complex | $d(N–B)$ | $\Sigma(B)$ | $\Sigma(N)$ | $\mu$ | $\Delta E$ | $\Delta H_{298}$ | $\Delta G_{298}$ | $\Delta G_{298}$ (qRRHO) | $\Delta E^{\ddagger}(ecl)$ |
|---:|---|---|---|---|---|---|---|---|---|
| $H_3N \rightarrow BH_3$ | 1.647 | 340.3 | 324.6 | 5.49 | −135.8 | −118.3 | −76.1 | −76.1 | 8.7 |
| $C_4H_7N \rightarrow BH_3$ | 1.580 | 339.2 | 259.4 | 6.32 | −176.3 | −162.4 | −117.4 | −117.5 | 10.2 |
| $C_6H_9N \rightarrow BH_3$ | 1.606 | 338.7 | 305.0 | 6.12 | −175.5 | −160.8 | −114.1 | −114.1 | 13.3 |
| $C_7H_7N \rightarrow BH_3$ | 1.572 | 338.7 | 270.9 | 6.51 | −185.5 | −172.1 | −126.8 | −126.8 | 15.0 |
| $C_7H_{13}N \rightarrow BH_3$ | 1.626 | 338.4 | 326.1 | 5.85 | −177.2 | −161.2 | −111.0 | −112.5 | —[a] |
| $C_9H_{15}N \rightarrow BH_3$ | 1.625 | 338.5 | 327.0 | 5.92 | −180.6 | −164.6 | −116.6 | −116.6 | 18.6 |
| $C_{19}H_{19}N \rightarrow BH_3$ | 1.631 | 338.6 | 326.7 | 6.21 | −175.3 | −159.2 | −110.5 | −110.5 | 35.2 |
| $H_3N \rightarrow BC_4H_7$ | 1.625 | 266.8 | 326.0 | 5.97 | −107.5 | −94.7 | −48.7 | −48.7 | 4.9 |
| $C_4H_7N \rightarrow BC_4H_7$ | 1.561 | 265.2 | 260.0 | 7.16 | −151.1 | −140.7 | −92.9 | −89.9 | 7.0 |
| $C_6H_9N \rightarrow BC_4H_7$ | 1.584 | 265.2 | 305.9 | 6.93 | −154.8 | −144.2 | −93.2 | −91.2 | 9.8 |
| $C_7H_7N \rightarrow BC_4H_7$ | 1.554 | 264.7 | 271.1 | 7.44 | −161.8 | −151.8 | −102.5 | −99.5 | 8.8 |
| $C_7H_{13}N \rightarrow BC_4H_7$ | 1.606 | 265.1 | 327.4 | 6.63 | −159.9 | −148.4 | −93.6 | −93.2 | —[a] |
| $C_9H_{15}N \rightarrow BC_4H_7$ | 1.606 | 265.1 | 328.3 | 6.71 | −163.8 | −152.1 | −99.4 | −97.5 | 14.4 |
| $C_{19}H_{19}N \rightarrow BC_4H_7$ | 1.608 | 264.9 | 327.8 | 7.11 | −164.3 | −152.9 | −99.0 | −96.9 | 22.4 |
| $H_3N \rightarrow BC_6H_9$ | 1.615 | 307.0 | 325.0 | 5.93 | −154.9 | −142.7 | −96.0 | −96.0 | 7.0 |
| $C_4H_7N \rightarrow BC_6H_9$ | 1.559 | 305.9 | 259.7 | 7.00 | −201.5 | −192.0 | −142.6 | −140.1 | 9.4 |
| $C_6H_9N \rightarrow BC_6H_9$ | 1.591 | 305.1 | 305.0 | 6.80 | −200.7 | −190.9 | −138.6 | −136.6 | 14.1 |
| $C_7H_7N \rightarrow BC_6H_9$ | 1.552 | 305.6 | 270.9 | 7.25 | −212.3 | −203.4 | −152.3 | −149.8 | 13.7 |
| $C_7H_{13}N \rightarrow BC_6H_9$ [c] | 1.618 | 304.3 | 325.4 | 6.56 | −200.9 | −189.5 | −131.5 | −132.0 | —[a] |
| $C_9H_{15}N \rightarrow BC_6H_9$ | 1.622 | 304.1 | 326.4 | 6.63 | −203.1 | −191.3 | −137.4 | −135.3 | 20.7 |
| $C_{19}H_{19}N \rightarrow BC_6H_9$ | 1.614 | 304.4 | 326.2 | 7.03 | −208.0 | −196.7 | −140.7 | −138.9 | —[b] |
| $H_3N \rightarrow BC_7H_7$ | 1.606 | 270.9 | 325.4 | 6.23 | −120.0 | −106.6 | −60.5 | −60.5 | 7.1 |
| $C_4H_7N \rightarrow BC_7H_7$ | 1.545 | 269.7 | 259.7 | 7.36 | −167.6 | −156.7 | −108.2 | −105.1 | 10.2 |
| $C_6H_9N \rightarrow BC_7H_7$ | 1.569 | 269.7 | 305.8 | 7.22 | −170.0 | −159.1 | −107.5 | −105.4 | 14.5 |
| $C_7H_7N \rightarrow BC_7H_7$ | 1.536 | 269.3 | 270.9 | 7.59 | −179.6 | −169.2 | −119.4 | −116.1 | 14.2 |
| $C_7H_{13}N \rightarrow BC_7H_7$ [c] | 1.589 | 269.6 | 327.4 | 6.93 | −175.6 | −163.7 | −108.5 | −108.0 | —[a] |
| $C_9H_{15}N \rightarrow BC_7H_7$ | 1.588 | 269.7 | 328.3 | 7.02 | −179.8 | −167.9 | −114.7 | −112.5 | 21.9 |
| $C_{19}H_{19}N \rightarrow BC_7H_7$ | 1.584 | 270.0 | 328.1 | 7.47 | −183.5 | −171.9 | −118.0 | −114.9 | 37.1 |
| $H_3N \rightarrow BC_7H_{13}$ | 1.642 | 329.3 | 325.2 | 5.30 | −111.3 | −100.6 | −52.4 | −53.2 | —[a] |
| $C_4H_7N \rightarrow BC_7H_{13}$ | 1.585 | 327.9 | 259.5 | 6.45 | −155.5 | −147.1 | −94.7 | −93.5 | —[a] |
| $C_6H_9N \rightarrow BC_7H_{13}$ | 1.634 | 325.8 | 304.4 | 6.26 | −149.7 | −140.3 | −82.7 | −83.0 | —[a] |
| $C_7H_7N \rightarrow BC_7H_{13}$ | 1.580 | 327.5 | 270.6 | 6.72 | −164.7 | −156.9 | −102.8 | −101.7 | —[a] |
| $C_7H_{13}N \rightarrow BC_7H_{13}$ [c] | 1.671 | 324.8 | 324.5 | 6.05 | −145.8 | −134.7 | −71.3 | −73.8 | —[a] |
| $C_9H_{15}N \rightarrow BC_7H_{13}$ | 1.678 | 324.3 | 325.6 | 6.10 | −146.6 | −134.5 | −74.0 | −74.5 | —[a] |
| $C_{19}H_{19}N \rightarrow BC_7H_{13}$ [c] | 1.664 | 325.0 | 325.4 | 6.50 | −153.9 | −143.4 | −83.5 | −83.1 | —[a] |
| $H_3N \rightarrow BC_9H_{15}$ | 1.646 | 330.5 | 325.3 | 5.32 | −105.4 | −95.0 | −48.2 | −48.2 | 7.3 |
| $C_4H_7N \rightarrow BC_9H_{15}$ | 1.589 | 329.3 | 259.5 | 6.50 | −149.7 | −141.4 | −91.2 | −88.5 | 11.1 |
| $C_6H_9N \rightarrow BC_9H_{15}$ | 1.644 | 327.6 | 304.1 | 6.30 | −142.1 | −132.6 | −79.5 | −77.2 | 18.8 |
| $C_7H_7N \rightarrow BC_9H_{15}$ | 1.583 | 329.0 | 270.7 | 6.77 | −159.3 | −151.7 | −99.2 | −96.8 | 17.8 |
| $C_7H_{13}N \rightarrow BC_9H_{15}$ [c] | 1.687 | 326.8 | 324.0 | 6.08 | −137.0 | −125.8 | −66.0 | −66.6 | —[a] |
| $C_9H_{15}N \rightarrow BC_9H_{15}$ [d] | 1.698 | 326.4 | 325.2 | 6.11 | −136.7 | −124.8 | −71.3 | −68.6 | 27.1 |
| $C_{19}H_{19}N \rightarrow BC_9H_{15}$ [c] | 1.674 | 327.1 | 325.3 | 6.51 | −148.8 | −138.3 | −81.1 | −78.9 | 56.5 |
| $H_3N \rightarrow BC_{19}H_{19}$ | 1.642 | 321.9 | 324.9 | 5.93 | −115.1 | −102.0 | −54.9 | −54.9 | 6.7 |
| $C_4H_7N \rightarrow BC_{19}H_{19}$ | 1.579 | 320.8 | 259.6 | 7.12 | −165.9 | −155.3 | −103.9 | −100.8 | 13.0 |
| $C_6H_9N \rightarrow BC_{19}H_{19}$ | 1.618 | 319.3 | 304.7 | 6.92 | −164.7 | −153.0 | −97.1 | −95.5 | 31.7 |
| $C_7H_7N \rightarrow BC_{19}H_{19}$ | 1.569 | 320.9 | 271.1 | 7.38 | −178.4 | −168.5 | −116.5 | −112.4 | 31.8 |
| $C_7H_{13}N \rightarrow BC_{19}H_{19}$ [c] | 1.651 | 318.3 | 325.0 | 6.70 | −162.3 | −149.4 | −89.8 | −89.6 | —[a] |
| $C_9H_{15}N \rightarrow BC_{19}H_{19}$ [c] | 1.653 | 318.2 | 326.2 | 6.78 | −166.6 | −153.6 | −97.0 | −94.5 | 49.6 |
| $C_{19}H_{19}N \rightarrow BC_{19}H_{19}$ | 1.635 | 319.7 | 326.5 | 7.30 | −180.8 | −168.1 | −110.5 | −106.6 | 102.5 |

a. No eclipsed transition state: the $C_3$-symmetric $C_7H_{13}N/B$ cages allow no $C_{3v}$ constraint.

b. $C_{19}H_{19}N \rightarrow BC_6H_9$ eclipsed and staggered minima differ by only 0.2 kJ/mol.

c. The frequency calculation ran without symmetry (point group $C_1$); $\Delta G_{298}$ and $\Delta G_{298}$(qRRHO) corrected to σ = 3 (+RT ln 3 = +2.72 kJ/mol).

d. Thermochemistry from the $C_{3v}$ frequency calculation of the basis-set series (Table S3; σ = 3); the $C_1$ 7×7 calculation has a spurious 6.4 $cm^{-1}$ N–B torsion.

**Table S5.** DLPNO-CCSD(T)/def2-TZVP (TightPNO, frozen core) single points at the ωB97X-D/def2-TZVP staggered and eclipsed geometries; $\Delta E^{\ddagger}$(CC) = $E$(eclipsed) − $E$(staggered) of the complex, in kJ/mol. The fragments cancel, so no counterpoise correction enters. The experimental gas-phase barrier of $H_3N{\rightarrow}BH_3$, 8.66 kJ/mol (2.07 kcal/mol),[43] compares with 8.28 kJ/mol at ωB97X-D/def2-QZVP (**Table S3**).

| ***Complex*** | $\Delta E^{\ddagger}$ ***ωB97X-D*** | $\Delta E^{\ddagger}$ ***DLPNO-CCSD(T)*** | ***CC − DFT*** |
| ---: | :---: | :---: | :---: |
| $H_3N{\rightarrow}BH_3$ | 8.7 | 8.4 | −0.3 |
| $C_4H_7N{\rightarrow}BC_4H_7$ | 7.0 | 6.8 | −0.2 |
| $C_6H_9N{\rightarrow}BC_6H_9$ | 14.1 | 14.1 | 0.0 |
| $C_7H_7N{\rightarrow}BC_7H_7$ | 14.2 | 15.5 | +1.4 |
| $C_9H_{15}N{\rightarrow}BC_9H_{15}$ | 27.1 | 27.4 | +0.2 |
| $C_{19}H_{19}N{\rightarrow}BC_{19}H_{19}$ | 102.5 | 105.1 | +2.6 |

**Table S6.** GIAO $^{11}B$ and $^{15}N$ NMR isotropic shieldings σ (ppm) at ωB97X-D/def2-TZVP (ultrafine grid), at each ωB97X-D/def2-TZVP system minimum. Δδ = σ(free fragment) − σ(complex) is the reference-free complexation shift (negative: shielded on complexation). δ = σ(ref) − σ, with $^{11}B$ against $BF_3·OEt_2$ (σ = 103.43) and $^{15}N$ against $CH_3NO_2$ (σ = −146.13), both computed at the same level. Complexes are written donor→acceptor; the $C_6H_9$ fragments are the $C_{3v}$ conformers.

| Complex | $σ(^{11}B)$ | $Δδ(^{11}B)$ | $δ(^{11}B)$ | $σ(^{15}N)$ | $Δδ(^{15}N)$ | $δ(^{15}N)$ |
|---:|:---:|:---:|:---:|:---:|:---:|:---:|
| $H_3N→BH_3$ | 128.86 | −109.9 | −25.4 | 233.73 | 32.9 | −379.9 |
| $C_4H_7N→BH_3$ | 126.44 | −107.5 | −23.0 | 159.41 | −6.6 | −305.5 |
| $C_6H_9N→BH_3$ | 125.62 | −106.6 | −22.2 | 182.95 | 18.4 | −329.1 |
| $C_7H_7N→BH_3$ | 127.11 | −108.1 | −23.7 | 177.77 | 3.1 | −323.9 |
| $C_7H_{13}N→BH_3$ | 118.43 | −99.5 | −15.0 | 213.41 | 21.7 | −359.5 |
| $C_9H_{15}N→BH_3$ | 116.57 | −97.6 | −13.1 | 205.97 | 11.4 | −352.1 |
| $C_{19}H_{19}N→BH_3$ | 114.05 | −95.1 | −10.6 | 125.52 | 40.5 | −271.7 |
| $H_3N→BC_4H_7$ | 126.59 | −35.5 | −23.2 | 215.21 | 51.4 | −361.3 |
| $C_4H_7N→BC_4H_7$ | 125.37 | −34.3 | −21.9 | 162.59 | −9.8 | −308.7 |
| $C_6H_9N→BC_4H_7$ | 124.82 | −33.7 | −21.4 | 177.31 | 24.0 | −323.4 |
| $C_7H_7N→BC_4H_7$ | 125.96 | −34.8 | −22.5 | 180.80 | 0.1 | −326.9 |
| $C_7H_{13}N→BC_4H_7$ | 121.62 | −30.5 | −18.2 | 210.74 | 24.4 | −356.9 |
| $C_9H_{15}N→BC_4H_7$ | 120.89 | −29.8 | −17.5 | 204.68 | 12.7 | −350.8 |
| $C_{19}H_{19}N→BC_4H_7$ | 120.97 | −29.9 | −17.5 | 119.76 | 46.3 | −265.9 |
| $H_3N→BC_6H_9$ | 115.98 | −94.4 | −12.6 | 225.71 | 40.9 | −371.8 |
| $C_4H_7N→BC_6H_9$ | 116.37 | −94.8 | −12.9 | 159.56 | −6.7 | −305.7 |
| $C_6H_9N→BC_6H_9$ | 114.92 | −93.3 | −11.5 | 180.47 | 20.9 | −326.6 |
| $C_7H_7N→BC_6H_9$ | 116.93 | −95.3 | −13.5 | 176.76 | 4.1 | −322.9 |
| $C_7H_{13}N→BC_6H_9$ | 110.79 | −89.2 | −7.4 | 213.56 | 21.6 | −359.7 |
| $C_9H_{15}N→BC_6H_9$ | 109.57 | −88.0 | −6.1 | 206.06 | 11.3 | −352.2 |
| $C_{19}H_{19}N→BC_6H_9$ | 108.72 | −87.1 | −5.3 | 122.92 | 43.1 | −269.1 |
| $H_3N→BC_7H_7$ | 105.00 | −66.4 | −1.6 | 215.33 | 51.3 | −361.5 |
| $C_4H_7N→BC_7H_7$ | 105.16 | −66.6 | −1.7 | 162.43 | −9.6 | −308.6 |
| $C_6H_9N→BC_7H_7$ | 104.61 | −66.0 | −1.2 | 176.58 | 24.8 | −322.7 |
| $C_7H_7N→BC_7H_7$ | 107.08 | −68.5 | −3.7 | 180.00 | 0.9 | −326.1 |
| $C_7H_{13}N→BC_7H_7$ | 101.34 | −62.8 | 2.1 | 209.32 | 25.8 | −355.4 |
| $C_9H_{15}N→BC_7H_7$ | 100.82 | −62.2 | 2.6 | 203.58 | 13.8 | −349.7 |
| $C_{19}H_{19}N→BC_7H_7$ | 102.03 | −63.5 | 1.4 | 117.76 | 48.3 | −263.9 |
| $H_3N→BC_7H_{13}$ | 115.84 | −100.8 | −12.4 | 214.00 | 52.6 | −360.1 |
| $C_4H_7N→BC_7H_{13}$ | 118.31 | −103.3 | −14.9 | 154.24 | −1.4 | −300.4 |
| $C_6H_9N→BC_7H_{13}$ | 115.28 | −100.3 | −11.9 | 176.75 | 24.6 | −322.9 |
| $C_7H_7N→BC_7H_{13}$ | 118.74 | −103.7 | −15.3 | 172.53 | 8.4 | −318.7 |
| $C_7H_{13}N→BC_7H_{13}$ | 110.66 | −95.7 | −7.2 | 212.42 | 22.7 | −358.6 |
| $C_9H_{15}N→BC_7H_{13}$ | 109.83 | −94.8 | −6.4 | 205.59 | 11.8 | −351.7 |
| $C_{19}H_{19}N→BC_7H_{13}$ | 109.21 | −94.2 | −5.8 | 117.99 | 48.1 | −264.1 |
| $H_3N→BC_9H_{15}$ | 116.54 | −94.3 | −13.1 | 211.15 | 55.5 | −357.3 |
| $C_4H_7N→BC_9H_{15}$ | 118.90 | −96.7 | −15.5 | 153.57 | −0.7 | −299.7 |
| $C_6H_9N→BC_9H_{15}$ | 115.69 | −93.4 | −12.3 | 175.43 | 25.9 | −321.6 |
| $C_7H_7N→BC_9H_{15}$ | 119.52 | −97.3 | −16.1 | 172.31 | 8.6 | −318.4 |
| $C_7H_{13}N→BC_9H_{15}$ | 111.49 | −89.2 | −8.1 | 212.65 | 22.5 | −358.8 |
| $C_9H_{15}N→BC_9H_{15}$ | 110.34 | −88.1 | −6.9 | 205.27 | 12.1 | −351.4 |
| $C_{19}H_{19}N→BC_9H_{15}$ | 111.04 | −88.8 | −7.6 | 117.94 | 48.1 | −264.1 |
| $H_3N→BC_{19}H_{19}$ | 91.50 | −95.8 | 11.9 | 215.30 | 51.3 | −361.4 |
| $C_4H_7N→BC_{19}H_{19}$ | 92.30 | −96.6 | 11.1 | 159.06 | −6.2 | −305.2 |
| $C_6H_9N→BC_{19}H_{19}$ | 90.70 | −95.0 | 12.7 | 177.25 | 24.1 | −323.4 |
| $C_7H_7N→BC_{19}H_{19}$ | 92.04 | −96.3 | 11.4 | 177.15 | 3.7 | −323.3 |
| $C_7H_{13}N→BC_{19}H_{19}$ | 86.05 | −90.3 | 17.4 | 211.08 | 24.1 | −357.2 |
| $C_9H_{15}N→BC_{19}H_{19}$ | 85.52 | −89.8 | 17.9 | 204.37 | 13.0 | −350.5 |
| $C_{19}H_{19}N→BC_{19}H_{19}$ | 82.04 | −86.3 | 21.4 | 115.49 | 50.6 | −261.6 |

**Table S7.** GIAO $^{11}B$ and $^{15}N$ shieldings and shifts of other adducts (as generated for **Table S6**).

| Complex | $\sigma(^{11}B)$ | $\Delta\delta(^{11}B)$ | $\delta(^{11}B)$ | $\sigma(^{15}N)$ | $\Delta\delta(^{15}N)$ | $\delta(^{15}N)$ |
| --- | --- | --- | --- | --- | --- | --- |
| $Me_2N(C_9H_{15}) \rightarrow BC_9H_{15}$ | 110.50 | −88.3 | −7.1 | 200.96 | 14.7 | −347.1 |
| $C_5H_5N \rightarrow BC_9H_{15}$ | 111.97 | −89.7 | −8.5 | −39.17 | −53.7 | −107.0 |
| $HCN \rightarrow BF_3$ | 95.90 | −1.6 | 7.5 | −18.04 | −18.7 | −128.1 |
| $H_3N \rightarrow BF_3$ | 105.11 | −10.8 | −1.7 | 218.21 | 48.4 | −364.3 |
| $Me_3N \rightarrow BMe_3$ | 105.49 | −85.1 | −2.1 | 211.03 | 24.4 | −357.2 |
| $C_5H_5N \rightarrow BMe_3$ | 107.56 | −87.2 | −4.1 | −43.16 | −49.7 | −103.0 |
| $C_7H_{13}N \rightarrow BMe_3$ *(quinuclidine)* | 107.92 | −87.6 | −4.5 | 211.83 | 23.3 | −358.0 |

**Table S8.** GIAO $^{11}B$ and $^{15}N$ shieldings of the free fragments (as generated for **Table S6**).

| Fragment | $\sigma(^{11}B)$ | $\delta(^{11}B)$ | $\sigma(^{15}N)$ | $\delta(^{15}N)$ |
| --- | --- | --- | --- | --- |
| $BH_3$ | 18.97 | 84.5 | — | — |
| $BC_4H_7$ | 91.12 | 12.3 | — | — |
| $BC_6H_9$ | 21.58 | 81.8 | — | — |
| $BC_7H_7$ | 38.57 | 64.9 | — | — |
| $BC_7H_{13}$ | 15.00 | 88.4 | — | — |
| $BC_9H_{15}$ | 22.25 | 81.2 | — | — |
| $BC_{19}H_{19}$ | −4.29 | 107.7 | — | — |
| $BF_3$ | 94.27 | 9.2 | — | — |
| $BMe_3$ | 20.35 | 83.1 | — | — |
| $H_3N$ | — | — | 266.60 | −412.7 |
| $C_4H_7N$ | — | — | 152.84 | −299.0 |
| $C_6H_9N$ | — | — | 201.36 | −347.5 |
| $C_7H_7N$ | — | — | 180.89 | −327.0 |
| $C_7H_{13}N$ | — | — | 235.14 | −381.3 |
| $C_9H_{15}N$ | — | — | 217.37 | −363.5 |
| $C_{19}H_{19}N$ | — | — | 166.07 | −312.2 |
| $C_5H_5N$ *(pyridine)* | — | — | −92.88 | −53.2 |
| $HCN$ | — | — | −36.71 | −109.4 |
| $Me_2N(C_9H_{15})$ | — | — | 215.68 | −361.8 |
| $Me_3N$ | — | — | 235.39 | −381.5 |

**Table S9**. NMR level-of-theory check: GIAO isotropic shieldings and complexation shifts for a subset of **Table S6** at ωB97X-D/def2-TZVP, ωB97X-D/pcSseg-2, and HF and MP2/pcSseg-2 (both from the MP2 calculations), all at the ωB97X-D/def2-TZVP geometries.[75] $\Delta\delta = \sigma(\text{free fragment}) - \sigma(\text{complex})$ (ppm); — marks a level at which the complex or a fragment was not computed (MP2 was not run for the larger systems).

| ***Structure*** | ***Nucleus*** | ***ωB97X-D/def2-TZVP*** | ***ωB97X-D/pcSseg-2*** | ***HF/pcSseg-2*** | ***MP2/pcSseg-2*** |
| --- | --- | --- | --- | --- | --- |
| $H_3N{\rightarrow}BH_3$ | $^{11}B$ | 128.9 | 124.7 | 131.5 | 130.5 |
| | $^{15}N$ | 233.7 | 230.6 | 237.9 | 247.4 |
| $H_3N{\rightarrow}BF_3$ | $^{11}B$ | 105.1 | 101.2 | 115.2 | 108.2 |
| | $^{15}N$ | 218.2 | 214.6 | 223.4 | 230.0 |
| $H_3N{\rightarrow}BC_4H_7$ | $^{11}B$ | 126.6 | 123.0 | 131.0 | 128.0 |
| | $^{15}N$ | 215.2 | 211.2 | 220.2 | 225.0 |
| $H_3N{\rightarrow}BC_9H_{15}$ | $^{11}B$ | 116.5 | 112.5 | — | — |
| | $^{15}N$ | 211.1 | 207.1 | — | — |
| $Me_3N{\rightarrow}BMe_3$ | $^{11}B$ | 105.5 | 100.9 | — | — |
| | $^{15}N$ | 211.0 | 208.6 | — | — |
| $C_5H_5N{\rightarrow}BMe_3$ | $^{11}B$ | 107.6 | 103.0 | — | — |
| | $^{15}N$ | −43.2 | −52.6 | — | — |
| $HCN{\rightarrow}BF_3$ | $^{11}B$ | 95.9 | 91.5 | 105.5 | 99.2 |
| | $^{15}N$ | −18.0 | −27.5 | −24.3 | 18.0 |
| $BC_9H_{15}$ | $^{11}B$ | 22.2 | 14.9 | — | — |
| $BC_4H_7$ | $^{11}B$ | 91.1 | 86.0 | 95.9 | 97.6 |
| $BF_3$ | $^{11}B$ | 94.3 | 89.9 | 104.1 | 97.9 |
| $BH_3$ | $^{11}B$ | 19.0 | 10.4 | 31.6 | 22.7 |
| $BMe_3$ | $^{11}B$ | 20.3 | 12.4 | 30.8 | 20.2 |
| $HCN$ | $^{15}N$ | −36.7 | −45.6 | −44.6 | 5.4 |
| $H_3N$ | $^{15}N$ | 266.6 | 262.5 | 263.0 | 277.6 |
| $Me_3N$ | $^{15}N$ | 235.4 | 232.8 | — | — |
| $C_5H_5N$ | $^{15}N$ | −92.9 | −104.2 | −103.3 | −60.9 |

**Table S10.** Binding energies in solution (SMD[117]) at the ωB97X-D/def2-TZVP level, in kJ/mol. Complexes and both free fragments were each computed with SMD in toluene and in acetonitrile as single points at their gas-phase minima (for five of the $C_7H_{13}N$ complexes, at the re-optimized minima). $D_e$ = $E$(complex) − $E$(borane) − $E$(amine), with all three energies in the same phase; the SMD energies include the solvation free energy, so $D_e$ in solution is the gas-phase electronic binding energy plus the change in solvation free energy on binding, without thermal corrections or geometry relaxation in solvent. $\Delta G_{solv}$(complex) = $E_{SMD}$ − $E_{gas}$ of the complex at fixed geometry. The gas-phase $D_e$ column reproduces the $\Delta E$ of **Table S4** to 0.1 kJ/mol for all 49 pairs.

| Complex | $D_e$ gas | $D_e$ toluene | $D_e$ acetonitrile | $\Delta G_{solv}$(complex) toluene | $\Delta G_{solv}$(complex) acetonitrile |
|---|---|---|---|---|---|
| $H_3N \rightarrow BH_3$ | −135.8 | −159.5 | −178.2 | −27.6 | −60.1 |
| $C_4H_7N \rightarrow BH_3$ | −176.3 | −194.5 | −205.4 | −36.8 | −58.2 |
| $C_6H_9N \rightarrow BH_3$ | −175.5 | −190.6 | −201.7 | −40.2 | −58.6 |
| $C_7H_7N \rightarrow BH_3$ | −185.5 | −201.1 | −211.2 | −45.4 | −62.1 |
| $C_7H_{13}N \rightarrow BH_3$ | −177.2 | −191.4 | −204.1 | −36.1 | −53.0 |
| $C_9H_{15}N \rightarrow BH_3$ | −180.6 | −194.6 | −207.0 | −38.7 | −54.9 |
| $C_{19}H_{19}N \rightarrow BH_3$ | −175.3 | −188.0 | −201.0 | −52.6 | −65.4 |
| $H_3N \rightarrow BC_4H_7$ | −107.5 | −128.1 | −140.8 | −34.4 | −60.9 |
| $C_4H_7N \rightarrow BC_4H_7$ | −151.1 | −165.8 | −170.6 | −43.2 | −58.5 |
| $C_6H_9N \rightarrow BC_4H_7$ | −154.8 | −166.1 | −170.6 | −46.3 | −58.1 |
| $C_7H_7N \rightarrow BC_4H_7$ | −161.8 | −173.7 | −177.6 | −51.6 | −62.1 |
| $C_7H_{13}N \rightarrow BC_4H_7$ | −159.9 | −169.4 | −175.3 | −41.3 | −51.3 |
| $C_9H_{15}N \rightarrow BC_4H_7$ | −163.8 | −173.0 | −178.3 | −43.8 | −52.9 |
| $C_{19}H_{19}N \rightarrow BC_4H_7$ | −164.3 | −171.5 | −177.7 | −56.9 | −63.0 |
| $H_3N \rightarrow BC_6H_9$ | −154.9 | −174.9 | −188.5 | −42.2 | −66.8 |
| $C_4H_7N \rightarrow BC_6H_9$ | −201.5 | −214.3 | −219.7 | −49.7 | −62.8 |
| $C_6H_9N \rightarrow BC_6H_9$ | −200.7 | −209.0 | −215.0 | −51.6 | −62.1 |
| $C_7H_7N \rightarrow BC_6H_9$ | −212.3 | −221.3 | −226.1 | −57.2 | −65.8 |
| $C_7H_{13}N \rightarrow BC_6H_9$ | −200.9 | −208.4 | −216.1 | −47.7 | −56.7 |
| $C_9H_{15}N \rightarrow BC_6H_9$ | −203.1 | −209.9 | −217.2 | −49.8 | −58.0 |
| $C_{19}H_{19}N \rightarrow BC_6H_9$ | −208.0 | −213.1 | −221.1 | −63.3 | −68.4 |
| $H_3N \rightarrow BC_7H_7$ | −120.0 | −140.9 | −154.7 | −47.1 | −72.0 |
| $C_4H_7N \rightarrow BC_7H_7$ | −167.6 | −181.3 | −186.4 | −54.6 | −67.4 |
| $C_6H_9N \rightarrow BC_7H_7$ | −170.0 | −179.6 | −184.8 | −56.9 | −66.6 |
| $C_7H_7N \rightarrow BC_7H_7$ | −179.6 | −190.2 | −194.4 | −62.8 | −70.8 |
| $C_7H_{13}N \rightarrow BC_7H_7$ | −175.6 | −183.3 | −189.9 | −51.9 | −59.8 |
| $C_9H_{15}N \rightarrow BC_7H_7$ | −179.8 | −187.2 | −193.3 | −54.4 | −61.5 |
| $C_{19}H_{19}N \rightarrow BC_7H_7$ | −183.5 | −190.1 | −197.5 | −68.8 | −73.2 |
| $H_3N \rightarrow BC_7H_{13}$ | −111.3 | −126.2 | −134.6 | −36.0 | −53.7 |
| $C_4H_7N \rightarrow BC_7H_{13}$ | −155.5 | −163.2 | −164.9 | −43.5 | −51.2 |
| $C_6H_9N \rightarrow BC_7H_{13}$ | −149.7 | −153.5 | −156.1 | −46.1 | −51.5 |
| $C_7H_7N \rightarrow BC_7H_{13}$ | −164.7 | −168.7 | −170.4 | −51.0 | −54.9 |
| $C_7H_{13}N \rightarrow BC_7H_{13}$ | −145.8 | −148.8 | −153.0 | −42.1 | −46.1 |
| $C_9H_{15}N \rightarrow BC_7H_{13}$ | −146.6 | −149.4 | −153.1 | −44.7 | −47.8 |
| $C_{19}H_{19}N \rightarrow BC_7H_{13}$ | −153.9 | −154.6 | −159.6 | −57.8 | −58.2 |
| $H_3N \rightarrow BC_9H_{15}$ | −105.4 | −119.5 | −127.0 | −38.1 | −54.4 |
| $C_4H_7N \rightarrow BC_9H_{15}$ | −149.7 | −156.3 | −157.3 | −45.4 | −51.7 |
| $C_6H_9N \rightarrow BC_9H_{15}$ | −142.1 | −144.9 | −146.8 | −48.0 | −52.1 |
| $C_7H_7N \rightarrow BC_9H_{15}$ | −159.3 | −162.2 | −163.3 | −52.9 | −55.4 |
| $C_7H_{13}N \rightarrow BC_9H_{15}$ | −137.0 | −139.3 | −142.8 | −44.4 | −46.9 |
| $C_9H_{15}N \rightarrow BC_9H_{15}$ | −136.7 | −138.7 | −141.8 | −46.7 | −48.6 |
| $C_{19}H_{19}N \rightarrow BC_9H_{15}$ | −148.8 | −148.5 | −152.9 | −59.7 | −58.9 |
| $H_3N \rightarrow BC_{19}H_{19}$ | −115.1 | −128.6 | −135.8 | −54.9 | −69.3 |
| $C_4H_7N \rightarrow BC_{19}H_{19}$ | −165.9 | −170.8 | −170.8 | −61.0 | −64.8 |
| $C_6H_9N \rightarrow BC_{19}H_{19}$ | −164.7 | −165.5 | −166.7 | −63.4 | −65.2 |
| $C_7H_7N \rightarrow BC_{19}H_{19}$ | −178.4 | −179.6 | −179.4 | −68.6 | −68.3 |
| $C_7H_{13}N \rightarrow BC_{19}H_{19}$ | −162.3 | −162.2 | −165.1 | −59.4 | −59.8 |
| $C_9H_{15}N \rightarrow BC_{19}H_{19}$ | −166.6 | −166.2 | −168.8 | −61.8 | −61.5 |
| $C_{19}H_{19}N \rightarrow BC_{19}H_{19}$ | −180.8 | −177.0 | −180.9 | −73.7 | −70.8 |

**Table S11.** Basis-set convergence of the NBO descriptors (raw data for **Figure 3**). ωB97X-D with the def2 series at staggered minimum for each basis set. WBI is the Wiberg bond index of N→B; $q_{CT}$ is the N→B charge transfer (positive; see Methods); *q*(B) and *q*(N) the NPA charges in the complex; %N and %s(B) the nitrogen share and the boron s character of the BD(N–B) NBO; BD occ. its occupancy; $E^{(2)}(σ)$ the sum of the second-order interaction energies of all donor NBOs with σ*(N–B), as printed by NBO 3.1 (threshold 2.1 kJ/mol per interaction). *d*(N→B) is in **Table S3**. SVP/SV(P), TZV/TZVP/TZVPP and QZVP are the [3s2p], [5s3p] and [7s4p] divisions highlighted in **Figure 3**.

| Complex | Basis | WBI | $q_{CT}$ (e) | q(B) (e) | q(N) (e) | %N | %s(B) | BD occ. (e) | $E^{(2)}(σ)$ (kJ/mol) |
|---|---|---|---|---|---|---|---|---|---|
| $H_3N→BH_3$ | SVP | 0.5997 | 0.3353 | −0.1120 | −0.9124 | 82.29 | 15.94 | 1.9912 | 16.5 |
| | SV(P) | 0.5962 | 0.3324 | −0.0960 | −0.8842 | 82.45 | 15.79 | 1.9920 | 16.2 |
| | TZV | 0.6635 | 0.3940 | −0.2439 | −0.8300 | 79.74 | 17.57 | 1.9926 | 29.7 |
| | TZVP | 0.6656 | 0.3904 | −0.2238 | −0.8146 | 79.76 | 17.43 | 1.9931 | 25.4 |
| | TZVPP | 0.6668 | 0.3914 | −0.2284 | −0.8129 | 79.70 | 17.46 | 1.9928 | 25.2 |
| | QZVP | 0.6479 | 0.3797 | −0.1996 | −0.8466 | 80.37 | 17.16 | 1.9916 | 28.5 |
| $C_4H_7N→BC_4H_7$ | SVP | 0.5329 | 0.3183 | 0.6405 | −0.5253 | 82.81 | 17.91 | 1.9816 | 531.0 |
| | SV(P) | 0.5343 | 0.3192 | 0.6330 | −0.5275 | 82.78 | 18.01 | 1.9817 | 527.4 |
| | TZV | 0.6607 | 0.3818 | 0.3341 | −0.2765 | 78.10 | 20.80 | 1.9911 | 407.9 |
| | TZVP | 0.6472 | 0.3829 | 0.3285 | −0.2788 | 78.27 | 19.85 | 1.9893 | 436.7 |
| | TZVPP | 0.6473 | 0.3830 | 0.3287 | −0.2778 | 78.27 | 19.84 | 1.9892 | 436.8 |
| | QZVP | 0.5942 | 0.3547 | 0.4383 | −0.4189 | 80.34 | 19.22 | 1.9829 | 434.1 |
| $C_6H_9N→BC_6H_9$ | SVP | 0.4931 | 0.3079 | 0.7715 | −0.5754 | 84.43 | 19.15 | 1.9566 | 346.9 |
| | SV(P) | 0.4937 | 0.3084 | 0.7632 | −0.5774 | 84.42 | 19.17 | 1.9565 | 346.2 |
| | TZV | 0.6224 | 0.3789 | 0.4542 | −0.3197 | 79.85 | 21.55 | 1.9721 | 188.3 |
| | TZVP | 0.6242 | 0.3838 | 0.4296 | −0.3191 | 79.76 | 21.40 | 1.9705 | 187.9 |
| | TZVPP | 0.6243 | 0.3835 | 0.4299 | −0.3180 | 79.76 | 21.39 | 1.9704 | 187.9 |
| | QZVP | 0.5684 | 0.3483 | 0.5655 | −0.4552 | 81.85 | 20.83 | 1.9624 | 250.7 |
| $C_7H_7N→BC_7H_7$ | SVP | 0.5541 | 0.3071 | 0.6971 | −0.5786 | 82.76 | 20.85 | 1.9761 | 348.7 |
| | SV(P) | 0.5548 | 0.3073 | 0.6936 | −0.5795 | 82.75 | 20.89 | 1.9761 | 348.0 |
| | TZV | 0.6814 | 0.3636 | 0.4281 | −0.3164 | 78.35 | 23.30 | 1.9881 | 221.4 |
| | TZVP | 0.6750 | 0.3671 | 0.4176 | −0.3137 | 78.35 | 22.91 | 1.9863 | 230.1 |
| | TZVPP | 0.6749 | 0.3670 | 0.4179 | −0.3134 | 78.36 | 22.90 | 1.9863 | 230.5 |
| | QZVP | 0.6164 | 0.3415 | 0.5589 | −0.4548 | 80.42 | 22.29 | 1.9774 | 243.4 |
| $C_7H_{13}N→BC_7H_{13}$ | SVP | 0.4471 | 0.2862 | 0.8726 | −0.5752 | 85.74 | 17.42 | 1.9435 | 300.0 |
| | SV(P) | 0.4468 | 0.2865 | 0.8651 | −0.5764 | 85.75 | 17.37 | 1.9434 | 299.1 |
| | TZV | 0.5460 | 0.3437 | 0.6361 | −0.3583 | 82.19 | 19.53 | 1.9543 | 184.9 |
| | TZVP | 0.5502 | 0.3492 | 0.6101 | −0.3602 | 82.08 | 19.58 | 1.9520 | 184.2 |
| | TZVPP | 0.5499 | 0.3480 | 0.6112 | −0.3594 | 82.07 | 19.57 | 1.9521 | 183.9 |
| | QZVP | 0.5086 | 0.3216 | 0.7185 | −0.4757 | 83.68 | 19.27 | 1.9455 | 248.9 |
| $C_9H_{15}N→BC_9H_{15}$ | SVP | 0.4439 | 0.2836 | 0.8879 | −0.5714 | 85.85 | 16.85 | 1.9436 | 272.0 |
| | SV(P) | 0.4436 | 0.2840 | 0.8792 | −0.5720 | 85.87 | 16.81 | 1.9435 | 270.3 |
| | TZV | 0.5237 | 0.3254 | 0.7034 | −0.3726 | 82.95 | 19.30 | 1.9519 | 204.0 |
| | TZVP | 0.5271 | 0.3288 | 0.6845 | −0.3754 | 82.88 | 19.36 | 1.9495 | 204.6 |
| | TZVPP | 0.5267 | 0.3282 | 0.6859 | −0.3750 | 82.87 | 19.35 | 1.9495 | 203.5 |
| | QZVP | 0.4985 | 0.3137 | 0.7571 | −0.4862 | 84.06 | 18.93 | 1.9450 | 244.6 |
| $C_{19}H_{19}N→BC_{19}H_{19}$ | SVP | 0.4478 | 0.2925 | 0.9395 | −0.6008 | 85.98 | 18.43 | 1.9417 | 271.8 |
| | SV(P) | 0.4478 | 0.2924 | 0.9362 | −0.6012 | 85.99 | 18.40 | 1.9415 | 271.9 |
| | TZV | 0.5146 | 0.3234 | 0.8352 | −0.4099 | 83.59 | 21.09 | 1.9492 | 224.4 |
| | TZVP | 0.5168 | 0.3284 | 0.8229 | −0.4139 | 83.56 | 21.24 | 1.9474 | 224.0 |
| | TZVPP | 0.5172 | 0.3282 | 0.8232 | −0.4130 | 83.55 | 21.26 | 1.9474 | 223.6 |
| | QZVP | 0.4946 | 0.3189 | 0.8681 | −0.5067 | 84.47 | 20.72 | 1.9402 | 240.2 |

**Table S12.** Basis-set convergence of the N–B stretching mode (raw data for **Figure 4**). ωB97X-D harmonic frequencies at the staggered minimum for each basis set. The N→B share of normal mode k is $c_k = (u \cdot Q_k)^2$, with u the normalized mass-weighted N–B stretch vector and $Q_k$ the mass-weighted normal mode; the shares sum to 1 over all modes. $PR = 1/\Sigma c_k^2$ is the *participation ratio*, the effective number of modes the N–B stretch is spread over. ν and $c_k$ are for the mode followed across the series: the mode with the largest share at the reference basis (QZVP) matched at every other basis to the closest in frequency among three largest-share modes of that basis. Where the followed mode is not the largest-share mode of that basis (open markers in **Figure 4**), the largest-share mode is given in the last column.

| *Complex* | *Basis* | *ν(N–B mode) ($cm^{-1}$)* | $c_k$ | *PR* | *top-share mode, if different ($cm^{-1}$, $c_k$)* |
| --- | --- | --- | --- | --- | --- |
| $H_3N→BH_3$ | SVP | 679 | 0.854 | 1.35 | |
| | SV(P) | 668 | 0.855 | 1.35 | |
| | TZV | 685 | 0.888 | 1.26 | |
| | TZVP | 669 | 0.866 | 1.32 | |
| | TZVPP | 671 | 0.865 | 1.32 | |
| | QZVP | 672 | 0.864 | 1.33 | |
| $C_4H_7N→BC_4H_7$ | SVP | 1270 | 0.422 | 4.09 | |
| | SV(P) | 1272 | 0.431 | 3.99 | |
| | TZV | 1291 | 0.501 | 3.25 | |
| | TZVP | 1259 | 0.471 | 3.59 | |
| | TZVPP | 1259 | 0.472 | 3.58 | |
| | QZVP | 1260 | 0.466 | 3.62 | |
| $C_6H_9N→BC_6H_9$ | SVP | 1113 | 0.462 | 3.88 | |
| | SV(P) | 1114 | 0.447 | 4.05 | |
| | TZV | 1118 | 0.412 | 4.28 | |
| | TZVP | 1112 | 0.283 | 5.72 | |
| | TZVPP | 1112 | 0.289 | 5.67 | |
| | QZVP | 1112 | 0.281 | 5.74 | |
| $C_7H_7N→BC_7H_7$ | SVP | 1202 | 0.443 | 3.87 | |
| | SV(P) | 1205 | 0.449 | 3.84 | |
| | TZV | 1211 | 0.385 | 3.74 | |
| | TZVP | 1196 | 0.447 | 3.98 | |
| | TZVPP | 1196 | 0.448 | 3.98 | |
| | QZVP | 1195 | 0.450 | 3.98 | |
| $C_7H_{13}N→BC_7H_{13}$ | SVP | 1047 | 0.214 | 7.80 | |
| | SV(P) | 1049 | 0.150 | 9.26 | 852 (0.182) |
| | TZV | 1052 | 0.203 | 5.77 | 845 (0.324) |
| | TZVP | 1048 | 0.213 | 7.25 | 846 (0.213) |
| | TZVPP | 1048 | 0.212 | 7.25 | 846 (0.216) |
| | QZVP | 1048 | 0.213 | 7.27 | |
| $C_9H_{15}N→BC_9H_{15}$ | SVP | 749 | 0.349 | 5.62 | |
| | SV(P) | 747 | 0.376 | 5.21 | |
| | TZV | 748 | 0.194 | 7.14 | 824 (0.211) |
| | TZVP | 747 | 0.339 | 5.71 | |
| | TZVPP | 747 | 0.341 | 5.69 | |
| | QZVP | 746 | 0.339 | 5.71 | |
| $C_{19}H_{19}N→BC_{19}H_{19}$ | SVP | 924 | 0.469 | 4.13 | |
| | SV(P) | 926 | 0.471 | 4.11 | |
| | TZV | 928 | 0.457 | 4.27 | |
| | TZVP | 920 | 0.470 | 4.14 | |
| | TZVPP | 920 | 0.470 | 4.15 | |
| | QZVP[a] | — | — | — | |

a. QZVP normal mode analyses of the dodecahedrane cage pair are computationally demanding despite the $C_{3v}$ symmetry of its conformation and not reported as part of this study. TZVPP results are used as the reference in assessments.

**Table S13**. Basis-set test of the half-counterpoise choice. DLPNO-CCSD(T) interaction energies (kJ/mol) with the def2-TZVP and def2-QZVP basis sets at the ωB97X-D/def2-TZVP geometries: without counterpoise correction, with the full correction (CP), and with half of it (½-CP). The last column is the ½-CP value at def2-QZVP minus that at def2-TZVP.

| ***Complex*** | ***TZVP uncorrected*** | ***TZVP CP*** | ***TZVP ½-CP*** | ***QZVP uncorrected*** | ***QZVP CP*** | ***QZVP ½-CP*** | ***½-CP change*** |
| --- | --- | --- | --- | --- | --- | --- | --- |
| $H_3N \rightarrow BH_3$ | −193.0 | −180.0 | −186.5 | −189.5 | −186.6 | −188.0 | −1.5 |
| $H_3N \rightarrow BC_4H_7$ | −149.8 | −132.2 | −141.0 | −143.3 | −138.8 | −141.1 | −0.1 |
| $H_3N \rightarrow BC_6H_9$ | −208.4 | −190.1 | −199.2 | −201.1 | −196.6 | −198.8 | +0.4 |
| $H_3N \rightarrow BC_7H_7$ | −150.7 | −132.6 | −141.7 | −144.2 | −139.7 | −142.0 | −0.3 |
| $H_3N \rightarrow BC_7H_{13}$ | −170.0 | −151.8 | −160.9 | −163.5 | −158.9 | −161.2 | −0.3 |
| $H_3N \rightarrow BC_9H_{15}$ | −163.0 | −144.8 | −153.9 | −156.3 | −151.7 | −154.0 | −0.1 |
| $C_4H_7N \rightarrow BC_4H_7$ | −201.4 | −183.8 | −192.6 | −198.2 | −192.1 | −195.2 | −2.6 |
| $C_6H_9N \rightarrow BC_6H_9$ | −264.1 | −243.2 | −253.6 | −259.6 | −252.8 | −256.2 | −2.5 |
| $C_7H_7N \rightarrow BC_7H_7$ | −215.4 | −197.0 | −206.2 | −212.3 | −206.0 | −209.1 | −2.9 |
| $C_9H_{15}N \rightarrow BC_9H_{15}$[a] | −215.7 | −193.8 | −204.7 | −211.3 | −204.6 | −208.0 | −3.2 |

a. The def2-QZVP energy of the complex was computed with S_CUT = $10^{-6}$ instead of the default $10^{-8}$, to remove a linear dependence in the pair domains.

**Table S14**. $D_e$ of all 49 pairs with three density functionals and DLPNO-CCSD(T) in kJ/mol with the def2-TZVP basis set, all at the ωB97X-D/def2-TZVP geometries. DLPNO-CCSD(T) is half-counterpoise corrected; the DFT values are uncorrected. The first six rows are averages over the six cage amines.

| ***Pair*** | ***DLPNO-CCSD(T)*** | ***ωB97X-D*** | ***ωB97M-V*** | ***M06-2X*** |
| --- | --- | --- | --- | --- |
| $C_6H_9B$ *(Amine Avgs.)* | −205.6 | −204.4 | −207.2 | −202.8 |
| $C_7H_7B$ *(Amine Avgs.)* | −171.8 | −176.0 | −176.4 | −169.8 |
| $C_{19}H_{19}B$ *(Amine Avgs.)* | −168.1 | −169.8 | −170.8 | −162.8 |
| $C_7H_{13}B$ *(Amine Avgs.)* | −151.6 | −152.7 | −155.6 | −153.8 |
| $C_4H_7B$ *(Amine Avgs.)* | −150.8 | −159.3 | −155.2 | −147.4 |
| $C_9H_{15}B$ *(Amine Avgs.)* | −142.3 | −145.6 | −146.7 | −142.5 |
| $H_3N→BH_3$ | −129.4 | −135.8 | −139.4 | −136.8 |
| $C_4H_7N→BH_3$ | −167.6 | −176.3 | −178.4 | −175.4 |
| $C_6H_9N→BH_3$ | −168.4 | −175.5 | −178.1 | −176.1 |
| $C_7H_7N→BH_3$ | −178.1 | −185.5 | −188.3 | −183.8 |
| $C_7H_{13}N→BH_3$ | −175.3 | −177.2 | −182.6 | −181.8 |
| $C_9H_{15}N→BH_3$ | −177.3 | −180.6 | −185.0 | −183.1 |
| $C_{19}H_{19}N→BH_3$ | −173.0 | −175.3 | −179.8 | −174.7 |
| $H_3N→BC_4H_7$ | −98.8 | −107.5 | −105.1 | −100.1 |
| $C_4H_7N→BC_4H_7$ | −140.9 | −151.1 | −146.1 | −139.2 |
| $C_6H_9N→BC_4H_7$ | −144.5 | −154.8 | −149.7 | −143.3 |
| $C_7H_7N→BC_4H_7$ | −152.3 | −161.8 | −157.0 | −148.3 |
| $C_7H_{13}N→BC_4H_7$ | −153.9 | −159.9 | −157.5 | −151.9 |
| $C_9H_{15}N→BC_4H_7$ | −156.4 | −163.8 | −160.5 | −153.4 |
| $C_{19}H_{19}N→BC_4H_7$ | −156.5 | −164.3 | −160.7 | −148.2 |
| $H_3N→BC_6H_9$ | −156.4 | −154.9 | −158.8 | −158.3 |
| $C_4H_7N→BC_6H_9$ | −200.9 | −201.5 | −202.7 | −200.1 |
| $C_6H_9N→BC_6H_9$ | −200.1 | −200.7 | −202.2 | −199.4 |
| $C_7H_7N→BC_6H_9$ | −212.3 | −212.3 | −213.6 | −208.9 |
| $C_7H_{13}N→BC_6H_9$ | −205.4 | −200.9 | −206.2 | −204.3 |
| $C_9H_{15}N→BC_6H_9$ | −205.2 | −203.1 | −206.9 | −202.5 |
| $C_{19}H_{19}N→BC_6H_9$ | −209.8 | −208.0 | −211.5 | −201.6 |
| $H_3N→BC_7H_7$ | −115.6 | −120.0 | −122.0 | −119.2 |
| $C_4H_7N→BC_7H_7$ | −161.3 | −167.6 | −166.8 | −161.9 |
| $C_6H_9N→BC_7H_7$ | −163.8 | −170.0 | −169.2 | −164.0 |
| $C_7H_7N→BC_7H_7$ | −174.2 | −179.6 | −178.8 | −172.2 |
| $C_7H_{13}N→BC_7H_7$ | −174.0 | −175.6 | −177.7 | −172.7 |
| $C_9H_{15}N→BC_7H_7$ | −176.6 | −179.8 | −181.0 | −174.4 |
| $C_{19}H_{19}N→BC_7H_7$ | −181.0 | −183.5 | −184.5 | −173.5 |
| $H_3N→BC_7H_{13}$ | −110.7 | −111.3 | −114.9 | −116.9 |
| $C_4H_7N→BC_7H_{13}$ | −151.9 | −155.5 | −155.8 | −156.0 |
| $C_6H_9N→BC_7H_{13}$ | −146.8 | −149.7 | −151.3 | −151.4 |
| $C_7H_7N→BC_7H_{13}$ | −162.1 | −164.7 | −165.5 | −162.8 |
| $C_7H_{13}N→BC_7H_{13}$ | −148.5 | −145.8 | −151.6 | −152.5 |
| $C_9H_{15}N→BC_7H_{13}$ | −146.8 | −146.6 | −151.1 | −149.4 |
| $C_{19}H_{19}N→BC_7H_{13}$ | −153.8 | −153.9 | −158.1 | −150.5 |
| $H_3N→BC_9H_{15}$ | −103.5 | −105.4 | −108.0 | −109.1 |
| $C_4H_7N→BC_9H_{15}$ | −144.5 | −149.7 | −148.8 | −147.3 |
| $C_6H_9N→BC_9H_{15}$ | −136.7 | −142.1 | −141.8 | −139.1 |
| $C_7H_7N→BC_9H_{15}$ | −155.1 | −159.3 | −158.8 | −154.5 |
| $C_7H_{13}N→BC_9H_{15}$ | −137.7 | −137.0 | −141.2 | −139.5 |
| $C_9H_{15}N→BC_9H_{15}$ | −134.1 | −136.7 | −138.8 | −133.6 |
| $C_{19}H_{19}N→BC_9H_{15}$ | −145.9 | −148.8 | −151.0 | −140.7 |
| $H_3N→BC_{19}H_{19}$ | −115.9 | −115.1 | −118.3 | −117.2 |
| $C_4H_7N→BC_{19}H_{19}$ | −162.5 | −165.9 | −165.1 | −159.9 |
| $C_6H_9N→BC_{19}H_{19}$ | −161.0 | −164.7 | −164.4 | −157.8 |
| $C_7H_7N→BC_{19}H_{19}$ | −176.6 | −178.4 | −177.9 | −170.8 |
| $C_7H_{13}N→BC_{19}H_{19}$ | −164.2 | −162.3 | −165.9 | −159.1 |
| $C_9H_{15}N→BC_{19}H_{19}$ | −165.9 | −166.6 | −168.9 | −159.5 |
| $C_{19}H_{19}N→BC_{19}H_{19}$ | −178.5 | −180.8 | −182.5 | −169.4 |

**Table S15.** Isodesmic boron and nitrogen site strain of the free cages. From the isodesmic reaction X(cage) + $HC(CH_3)_3$ → HC(cage) + $X(CH_3)_3$ (X = B or N; HC(cage) = the parent hydrocarbon), $S_X = -\Delta E$ (kJ/mol; positive = the cage destabilizes X more than it destabilizes C–H, relative to the unstrained $XMe_3/HCMe_3$ pair). Every species is at its own minimum, with only electronic energies reported. “TZVP” and “QZVP”: ωB97X-D/def2-TZVP and /def2-QZVP (each at its own minimum); “DLPNO”: DLPNO-CCSD(T)/def2-TZVP at the TZVP geometries. The hydrocarbon cage strain cancels. $BH_3/NH_3$ use $CH_4$ and are a different reaction (X–H vs. X–C bonds), listed for reference only. Σ(B) free and $\Delta E_{prep}(B)$ (DLPNO, mean over the six cage amines). See **Table S22** and **Figure 8**.

| Borane | Amine | Hydrocarbon | $S_B$ TZVP | $S_B$ QZVP | $S_B$ DLPNO | $S_N$ TZVP | $S_N$ QZVP | $S_N$ DLPNO | Σ(B) free (°) | $\Delta E_{prep}(B)$ (DLPNO) |
|---|---|---|---|---|---|---|---|---|---|---|
| $BH_3$ | $NH_3$ | $CH_4$ | 159.9 | 161.5 | 149.1 | −75.0 | −80.1 | −72.7 | — | — |
| $BC_4H_7$ | $C_4H_7N$ | $C_5H_8$ | 21.2 | 21.0 | 12.4 | 11.9 | 12.0 | 3.5 | 290.4 | 47.1 |
| $BC_6H_9$ | $C_6H_9N$ | $C_7H_{10}$ | 118.4 | 118.1 | 120.9 | −9.5 | −9.1 | −14.8 | 331.4 | 50.0 |
| $BC_7H_7$ | $C_7H_7N$ | $C_8H_8$ | 72.0 | 71.8 | 63.2 | −35.8 | −35.4 | −41.3 | 291.9 | 28.6 |
| $BC_7H_{13}$ | $C_7H_{13}N$ | $C_8H_{14}$ | 69.1 | 68.5 | 65.2 | −11.5 | −11.1 | −13.7 | 349.8 | 61.0 |
| $BC_9H_{15}$ | $C_9H_{15}N$ | $C_{10}H_{16}$ | 58.2 | 57.9 | 53.8 | −8.2 | −7.8 | −10.7 | 349.7 | 62.0 |
| $BC_{19}H_{19}$ | $C_{19}H_{19}N$ | $C_{20}H_{20}$ | 97.2 | 96.9 | 94.4 | −41.8 | −41.0 | −41.7 | 343.6 | 49.3 |

**Table S16**. Dissociation of all 49 complexes to their neutral molecules vs. to their radical ions, (ωB97X-D, in kJ/mol). Neutral: $D_e$ against the relaxed closed-shell fragments (TZVPD columns are counterpoise-corrected). Ions: neutral + IE(amine) − EA(borane), adiabatic (each ion relaxed). def2-TZVPD: single points at the def2-TZVP geometries. Gap: IE − EA at def2-TZVPD (fragments only, so the gap calculations are complete for all 49).

| ***Complex*** | ***Neutral TZVP*** | ***Ions TZVP*** | ***Neutral TZVPD*** | ***Ions TZVPD*** | ***Gap TZVPD*** |
|---|---|---|---|---|---|
| $H_3N→BH_3$ | 135.8 | 1134.6 | 131.6 | 1133.9 | 1002.3 |
| $C_4H_7N→BH_3$ | 176.3 | 1000.8 | 174.4 | 999.7 | 825.3 |
| $C_6H_9N→BH_3$ | 175.5 | 1020.3 | 174.2 | 1019.3 | 845.1 |
| $C_7H_7N→BH_3$ | 185.5 | 968.3 | 183.5 | 967.0 | 783.5 |
| $C_7H_{13}N→BH_3$ | 177.2 | 922.3 | 175.7 | 921.2 | 745.5 |
| $C_9H_{15}N→BH_3$ | 180.6 | 899.8 | 179.2 | 898.9 | 719.7 |
| $C_{19}H_{19}N→BH_3$ | 175.3 | 868.7 | 173.7 | 867.3 | 693.6 |
| $H_3N→BC_4H_7$ | 107.5 | 1134.1 | 102.4 | 1126.0 | 1023.6 |
| $C_4H_7N→BC_4H_7$ | 151.1 | 1003.3 | 148.0 | 994.6 | 846.6 |
| $C_6H_9N→BC_4H_7$ | 154.8 | 1027.4 | 152.3 | 1018.7 | 866.4 |
| $C_7H_7N→BC_4H_7$ | 161.8 | 972.4 | 158.7 | 963.6 | 804.9 |
| $C_7H_{13}N→BC_4H_7$ | 159.9 | 932.8 | 157.3 | 924.1 | 766.8 |
| $C_9H_{15}N→BC_4H_7$ | 163.8 | 910.9 | 161.1 | 902.2 | 741.1 |
| $C_{19}H_{19}N→BC_4H_7$ | 164.3 | 885.5 | 161.8[a] | 876.8 | 715.0 |
| $H_3N→BC_6H_9$ | 154.9 | 1145.0 | 149.9 | 1137.8 | 987.9 |
| $C_4H_7N→BC_6H_9$ | 201.5 | 1017.3 | 198.6 | 1009.5 | 810.9 |
| $C_6H_9N→BC_6H_9$ | 200.7 | 1036.8 | 198.3 | 1029.1 | 830.8 |
| $C_7H_7N→BC_6H_9$ | 212.3 | 986.4 | 209.2 | 978.4 | 769.2 |
| $C_7H_{13}N→BC_6H_9$ | 200.9 | 937.3 | 198.3 | 929.5 | 731.2 |
| $C_9H_{15}N→BC_6H_9$ | 203.1 | 913.7 | 200.4 | 905.8 | 705.4 |
| $C_{19}H_{19}N→BC_6H_9$ | 208.0 | 892.7 | 205.1[a] | 884.4 | 679.3 |
| $H_3N→BC_7H_7$ | 120.0 | 1121.6 | 115.1 | 1115.3 | 1000.2 |
| $C_4H_7N→BC_7H_7$ | 167.6 | 994.9 | 164.7 | 988.0 | 823.3 |
| $C_6H_9N→BC_7H_7$ | 170.0 | 1017.6 | 167.6 | 1010.7 | 843.1 |
| $C_7H_7N→BC_7H_7$ | 179.6 | 965.1 | 176.6 | 958.1 | 781.5 |
| $C_7H_{13}N→BC_7H_7$ | 175.6 | 923.5 | 173.0 | 916.5 | 743.5 |
| $C_9H_{15}N→BC_7H_7$ | 179.8 | 901.9 | 177.2 | 894.9 | 717.7 |
| $C_{19}H_{19}N→BC_7H_7$ | 183.5 | 879.7 | 180.7[a] | 872.3 | 691.6 |
| $H_3N→BC_7H_{13}$ | 111.3 | 1155.1 | 106.4 | 1146.1 | 1039.7 |
| $C_4H_7N→BC_7H_{13}$ | 155.5 | 1025.0 | 152.6 | 1015.3 | 862.7 |
| $C_6H_9N→BC_7H_{13}$ | 149.7 | 1039.5 | 147.3 | 1029.9 | 882.6 |
| $C_7H_7N→BC_7H_{13}$ | 164.7 | 992.5 | 161.8 | 982.8 | 821.0 |
| $C_7H_{13}N→BC_7H_{13}$ | 145.8 | 935.9 | 143.0 | 926.0 | 783.0 |
| $C_9H_{15}N→BC_7H_{13}$ | 146.6 | 910.9 | 143.9 | 901.1 | 757.2 |
| $C_{19}H_{19}N→BC_7H_{13}$ | 153.9 | 892.3 | 151.0[a] | 882.1 | 731.1 |
| $H_3N→BC_9H_{15}$ | 105.4 | 1152.4 | 100.4 | 1143.6 | 1043.2 |
| $C_4H_7N→BC_9H_{15}$ | 149.7 | 1022.4 | 146.7 | 1013.0 | 866.3 |
| $C_6H_9N→BC_9H_{15}$ | 142.1 | 1035.1 | 139.6 | 1025.7 | 886.1 |
| $C_7H_7N→BC_9H_{15}$ | 159.3 | 990.3 | 156.2 | 980.7 | 824.5 |
| $C_7H_{13}N→BC_9H_{15}$ | 137.0 | 930.3 | 134.2 | 920.7 | 786.5 |
| $C_9H_{15}N→BC_9H_{15}$ | 136.7 | 904.2 | 134.0 | 894.7 | 760.7 |
| $C_{19}H_{19}N→BC_9H_{15}$ | 148.8 | 890.4 | 145.8[a] | 880.4 | 734.6 |
| $H_3N→BC_{19}H_{19}$ | 115.1 | 1126.5 | 109.8 | 1120.8 | 1011.0 |
| $C_4H_7N→BC_{19}H_{19}$ | 165.9 | 1003.0 | 162.5 | 996.5 | 834.0 |
| $C_6H_9N→BC_{19}H_{19}$ | 164.7 | 1022.1 | 161.7[a] | 1015.6 | 853.9 |
| $C_7H_7N→BC_{19}H_{19}$ | 178.4 | 973.8 | 174.9[a] | 967.2 | 792.3 |
| $C_7H_{13}N→BC_{19}H_{19}$ | 162.3 | 920.0 | 159.1[a] | 913.4 | 754.3 |
| $C_9H_{15}N→BC_{19}H_{19}$ | 166.6 | 898.5 | 163.4[a] | 891.9 | 728.5 |
| $C_{19}H_{19}N→BC_{19}H_{19}$ | 180.8 | 886.8 | 177.1[a] | 879.5 | 702.4 |

a. Values for the ten pairs marked “a” use the counterpoise-corrected interaction energy from Psi4 (which agrees with Gaussian to 0.01 kJ/mol for three pairs) and the def2-TZVP preparation energy.

**Table S17.** Fragment ionization energies and electron affinities (adiabatic, electronic, in kJ/mol). UωB97X-D; ions optimized with def2-TZVP with stable=opt (all minima, NImag 0, stable wavefunctions); TZVPD = def2-TZVPD single points at those geometries. IE for the amines ($\rightarrow R_3N^{\bullet +}$), EA for the boranes ($R_3B + e^- \rightarrow R_3B^{\bullet -}$; negative = the anion is unbound).

| ***Fragment*** | ***Ion*** | ***IE or EA, TZVP*** | ***IE or EA, TZVPD*** | ***NImag*** | $\langle S^2 \rangle$ |
|---|---|---|---|---|---|
| $BH_3$ | anion | −26.0 | −25.5 | 0 | 0.7531 |
| $BC_4H_7$ | anion | −53.8 | −46.8 | 0 | 0.7531 |
| $BC_6H_9$ | anion | −17.3 | −11.2 | 0 | 0.7523 |
| $BC_7H_7$ | anion | −28.8 | −23.5 | 0 | 0.7538 |
| $BC_7H_{13}$ | anion | −71.0 | −62.9 | 0 | 0.7525 |
| $BC_9H_{15}$ | anion | −74.2 | −66.5 | 0 | 0.7525 |
| $BC_{19}H_{19}$ | anion | −38.6 | −34.2 | 0 | 0.7532 |
| $H_3N$ | cation | 972.8 | 976.8 | 0 | 0.7539 |
| $C_4H_7N$ | cation | 798.5 | 799.8 | 0 | 0.7539 |
| $C_6H_9N$ | cation | 818.8 | 819.6 | 0 | 0.7543 |
| $C_7H_7N$ | cation | 756.8 | 758.1 | 0 | 0.7540 |
| $C_7H_{13}N$ | cation | 719.1 | 720.0 | 0 | 0.7552 |
| $C_9H_{15}N$ | cation | 693.3 | 694.3 | 0 | 0.7551 |
| $C_{19}H_{19}N$ | cation | 667.4 | 668.2 | 0 | 0.7551 |

**Table S18.** The 7×7 series: SAPT0 decomposition and cage–cage contact. All 49 complexes of the 7×7 series at their staggered ωB97X-D/def2-TZVP minima ($C_7H_{13}N \rightarrow BH_3$ and $C_7H_{13}N \rightarrow BC_4H_7$ are the original minima; the other five $C_7H_{13}N$ complexes are the re-optimized minima), grouped by acceptor. “SAPT0” energies at the ωB97X-D/def2-TZVP geometries, in kJ/mol.[89] “Elst” = electrostatics, “Exch” = exchange-repulsion, “Ind” = polarization, “Disp” = charge-transfer and dispersion. SAPT0 over-binds these dative complexes; its terms are reported for trends only. “min H···H”: closest inter-fragment H···H distance (Å), the number of inter-fragment H···H pairs inside the van der Waals sum (2.4 Å), and the *contact index* $\Sigma \exp[-(r - r_{vdW})]$ over all inter-fragment atom pairs ($r_{vdW}$: H 1.20, B 1.92, C 1.70, N 1.55 Å).

| *Complex* | *Elst* | *Exch* | *Ind* | *Disp* | *SAPT0* | *min H···H* | *n(H···H < 2.4)* | *Contact index* |
|---|---|---|---|---|---|---|---|---|
| $H_3N \rightarrow BH_3$ | −353.9 | 461.2 | −249.6 | −59.9 | −202.2 | 2.560 | 0 | 19 |
| $C_4H_7N \rightarrow BH_3$ | −420.6 | 538.1 | −300.5 | −82.6 | −265.5 | 3.005 | 0 | 33 |
| $C_6H_9N \rightarrow BH_3$ | −421.0 | 526.0 | −284.7 | −84.3 | −264.0 | 2.642 | 0 | 43 |
| $C_7H_7N \rightarrow BH_3$ | −431.3 | 550.0 | −310.7 | −86.6 | −278.6 | 2.970 | 0 | 36 |
| $C_7H_{13}N \rightarrow BH_3$ | −423.2 | 523.6 | −279.0 | −86.5 | −265.1 | 2.426 | 0 | 50 |
| $C_9H_{15}N \rightarrow BH_3$ | −425.2 | 526.2 | −280.6 | −87.7 | −267.3 | 2.431 | 0 | 52 |
| $C_{19}H_{19}N \rightarrow BH_3$ | −413.6 | 517.5 | −282.4 | −94.2 | −272.7 | 2.407 | 0 | 57 |
| $H_3N \rightarrow BC_4H_7$ | −415.1 | 584.9 | −287.8 | −83.0 | −201.0 | 3.360 | 0 | 28 |
| $C_4H_7N \rightarrow BC_4H_7$ | −494.7 | 675.3 | −341.2 | −114.4 | −274.9 | 3.482 | 0 | 50 |
| $C_6H_9N \rightarrow BC_4H_7$ | −500.1 | 671.3 | −327.6 | −120.0 | −276.4 | 3.029 | 0 | 66 |
| $C_7H_7N \rightarrow BC_4H_7$ | −504.7 | 688.0 | −352.7 | −120.6 | −290.0 | 3.264 | 0 | 54 |
| $C_7H_{13}N \rightarrow BC_4H_7$ | −500.6 | 666.1 | −319.7 | −124.8 | −279.1 | 2.730 | 0 | 78 |
| $C_9H_{15}N \rightarrow BC_4H_7$ | −502.6 | 668.5 | −321.1 | −126.7 | −281.8 | 2.780 | 0 | 81 |
| $C_{19}H_{19}N \rightarrow BC_4H_7$ | −490.1 | 660.0 | −325.6 | −138.5 | −294.2 | 2.632 | 0 | 92 |
| $H_3N \rightarrow BC_6H_9$ | −392.2 | 506.4 | −270.5 | −77.0 | −233.4 | 2.975 | 0 | 35 |
| $C_4H_7N \rightarrow BC_6H_9$ | −458.2 | 578.4 | −315.4 | −107.9 | −303.1 | 2.974 | 0 | 64 |
| $C_6H_9N \rightarrow BC_6H_9$ | −453.8 | 564.2 | −298.1 | −114.0 | −301.7 | 2.552 | 0 | 83 |
| $C_7H_7N \rightarrow BC_6H_9$ | −467.2 | 589.3 | −325.2 | −114.2 | −317.2 | 2.847 | 0 | 69 |
| $C_7H_{13}N \rightarrow BC_6H_9$ | −449.8 | 555.7 | −290.2 | −119.5 | −303.8 | 2.369 | 3 | 97 |
| $C_9H_{15}N \rightarrow BC_6H_9$ | −447.3 | 553.8 | −290.0 | −120.7 | −304.2 | 2.342 | 6 | 100 |
| $C_{19}H_{19}N \rightarrow BC_6H_9$ | −448.1 | 563.0 | −300.1 | −135.7 | −320.9 | 2.299 | 6 | 116 |
| $H_3N \rightarrow BC_7H_7$ | −443.5 | 629.1 | −308.8 | −88.9 | −212.0 | 3.450 | 0 | 29 |
| $C_4H_7N \rightarrow BC_7H_7$ | −526.4 | 724.0 | −363.4 | −122.9 | −288.6 | 3.429 | 0 | 53 |
| $C_6H_9N \rightarrow BC_7H_7$ | −532.4 | 719.5 | −347.9 | −128.7 | −289.5 | 3.036 | 0 | 69 |
| $C_7H_7N \rightarrow BC_7H_7$ | −540.2 | 742.5 | −377.2 | −130.2 | −305.1 | 3.551 | 0 | 57 |
| $C_7H_{13}N \rightarrow BC_7H_7$ | −536.8 | 719.3 | −341.3 | −134.6 | −293.3 | 2.829 | 0 | 82 |
| $C_9H_{15}N \rightarrow BC_7H_7$ | −539.0 | 721.7 | −342.7 | −136.6 | −296.5 | 2.815 | 0 | 85 |
| $C_{19}H_{19}N \rightarrow BC_7H_7$ | −532.4 | 722.5 | −351.2 | −151.9 | −313.0 | 3.011 | 0 | 98 |
| $H_3N \rightarrow BC_7H_{13}$ | −384.5 | 521.8 | −252.3 | −80.2 | −195.2 | 2.691 | 0 | 41 |
| $C_4H_7N \rightarrow BC_7H_{13}$ | −449.4 | 597.5 | −296.1 | −114.6 | −262.6 | 2.648 | 0 | 75 |
| $C_6H_9N \rightarrow BC_7H_{13}$ | −429.1 | 562.4 | −271.5 | −119.3 | −257.5 | 2.361 | 3 | 95 |
| $C_7H_7N \rightarrow BC_7H_{13}$ | −457.6 | 607.6 | −304.6 | −121.3 | −275.9 | 2.613 | 0 | 81 |
| $C_7H_{13}N \rightarrow BC_7H_{13}$ | −415.5 | 541.5 | −258.6 | −123.5 | −256.1 | 2.203 | 6 | 109 |
| $C_9H_{15}N \rightarrow BC_7H_{13}$ | −410.6 | 536.4 | −256.6 | −124.6 | −255.5 | 2.210 | 6 | 113 |
| $C_{19}H_{19}N \rightarrow BC_7H_{13}$ | −418.3 | 554.2 | −268.4 | −142.1 | −274.5 | 2.125 | 6 | 132 |
| $H_3N \rightarrow BC_9H_{15}$ | −385.0 | 527.5 | −251.8 | −81.4 | −190.8 | 2.727 | 0 | 42 |
| $C_4H_7N \rightarrow BC_9H_{15}$ | −450.3 | 604.1 | −295.7 | −116.7 | −258.6 | 2.678 | 0 | 78 |
| $C_6H_9N \rightarrow BC_9H_{15}$ | −423.2 | 560.7 | −267.6 | −120.2 | −250.3 | 2.305 | 6 | 98 |
| $C_7H_7N \rightarrow BC_9H_{15}$ | −458.9 | 615.0 | −304.4 | −123.9 | −272.2 | 2.601 | 0 | 84 |
| $C_7H_{13}N \rightarrow BC_9H_{15}$ | −404.7 | 532.4 | −251.1 | −123.9 | −247.3 | 2.203 | 6 | 112 |
| $C_9H_{15}N \rightarrow BC_9H_{15}$ | −396.6 | 524.2 | −248.0 | −124.0 | −244.3 | 2.133 | 6 | 116 |
| $C_{19}H_{19}N \rightarrow BC_9H_{15}$ | −413.0 | 553.2 | −264.2 | −144.6 | −268.6 | 2.124 | 6 | 137 |
| $H_3N \rightarrow BC_{19}H_{19}$ | −387.1 | 531.9 | −255.0 | −84.6 | −194.8 | 2.740 | 0 | 45 |
| $C_4H_7N \rightarrow BC_{19}H_{19}$ | −460.8 | 619.8 | −303.8 | −124.3 | −269.1 | 2.621 | 0 | 85 |
| $C_6H_9N \rightarrow BC_{19}H_{19}$ | −449.9 | 598.3 | −284.2 | −132.4 | −268.2 | 2.310 | 6 | 110 |
| $C_7H_7N \rightarrow BC_{19}H_{19}$ | −474.5 | 637.4 | −315.1 | −133.3 | −285.6 | 2.897 | 0 | 93 |
| $C_7H_{13}N \rightarrow BC_{19}H_{19}$ | −440.3 | 583.6 | −273.7 | −138.6 | −268.9 | 2.168 | 6 | 127 |
| $C_9H_{15}N \rightarrow BC_{19}H_{19}$ | −440.2 | 584.2 | −274.2 | −141.3 | −271.5 | 2.156 | 6 | 132 |
| $C_{19}H_{19}N \rightarrow BC_{19}H_{19}$ | −448.8 | 603.2 | −284.9 | −164.7 | −295.2 | 2.502 | 0 | 158 |

**Table S19.** The borane acceptor orbital energy on pyramidalization at the ωB97X-D/def2-TZVP level, from the relaxed (free) geometry to the geometry in the staggered $NH_3$ adduct. Pyramidalization (Σ(B) falls by 19.3–24.4°) lowers the LUMO (the empty boron p orbital) by 0.68–1.22 eV for the cages and 0.52 eV for $BH_3$ and empties that orbital further (lower LP*(B) occupancy). $E_{int}$ is the DLPNO-CCSD(T)/def2-TZVP half-counterpoise interaction energy with $NH_3$ at the adduct geometry.

| Borane | Σ(B) free → prepared (°) | ΔΣ(B) (°) | LUMO free → prepared (eV) | ΔLUMO (eV) | LP*(B) free → prepared (e) | $E_{int}$ with $NH_3$ (kJ/mol) |
| --- | --- | --- | --- | --- | --- | --- |
| $BH_3$ | 360.0 → 340.3 | −19.7 | +0.02 → −0.50 | −0.52 | 0.000 → 0.000 | −186.5 |
| $BC_6H_9$ | 331.4 → 307.0 | −24.4 | +1.08 → −0.14 | −1.22 | 0.169 → 0.108 | −199.2 |
| $BC_{19}H_{19}$ | 343.6 → 321.9 | −21.8 | +1.00 → +0.32 | −0.68 | 0.142 → 0.124 | −157.0 |
| $BC_7H_{13}$ | 349.8 → 329.3 | −20.5 | +1.50 → +0.41 | −1.09 | 0.165 → 0.124 | −160.9 |
| $BC_9H_{15}$ | 349.7 → 330.5 | −19.3 | +1.55 → +0.49 | −1.06 | 0.171 → 0.130 | −153.9 |
| $BC_4H_7$ | 290.4 → 266.8 | −23.6 | +1.33 → +0.22 | −1.11 | 0.326 → 0.233 | −141.0 |
| $BC_7H_7$ | 291.9 → 270.9 | −21.0 | +0.91 → +0.13 | −0.79 | 0.286 → 0.233 | −141.7 |

**Table S20**. SAPT0 at a common N–B distance, with the F-SAPT0 exchange partition. $H_3N→BR_3$ with the N–B distance fixed at 1.630 Å (all other coordinates optimized, ωB97X-D/def2-TZVP); SAPT0/jun-cc-pVDZ (Psi4), in kJ/mol. Exchange is partitioned by F-SAPT0 over the atoms of each borane: boron, the three α-carbons, the hydrogens on the α-carbons, and the rest of the cage (the four columns sum to the SAPT0 exchange). At the common distance, $BC_6H_9$ has the lowest exchange of the cages (486.4 kJ/mol, against 481.9 for $BH_3$ and 538.2–593.3 for the other cages). Against $BC_7H_{13}$ it is 51.8 kJ/mol lower, of which 28.8 is on the three α-carbons, 10.4 on the rest of the cage, 6.7 on the α-hydrogens and 6.0 on boron. $BC_4H_7$ and $BC_7H_7$ keep the largest exchange and induction at this distance.

| Borane | Elst | Exch | Ind | Disp | SAPT0 total | Exch: B | Exch: α-C (3) | Exch: H on α-C | Exch: rest of cage |
| --- | --- | --- | --- | --- | --- | --- | --- | --- | --- |
| $BH_3$ | −366.8 | 481.9 | −258.8 | −61.9 | −205.6 | 318.6 | 163.3[a] | — | — |
| $BC_4H_7$ | −410.1 | 576.7 | −284.6 | −82.2 | −200.2 | 312.0 | 233.8 | 3.5 | 27.4 |
| $BC_7H_7$ | −421.1 | 593.3 | −294.4 | −85.1 | −207.3 | 307.9 | 237.0 | 2.8 | 45.7 |
| $BC_6H_9$ | −380.0 | 486.4 | −262.2 | −74.9 | −230.7 | 278.5 | 191.1 | 4.3 | 12.4 |
| $BC_7H_{13}$ | −394.7 | 538.2 | −259.1 | −81.9 | −197.5 | 284.5 | 219.9 | 11.0 | 22.8 |
| $BC_9H_{15}$ | −398.4 | 549.1 | −260.7 | −83.8 | −193.8 | 287.8 | 223.9 | 11.0 | 26.3 |
| $BC_{19}H_{19}$ | −397.3 | 548.5 | −261.7 | −86.4 | −196.9 | 288.3 | 221.5 | 15.0 | 23.7 |

a. For $BH_3$, the three hydrogens (in the α position).

**Table S21.** Additive model of the DLPNO-CCSD(T) binding energies of the 36 cage pairs (in kJ/mol). $D_e$(pair) ≈ −165.0 + borane contribution + amine contribution, where −165.0 is the mean over all 36 pairs and each contribution is the average for that cage minus the mean. Negative contributions mean stronger binding than the mean. RMS deviation 3.7 kJ/mol; largest deviation about 7 kJ/mol ($C_9H_{15}N→BC_9H_{15}$).

| Borane | Contribution | Amine | Contribution |
| --- | --- | --- | --- |
| $C_6H_9B$ | −40.6 | $C_7H_7N$ | −7.1 |
| $C_7H_7B$ | −6.8 | $C_{19}H_{19}N$ | −5.9 |
| $C_{19}H_{19}B$ | −3.1 | $C_9H_{15}N$ | +0.9 |
| $C_7H_{13}B$ | +13.4 | $C_7H_{13}N$ | +1.1 |
| $C_4H_7B$ | +14.3 | $C_4H_7N$ | +4.7 |
| $C_9H_{15}B$ | +22.7 | $C_6H_9N$ | +6.2 |

**Table S22.** The change in boron pyramidalization on adduct formation. From the $\omega$B97X-D/def2-TZVP geometries; adduct values are means over the six cage amines. $\Sigma(B)$ is the sum of the three C–B–C angles. $h(B)$ is the distance of the boron from the plane of its three carbon neighbors. $\Delta E_{prep}(B)$ is the boron reorganization energy (DLPNO-CCSD(T)/def2-TZVP, in kJ/mol).

| Borane | $\Sigma(B)$ free (°) | $\Sigma(B)$ adduct (°) | Decrease in $\Sigma(B)$ (°) | $h(B)$ free (Å) | $h(B)$ adduct (Å) | Increase in $h(B)$ (Å) | $\Delta E_{prep}(B)$ |
| --- | --- | --- | --- | --- | --- | --- | --- |
| $C_7H_7B$ | 291.9 | 269.7 | 22.2 | 0.788 | 0.951 | 0.163 | 28.6 |
| $C_4H_7B$ | 290.4 | 265.0 | 25.4 | 0.787 | 0.964 | 0.177 | 47.1 |
| $C_6H_9B$ | 331.4 | 304.9 | 26.5 | 0.498 | 0.728 | 0.230 | 50.0 |
| $C_{19}H_{19}B$ | 343.6 | 319.5 | 24.1 | 0.371 | 0.619 | 0.247 | 49.3 |
| $C_9H_{15}B$ | 349.7 | 327.7 | 22.0 | 0.293 | 0.549 | 0.256 | 62.0 |
| $C_7H_{13}B$ | 349.8 | 325.9 | 23.9 | 0.293 | 0.565 | 0.272 | 61.0 |

**Table S23**. SAPT0 with the charge-transfer split (SAPT0-CT): polarization and charge transfer, 36 cage pairs and $H_3N{\rightarrow}BH_3$. SAPT0-CT/jun-cc-pVDZ (Psi4) decomposition of the interaction energy at the ωB97X-D/def2-TZVP staggered minima (re-optimized minima for the five $C_7H_{13}N$ complexes, as in **Table S18**), in kJ/mol. The SAPT0 induction is split into polarization (Pol, monomer-centered basis) and charge transfer (CT, the dimer-centered minus monomer-centered induction); Pol + CT equals the Ind column of **Table S18**, and Elst, Exch, Disp and the total agree with **Table S18** to within 0.5 kJ/mol (the totals to 0.1 kJ/mol). CT share = CT/(Pol + CT). Per-borane means are over the six cage amines. SAPT0 over-binds these complexes relative to the DLPNO interaction energy (**Table S2**); the induction terms, and hence Pol and CT, are the least reliable SAPT0 terms and are reported for trends only.

| ***Complex*** | ***Elst*** | ***Exch*** | ***Pol*** | ***CT*** | ***Disp*** | ***SAPT0 total*** | ***CT share of Ind*** |
|---|---|---|---|---|---|---|---|
| $H_3N{\rightarrow}BH_3$ | −353.9 | 461.2 | −124.1 | −125.6 | −59.9 | −202.2 | 0.50 |
| $C_4H_7N{\rightarrow}BC_4H_7$ | −494.7 | 675.4 | −197.2 | −144.1 | −114.4 | −274.9 | 0.42 |
| $C_6H_9N{\rightarrow}BC_4H_7$ | −500.0 | 671.3 | −195.9 | −131.9 | −120.0 | −276.4 | 0.40 |
| $C_7H_7N{\rightarrow}BC_4H_7$ | −504.7 | 688.0 | −214.7 | −138.1 | −120.6 | −290.0 | 0.39 |
| $C_7H_{13}N{\rightarrow}BC_4H_7$ | −500.6 | 666.2 | −203.3 | −116.5 | −124.8 | −279.1 | 0.36 |
| $C_9H_{15}N{\rightarrow}BC_4H_7$ | −502.6 | 668.6 | −204.8 | −116.4 | −126.7 | −281.8 | 0.36 |
| $C_{19}H_{19}N{\rightarrow}BC_4H_7$ | −490.0 | 660.1 | −216.9 | −108.9 | −138.5 | −294.2 | 0.33 |
| $C_4H_7N{\rightarrow}BC_6H_9$ | −458.1 | 578.5 | −200.8 | −114.8 | −107.9 | −303.1 | 0.36 |
| $C_6H_9N{\rightarrow}BC_6H_9$ | −453.7 | 564.3 | −196.9 | −101.4 | −114.0 | −301.7 | 0.34 |
| $C_7H_7N{\rightarrow}BC_6H_9$ | −467.1 | 589.4 | −216.6 | −108.6 | −114.2 | −317.2 | 0.33 |
| $C_7H_{13}N{\rightarrow}BC_6H_9$ | −449.8 | 555.8 | −202.9 | −87.5 | −119.5 | −303.8 | 0.30 |
| $C_9H_{15}N{\rightarrow}BC_6H_9$ | −447.3 | 553.9 | −203.9 | −86.2 | −120.7 | −304.2 | 0.30 |
| $C_{19}H_{19}N{\rightarrow}BC_6H_9$ | −448.0 | 563.1 | −218.1 | −82.2 | −135.7 | −320.9 | 0.27 |
| $C_4H_7N{\rightarrow}BC_7H_7$ | −526.3 | 724.1 | −210.7 | −152.9 | −122.9 | −288.6 | 0.42 |
| $C_6H_9N{\rightarrow}BC_7H_7$ | −532.3 | 719.6 | −208.6 | −139.4 | −128.7 | −289.5 | 0.40 |
| $C_7H_7N{\rightarrow}BC_7H_7$ | −540.0 | 742.5 | −229.2 | −148.3 | −130.2 | −305.1 | 0.39 |
| $C_7H_{13}N{\rightarrow}BC_7H_7$ | −536.7 | 719.4 | −217.1 | −124.3 | −134.6 | −293.3 | 0.36 |
| $C_9H_{15}N{\rightarrow}BC_7H_7$ | −538.9 | 721.8 | −218.8 | −124.0 | −136.6 | −296.5 | 0.36 |
| $C_{19}H_{19}N{\rightarrow}BC_7H_7$ | −532.1 | 722.6 | −232.4 | −119.2 | −151.9 | −313.0 | 0.34 |
| $C_4H_7N{\rightarrow}BC_7H_{13}$ | −449.4 | 597.6 | −184.7 | −111.6 | −114.6 | −262.6 | 0.38 |
| $C_6H_9N{\rightarrow}BC_7H_{13}$ | −429.0 | 562.5 | −178.5 | −93.2 | −119.3 | −257.5 | 0.34 |
| $C_7H_7N{\rightarrow}BC_7H_{13}$ | −457.5 | 607.7 | −199.9 | −104.9 | −121.3 | −275.9 | 0.34 |
| $C_7H_{13}N{\rightarrow}BC_7H_{13}$ | −415.4 | 541.7 | −181.2 | −77.6 | −123.5 | −256.1 | 0.30 |
| $C_9H_{15}N{\rightarrow}BC_7H_{13}$ | −410.6 | 536.6 | −181.1 | −75.7 | −124.6 | −255.5 | 0.29 |
| $C_{19}H_{19}N{\rightarrow}BC_7H_{13}$ | −418.2 | 554.4 | −194.9 | −73.7 | −142.1 | −274.5 | 0.27 |
| $C_4H_7N{\rightarrow}BC_9H_{15}$ | −450.2 | 604.2 | −183.8 | −112.1 | −116.7 | −258.6 | 0.38 |
| $C_6H_9N{\rightarrow}BC_9H_{15}$ | −423.1 | 560.8 | −175.9 | −91.9 | −120.2 | −250.3 | 0.34 |
| $C_7H_7N{\rightarrow}BC_9H_{15}$ | −458.8 | 615.1 | −199.2 | −105.4 | −123.9 | −272.2 | 0.35 |
| $C_7H_{13}N{\rightarrow}BC_9H_{15}$ | −404.7 | 532.6 | −176.0 | −75.3 | −123.9 | −247.3 | 0.30 |
| $C_9H_{15}N{\rightarrow}BC_9H_{15}$ | −396.6 | 524.3 | −175.4 | −72.8 | −124.0 | −244.3 | 0.29 |
| $C_{19}H_{19}N{\rightarrow}BC_9H_{15}$ | −413.0 | 553.3 | −191.7 | −72.7 | −144.6 | −268.6 | 0.27 |
| $C_4H_7N{\rightarrow}BC_{19}H_{19}$ | −460.8 | 619.9 | −190.4 | −113.4 | −124.3 | −269.1 | 0.37 |
| $C_6H_9N{\rightarrow}BC_{19}H_{19}$ | −449.9 | 598.4 | −186.3 | −98.0 | −132.4 | −268.2 | 0.34 |
| $C_7H_7N{\rightarrow}BC_{19}H_{19}$ | −474.5 | 637.5 | −205.9 | −109.4 | −133.4 | −285.6 | 0.35 |
| $C_7H_{13}N{\rightarrow}BC_{19}H_{19}$ | −440.2 | 583.8 | −190.8 | −83.0 | −138.6 | −268.9 | 0.30 |
| $C_9H_{15}N{\rightarrow}BC_{19}H_{19}$ | −440.1 | 584.4 | −192.2 | −82.2 | −141.3 | −271.5 | 0.30 |
| $C_{19}H_{19}N{\rightarrow}BC_{19}H_{19}$ | −448.5 | 603.3 | −205.1 | −80.3 | −164.7 | −295.2 | 0.28 |
| ***$BC_4H_7$ (mean of 6)*** | −498.8 | 671.6 | −205.5 | −126.0 | −124.2 | −282.7 | 0.38 |
| ***$BC_6H_9$ (mean of 6)*** | −454.0 | 567.5 | −206.5 | −96.8 | −118.7 | −308.5 | 0.32 |
| ***$BC_7H_7$ (mean of 6)*** | −534.4 | 725.0 | −219.5 | −134.7 | −134.2 | −297.7 | 0.38 |
| ***$BC_7H_{13}$ (mean of 6)*** | −430.0 | 566.8 | −186.7 | −89.5 | −124.2 | −263.7 | 0.32 |
| ***$BC_9H_{15}$ (mean of 6)*** | −424.4 | 565.1 | −183.7 | −88.4 | −125.5 | −256.9 | 0.32 |
| ***$BC_{19}H_{19}$ (mean of 6)*** | −452.3 | 604.5 | −195.1 | −94.4 | −139.1 | −276.4 | 0.32 |
| ***36-pair mean*** | −465.7 | 616.7 | −199.5 | −104.9 | −127.6 | −281.0 | 0.34 |

**Table S24**. sobEDA decomposition of the 36 cage pairs, at the B3LYP-D3(BJ)/def2-TZVP level of theory, counterpoise-corrected, using the ωB97X-D/def2-TZVP geometries (in kJ/mol). DLPNO is the DLPNO-CCSD(T)/def2-TZVP half-counterpoise interaction energy.

| ***Complex*** | ***Electrostatics*** | ***Exchange-repulsion*** | ***Orbital*** | ***DFT correlation*** | ***Dispersion*** | ***sobEDA total*** | ***DLPNO*** |
|---|---|---|---|---|---|---|---|
| $C_4H_7N→BC_4H_7$ | −498.9 | 823.4 | −440.6 | −52.0 | −27.3 | −195.4 | −192.6 |
| $C_6H_9N→BC_4H_7$ | −506.1 | 827.7 | −426.4 | −57.3 | −34.7 | −196.8 | −196.5 |
| $C_7H_7N→BC_4H_7$ | −509.6 | 841.0 | −455.6 | −53.5 | −29.9 | −207.7 | −203.3 |
| $C_7H_{13}N→BC_4H_7$ | −506.2 | 821.0 | −413.8 | −62.2 | −39.2 | −200.4 | −204.4 |
| $C_9H_{15}N→BC_4H_7$ | −508.9 | 823.9 | −415.6 | −62.4 | −40.5 | −203.5 | −207.0 |
| $C_{19}H_{19}N→BC_4H_7$ | −494.5 | 811.4 | −416.3 | −63.6 | −46.2 | −209.3 | −210.0 |
| $C_4H_7N→BC_6H_9$ | −450.1 | 688.9 | −400.3 | −54.5 | −33.6 | −249.7 | −251.7 |
| $C_6H_9N→BC_6H_9$ | −448.6 | 685.2 | −382.5 | −61.4 | −41.8 | −249.1 | −253.6 |
| $C_7H_7N→BC_6H_9$ | −458.8 | 703.3 | −413.5 | −56.1 | −36.7 | −261.8 | −262.3 |
| $C_7H_{13}N→BC_6H_9$ | −445.2 | 679.3 | −372.8 | −66.9 | −46.4 | −252.0 | −260.9 |
| $C_9H_{15}N→BC_6H_9$ | −443.2 | 676.4 | −372.5 | −67.1 | −47.7 | −254.1 | −261.8 |
| $C_{19}H_{19}N→BC_6H_9$ | −441.9 | 686.1 | −382.3 | −69.1 | −56.1 | −263.3 | −268.6 |
| $C_4H_7N→BC_7H_7$ | −547.9 | 918.0 | −483.6 | −54.8 | −28.4 | −196.6 | −194.7 |
| $C_6H_9N→BC_7H_7$ | −555.4 | 920.5 | −465.2 | −60.0 | −36.3 | −196.4 | −197.6 |
| $C_7H_7N→BC_7H_7$ | −563.1 | 943.4 | −503.1 | −56.1 | −31.3 | −210.2 | −206.2 |
| $C_7H_{13}N→BC_7H_7$ | −559.1 | 918.0 | −453.0 | −65.1 | −41.3 | −200.5 | −206.3 |
| $C_9H_{15}N→BC_7H_7$ | −562.1 | 920.9 | −454.8 | −65.3 | −42.7 | −204.1 | −209.2 |
| $C_{19}H_{19}N→BC_7H_7$ | −554.2 | 920.0 | −460.3 | −66.7 | −49.8 | −211.1 | −214.5 |
| $C_4H_7N→BC_7H_{13}$ | −449.7 | 728.2 | −386.4 | −59.8 | −38.0 | −205.7 | −211.0 |
| $C_6H_9N→BC_7H_{13}$ | −433.4 | 701.9 | −358.9 | −66.7 | −46.0 | −203.1 | −211.0 |
| $C_7H_7N→BC_7H_{13}$ | −457.6 | 741.7 | −397.9 | −61.2 | −41.5 | −216.6 | −220.6 |
| $C_7H_{13}N→BC_7H_{13}$ | −420.5 | 681.0 | −342.3 | −71.7 | −50.4 | −203.8 | −216.0 |
| $C_9H_{15}N→BC_7H_{13}$ | −416.1 | 674.2 | −339.7 | −71.8 | −51.7 | −204.9 | −215.9 |
| $C_{19}H_{19}N→BC_7H_{13}$ | −421.7 | 693.7 | −352.4 | −74.6 | −62.0 | −216.9 | −225.0 |
| $C_4H_7N→BC_9H_{15}$ | −453.2 | 741.9 | −388.0 | −60.1 | −39.0 | −198.5 | −204.3 |
| $C_6H_9N→BC_9H_{15}$ | −429.8 | 704.5 | −355.6 | −66.9 | −47.0 | −194.8 | −202.4 |
| $C_7H_7N→BC_9H_{15}$ | −461.8 | 756.6 | −399.9 | −61.8 | −42.7 | −209.5 | −214.3 |
| $C_7H_{13}N→BC_9H_{15}$ | −411.8 | 674.3 | −334.2 | −71.4 | −51.4 | −194.5 | −206.7 |
| $C_9H_{15}N→BC_9H_{15}$ | −403.7 | 662.6 | −330.1 | −71.2 | −52.5 | −194.9 | −204.7 |
| $C_{19}H_{19}N→BC_9H_{15}$ | −418.8 | 696.8 | −348.6 | −75.2 | −63.9 | −209.6 | −217.7 |
| $C_4H_7N→BC_{19}H_{19}$ | −466.9 | 765.0 | −401.2 | −60.3 | −42.4 | −205.8 | −211.5 |
| $C_6H_9N→BC_{19}H_{19}$ | −459.3 | 752.7 | −379.7 | −67.8 | −52.9 | −207.0 | −214.6 |
| $C_7H_7N→BC_{19}H_{19}$ | −480.9 | 787.8 | −416.4 | −61.5 | −47.5 | −218.5 | −223.4 |
| $C_7H_{13}N→BC_{19}H_{19}$ | −449.9 | 737.5 | −365.1 | −73.3 | −58.9 | −209.8 | −221.2 |
| $C_9H_{15}N→BC_{19}H_{19}$ | −450.2 | 737.8 | −365.9 | −73.8 | −60.9 | −213.0 | −223.5 |
| $C_{19}H_{19}N→BC_{19}H_{19}$ | −458.6 | 765.5 | −376.3 | −78.0 | −75.1 | −222.6 | −233.5 |

**Table S25**. SAPT0 along the N–B coordinate for three isostructural pairs. SAPT0/jun-cc-pVDZ (Psi4) exchange and total interaction energy (in kJ/mol) along the N–B coordinate for $C_9H_{15}N{\rightarrow}BC_9H_{15}$, $C_6H_9N{\rightarrow}BC_6H_9$ and $C_7H_7N{\rightarrow}BC_7H_7$. At each $r$(N–B) the complex was optimized with the N–B distance fixed (ωB97X-D/def2-TZVP); fragments are the two cages at that geometry. ΔExch is the exchange difference between the listed pair and $C_6H_9N{\rightarrow}BC_6H_9$ at the same distance.

| *r(N–B) (Å)* | *Exch* $C_9H_{15}N{\rightarrow}BC_9H_{15}$ | *Exch* $C_6H_9N{\rightarrow}BC_6H_9$ | *Exch* $C_7H_7N{\rightarrow}BC_7H_7$ | *ΔExch* ($C_9H_{15}$ − $C_6H_9$) | *ΔExch* ($C_7H_7$ − $C_6H_9$) | *SAPT0* $C_9H_{15}N{\rightarrow}BC_9H_{15}$ | *SAPT0* $C_6H_9N{\rightarrow}BC_6H_9$ | *SAPT0* $C_7H_7N{\rightarrow}BC_7H_7$ |
|---|---|---|---|---|---|---|---|---|
| *1.45* | 936.6 | 810.2 | 917.6 | 126.4 | 107.5 | −284.3 | −315.8 | −317.1 |
| *1.50* | 834.1 | 713.0 | 811.0 | 121.0 | 97.9 | −284.3 | −315.6 | −311.9 |
| *1.55* | 742.2 | 627.1 | 715.5 | 115.1 | 88.4 | −279.0 | −309.0 | −302.4 |
| *1.60* | 659.4 | 550.1 | 632.0 | 109.3 | 81.9 | −269.9 | −300.5 | −288.2 |
| *1.65* | 586.1 | 483.6 | 557.2 | 102.5 | 73.6 | −257.8 | −286.5 | −272.3 |
| *1.70* | 520.5 | 424.0 | 490.9 | 96.5 | 66.9 | −244.1 | −271.5 | −255.0 |
| *1.75* | 462.3 | 371.4 | 432.3 | 90.9 | 60.9 | −228.7 | −255.3 | −237.0 |
| *1.85* | 362.9 | 284.5 | 334.3 | 78.5 | 49.8 | −197.9 | −221.6 | −201.3 |
| *2.00* | 251.3 | 189.1 | 226.1 | 62.2 | 37.0 | −154.0 | −173.7 | −152.7 |
| *2.20* | 151.3 | 108.4 | 133.1 | 42.9 | 24.6 | −108.6 | −122.0 | −102.8 |
| *2.50* | 67.5 | 46.2 | 59.2 | 21.3 | 13.0 | −66.1 | −71.9 | −57.3 |
| *3.00* | 15.7 | 10.6 | 14.8 | 5.1 | 4.1 | −32.6 | −32.9 | −24.5 |

**Full decomposition (in kJ/mol. “Elst” = electrostatics, “Exch” = exchange-repulsion, “Ind” = polarization, “Disp” = charge-transfer and dispersion):**

| *r(N–B) (Å)* | *Complex* | *Elst* | *Exch* | *Ind* | *Disp* | *SAPT0 Total* |
|---|---|---|---|---|---|---|
| *1.45* | $C_9H_{15}N{\rightarrow}BC_9H_{15}$ | −651.6 | 936.6 | −395.1 | −174.2 | −284.3 |
| *1.45* | $C_6H_9N{\rightarrow}BC_6H_9$ | −599.8 | 810.2 | −382.9 | −143.3 | −315.8 |
| *1.45* | $C_7H_7N{\rightarrow}BC_7H_7$ | −645.4 | 917.6 | −437.5 | −151.8 | −317.1 |
| *1.50* | $C_9H_{15}N{\rightarrow}BC_9H_{15}$ | −593.1 | 834.1 | −362.8 | −162.4 | −284.3 |
| *1.50* | $C_6H_9N{\rightarrow}BC_6H_9$ | −544.9 | 713.0 | −351.8 | −132.0 | −315.6 |
| *1.50* | $C_7H_7N{\rightarrow}BC_7H_7$ | −582.3 | 811.0 | −401.8 | −138.7 | −311.9 |
| *1.55* | $C_9H_{15}N{\rightarrow}BC_9H_{15}$ | −537.9 | 742.2 | −331.8 | −151.6 | −279.0 |
| *1.55* | $C_6H_9N{\rightarrow}BC_6H_9$ | −492.8 | 627.1 | −321.5 | −121.7 | −309.0 |
| *1.55* | $C_7H_7N{\rightarrow}BC_7H_7$ | −523.5 | 715.5 | −367.6 | −126.8 | −302.4 |
| *1.60* | $C_9H_{15}N{\rightarrow}BC_9H_{15}$ | −485.9 | 659.4 | −302.0 | −141.3 | −269.9 |
| *1.60* | $C_6H_9N{\rightarrow}BC_6H_9$ | −445.1 | 550.1 | −293.2 | −112.2 | −300.5 |
| *1.60* | $C_7H_7N{\rightarrow}BC_7H_7$ | −469.7 | 632.0 | −334.3 | −116.2 | −288.2 |
| *1.65* | $C_9H_{15}N{\rightarrow}BC_9H_{15}$ | −438.2 | 586.1 | −273.6 | −132.1 | −257.8 |
| *1.65* | $C_6H_9N{\rightarrow}BC_6H_9$ | −400.8 | 483.6 | −265.7 | −103.7 | −286.5 |
| *1.65* | $C_7H_7N{\rightarrow}BC_7H_7$ | −420.2 | 557.2 | −302.9 | −106.4 | −272.3 |
| *1.70* | $C_9H_{15}N{\rightarrow}BC_9H_{15}$ | −394.3 | 520.5 | −246.7 | −123.5 | −244.1 |
| *1.70* | $C_6H_9N{\rightarrow}BC_6H_9$ | −360.0 | 424.0 | −239.8 | −95.7 | −271.5 |
| *1.70* | $C_7H_7N{\rightarrow}BC_7H_7$ | −375.3 | 490.9 | −273.1 | −97.6 | −255.0 |
| *1.75* | $C_9H_{15}N{\rightarrow}BC_9H_{15}$ | −354.1 | 462.3 | −221.3 | −115.6 | −228.7 |
| *1.75* | $C_6H_9N{\rightarrow}BC_6H_9$ | −322.8 | 371.4 | −215.4 | −88.4 | −255.3 |
| *1.75* | $C_7H_7N{\rightarrow}BC_7H_7$ | −334.6 | 432.3 | −245.1 | −89.6 | −237.0 |
| *1.85* | $C_9H_{15}N{\rightarrow}BC_9H_{15}$ | −283.9 | 362.9 | −175.7 | −101.2 | −197.9 |
| *1.85* | $C_6H_9N{\rightarrow}BC_6H_9$ | −258.8 | 284.5 | −171.6 | −75.6 | −221.6 |
| *1.85* | $C_7H_7N{\rightarrow}BC_7H_7$ | −264.9 | 334.3 | −195.0 | −75.6 | −201.3 |
| *2.00* | $C_9H_{15}N{\rightarrow}BC_9H_{15}$ | −202.0 | 251.3 | −120.2 | −83.2 | −154.0 |
| *2.00* | $C_6H_9N{\rightarrow}BC_6H_9$ | −184.5 | 189.1 | −118.3 | −59.9 | −173.7 |
| *2.00* | $C_7H_7N{\rightarrow}BC_7H_7$ | −185.3 | 226.1 | −134.5 | −59.1 | −152.7 |
| *2.20* | $C_9H_{15}N{\rightarrow}BC_9H_{15}$ | −126.8 | 151.3 | −69.1 | −64.0 | −108.6 |
| *2.20* | $C_6H_9N{\rightarrow}BC_6H_9$ | −117.3 | 108.4 | −68.9 | −44.2 | −122.0 |
| *2.20* | $C_7H_7N{\rightarrow}BC_7H_7$ | −114.2 | 133.1 | −78.7 | −42.9 | −102.8 |
| *2.50* | $C_9H_{15}N{\rightarrow}BC_9H_{15}$ | −62.4 | 67.5 | −28.5 | −42.8 | −66.1 |
| *2.50* | $C_6H_9N{\rightarrow}BC_6H_9$ | −60.7 | 46.2 | −29.0 | −28.4 | −71.9 |
| *2.50* | $C_7H_7N{\rightarrow}BC_7H_7$ | −55.3 | 59.2 | −34.0 | −27.2 | −57.3 |
| *3.00* | $C_9H_{15}N{\rightarrow}BC_9H_{15}$ | −20.0 | 15.7 | −6.8 | −21.6 | −32.6 |
| *3.00* | $C_6H_9N{\rightarrow}BC_6H_9$ | −22.5 | 10.6 | −7.1 | −13.9 | −32.9 |
| *3.00* | $C_7H_7N{\rightarrow}BC_7H_7$ | −17.0 | 14.8 | −8.9 | −13.3 | −24.5 |

**Table S26**. Hydride affinities of the cage boranes. The hydride affinity is $-\Delta H_{298}$ for $BR_3 + H^- \rightarrow [HBR_3]^-$. “Preparation” is the energy to distort the free borane to its geometry in $[HBR_3]^-$, and “interaction” is the energy gained when that distorted borane binds $H^-$; both are electronic energies, so they do not sum exactly to the affinity. Mean $D_e$ is over the six cage amines. ωB97X-D/def2-TZVP, in kJ/mol. The basis has no diffuse functions, so only the trend should be considered.

| Borane | Free Σ(B) | Hydride affinity | Mean $D_e$ (DFT, six amines) | Preparation for $H^-$ | Interaction with $H^-$ |
|---|---|---|---|---|---|
| $C_6H_9B$ | 331.4° | 407.4 | −204.4 | 93.3 | −511.9 |
| $C_7H_7B$ | 291.9° | 378.7 | −176.0 | 71.6 | −463.0 |
| 1-Boranorbornane ($C_6H_{11}B$) | 340.4° | 370.8 | −173.8 | 103.5 | −484.5 |
| $C_{19}H_{19}B$ | 343.6° | 368.3 | −169.8 | 87.2 | −467.8 |
| $C_4H_7B$ | 290.4° | 357.7 | −159.3 | 99.0 | −468.7 |
| $C_7H_{13}B$ | 349.8° | 344.9 | −152.7 | 100.0 | −454.3 |
| $C_9H_{15}B$ | 349.7° | 340.7 | −145.6 | 100.6 | −450.3 |
| $BMe_3$ | | 280.8 | | 126.6 | −420.1 |

**Table S27.** The free energy of dimer + 2 amines → 2 adducts ($\Delta G_{298}$, in kJ/mol). ωB97X-D/def2-TZVP, gas phase, 1 atm.

| Amine | $C_6H_9B$ | $C_7H_{13}B$ | $C_4H_7B$ | $C_7H_7B$ |
|---|---|---|---|---|
| $C_4H_7N$ | −105.5 | −128.2 | +77.7 | +178.5 |
| $C_6H_9N$ | −97.5 | −104.2 | +77.0 | +179.7 |
| $C_7H_7N$ | −124.9 | −144.6 | +58.5 | +156.0 |
| $C_7H_{13}N$ | −83.4 | −81.4 | +76.2 | +177.8 |
| $C_9H_{15}N$ | −95.1 | −86.9 | +64.6 | +165.5 |
| $C_{19}H_{19}N$ | −101.6 | −105.9 | +65.3 | +158.7 |

**Table S28**. Formation of the borane dimers from two separate boranes (in kJ/mol). Conditions: ωB97X-D/def2-TZVP level of theory, gas phase, 298.15 K, 1 atm. In a bridged dimer, the two boron atoms share two cage carbons in a four-membered B–C–B–C ring; in an exchanged dimer, each boron is bonded to carbons of both cages. DLPNO $\Delta E$ is the DLPNO-CCSD(T)/def2-TZVP electronic energy at the ωB97X-D geometries, without counterpoise correction. A dash marks values not calculated.

| Dimer | $\Delta E$ | $\Delta H_{298}$ | $\Delta G_{298}$ | DLPNO $\Delta E$ |
|---|---|---|---|---|
| $C_7H_7B$ exchange | −465.3 | −448.3 | −394.8 | −474.0 |
| $C_4H_7B$ exchange | −325.6 | −314.7 | −263.4 | −302.2 |
| $C_6H_9B$ exchange | −232.6 | −226.1 | −179.7 | −220.5 |
| 1-Boranorbornane exchange (lower conformer) | −226.5 | −223.0 | −165.0 | −212.9 (other conformer, DFT −225.5) |
| $C_7H_{13}B$ exchange | −119.3 | −115.7 | −61.1 | — |
| $C_7H_{13}B$ bridged | −46.2 | −35.3 | +29.0 | — |
| $C_{19}H_{19}B$ bridged (from both starts) | −120.5 | — | — | — |
| $C_6H_9B$ bridged | −167.7 | −158.6 | −106.2 | −183.8 |
| $C_9H_{15}B$ face-to-face pair[a] | −27.5 | −25.0 | +16.6 | — |

a. One small imaginary mode remains (−5.8 $cm^{-1}$), so the free energy is approximate.

**Table S29**. Splitting of the borane dimers by two molecules of base (dimer + 2 base → 2 adducts), reported as $\Delta H_{298}$ / $\Delta G_{298}$ (in kJ/mol). Conditions: ωB97X-D/def2-TZVP, gas phase, 298.15 K, 1 atm. Negative values mean that the base splits the dimer. Each row starts from the most stable dimer found (**Table S28**): the exchanged dimer, except for $C_9H_{15}B$, whose two molecules form only a face-to-face contact pair. MeCN is acetonitrile and THF is tetrahydrofuran.

| ***Borane*** | ***MeCN*** | ***THF*** | $NH_3$ | $C_6H_9N$ |
| --- | --- | --- | --- | --- |
| $C_4H_7B$ | 217.1 / 248.9 | 175.2 / 222.2 | 125.3 / 166.0 | 26.3 / 77.0 |
| $C_6H_9B$ | 17.3 / 56.1 | 4.2 / 61.3 | −59.2 / −12.3 | −155.6 / −97.5 |
| $C_7H_{13}B$ | 0.9 / 34.1 | −21.2 / 32.6 | −85.5 / −43.7 | −165.0 / −104.2 |
| *1-Boranorbornane* | 70.9 / 98.9 | 51.3 / 102.8 | −8.5 / 27.5 | −98.3 / −51.7 |
| $C_9H_{15}B$ *(face-to-face pair)* | −76.4 / −33.9 | −104.3 / −41.2 | −164.9 / −113.0 | −240.2 / −175.5 |
| $C_7H_7B$ | 307.0 / 335.4 | 288.2 / 333.7 | 235.1 / 273.7 | 130.0 / 179.7 |

**Table S30**. Binding of acetonitrile (MeCN) to the free boranes (borane + MeCN → adduct, in kJ/mol). Conditions: ωB97X-D/def2-TZVP, gas phase, 298.15 K, 1 atm. The values are not counterpoise-corrected. 1-Boranorbornane ($C_6H_{11}B$) and 9-boratriptycene are included for comparison with the six cage boranes.

| ***Borane*** | ***MeCN*** $\Delta E$ | ***MeCN*** $\Delta H_{298}$ | ***MeCN*** $\Delta G_{298}$ |
| --- | --- | --- | --- |
| $C_4H_7B$ | −56.6 | −48.8 | −7.2 |
| $C_6H_9B$ | −111.4 | −104.4 | −61.8 |
| $C_7H_7B$ | −78.6 | −70.6 | −29.7 |
| $C_7H_{13}B$ | −63.6 | −57.4 | −13.5 |
| $C_9H_{15}B$ | −56.6 | −50.7 | −8.6 |
| *1-Boranorbornane* | −82.6 | −76.0 | −33.0 |
| $C_{19}H_{19}B$ | −72.0 | −63.6 | −21.1 |
| *9-Boratriptycene* | −141.2 | −133.8 | −88.3 |

# Coordinates (.xyz Format With Electronic Energies)

```
4
NH3 | ammonia | E(wB97X-D/def2-TZVP) = -56.5643350105 Eh
N       0.000000      0.000000      0.110488
H       0.000000      0.941768     -0.257804
H       0.815595     -0.470884     -0.257804
H      -0.815595     -0.470884     -0.257804
12
C4H7N | 1-azabicyclo[1.1.1]pentane | E(wB97X-D/def2-TZVP) = -211.283726776 Eh
N       0.000000      0.000000      0.979696
C       0.000000      1.188401      0.021348
H      -0.900990      1.800319      0.086588
C      -1.029186     -0.594201      0.021348
H      -1.108627     -1.680440      0.086588
H      -2.009617     -0.119879      0.086588
C       1.029186     -0.594201      0.021348
H       2.009617     -0.119879      0.086588
H       1.108627     -1.680440      0.086588
C       0.000000      0.000000     -0.952808
H       0.000000      0.000000     -2.044817
H       0.900990      1.800319      0.086588
16
C6H9N | 4-azatricyclo[2.2.1.0^2,6]heptane | E(wB97X-D/def2-TZVP) = -288.768665470 Eh
N       0.000000      0.000000      1.186163
C       0.000000      1.316897      0.514171
H      -0.887965      1.884726      0.794989
H       0.887965      1.884726      0.794989
C       1.140466     -0.658448      0.514171
H       2.076203     -0.173362      0.794989
H       1.188238     -1.711363      0.794989
C      -1.140466     -0.658448      0.514171
H      -1.188238     -1.711363      0.794989
H      -2.076203     -0.173362      0.794989
C       0.000000      0.868781     -0.943140
H       0.000000      1.544901     -1.783875
C       0.752387     -0.434391     -0.943140
H       1.337924     -0.772451     -1.783875
C      -0.752387     -0.434391     -0.943140
H      -1.337924     -0.772451     -1.783875
15
C7H7N | 1-azapentacyclo[4.2.0.0^2,5.0^3,8.0^4,7]octane | E(wB97X-D/def2-TZVP) = -325.509391071 Eh
N       0.000000      0.000000      1.355856
C       0.000000      1.277980     -0.438490
H       0.000000      2.303440     -0.795333
C       1.065734      0.615302      0.469808
H       1.918744      1.107788      0.931429
C       0.000000      0.000000     -1.339674
H       0.000000      0.000000     -2.424976
C       1.106763     -0.638990     -0.438490
H       1.994838     -1.151720     -0.795333
C       0.000000     -1.230603      0.469808
H       0.000000     -2.215575      0.931429
C      -1.106763     -0.638990     -0.438490
H      -1.994838     -1.151720     -0.795333
C      -1.065734      0.615302      0.469808
H      -1.918744      1.107788      0.931429
21
C7H13N | 1-azabicyclo[2.2.2]octane | E(wB97X-D/def2-TZVP) = -329.331305743 Eh
N       0.000000      0.000000      1.279585
C       0.000000     -1.377015      0.794211
H       0.879123     -1.878310      1.204039
C       1.192530      0.688508      0.794211
H       1.187103      1.700498      1.204039
H       2.066361      0.180285      1.206789
C      -1.192530      0.688508      0.794211
H      -2.066226      0.177812      1.204039
H      -1.189312      1.699378      1.206789
H      -0.877049     -1.879664      1.206789
C       1.246266      0.716925     -0.757146
H       2.146237      0.220118     -1.126857
H       1.271035      1.743744     -1.129246
C      -0.002258     -1.437761     -0.757146
H      -0.882491     -1.968755     -1.126857
H       0.874609     -1.972620     -1.129246
C      -1.244008      0.720836     -0.757146
H      -1.263747      1.748637     -1.126857
H      -2.145644      0.228876     -1.129246
C       0.000000      0.000000     -1.285349
H       0.000000      0.000000     -2.376328
25
C9H15N | 1-azatricyclo[3.3.1.1^3,7]decane | E(wB97X-D/def2-TZVP) = -406.773055894 Eh
N       0.000000      0.000000      1.520724
C      -1.195267     -0.690088      1.038149
H      -1.193698     -1.707177      1.440837
H      -2.075308     -0.180184      1.440837
C       0.000000      1.380175      1.038149
H      -0.881610      1.887361      1.440837
H       0.881610      1.887361      1.440837
C       1.195267     -0.690088      1.038149
H       2.075308     -0.180184      1.440837
H       1.193698     -1.707177      1.440837
C       0.000000      1.441118     -0.495925
H       0.000000      2.483917     -0.823647
C      -1.248045     -0.720559     -0.495925
H      -2.151136     -1.241959     -0.823647
C       1.248045     -0.720559     -0.495925
H       2.151136     -1.241959     -0.823647
C      -1.252226      0.722973     -1.013723
H      -1.271418      0.734053     -2.107688
H      -2.152079      1.242503     -0.669696
C       1.252226      0.722973     -1.013723
H       2.152079      1.242503     -0.669696
H       1.271418      0.734053     -2.107688
C       0.000000     -1.445946     -1.013723
H       0.000000     -1.468107     -2.107688
H       0.000000     -2.485007     -0.669696
39
C19H19N | 1-azaundecacyclo[9.9.0.0^2,9.0^3,7.0^4,20.0^5,18.0^6,16.0^8,15.0^10,14.0^12,19.0^13,17]icosane | E(wB97X-D/def2-TZVP) = -790.280903922 Eh
N       0.000000      0.000000      2.032825
C       0.000000      0.000000     -2.147802
H       0.000000      0.000000     -3.237372
C      -1.248993      0.721106     -1.596996
H      -1.878208      1.084384     -2.409127
C      -0.772286      1.887380     -0.705227
H      -1.161528      2.838507     -1.067071
C       1.248993      0.721106     -1.596996
H       1.878208      1.084384     -2.409127
C       0.772286      1.887380     -0.705227
H       1.161528      2.838507     -1.067071
C       1.251461      1.612404      0.736861
H       1.862805      2.430345      1.115394
C       2.020662     -0.274870     -0.705227
H       3.038983     -0.413341     -1.067071
C      -1.251461      1.612404      0.736861
H      -1.862805      2.430345      1.115394
C      -2.020662     -0.274870     -0.705227
H      -3.038983     -0.413341     -1.067071
C       0.000000     -1.442213     -1.596996
H       0.000000     -2.168767     -2.409127
C      -2.022114      0.277595      0.736861
H      -3.036143      0.398064      1.115394
C       0.000000      1.396252      1.611221
H       0.000000      2.062180      2.478992
C      -1.248376     -1.612509     -0.705227
H      -1.877455     -2.425166     -1.067071
C       1.248376     -1.612509     -0.705227
H       1.877455     -2.425166     -1.067071
C       2.022114      0.277595      0.736861
H       3.036143      0.398064      1.115394
C       1.209190     -0.698126      1.611221
H       1.785901     -1.031090      2.478992
C      -1.209190     -0.698126      1.611221
H      -1.785901     -1.031090      2.478992
C      -0.770653     -1.889999      0.736861
H      -1.173338     -2.828409      1.115394
C       0.770653     -1.889999      0.736861
H       1.173338     -2.828409      1.115394
4
BH3 | borane | E(wB97X-D/def2-TZVP) = -26.6080144641 Eh
B       0.000000      0.000000      0.000000
H       0.000000      1.193147      0.000000
H       1.033296     -0.596573      0.000000
H      -1.033296     -0.596573      0.000000
12
C4H7B | 1-borabicyclo[1.1.1]pentane | E(wB97X-D/def2-TZVP) = -181.413325594 Eh
B       0.000000      0.000000     -0.886363
C       0.000000      1.346322     -0.099794
H       0.910367      1.928435      0.008170
C       1.165949     -0.673161     -0.099794
H       1.214890     -1.752618      0.008170
H       2.125257     -0.175817      0.008170
C      -1.165949     -0.673161     -0.099794
H      -2.125257     -0.175817      0.008170
H      -1.214890     -1.752618      0.008170
C       0.000000      0.000000      0.728517
H       0.000000      0.000000      1.807982
H      -0.910367      1.928435      0.008170
16
C6H9B | 4-boratricyclo[2.2.1.0^2,6]heptane | E(wB97X-D/def2-TZVP) = -258.853096818 Eh
B       0.000000      0.000000      1.071565
C       0.000000      1.492616      0.573757
H      -0.896091      2.083900      0.757550
H       0.896091      2.083900      0.757550
C       1.292643     -0.746308      0.573757
H       2.252756     -0.265912      0.757550
H       1.356665     -1.817988      0.757550
C      -1.292643     -0.746308      0.573757
H      -1.356665     -1.817988      0.757550
H      -2.252756     -0.265912      0.757550
C       0.000000      0.879861     -0.837606
H       0.000000      1.508026     -1.717945
C       0.761982     -0.439931     -0.837606
H       1.305989     -0.754013     -1.717945
```

```
C      -0.761982     -0.439931     -0.837606
H      -1.305989     -0.754013     -1.717945
15
C7H7B | 1-borapentacyclo[4.2.0.0^2,5.0^3,8.0^4,7]octane | E(wB97X-D/def2-TZVP) = -295.601479610 Eh
B       0.000000      0.000000     -1.302996
C       0.000000      1.275850      0.338231
H       0.000000      2.305007      0.685486
C      -1.186414      0.684977     -0.514954
H      -2.111612      1.219140     -0.677543
C       0.000000      0.000000      1.226817
H       0.000000      0.000000      2.311276
C      -1.104918     -0.637925      0.338231
H      -1.996194     -1.152503      0.685486
C       0.000000     -1.369953     -0.514954
H       0.000000     -2.438280     -0.677543
C       1.104918     -0.637925      0.338231
H       1.996194     -1.152503      0.685486
C       1.186414      0.684977     -0.514954
H       2.111612      1.219140     -0.677543
21
C7H13B | 1-borabicyclo[2.2.2]octane | E(wB97X-D/def2-TZVP) = -299.433747181 Eh
B       0.000000      0.000000     -1.162173
C      -1.271329     -0.866748     -0.869766
H      -2.206369     -0.476984     -1.272103
C      -0.114961      1.534377     -0.869766
H       0.690105      2.149264     -1.272103
H      -1.067415      1.982304     -1.154755
C       1.386290     -0.667630     -0.869766
H       1.516265     -1.672280     -1.272103
H       2.250433     -0.066743     -1.154755
H      -1.183018     -1.915561     -1.154755
C       0.000000      1.457861      0.703284
H      -0.829729      1.998905      1.161376
H       0.920321      1.945829      1.029802
C      -1.262545     -0.728931      0.703284
H      -1.316238     -1.718019      1.161376
H      -2.145298     -0.175893      1.029802
C       1.262545     -0.728931      0.703284
H       2.145967     -0.280886      1.161376
H       1.224977     -1.769936      1.029802
C       0.000000      0.000000      1.203054
H       0.000000      0.000000      2.296260
25
C9H15B | 1-boratricyclo[3.3.1.1^3,7]decane | E(wB97X-D/def2-TZVP) = -376.880901155 Eh
B       0.000000      0.000000      1.404378
C      -1.331913     -0.768981      1.111324
H      -1.356592     -1.809445      1.441934
H      -2.245322     -0.270121      1.441934
C       0.000000      1.537961      1.111324
H      -0.888729      2.079566      1.441934
H       0.888729      2.079566      1.441934
C       1.331913     -0.768981      1.111324
H       2.245322     -0.270121      1.441934
H       1.356592     -1.809445      1.441934
C       0.000000      1.462172     -0.455665
H       0.000000      2.477993     -0.858782
C      -1.266278     -0.731086     -0.455665
H      -2.146005     -1.238996     -0.858782
C       1.266278     -0.731086     -0.455665
H       2.146005     -1.238996     -0.858782
C      -1.253784      0.723873     -0.944719
H      -1.282114      0.740229     -2.038449
H      -2.150361      1.241511     -0.592906
C       1.253784      0.723873     -0.944719
H       2.150361      1.241511     -0.592906
H       1.282114      0.740229     -2.038449
C       0.000000     -1.447745     -0.944719
H       0.000000     -1.480457     -2.038449
H       0.000000     -2.483023     -0.592906
39
C19H19B | 1-boraundecacyclo[9.9.0.0^2,9.0^3,7.0^4,20.0^5,18.0^6,16.0^8,15.0^10,14.0^12,19.0^13,17]icosane | E(wB97X-D/def2-TZVP) = -760.361133324 Eh
B       0.000000      0.000000     -2.038763
C       0.000000      0.000000      2.115769
H       0.000000      0.000000      3.205462
C       1.249220      0.721237      1.565133
H       1.878002      1.084265      2.377622
C       0.773104      1.890241      0.676155
H       1.155735      2.840612      1.047423
C      -1.249220      0.721237      1.565133
H      -1.878002      1.084265      2.377622
C      -0.773104      1.890241      0.676155
H      -1.155735      2.840612      1.047423
C      -1.261445      1.631588     -0.765430
H      -1.910152      2.437478     -1.108012
C      -2.023548     -0.275592      0.676155
H      -3.037910     -0.419410      1.047423
C       1.261445      1.631588     -0.765430
H       1.910152      2.437478     -1.108012
C       2.023548     -0.275592      0.676155
H       3.037910     -0.419410      1.047423
C       0.000000     -1.442475      1.565133
H       0.000000     -2.168530      2.377622
C       2.043719      0.276650     -0.765430
H       3.065993      0.435501     -1.108012
C       0.000000      1.518056     -1.667491
H       0.000000      2.251537     -2.473080
C       1.250444     -1.614648      0.676155
H       1.882174     -2.421202      1.047423
C      -1.250444     -1.614648      0.676155
H      -1.882174     -2.421202      1.047423
C      -2.043719      0.276650     -0.765430
H      -3.065993      0.435501     -1.108012
C      -1.314675     -0.759028     -1.667491
H      -1.949889     -1.125769     -2.473080
C       1.314675     -0.759028     -1.667491
H       1.949889     -1.125769     -2.473080
C       0.782274     -1.908238     -0.765430
H       1.155842     -2.872979     -1.108012
C      -0.782274     -1.908238     -0.765430
H      -1.155842     -2.872979     -1.108012
8
H3N->BH3 | ammonia - borane (1/1) | E(wB97X-D/def2-TZVP) = -83.2240663387 Eh
N       0.000000      0.000000      0.725141
H       0.000000      0.948001      1.083700
H      -0.820993     -0.474000      1.083700
H       0.820993     -0.474000      1.083700
B       0.000000      0.000000     -0.922227
H      -1.013553      0.585175     -1.238649
H       0.000000     -1.170350     -1.238649
H       1.013553      0.585175     -1.238649
16
C4H7N->BH3 | 1-azabicyclo[1.1.1]pentane - borane (1/1) | E(wB97X-D/def2-TZVP) = -237.958880473 Eh
N       0.000000      0.000000      0.488981
C       0.000000      1.198545     -0.438181
H      -0.903783      1.798871     -0.351550
C      -1.037970     -0.599273     -0.438181
H      -1.105977     -1.682135     -0.351550
H      -2.009760     -0.116737     -0.351550
C       1.037970     -0.599273     -0.438181
H       2.009760     -0.116737     -0.351550
H       1.105977     -1.682135     -0.351550
C       0.000000      0.000000     -1.410130
H       0.000000      0.000000     -2.494524
H       0.903783      1.798871     -0.351550
B       0.000000      0.000000      2.068511
H      -1.014550      0.585751      2.395479
H       1.014550      0.585751      2.395479
H       0.000000     -1.171502      2.395479
20
C6H9N->BH3 | 4-azatricyclo[2.2.1.0^2,6]heptane - borane (1/1) | E(wB97X-D/def2-TZVP) = -315.443524114 Eh
N       0.000000      0.000000      0.782833
C       0.000000      1.334975      0.118682
H      -0.888954      1.884326      0.423282
H       0.888954      1.884326      0.423282
C       1.156122     -0.667487      0.118682
H       2.076351     -0.172306      0.423282
H       1.187397     -1.712020      0.423282
C      -1.156122     -0.667487      0.118682
H      -1.187397     -1.712020      0.423282
H      -2.076351     -0.172306      0.423282
C       0.000000      0.869852     -1.321277
H       0.000000      1.547750     -2.159578
C       0.753314     -0.434926     -1.321277
H       1.340391     -0.773875     -2.159578
C      -0.753314     -0.434926     -1.321277
H      -1.340391     -0.773875     -2.159578
B       0.000000      0.000000      2.389138
H       1.013279      0.585017      2.720076
H       0.000000     -1.170034      2.720076
H      -1.013279      0.585017      2.720076
19
C7H7N->BH3 | 1-azapentacyclo[4.2.0.0^2,5.0^3,8.0^4,7]octane - borane (1/1) | E(wB97X-D/def2-TZVP) = -352.188063414 Eh
N       0.000000      0.000000      0.957994
C      -1.106020      0.638561     -0.815466
H      -1.996456      1.152654     -1.157818
C       0.000000      1.240732      0.087199
H       0.000000      2.203384      0.586749
C       0.000000      0.000000     -1.719354
H       0.000000      0.000000     -2.803811
C       1.106020      0.638561     -0.815466
H       1.996456      1.152654     -1.157818
C       1.074505     -0.620366      0.087199
H       1.908187     -1.101692      0.586749
C       0.000000     -1.277122     -0.815466
H       0.000000     -2.305308     -1.157818
C      -1.074505     -0.620366      0.087199
H      -1.908187     -1.101692      0.586749
B       0.000000      0.000000      2.530262
H       1.015324      0.586198      2.861556
H       0.000000     -1.172395      2.861556
H      -1.015324      0.586198      2.861556
25
C7H13N->BH3 | 1-azabicyclo[2.2.2]octane - borane (1/1) | E(wB97X-D/def2-TZVP) = -356.006801079 Eh
N       0.000000      0.000000      0.943679
C       0.000000      1.395624      0.429696
H      -0.950771      1.833486      0.729320
C      -1.208646     -0.697812      0.429696
H      -1.112460     -1.740134      0.729320
H      -2.063371     -0.284420      0.961197
C       1.208646     -0.697812      0.429696
```

```
H        2.063231     -0.093352      0.729320
H        1.278001     -1.644722      0.961197
H        0.785370      1.929142      0.961197
C       -1.327379     -0.538982     -1.096311
H       -2.136652      0.148093     -1.351550
H       -1.563877     -1.499673     -1.555644
C        0.196917      1.419035     -1.096311
H        1.196579      1.776349     -1.351550
H       -0.516817      2.104194     -1.555644
C        1.130462     -0.880053     -1.096311
H        0.940074     -1.924442     -1.351550
H        2.080694     -0.604520     -1.555644
C        0.000000      0.000000     -1.632005
H        0.000000      0.000000     -2.721934
B        0.000000      0.000000      2.569952
H       -0.960970      0.665737      2.902518
H        1.057030      0.499356      2.902518
H       -0.096060     -1.165093      2.902518
29
C9H15N->BH3 | 1-azatricyclo[3.3.1.1^3,7]decane - borane (1/1) | E(wB97X-D/def2-TZVP) = -433.449839472 Eh
N        0.000000      0.000000      1.223954
C        0.000000      1.399284      0.716799
H       -0.880347      1.888177      1.134177
H        0.880347      1.888177      1.134177
C        1.211815     -0.699642      0.716799
H        2.075382     -0.181686      1.134177
H        1.195036     -1.706491      1.134177
C       -1.211815     -0.699642      0.716799
H       -1.195036     -1.706491      1.134177
H       -2.075382     -0.181686      1.134177
C        1.243451     -0.717907     -0.809013
H        2.148110     -1.240212     -1.126324
C        0.000000      1.435813     -0.809013
H        0.000000      2.480424     -1.126324
C       -1.243451     -0.717907     -0.809013
H       -2.148110     -1.240212     -1.126324
C        1.252524      0.723145     -1.328149
H        1.267976      0.732066     -2.420964
H        2.151689      1.242278     -0.985255
C        0.000000     -1.446290     -1.328149
H        0.000000     -2.484556     -0.985255
H        0.000000     -1.464133     -2.420964
C       -1.252524      0.723145     -1.328149
H       -1.267976      0.732066     -2.420964
H       -2.151689      1.242278     -0.985255
B        0.000000      0.000000      2.849310
H        1.012683      0.584673      3.181618
H        0.000000     -1.169346      3.181618
H       -1.012683      0.584673      3.181618
43
C19H19N->BH3 | 1-azaundecacyclo[9.9.0.0^2,9.0^3,7.0^4,20.0^5,18.0^6,16.0^8,15.0^10,14.0^12,19.0^13,17]icosane - borane (1/1) | E(wB97X-D/def2-TZVP) = -816.955697162 Eh
N        0.000000      0.000000      1.910597
C        0.000000      0.000000     -2.362072
H        0.000000      0.000000     -3.451306
C       -1.249138     -0.721190     -1.811348
H       -1.878572     -1.084594     -2.622579
C       -2.020992      0.275155     -0.919834
H       -3.040658      0.411595     -1.277039
C        0.000000      1.442380     -1.811348
H        0.000000      2.169188     -2.622579
C       -1.248787      1.612653     -0.919834
H       -1.876781      2.427490     -1.277039
C       -0.768964      1.881846      0.522394
H       -1.165364      2.818114      0.909497
C        1.248787      1.612653     -0.919834
H        1.876781      2.427490     -1.277039
C       -2.014208     -0.274981      0.522394
H       -3.023240     -0.399822      0.909497
C       -0.772205     -1.887808     -0.919834
H       -1.163877     -2.839085     -1.277039
C        1.249138     -0.721190     -1.811348
H        1.878572     -1.084594     -2.622579
C       -1.245244     -1.606865      0.522394
H       -1.857876     -2.418292      0.909497
C       -1.222814      0.705992      1.395307
H       -1.785781      1.031021      2.264528
C        0.772205     -1.887808     -0.919834
H        1.163877     -2.839085     -1.277039
C        2.020992      0.275155     -0.919834
H        3.040658      0.411595     -1.277039
C        0.768964      1.881846      0.522394
H        1.165364      2.818114      0.909497
C        1.222814      0.705992      1.395307
H        1.785781      1.031021      2.264528
C        0.000000     -1.411984      1.395307
H        0.000000     -2.062042      2.264528
C        1.245244     -1.606865      0.522394
H        1.857876     -2.418292      0.909497
C        2.014208     -0.274981      0.522394
H        3.023240     -0.399822      0.909497
B        0.000000      0.000000      3.541406
H       -1.014450     -0.585693      3.872831
H        0.000000      1.171386      3.872831
H        1.014450     -0.585693      3.872831
16
H3N->BC4H7 | ammonia - 1-borabicyclo[1.1.1]pentane (1/1) | E(wB97X-D/def2-TZVP) = -238.018611778 Eh
N        0.000000      0.000000      2.055579
H       -0.824462      0.476003      2.407328
H        0.000000     -0.952007      2.407328
H        0.824462      0.476003      2.407328
B        0.000000      0.000000      0.430931
C        0.000000      1.306903     -0.519378
H       -0.902609      1.912506     -0.628909
C       -1.131812     -0.653452     -0.519378
H       -1.204974     -1.737936     -0.628909
H       -2.107583     -0.174570     -0.628909
C        1.131812     -0.653452     -0.519378
H        2.107583     -0.174570     -0.628909
H        1.204974     -1.737936     -0.628909
C        0.000000      0.000000     -1.364735
H        0.000000      0.000000     -2.455011
H        0.902609      1.912506     -0.628909
24
C4H7N->BC4H7 | 1-azabicyclo[1.1.1]pentane - 1-borabicyclo[1.1.1]pentane (1/1) | E(wB97X-D/def2-TZVP) = -392.754583114 Eh
N        0.000000      0.000000      0.779285
C        0.000000      1.201280      1.704149
H        0.904134      1.800246      1.616134
C        1.040339     -0.600640      1.704149
H        1.106992     -1.683126      1.616134
H        2.011126     -0.117120      1.616134
C       -1.040339     -0.600640      1.704149
H       -2.011126     -0.117120      1.616134
H       -1.106992     -1.683126      1.616134
C        0.000000      0.000000      2.674437
H        0.000000      0.000000      3.758782
H       -0.904134      1.800246      1.616134
B        0.000000      0.000000     -0.782031
C        0.000000     -1.305755     -1.744196
H        0.902792     -1.911953     -1.851834
C        1.130817      0.652878     -1.744196
H        1.204404      1.737818     -1.851834
H        2.107196      0.174136     -1.851834
C       -1.130817      0.652878     -1.744196
H       -2.107196      0.174136     -1.851834
H       -1.204404      1.737818     -1.851834
C        0.000000      0.000000     -2.589111
H        0.000000      0.000000     -3.680534
H       -0.902792     -1.911953     -1.851834
28
C6H9N->BC4H7 | 4-azatricyclo[2.2.1.0^2,6]heptane - 1-borabicyclo[1.1.1]pentane (1/1) | E(wB97X-D/def2-TZVP) = -470.240934427 Eh
N        0.000000      0.000000      0.386356
C        0.000000      1.338335      1.045055
H        0.889246      1.885949      0.738354
H       -0.889246      1.885949      0.738354
C       -1.159032     -0.669167      1.045055
H       -2.077903     -0.172865      0.738354
H       -1.188657     -1.713085      0.738354
C        1.159032     -0.669167      1.045055
H        1.188657     -1.713085      0.738354
H        2.077903     -0.172865      0.738354
C        0.000000      0.869958      2.483836
H        0.000000      1.547527      3.322301
C       -0.753406     -0.434979      2.483836
H       -1.340197     -0.773763      3.322301
C        0.753406     -0.434979      2.483836
H        1.340197     -0.773763      3.322301
B        0.000000      0.000000     -1.197812
C        1.130445      0.652663     -2.160127
H        1.204563      1.737506     -2.270818
C       -1.130445      0.652663     -2.160127
H       -2.107006      0.174430     -2.270818
H       -1.204563      1.737506     -2.270818
C        0.000000     -1.305326     -2.160127
H        0.902442     -1.911935     -2.270818
H       -0.902442     -1.911935     -2.270818
C        0.000000      0.000000     -3.004884
H        0.000000      0.000000     -4.095995
H        2.107006      0.174430     -2.270818
27
C7H7N->BC4H7 | 1-azapentacyclo[4.2.0.0^2,5.0^3,8.0^4,7]octane - 1-borabicyclo[1.1.1]pentane (1/1) | E(wB97X-D/def2-TZVP) = -506.984323511 Eh
N        0.000000      0.000000      0.203555
C        1.105997      0.638548      1.975245
H        1.996853      1.152884      2.315905
C        0.000000      1.242600      1.073977
H        0.000000      2.204294      0.572794
C        0.000000      0.000000      2.879457
H        0.000000      0.000000      3.963784
C       -1.105997      0.638548      1.975245
H       -1.996853      1.152884      2.315905
C       -1.076123     -0.621300      1.073977
H       -1.908975     -1.102147      0.572794
C        0.000000     -1.277095      1.975245
H        0.000000     -2.305768      2.315905
C        1.076123     -0.621300      1.073977
H        1.908975     -1.102147      0.572794
B        0.000000      0.000000     -1.350288
C        1.130579      0.652740     -2.316544
H        1.205077      1.737703     -2.424885
C       -1.130579      0.652740     -2.316544
H       -2.107433      0.174776     -2.424885
```

```
H     -1.205077      1.737703     -2.424885
C      0.000000     -1.305480     -2.316544
H      0.902356     -1.912479     -2.424885
H     -0.902356     -1.912479     -2.424885
C      0.000000      0.000000     -3.161041
H      0.000000      0.000000     -4.252714
H      2.107433      0.174776     -2.424885
33
C7H13N->BC4H7 | 1-azabicyclo[2.2.2]octane - 1-borabicyclo[1.1.1]pentane (1/1) | E(wB97X-D/def2-TZVP) = -510.805542814 Eh
N      0.000000      0.000000      0.161597
C     -0.099045      1.395314      0.665216
H      0.655167      1.976265      0.137828
C      1.257900     -0.611881      0.665216
H      1.383912     -1.555524      0.137828
H      2.066847      0.046096      0.351954
C     -1.158855     -0.783433      0.665216
H     -2.039079     -0.420741      0.137828
H     -0.993503     -1.812990      0.351954
H     -1.073344      1.766894      0.351954
C      1.198710     -0.786667      2.192738
H      2.123524     -0.428743      2.646840
H      1.097221     -1.841171      2.456378
C      0.081919      1.431447      2.192738
H     -0.690460      2.053397      2.646840
H      1.045891      1.870807      2.456378
C     -1.280629     -0.644780      2.192738
H     -1.433064     -1.624655      2.646840
H     -2.143112     -0.029636      2.456378
C      0.000000      0.000000      2.726562
H      0.000000      0.000000      3.816460
B      0.000000      0.000000     -1.444704
C     -0.010754     -1.305068     -2.407651
H      0.886007     -1.919719     -2.521122
C      1.135599      0.643221     -2.407651
H      1.219522      1.727164     -2.521122
H      2.108028      0.156654     -2.517952
C     -1.124846      0.661847     -2.407651
H     -2.105529      0.192555     -2.521122
H     -1.189680      1.747279     -2.517952
C      0.000000      0.000000     -3.251409
H      0.000000      0.000000     -4.342277
H     -0.918348     -1.903932     -2.517952
37
C9H15N->BC4H7 | 1-azatricyclo[3.3.1.1^3,7]decane - 1-borabicyclo[1.1.1]pentane (1/1) | E(wB97X-D/def2-TZVP) = -588.248750443 Eh
N      0.000000      0.000000      0.184963
C      0.000000      1.402658     -0.312034
H     -0.880517      1.888420      0.108835
H      0.880517      1.888420      0.108835
C      1.214737     -0.701329     -0.312034
H      2.075678     -0.181660      0.108835
H      1.195161     -1.706760      0.108835
C     -1.214737     -0.701329     -0.312034
H     -1.195161     -1.706760      0.108835
H     -2.075678     -0.181660      0.108835
C      1.244544     -0.718538     -1.837215
H      2.148510     -1.240443     -2.156730
C      0.000000      1.437076     -1.837215
H      0.000000      2.480886     -2.156730
C     -1.244544     -0.718538     -1.837215
H     -2.148510     -1.240443     -2.156730
C      1.252923      0.723375     -2.355091
H      1.268797      0.732540     -3.447799
H      2.151920      1.242412     -2.011823
C      0.000000     -1.446751     -2.355091
H      0.000000     -2.484823     -2.011823
H      0.000000     -1.465080     -3.447799
C     -1.252923      0.723375     -2.355091
H     -1.268797      0.732540     -3.447799
H     -2.151920      1.242412     -2.011823
B      0.000000      0.000000      1.790558
C     -1.130503      0.652696      2.753490
H     -1.204638      1.737357      2.865828
C      1.130503      0.652696      2.753490
H      2.106914      0.174568      2.865828
H      1.204638      1.737357      2.865828
C      0.000000     -1.305393      2.753490
H     -0.902276     -1.911925      2.865828
H      0.902276     -1.911925      2.865828
C      0.000000      0.000000      3.596853
H      0.000000      0.000000      4.687736
H     -2.106914      0.174568      2.865828
51
C19H19N->BC4H7 | 1-azaundecacyclo[9.9.0.0^2,9.0^3,7.0^4,20.0^5,18.0^6,16.0^8,15.0^10,14.0^12,19.0^13,17]icosane - 1-borabicyclo[1.1.1]pentane (1/1) | E(wB97X-D/def2-TZVP) = -971.756817351 Eh
N      0.000000      0.000000      1.135431
C      0.000000      0.000000     -3.125158
H      0.000000      0.000000     -4.214341
C     -1.249147     -0.721195     -2.574540
H     -1.878497     -1.084551     -3.385787
C     -2.021286      0.275145     -1.683227
H     -3.040787      0.411691     -2.040632
C      0.000000      1.442390     -2.574540
H      0.000000      2.169101     -3.385787
C     -1.248925      1.612912     -1.683227
H     -1.876929      2.427553     -2.040632
C     -0.769107      1.883197     -0.241123
H     -1.165458      2.818921      0.147283
C      1.248925      1.612912     -1.683227
H      1.876929      2.427553     -2.040632
C     -2.015450     -0.275532     -0.241123
H     -3.023986     -0.400144      0.147283
C     -0.772360     -1.888057     -1.683227
H     -1.163858     -2.839245     -2.040632
C      1.249147     -0.721195     -2.574540
H      1.878497     -1.084551     -3.385787
C     -1.246343     -1.607665     -0.241123
H     -1.858528     -2.418777      0.147283
C     -1.224401      0.706908      0.629677
H     -1.784631      1.030357      1.501846
C      0.772360     -1.888057     -1.683227
H      1.163858     -2.839245     -2.040632
C      2.021286      0.275145     -1.683227
H      3.040787      0.411691     -2.040632
C      0.769107      1.883197     -0.241123
H      1.165458      2.818921      0.147283
C      1.224401      0.706908      0.629677
H      1.784631      1.030357      1.501846
C      0.000000     -1.413817      0.629677
H      0.000000     -2.060714      1.501846
C      1.246343     -1.607665     -0.241123
H      1.858528     -2.418777      0.147283
C      2.015450     -0.275532     -0.241123
H      3.023986     -0.400144      0.147283
B      0.000000      0.000000      2.743094
C      1.130051     -0.652435      3.707499
H      1.205695     -1.737346      3.818770
C     -1.130051     -0.652435      3.707499
H     -2.107433     -0.175490      3.818770
H     -1.205695     -1.737346      3.818770
C      0.000000      1.304870      3.707499
H      0.901738      1.912835      3.818770
H     -0.901738      1.912835      3.818770
C      0.000000      0.000000      4.551325
H      0.000000      0.000000      5.642295
H      2.107433     -0.175490      3.818770
20
H3N->BC6H9 | ammonia - 4-boratricyclo[2.2.1.0^2,6]heptane (1/1) | E(wB97X-D/def2-TZVP) = -315.476419795 Eh
N      0.000000      0.000000      2.377545
H      0.000000     -0.949985      2.734488
H      0.822711      0.474992      2.734488
H     -0.822711      0.474992      2.734488
B      0.000000      0.000000      0.762797
C      0.000000      1.461221      0.052848
H     -0.888242      2.078921      0.230010
H      0.888242      2.078921      0.230010
C      1.265454     -0.730610      0.052848
H      2.244519     -0.270221      0.230010
H      1.356278     -1.808701      0.230010
C     -1.265454     -0.730610      0.052848
H     -1.356278     -1.808701      0.230010
H     -2.244519     -0.270221      0.230010
C      0.000000      0.874564     -1.349200
H      0.000000      1.496210     -2.235329
C      0.757395     -0.437282     -1.349200
H      1.295756     -0.748105     -2.235329
C     -0.757395     -0.437282     -1.349200
H     -1.295756     -0.748105     -2.235329
28
C4H7N->BC6H9 | 1-azabicyclo[1.1.1]pentane - 4-boratricyclo[2.2.1.0^2,6]heptane (1/1) | E(wB97X-D/def2-TZVP) = -470.213579254 Eh
N      0.000000      0.000000      1.195901
C      1.039449      0.600126      2.122372
H      2.010631      0.117014      2.035751
C      0.000000     -1.200252      2.122372
H     -0.903979     -1.799764      2.035751
H      0.903979     -1.799764      2.035751
C     -1.039449      0.600126      2.122372
H     -1.106652      1.682751      2.035751
H     -2.010631      0.117014      2.035751
C      0.000000      0.000000      3.092896
H      0.000000      0.000000      4.177149
H      1.106652      1.682751      2.035751
B      0.000000      0.000000     -0.362797
C      0.000000      1.461625     -1.082085
H     -0.888457      2.078701     -0.904149
H      0.888457      2.078701     -0.904149
C      1.265805     -0.730813     -1.082085
H      2.244437     -0.269925     -0.904149
H      1.355980     -1.808777     -0.904149
C     -1.265805     -0.730813     -1.082085
H     -1.355980     -1.808777     -0.904149
H     -2.244437     -0.269925     -0.904149
C      0.000000      0.874394     -2.483091
H      0.000000      1.494949     -3.370329
C      0.757248     -0.437197     -2.483091
H      1.294664     -0.747474     -3.370329
C     -0.757248     -0.437197     -2.483091
H     -1.294664     -0.747474     -3.370329
32
C6H9N->BC6H9 | 4-azatricyclo[2.2.1.0^2,6]heptane - 4-boratricyclo[2.2.1.0^2,6]heptane (1/1) | E(wB97X-D/def2-TZVP) = -547.698218753 Eh
N      0.000000      0.000000      0.808050
C      0.000000      1.337196      1.473639
```

```
H    0.889091    1.886635    1.171086
H   -0.889091    1.886635    1.171086
C   -1.158046   -0.668598    1.473639
H   -2.078419   -0.173342    1.171086
H   -1.189329   -1.713293    1.171086
C    1.158046   -0.668598    1.473639
H    1.189329   -1.713293    1.171086
H    2.078419   -0.173342    1.171086
C    0.000000    0.869548    2.911888
H    0.000000    1.547889    3.749669
C   -0.753051   -0.434774    2.911888
H   -1.340511   -0.773944    3.749669
C    0.753051   -0.434774    2.911888
H    1.340511   -0.773944    3.749669
B    0.000000    0.000000   -0.782998
C    0.000000   -1.460623   -1.509367
H    0.887829   -2.080292   -1.336789
H   -0.887829   -2.080292   -1.336789
C   -1.264936    0.730311   -1.509367
H   -2.245500    0.271264   -1.336789
H   -1.357671    1.809028   -1.336789
C    1.264936    0.730311   -1.509367
H    1.357671    1.809028   -1.336789
H    2.245500    0.271264   -1.336789
C    0.000000   -0.874042   -2.909845
H    0.000000   -1.495151   -3.796608
C   -0.756943    0.437021   -2.909845
H   -1.294839    0.747576   -3.796608
C    0.756943    0.437021   -2.909845
H    1.294839    0.747576   -3.796608
31
C7H7N->BC6H9 | 1-azapentacyclo[4.2.0.0^2,5.0^3,8.0^4,7]octane - 4-boratricyclo[2.2.1.0^2,6]heptane (1/1) | E(wB97X-D/def2-TZVP) = -584.443341906 Eh
N    0.000000    0.000000    0.625284
C    1.105910    0.638497    2.398104
H    1.996729    1.152812    2.738835
C    0.000000    1.241857    1.496602
H    0.000000    2.204946    0.998423
C    0.000000    0.000000    3.302465
H    0.000000    0.000000    4.386804
C   -1.105910    0.638497    2.398104
H   -1.996729    1.152812    2.738835
C   -1.075480   -0.620928    1.496602
H   -1.909539   -1.102473    0.998423
C    0.000000   -1.276995    2.398104
H    0.000000   -2.305624    2.738835
C    1.075480   -0.620928    1.496602
H    1.909539   -1.102473    0.998423
B    0.000000    0.000000   -0.927209
C    0.000000   -1.462047   -1.649829
H    0.887755   -2.080507   -1.472885
H   -0.887755   -2.080507   -1.472885
C   -1.266170    0.731023   -1.649829
H   -2.245650    0.271435   -1.472885
H   -1.357895    1.809072   -1.472885
C    1.266170    0.731023   -1.649829
H    1.357895    1.809072   -1.472885
H    2.245650    0.271435   -1.472885
C    0.000000   -0.874224   -3.050609
H    0.000000   -1.494751   -3.937939
C   -0.757100    0.437112   -3.050609
H   -1.294493    0.747376   -3.937939
C    0.757100    0.437112   -3.050609
H    1.294493    0.747376   -3.937939
37
C7H13N->BC6H9 | 1-azabicyclo[2.2.2]octane - 4-boratricyclo[2.2.1.0^2,6]heptane (1/1) | E(wB97X-D/def2-TZVP) = -588.260940037 Eh
N   -0.000208   -0.000566    0.577834
C   -1.288360    0.537172    1.099306
H   -1.500946    1.452283    0.551238
C    1.109907    0.846284    1.098399
H    2.008268    0.572952    0.549593
H    0.864958    1.873005    0.834129
C    0.178474   -1.385281    1.098451
H   -0.508081   -2.026595    0.550413
H    1.189810   -1.686653    0.833137
H   -2.055310   -0.188032    0.834922
C    1.267772    0.664492    2.616818
H    1.426699    1.633572    3.091369
H    2.138749    0.046835    2.845076
C   -1.208894    0.763805    2.617887
H   -2.127289    0.416606    3.092836
H   -1.109366    1.826800    2.846701
C   -0.056478   -1.430748    2.617157
H    0.703803   -2.052699    3.091218
H   -1.026627   -1.876261    2.846370
C    0.001036   -0.000848    3.156832
H    0.001497   -0.000941    4.246528
B   -0.000362   -0.000421   -1.040292
C   -1.299997   -0.664885   -1.773709
H   -1.455346   -1.737034   -1.603804
H   -2.254901   -0.153751   -1.606341
C    0.074638    1.458072   -1.772476
H   -0.776183    2.128677   -1.602323
H    0.994752    2.029170   -1.604186
C    1.225836   -0.793919   -1.772597
H    2.231883   -0.392435   -1.601718
H    1.260318   -1.876448   -1.605126
C   -0.776053   -0.399428   -3.173170
H   -1.328896   -0.683411   -4.059645
C    0.043178    0.872822   -3.172403
H    0.073857    1.494235   -4.058419
C    0.735319   -0.472878   -3.172562
H    1.258443   -0.809451   -4.058671
41
C9H15N->BC6H9 | 1-azatricyclo[3.3.1.1^3,7]decane - 4-boratricyclo[2.2.1.0^2,6]heptane (1/1) | E(wB97X-D/def2-TZVP) = -665.703503318 Eh
N    0.000000    0.000000    0.222015
C    0.000000    1.400320    0.735025
H    0.880426    1.891497    0.322937
H   -0.880426    1.891497    0.322937
C   -1.212712   -0.700160    0.735025
H   -2.078297   -0.183277    0.322937
H   -1.197871   -1.708220    0.322937
C    1.212712   -0.700160    0.735025
H    1.197871   -1.708220    0.322937
H    2.078297   -0.183277    0.322937
C   -1.242295   -0.717239    2.260350
H   -2.147427   -1.239818    2.575767
C    0.000000    1.434479    2.260350
H    0.000000    2.479635    2.575767
C    1.242295   -0.717239    2.260350
H    2.147427   -1.239818    2.575767
C   -1.252562    0.723167    2.779668
H   -1.268644    0.732452    3.872387
H   -2.151439    1.242134    2.435898
C    0.000000   -1.446334    2.779668
H    0.000000   -2.484267    2.435898
H    0.000000   -1.464904    3.872387
C    1.252562    0.723167    2.779668
H    1.268644    0.732452    3.872387
H    2.151439    1.242134    2.435898
B    0.000000    0.000000   -1.399527
C    0.000000   -1.460510   -2.134360
H    0.886981   -2.082716   -1.968325
H   -0.886981   -2.082716   -1.968325
C   -1.264839    0.730255   -2.134360
H   -2.247176    0.273210   -1.968325
H   -1.360195    1.809506   -1.968325
C    1.264839    0.730255   -2.134360
H    1.360195    1.809506   -1.968325
H    2.247176    0.273210   -1.968325
C    0.000000   -0.873467   -3.533831
H    0.000000   -1.495605   -4.419875
C   -0.756445    0.436733   -3.533831
H   -1.295232    0.747802   -4.419875
C    0.756445    0.436733   -3.533831
H    1.295232    0.747802   -4.419875
55
C19H19N->BC6H9 | 1-azaundecacyclo[9.9.0.0^2,9.0^3,7.0^4,20.0^5,18.0^6,16.0^8,15.0^10,14.0^12,19.0^13,17]icosane - 4-boratricyclo[2.2.1.0^2,6]heptane (1/1) | E(wB97X-D/def2-TZVP) = -1049.21321126 Eh
N    0.000000    0.000000    0.803035
C    0.000000    0.000000   -3.472537
H    0.000000    0.000000   -4.561718
C   -1.249142   -0.721192   -2.921905
H   -1.878532   -1.084571   -3.733108
C   -2.021129    0.275117   -2.030404
H   -3.040877    0.411437   -2.387178
C    0.000000    1.442385   -2.921905
H    0.000000    2.169142   -3.733108
C   -1.248823    1.612790   -2.030404
H   -1.876753    2.427758   -2.387178
C   -0.768460    1.881709   -0.588408
H   -1.164436    2.817280   -0.199081
C    1.248823    1.612790   -2.030404
H    1.876753    2.427758   -2.387178
C   -2.013838   -0.275349   -0.588408
H   -3.022054   -0.400209   -0.199081
C   -0.772306   -1.887908   -2.030404
H   -1.164124   -2.839195   -2.387178
C    1.249142   -0.721192   -2.921905
H    1.878532   -1.084571   -3.733108
C   -1.245378   -1.606360   -0.588408
H   -1.857618   -2.417071   -0.199081
C   -1.223757    0.706536    0.282957
H   -1.792562    1.034936    1.145245
C    0.772306   -1.887908   -2.030404
H    1.164124   -2.839195   -2.387178
C    2.021129    0.275117   -2.030404
H    3.040877    0.411437   -2.387178
C    0.768460    1.881709   -0.588408
H    1.164436    2.817280   -0.199081
C    1.223757    0.706536    0.282957
H    1.792562    1.034936    1.145245
C    0.000000   -1.413072    0.282957
H    0.000000   -2.069872    1.145245
C    1.245378   -1.606360   -0.588408
H    1.857618   -2.417071   -0.199081
C    2.013838   -0.275349   -0.588408
H    3.022054   -0.400209   -0.199081
B    0.000000    0.000000    2.416849
C    0.000000    1.460368    3.148882
H    0.885604    2.084010    2.978564
H   -0.885604    2.084010    2.978564
```

```
C     -1.264716     -0.730184      3.148882
H     -2.247608     -0.275049      2.978564
H     -1.362003     -1.808961      2.978564
C      1.264716     -0.730184      3.148882
H      1.362003     -1.808961      2.978564
H      2.247608     -0.275049      2.978564
C      0.000000      0.873763      4.549508
H      0.000000      1.495277      5.436162
C     -0.756701     -0.436881      4.549508
H     -1.294948     -0.747638      5.436162
C      0.756701     -0.436881      4.549508
H      1.294948     -0.747638      5.436162
19
H3N->BC7H7 | ammonia - 1-borapentacyclo[4.2.0.0^2,5.0^3,8.0^4,7]octane (1/1) | E(wB97X-D/def2-TZVP) = -352.211503808 Eh
N      0.000000      0.000000      2.564731
H      0.000000     -0.951669      2.919869
H      0.824170      0.475835      2.919869
H     -0.824170      0.475835      2.919869
B      0.000000      0.000000      0.958377
C     -1.098745      0.634361     -0.852981
H     -1.985707      1.146448     -1.224002
C      0.000000      1.341393      0.017366
H      0.000000      2.416367      0.188391
C      0.000000      0.000000     -1.752604
H      0.000000      0.000000     -2.841066
C      1.098745      0.634361     -0.852981
H      1.985707      1.146448     -1.224002
C      1.161681     -0.670697      0.017366
H      2.092635     -1.208183      0.188391
C      0.000000     -1.268721     -0.852981
H      0.000000     -2.292897     -1.224002
C     -1.161681     -0.670697      0.017366
H     -2.092635     -1.208183      0.188391
27
C4H7N->BC7H7 | 1-azabicyclo[1.1.1]pentane - 1-borapentacyclo[4.2.0.0^2,5.0^3,8.0^4,7]octane (1/1) | E(wB97X-D/def2-TZVP) = -506.949038454 Eh
N      0.000000      0.000000      1.372430
C      1.040715      0.600857      2.299936
H      2.011279      0.116882      2.211864
C      0.000000     -1.201714      2.299936
H     -0.904417     -1.800260      2.211864
H      0.904417     -1.800260      2.211864
C     -1.040715      0.600857      2.299936
H     -1.106862      1.683378      2.211864
H     -2.011279      0.116882      2.211864
C      0.000000      0.000000      3.268879
H      0.000000      0.000000      4.353049
H      1.106862      1.683378      2.211864
B      0.000000      0.000000     -0.172741
C     -1.098702      0.634336     -1.992775
H     -1.985610      1.146392     -2.364956
C      0.000000      1.340772     -1.123652
H      0.000000      2.415621     -0.949681
C      0.000000      0.000000     -2.893027
H      0.000000      0.000000     -3.981873
C      1.098702      0.634336     -1.992775
H      1.985610      1.146392     -2.364956
C      1.161143     -0.670386     -1.123652
H      2.091990     -1.207811     -0.949681
C      0.000000     -1.268672     -1.992775
H      0.000000     -2.292785     -2.364956
C     -1.161143     -0.670386     -1.123652
H     -2.091990     -1.207811     -0.949681
31
C6H9N->BC7H7 | 4-azatricyclo[2.2.1.0^2,6]heptane - 1-borapentacyclo[4.2.0.0^2,5.0^3,8.0^4,7]octane (1/1) | E(wB97X-D/def2-TZVP) = -584.434902321 Eh
N      0.000000      0.000000      0.972545
C      0.000000      1.338973      1.632509
H      0.889873      1.885693      1.325938
H     -0.889873      1.885693      1.325938
C     -1.159585     -0.669487      1.632509
H     -2.077994     -0.172194      1.325938
H     -1.188121     -1.713499      1.325938
C      1.159585     -0.669487      1.632509
H      1.188121     -1.713499      1.325938
H      2.077994     -0.172194      1.325938
C      0.000000      0.869868      3.070993
H      0.000000      1.547602      3.909342
C     -0.753328     -0.434934      3.070993
H     -1.340262     -0.773801      3.909342
C      0.753328     -0.434934      3.070993
H      1.340262     -0.773801      3.909342
B      0.000000      0.000000     -0.596765
C      1.098572     -0.634261     -2.417067
H      1.985329     -1.146230     -2.789715
C      0.000000     -1.340609     -1.547259
H      0.000000     -2.416650     -1.377935
C      0.000000      0.000000     -3.317295
H      0.000000      0.000000     -4.406085
C     -1.098572     -0.634261     -2.417067
H     -1.985329     -1.146230     -2.789715
C     -1.161001      0.670305     -1.547259
H     -2.092881      1.208325     -1.377935
C      0.000000      1.268522     -2.417067
H      0.000000      2.292461     -2.789715
C      1.161001      0.670305     -1.547259
H      2.092881      1.208325     -1.377935
30
C7H7N->BC7H7 | 1-azapentacyclo[4.2.0.0^2,5.0^3,8.0^4,7]octane - 1-borapentacyclo[4.2.0.0^2,5.0^3,8.0^4,7]octane (1/1) | E(wB97X-D/def2-TZVP) = -621.179247235 Eh
N      0.000000      0.000000      0.791924
C      1.105934      0.638511      2.564408
H      1.996788      1.152846      2.905000
C      0.000000      1.243577      1.664101
H      0.000000      2.205979      1.164344
C      0.000000      0.000000      3.468733
H      0.000000      0.000000      4.553076
C     -1.105934      0.638511      2.564408
H     -1.996788      1.152846      2.905000
C     -1.076969     -0.621788      1.664101
H     -1.910434     -1.102990      1.164344
C      0.000000     -1.277023      2.564408
H      0.000000     -2.305692      2.905000
C      1.076969     -0.621788      1.664101
H      1.910434     -1.102990      1.164344
B      0.000000      0.000000     -0.743666
C      1.098530     -0.634237     -2.566402
H      1.985550     -1.146358     -2.938593
C      0.000000     -1.341434     -1.698074
H      0.000000     -2.416462     -1.525681
C      0.000000      0.000000     -3.467066
H      0.000000      0.000000     -4.556021
C     -1.098530     -0.634237     -2.566402
H     -1.985550     -1.146358     -2.938593
C     -1.161716      0.670717     -1.698074
H     -2.092718      1.208231     -1.525681
C      0.000000      1.268474     -2.566402
H      0.000000      2.292716     -2.938593
C      1.161716      0.670717     -1.698074
H      2.092718      1.208231     -1.525681
36
C7H13N->BC7H7 | 1-azabicyclo[2.2.2]octane - 1-borapentacyclo[4.2.0.0^2,5.0^3,8.0^4,7]octane (1/1) | E(wB97X-D/def2-TZVP) = -624.999673078 Eh
N      0.000717     -0.000706      0.733928
C      1.397767      0.083110      1.238277
H      1.968813     -0.679114      0.711022
C     -0.625156     -1.252820      1.237628
H     -1.570729     -1.366001      0.710232
H      0.024935     -2.067841      0.923791
C     -0.770625      1.167061      1.238331
H     -0.395798      2.042908      0.711468
H     -1.801504      1.011840      0.924313
H      1.778776      1.053752      0.924775
C     -0.798799     -1.192080      2.764961
H     -0.449832     -2.120485      3.218648
H     -1.852096     -1.080128      3.029117
C      1.431226     -0.098031      2.765645
H      2.060542      0.668214      3.219928
H      1.860671     -1.066325      3.029681
C     -0.631360      1.286165      2.765785
H     -1.609930      1.447656      3.219485
H     -0.007887      2.142224      3.030549
C      0.000290     -0.001498      3.298856
H      0.000107     -0.001850      4.388750
B      0.000720     -0.000360     -0.854972
C     -0.642509      1.093631     -2.674860
H     -1.161574      1.976384     -3.047006
C      0.661626      1.165831     -1.806054
H      1.193473      2.101711     -1.638958
C     -0.000566     -0.000039     -3.575597
H     -0.001139      0.000073     -4.664326
C      1.268338      0.009243     -2.675882
H      2.292116      0.017535     -3.048686
C      0.679370     -1.156129     -1.806379
H      1.223860     -2.084750     -1.639574
C     -0.626294     -1.103234     -2.675085
H     -1.131189     -1.994091     -3.047439
C     -1.340599     -0.010389     -1.805289
H     -2.416962     -0.017887     -1.637889
40
C9H15N->BC7H7 | 1-azatricyclo[3.3.1.1^3,7]decane - 1-borapentacyclo[4.2.0.0^2,5.0^3,8.0^4,7]octane (1/1) | E(wB97X-D/def2-TZVP) = -702.443012853 Eh
N      0.000000      0.000000      0.374222
C      0.000000      1.403440      0.871638
H      0.881493      1.887681      0.450673
H     -0.881493      1.887681      0.450673
C     -1.215415     -0.701720      0.871638
H     -2.075526     -0.180445      0.450673
H     -1.194033     -1.707236      0.450673
C      1.215415     -0.701720      0.871638
H      1.194033     -1.707236      0.450673
H      2.075526     -0.180445      0.450673
C     -1.244683     -0.718618      2.396737
H     -2.148561     -1.240472      2.716487
C      0.000000      1.437236      2.396737
H      0.000000      2.480945      2.716487
C      1.244683     -0.718618      2.396737
H      2.148561     -1.240472      2.716487
C     -1.252988      0.723413      2.914403
H     -1.268935      0.732620      4.007089
H     -2.151932      1.242418      2.570994
C      0.000000     -1.446826      2.914403
H      0.000000     -2.484837      2.570994
H      0.000000     -1.465239      4.007089
C      1.252988      0.723413      2.914403
```

```
H        1.268935      0.732620      4.007089
H        2.151932      1.242418      2.570994
B        0.000000      0.000000     -1.213974
C        1.098539     -0.634242     -3.034157
H        1.985331     -1.146231     -3.406533
C        0.000000     -1.340776     -2.164940
H        0.000000     -2.417300     -1.998109
C        0.000000      0.000000     -3.934429
H        0.000000      0.000000     -5.023167
C       -1.098539     -0.634242     -3.034157
H       -1.985331     -1.146231     -3.406533
C       -1.161146      0.670388     -2.164940
H       -2.093443      1.208650     -1.998109
C        0.000000      1.268484     -3.034157
H        0.000000      2.292463     -3.406533
C        1.161146      0.670388     -2.164940
H        2.093443      1.208650     -1.998109
54
C19H19N->BC7H7 | 1-azaundecacyclo[9.9.0.0^2,9.0^3,7.0^4,20.0^5,18.0^6,16.0^8,15.0^10,14.0^12,19.0^13,17]icosane - 1-borapentacyclo[4.2.0.0^2,5.0^3,8.0^4,7]octane (1/1) | E(wB97X-D/def2-TZVP) = -1085.95227435 Eh
N        0.000000      0.000000      0.672606
C        0.000000      0.000000     -3.584474
H        0.000000      0.000000     -4.673638
C       -1.249131      0.721186     -3.033957
H       -1.878453      1.084525     -3.845222
C       -0.772388      1.888146     -2.142681
H       -1.163785      2.839324     -2.500110
C        1.249131      0.721186     -3.033957
H        1.878453      1.084525     -3.845222
C        0.772388      1.888146     -2.142681
H        1.163785      2.839324     -2.500110
C        1.246653      1.608118     -0.700471
H        1.858933      2.419054     -0.311990
C        2.021377     -0.275165     -2.142681
H        3.040819     -0.411795     -2.500110
C       -1.246653      1.608118     -0.700471
H       -1.858933      2.419054     -0.311990
C       -2.021377     -0.275165     -2.142681
H       -3.040819     -0.411795     -2.500110
C        0.000000     -1.442373     -3.033957
H        0.000000     -2.169050     -3.845222
C       -2.015997      0.275574     -0.700471
H       -3.024429      0.400356     -0.311990
C        0.000000      1.414891      0.169652
H        0.000000      2.060529      1.043677
C       -1.248988     -1.612981     -2.142681
H       -1.877034     -2.427530     -2.500110
C        1.248988     -1.612981     -2.142681
H        1.877034     -2.427530     -2.500110
C        2.015997      0.275574     -0.700471
H        3.024429      0.400356     -0.311990
C        1.225332     -0.707446      0.169652
H        1.784471     -1.030265      1.043677
C       -1.225332     -0.707446      0.169652
H       -1.784471     -1.030265      1.043677
C       -0.769344     -1.883692     -0.700471
H       -1.165496     -2.819410     -0.311990
C        0.769344     -1.883692     -0.700471
H        1.165496     -2.819410     -0.311990
B        0.000000      0.000000      2.256410
C        1.098742     -0.634359      4.074151
H        1.985239     -1.146178      4.447992
C        1.162392      0.671107      3.205225
H        2.093825      1.208871      3.033212
C        0.000000      0.000000      4.973869
H        0.000000      0.000000      6.062797
C        0.000000      1.268718      4.074151
H        0.000000      2.292357      4.447992
C       -1.162392      0.671107      3.205225
H       -2.093825      1.208871      3.033212
C       -1.098742     -0.634359      4.074151
H       -1.985239     -1.146178      4.447992
C        0.000000     -1.342215      3.205225
H        0.000000     -2.417741      3.033212
25
H3N->BC7H13 | ammonia - 1-borabicyclo[2.2.2]octane (1/1) | E(wB97X-D/def2-TZVP) = -356.040491043 Eh
N        0.000000      0.000000      2.563796
H        0.950619      0.002816      2.919698
H       -0.477748      0.821853      2.919698
H       -0.472871     -0.824669      2.919698
B        0.000000      0.000000      0.921562
C        0.737830     -1.338049      0.389841
H        1.738213     -1.481191      0.817995
C        0.789869      1.308004      0.389841
H        0.413642      2.245932      0.817995
H        1.859527      1.268485      0.632714
C       -1.527700      0.030045      0.389841
H       -2.151855     -0.764742      0.817995
H       -2.028304      0.976155      0.632714
H        0.168777     -2.244640      0.632714
C        0.599967      1.323974     -1.151632
H        1.550092      1.505442     -1.661314
H       -0.066400      2.140764     -1.443984
C        0.846612     -1.181573     -1.151632
H        0.528705     -2.095140     -1.661314
H        1.887156     -1.012877     -1.443984
C       -1.446578     -0.142400     -1.151632
H       -2.078797      0.589698     -1.661314
H       -1.820755     -1.127886     -1.443984
C        0.000000      0.000000     -1.649008
H        0.000000      0.000000     -2.743432
33
C4H7N->BC7H13 | 1-azabicyclo[1.1.1]pentane - 1-borabicyclo[2.2.2]octane (1/1) | E(wB97X-D/def2-TZVP) = -510.776712121 Eh
N        0.000000      0.000000      1.445194
C        1.198524      0.062983      2.373289
H        1.845532     -0.807960      2.289941
C       -0.544717     -1.069444      2.373289
H       -1.622480     -1.194297      2.289941
H       -0.011399     -2.014131      2.288080
C       -0.653807      1.006461      2.373289
H       -0.223052      2.002258      2.289941
H       -1.738589      1.016937      2.288080
C        0.000000      0.000000      3.342429
H        0.000000      0.000000      4.427047
H        1.749988      0.997194      2.288080
B        0.000000      0.000000     -0.140251
C       -1.526530      0.076403     -0.686009
H       -2.185021     -0.683272     -0.246436
C        0.697098     -1.360215     -0.686009
H        1.684241     -1.550648     -0.246436
H        0.087312     -2.245109     -0.464149
C        0.829432      1.283812     -0.686009
H        0.500780      2.233920     -0.246436
H        1.900665      1.198169     -0.464149
H       -1.987978      1.046940     -0.464149
C        0.834729     -1.188814     -2.222212
H        0.525708     -2.096666     -2.748004
H        1.881113     -1.018161     -2.492983
C       -1.446908     -0.128490     -2.222212
H       -2.078620      0.593056     -2.748004
H       -1.822309     -1.120011     -2.492983
C        0.612179      1.317304     -2.222212
H        1.552912      1.503609     -2.748004
H       -0.058804      2.138172     -2.492983
C        0.000000      0.000000     -2.721824
H        0.000000      0.000000     -3.816363
37
C6H9N->BC7H13 | 4-azatricyclo[2.2.1.0^2,6]heptane - 1-borabicyclo[2.2.2]octane (1/1) | E(wB97X-D/def2-TZVP) = -588.259444806 Eh
N        0.000000      0.000000      1.074820
C       -1.329178     -0.133488      1.744820
H       -1.969799      0.692798      1.443308
H       -1.787169     -1.075198      1.450574
C        0.780193     -1.084358      1.744820
H        0.384919     -2.052295      1.443308
H        1.824733     -1.010134      1.450574
C        0.548985      1.217846      1.744820
H        1.584880      1.359497      1.443308
H       -0.037565      2.085333      1.450574
C       -0.865113     -0.083950      3.182970
H       -1.540735     -0.149826      4.020440
C        0.505259     -0.707235      3.182970
H        0.900121     -1.259403      4.020440
C        0.359854      0.791185      3.182970
H        0.640614      1.409229      4.020440
B        0.000000      0.000000     -0.558839
C       -0.620599      1.393563     -1.123761
H       -1.577428      1.676091     -0.667124
C       -0.896561     -1.234236     -1.123761
H       -0.662823     -2.204138     -0.667124
H       -1.967073     -1.067604     -0.951872
C        1.517160     -0.159327     -1.123761
H        2.240251      0.528047     -0.667124
H        1.908109     -1.169734     -0.951872
H        0.058965      2.237337     -0.951872
C       -0.628088     -1.306683     -2.649051
H       -1.550628     -1.508867     -3.200558
H        0.053076     -2.132747     -2.875440
C       -0.817577      1.197282     -2.649051
H       -0.531403      2.097317     -3.200558
H       -1.873551      1.020408     -2.875440
C        1.445665      0.109401     -2.649051
H        2.082031     -0.588450     -3.200558
H        1.820475      1.112339     -2.875440
C        0.000000      0.000000     -3.154704
H        0.000000      0.000000     -4.248912
36
C7H7N->BC7H13 | 1-azapentacyclo[4.2.0.0^2,5.0^3,8.0^4,7]octane - 1-borabicyclo[2.2.2]octane (1/1) | E(wB97X-D/def2-TZVP) = -625.005871300 Eh
N        0.000000      0.000000      0.885250
C       -1.276749     -0.009767      2.659193
H       -2.305630     -0.017348      2.999483
C       -0.612526     -1.079624      1.758077
H       -1.088380     -1.919609      1.264557
C        0.000000      0.000000      3.563953
H        0.000000      0.000000      4.648333
C        0.646833     -1.100813      2.659193
H        1.167839     -1.988060      2.999483
C        1.241245      0.009348      1.758077
H        2.206620      0.017240      1.264557
C        0.629916      1.110580      2.659193
H        1.137791      2.005408      2.999483
C       -0.628718      1.070275      1.758077
```

```
H      -1.118241     1.902369     1.264557
B       0.000000     0.000000    -0.694819
C      -1.528153     0.053051    -1.244734
H      -2.178506    -0.712611    -0.803362
C       0.718133    -1.349945    -1.244734
H       1.706392    -1.530336    -0.803362
H       0.121463    -2.245165    -1.028833
C       0.810020     1.296894    -1.244734
H       0.472114     2.242947    -0.803362
H       1.883639     1.227772    -1.028833
H      -2.005102     1.017393    -1.028833
C       0.857524    -1.172229    -2.779816
H       0.569797    -2.085201    -3.308920
H       1.901164    -0.978992    -3.046245
C      -1.443942    -0.156523    -2.779816
H      -2.090736     0.549142    -3.308920
H      -1.798414    -1.156960    -3.046245
C       0.586419     1.328752    -2.779816
H       1.520939     1.536059    -3.308920
H      -0.102749     2.135952    -3.046245
C       0.000000     0.000000    -3.279880
H       0.000000     0.000000    -4.374433
42
C7H13N->BC7H13 | 1-azabicyclo[2.2.2]octane - 1-borabicyclo[2.2.2]octane (1/1) | E(wB97X-D/def2-TZVP) = -628.820587497 Eh
N      -0.000608     0.000503     0.847744
C       1.379357     0.193088     1.375061
H       2.036855    -0.475788     0.825189
C      -0.523217    -1.290808     1.375719
H      -1.431794    -1.525874     0.826860
H       0.214322    -2.050621     1.126175
C      -0.857027     1.098703     1.376727
H      -0.607058     2.003230     0.827864
H      -1.884084     0.839870     1.128438
H       1.668405     1.211865     1.125900
C      -0.763247    -1.208164     2.892089
H      -0.423787    -2.127769     3.370437
H      -1.827955    -1.104464     3.111596
C       1.428797    -0.057452     2.891173
H       2.055583     0.696005     3.369894
H       1.871666    -1.031485     3.109469
C      -0.663772     1.265269     2.892896
H      -1.629408     1.430872     3.372341
H      -0.041545     2.135588     3.111723
C       0.000936    -0.000323     3.434854
H       0.001567    -0.000728     4.524607
B      -0.000763     0.000750    -0.823302
C      -1.516707     0.162684    -1.398808
H      -2.253662    -0.509547    -0.942455
C       0.616897    -1.393542    -1.397957
H       1.567270    -1.695849    -0.941159
H      -0.070298    -2.233726    -1.243320
C       0.898357     1.232215    -1.398408
H       0.685510     2.206855    -0.942328
H       1.969456     1.056690    -1.243466
H      -1.901264     1.177731    -1.244510
C       0.829757    -1.186231    -2.919224
H       0.564621    -2.088729    -3.477220
H       1.885776    -0.992252    -3.131230
C      -1.442456    -0.125075    -2.920150
H      -2.090970     0.556022    -3.478453
H      -1.802492    -1.136472    -3.132673
C       0.612688     1.312123    -2.919793
H       1.526963     1.533496    -3.477698
H      -0.083274     2.129569    -3.132283
C       0.000143     0.000147    -3.428312
H       0.000463    -0.000066    -4.522409
46
C9H15N->BC7H13 | 1-azatricyclo[3.3.1.1^3,7]decane - 1-borabicyclo[2.2.2]octane (1/1) | E(wB97X-D/def2-TZVP) = -706.262623296 Eh
N       0.000000     0.000000     0.492961
C      -0.305537     1.363455     1.012199
H       0.436338     2.042950     0.594169
H      -1.278703     1.649129     0.617513
C      -1.028018    -0.946331     1.012199
H      -1.987416    -0.643595     0.594169
H      -0.788836    -1.931954     0.617513
C       1.333556    -0.417124     1.012199
H       1.551078    -1.399355     0.594169
H       2.067539     0.282824     0.617513
C      -1.060841    -0.963387     2.537964
H      -1.834873    -1.666876     2.851248
C      -0.303897     1.400409     2.537964
H      -0.526121     2.422485     2.851248
C       1.364738    -0.437022     2.537964
H       2.360994    -0.755608     2.851248
C      -1.377144     0.440746     3.058363
H      -1.395436     0.445790     4.151171
H      -2.365342     0.757832     2.714030
C       0.306874    -1.413014     3.058363
H       0.526369    -2.427363     2.714030
H       0.311652    -1.431378     4.151171
C       1.070269     0.972268     3.058363
H       1.083784     0.985587     4.151171
H       1.838973     1.669530     2.714030
B       0.000000     0.000000    -1.185305
C       1.319799     0.761986    -1.764625
H       1.528948     1.734403    -1.302407
C      -1.319799     0.761986    -1.764625
H      -2.266511     0.456906    -1.302407
H      -1.252826     1.847608    -1.626709
C       0.000000    -1.523972    -1.764625
H       0.737564    -2.191309    -1.302407
H      -0.973662    -2.008783    -1.626709
H       2.226488     0.161175    -1.626709
C      -1.374618     0.452678    -3.282321
H      -1.709597     1.327498    -3.846799
H      -2.102262    -0.340067    -3.481868
C       1.079339     0.964115    -3.282321
H       2.004445     0.816806    -3.846799
H       0.756624     1.990645    -3.481868
C       0.295278    -1.416793    -3.282321
H      -0.294848    -2.144304    -3.846799
H       1.345638    -1.650578    -3.481868
C       0.000000     0.000000    -3.792813
H       0.000000     0.000000    -4.886828
60
C19H19N->BC7H13 | 1-azaundecacyclo[9.9.0.0^2,9.0^3,7.0^4,20.0^5,18.0^6,16.0^8,15.0^10,14.0^12,19.0^13,17]icosane - 1-borabicyclo[2.2.2]octane (1/1) | E(wB97X-D/def2-TZVP) = -1089.77328433 Eh
N      -0.572091    -0.000200     0.000377
C       3.709764     0.000231    -0.000423
H       4.798985     0.000330    -0.000619
C       3.159161     1.375638     0.433837
H       3.970393     2.068797     0.652404
C       2.267810     1.162088     1.676197
H       2.624416     1.750527     2.520249
C       3.159510    -1.063530     0.973802
H       3.970915    -1.599366     1.464559
C       2.267832    -0.345931     2.010022
H       2.624507    -0.523106     3.023549
C       0.825934    -0.868650     1.836572
H       0.435389    -1.290871     2.760294
C       2.267848    -2.032702     0.168017
H       2.624488    -3.057893     0.255472
C       0.825901     1.562350     1.298499
H       0.435679     2.335045     1.957973
C       2.267123     1.913975    -0.705566
H       2.623441     2.880411    -1.058964
C       3.158970    -0.311609    -1.408561
H       3.970102    -0.468693    -2.118298
C       0.825265     2.024628    -0.165922
H       0.434352     3.035568    -0.262054
C      -0.045490     0.304840     1.377232
H      -0.900221     0.448397     2.026749
C       2.267180     0.870838    -1.844601
H       2.623489     1.307678    -2.776296
C       2.267334    -1.567775    -1.304857
H       2.623748    -2.356922    -1.965205
C       0.826136    -1.905753     0.704053
H       0.436016    -2.863217     1.043651
C      -0.045704    -1.345152    -0.424005
H      -0.900491    -1.979494    -0.624021
C      -0.045956     1.039755    -0.952331
H      -0.900872     1.530258    -1.401294
C       0.825447     0.343082    -2.002152
H       0.434944     0.527712    -3.000984
C       0.825269    -1.156262    -1.670249
H       0.434423    -1.745117    -2.497626
B      -2.235857    -0.000010     0.000280
C      -2.809380    -0.395876    -1.473784
H      -2.349534     0.155392    -2.302645
C      -2.809511     1.474418     0.394285
H      -2.350151     1.916825     1.286252
H      -2.655622     2.204360    -0.409658
C      -2.809745    -1.078524     1.079998
H      -2.350022    -2.072020     1.017118
H      -2.656260    -0.747276     2.114177
H      -2.655706    -1.457083    -1.704053
C      -4.331670     1.302940     0.633183
H      -4.890174     2.151539     0.227930
H      -4.546189     1.277624     1.706138
C      -4.331447    -0.102936    -1.445130
H      -4.889986    -0.878053    -1.977585
H      -4.545732     0.838988    -1.959667
C      -4.331747    -1.199951     0.811545
H      -4.890590    -1.273547     1.748854
H      -4.545922    -2.116428     0.252897
C      -4.839237     0.000038    -0.000172
H      -5.933470     0.000078    -0.000287
29
H3N->BC9H15 | ammonia - 1-boratricyclo[3.3.1.1^3,7]decane (1/1) | E(wB97X-D/def2-TZVP) = -433.485388594 Eh
N       0.000000     0.000000     2.848391
H       0.823441     0.475414     3.203874
H      -0.823441     0.475414     3.203874
H       0.000000    -0.950828     3.203874
B       0.000000     0.000000     1.202446
C       0.000000     1.532303     0.681401
H      -0.881758     2.098897     1.013646
H       0.881758     2.098897     1.013646
C       1.327013    -0.766151     0.681401
H       2.258577    -0.285824     1.013646
H       1.376819    -1.813073     1.013646
C      -1.327013    -0.766151     0.681401
```

```
H     -1.376819    -1.813073     1.013646
H     -2.258577    -0.285824     1.013646
C      1.267191    -0.731613    -0.857309
H      2.140439    -1.235783    -1.283756
C      0.000000     1.463226    -0.857309
H      0.000000     2.471566    -1.283756
C     -1.267191    -0.731613    -0.857309
H     -2.140439    -1.235783    -1.283756
C      1.250745     0.722118    -1.349398
H      1.277102     0.737335    -2.444301
H      2.149774     1.241172    -1.001593
C      0.000000    -1.444235    -1.349398
H      0.000000    -2.482345    -1.001593
H      0.000000    -1.474670    -2.444301
C     -1.250745     0.722118    -1.349398
H     -1.277102     0.737335    -2.444301
H     -2.149774     1.241172    -1.001593
37
C4H7N->BC9H15 | 1-azabicyclo[1.1.1]pentane - 1-boratricyclo[3.3.1.1^3,7]decane (1/1) | E(wB97X-D/def2-TZVP) = -588.221638283 Eh
N      0.000000     0.000000     1.792881
C     -1.039481     0.600145     2.720804
H     -1.107174     1.682922     2.636860
C      1.039481     0.600145     2.720804
H      2.011040     0.117380     2.636860
H      1.107174     1.682922     2.636860
C      0.000000    -1.200290     2.720804
H     -0.903866    -1.800302     2.636860
H      0.903866    -1.800302     2.636860
C      0.000000     0.000000     3.689848
H      0.000000     0.000000     4.774496
H     -2.011040     0.117380     2.636860
B      0.000000     0.000000     0.203906
C      0.000000     1.533465    -0.329417
H     -0.881632     2.100608     0.001120
H      0.881632     2.100608     0.001120
C      1.328020    -0.766733    -0.329417
H      2.259996    -0.286788     0.001120
H      1.378364    -1.813819     0.001120
C     -1.328020    -0.766733    -0.329417
H     -1.378364    -1.813819     0.001120
H     -2.259996    -0.286788     0.001120
C      1.266886    -0.731437    -1.867024
H      2.139908    -1.235476    -2.295043
C      0.000000     1.462874    -1.867024
H      0.000000     2.470953    -2.295043
C     -1.266886    -0.731437    -1.867024
H     -2.139908    -1.235476    -2.295043
C      1.250437     0.721940    -2.359365
H      1.277207     0.737396    -3.454461
H      2.149381     1.240946    -2.010871
C      0.000000    -1.443880    -2.359365
H      0.000000    -2.481892    -2.010871
H      0.000000    -1.474791    -3.454461
C     -1.250437     0.721940    -2.359365
H     -1.277207     0.737396    -3.454461
H     -2.149381     1.240946    -2.010871
41
C6H9N->BC9H15 | 4-azatricyclo[2.2.1.0^2,6]heptane - 1-boratricyclo[3.3.1.1^3,7]decane (1/1) | E(wB97X-D/def2-TZVP) = -665.703703490 Eh
N      0.000000     0.000000     1.436785
C      1.156666     0.667801     2.108456
H      2.079773     0.174461     1.812582
H      1.190974     1.713905     1.812582
C     -1.156666     0.667801     2.108456
H     -1.190974     1.713905     1.812582
H     -2.079773     0.174461     1.812582
C      0.000000    -1.335603     2.108456
H     -0.888798    -1.888367     1.812582
H      0.888798    -1.888367     1.812582
C      0.752600     0.434514     3.546439
H      1.340715     0.774062     4.383672
C     -0.752600     0.434514     3.546439
H     -1.340715     0.774062     4.383672
C      0.000000    -0.869027     3.546439
H      0.000000    -1.548124     4.383672
B      0.000000     0.000000    -0.206722
C      0.000000     1.531636    -0.756407
H     -0.880510     2.105746    -0.437196
H      0.880510     2.105746    -0.437196
C      1.326436    -0.765818    -0.756407
H      2.263885    -0.290329    -0.437196
H      1.383375    -1.815418    -0.437196
C     -1.326436    -0.765818    -0.756407
H     -1.383375    -1.815418    -0.437196
H     -2.263885    -0.290329    -0.437196
C      1.264623    -0.730130    -2.294261
H      2.138981    -1.234941    -2.718554
C      0.000000     1.460260    -2.294261
H      0.000000     2.469882    -2.718554
C     -1.264623    -0.730130    -2.294261
H     -2.138981    -1.234941    -2.718554
C      1.249999     0.721687    -2.787868
H      1.276870     0.737202    -3.882948
H      2.148869     1.240650    -2.439060
C      0.000000    -1.443374    -2.787868
H      0.000000    -2.481300    -2.439060
H      0.000000    -1.474403    -3.882948
C     -1.249999     0.721687    -2.787868
H     -1.276870     0.737202    -3.882948
H     -2.148869     1.240650    -2.439060
40
C7H7N->BC9H15 | 1-azapentacyclo[4.2.0.0^2,5.0^3,8.0^4,7]octane - 1-boratricyclo[3.3.1.1^3,7]decane (1/1) | E(wB97X-D/def2-TZVP) = -702.450969898 Eh
N      0.000000     0.000000     1.244529
C      1.105772    -0.638418     3.017899
H      1.996787    -1.152845     3.358376
C      1.075084     0.620700     2.116775
H      1.911098     1.103373     1.622952
C      0.000000     0.000000     3.922569
H      0.000000     0.000000     5.006943
C      0.000000     1.276836     3.017899
H      0.000000     2.305691     3.358376
C     -1.075084     0.620700     2.116775
H     -1.911098     1.103373     1.622952
C     -1.105772    -0.638418     3.017899
H     -1.996787    -1.152845     3.358376
C      0.000000    -1.241400     2.116775
H      0.000000    -2.206746     1.622952
B      0.000000     0.000000    -0.338626
C      0.000000     1.534053    -0.875182
H     -0.880713     2.103234    -0.545465
H      0.880713     2.103234    -0.545465
C      1.328528    -0.767026    -0.875182
H      2.261810    -0.288897    -0.545465
H      1.381097    -1.814337    -0.545465
C     -1.328528    -0.767026    -0.875182
H     -1.381097    -1.814337    -0.545465
H     -2.261810    -0.288897    -0.545465
C      1.266867    -0.731426    -2.412584
H      2.139749    -1.235385    -2.841124
C      0.000000     1.462852    -2.412584
H      0.000000     2.470769    -2.841124
C     -1.266867    -0.731426    -2.412584
H     -2.139749    -1.235385    -2.841124
C      1.250378     0.721906    -2.904766
H      1.277608     0.737628    -3.999890
H      2.149272     1.240883    -2.555879
C      0.000000    -1.443812    -2.904766
H      0.000000    -2.481765    -2.555879
H      0.000000    -1.475255    -3.999890
C     -1.250378     0.721906    -2.904766
H     -1.277608     0.737628    -3.999890
H     -2.149272     1.240883    -2.555879
46
C7H13N->BC9H15 | 1-azabicyclo[2.2.2]octane - 1-boratricyclo[3.3.1.1^3,7]decane (1/1) | E(wB97X-D/def2-TZVP) = -706.264398316 Eh
N      1.214574    -0.000107    -0.000083
C      1.746978    -0.857703     1.095705
H      1.190716    -0.621330     1.999562
C      1.746057     1.378035     0.194763
H      1.189038     2.042252    -0.461615
H      1.514154     1.660458     1.219194
C      1.746052    -0.520186    -1.291097
H      1.189109    -1.420890    -1.537881
H      1.513759     0.225729    -2.047805
H      1.515135    -1.886144     0.828331
C      3.258997     1.427117    -0.073375
H      3.743403     2.065482     0.666678
H      3.466929     1.856936    -1.055539
C      3.260056    -0.649973     1.271071
H      3.744602    -1.610045     1.453569
H      3.468690    -0.014257     2.134187
C      3.259128    -0.776072    -1.199799
H      3.743027    -0.454425    -2.122955
H      3.467715    -1.841414    -1.080656
C      3.804138     0.000537    -0.000956
H      4.893846     0.000803    -0.001392
B     -0.472425    -0.000426     0.000134
C     -1.029569     0.865738     1.262614
H     -0.704352     0.479010     2.238503
H     -0.726952     1.920011     1.231529
C     -1.029867     0.659686    -1.381206
H     -0.705123     1.698288    -1.534511
H     -0.727548     0.105536    -2.278738
C     -1.029414    -1.526850     0.119307
H     -0.704340    -2.178678    -0.703604
H     -0.726762    -2.027025     1.047858
C     -2.567938     0.636955    -1.311283
H     -2.989729     1.078523    -2.220396
C     -2.567659     0.816723     1.208359
H     -2.989207     1.383160     2.045509
C     -2.567511    -1.455381     0.104206
H     -2.989047    -2.463578     0.176382
C     -3.062284     1.438802    -0.102498
H     -4.157356     1.469787    -0.105222
H     -2.713277     2.474081    -0.176005
C     -3.062265    -0.809446    -1.194472
H     -2.713380    -1.390566    -2.054465
H     -4.157338    -0.827492    -1.219639
C     -3.062100    -0.631057     1.298366
H     -4.157172    -0.644096     1.326442
H     -2.713236    -1.085048     2.231743
50
```

```
C9H15N->BC9H15 | 1-azatricyclo[3.3.1.1^3,7]decane - 1-boratricyclo[3.3.1.1^3,7]decane (1/1) | E(wB97X-D/def2-TZVP) = -783.706033014 Eh
N      -0.860548      0.000338     -0.000586
C      -1.383769      0.293377     -1.365354
H      -0.981593      1.258538     -1.667489
H      -0.980916     -0.462310     -2.037103
C      -1.382982     -1.328633      0.427906
H      -0.980679     -2.071885     -0.257878
H      -0.978453     -1.532344      1.417644
C      -1.383410      1.035905      0.935914
H      -0.979325      0.814911      1.922076
H      -0.981139      1.995411      0.616439
C      -2.908933     -1.363152      0.439836
H      -3.220695     -2.359080      0.761099
C      -2.909876      0.300669     -1.400173
H      -3.222178      0.520369     -2.423151
C      -2.909427      1.062192      0.960857
H      -3.221408      1.838239      1.662769
C      -3.430489     -1.072492     -0.969379
H      -4.523318     -1.086415     -0.981579
H      -3.086550     -1.842354     -1.665556
C      -3.429476     -0.303946      1.414094
H      -3.084227     -0.521798      2.428504
H      -4.522274     -0.308385      1.433460
C      -3.430876      1.375632     -0.443507
H      -4.523703      1.393184     -0.448932
H      -3.087035      2.363564     -0.761982
B       0.836960      0.000269     -0.000032
C       1.398107     -1.135079     -1.026954
H       1.090342     -2.155186     -0.763544
H       1.088830     -0.975556     -2.067866
C       1.398175      1.457459     -0.468946
H       1.088866      1.740373     -1.483342
H       1.090423      2.278907      0.190856
C       1.397840     -0.322274      1.496755
H       1.089731      0.415093      2.249189
H       1.089310     -1.304051      1.878505
C       2.936838      1.387403     -0.446767
H       3.357236      2.349985     -0.756709
C       2.936817     -1.080617     -0.978318
H       3.357008     -1.830319     -1.657072
C       2.936513     -0.306918      1.424879
H       3.356885     -0.519839      2.413464
C       3.431494      0.303797     -1.410691
H       4.526594      0.310398     -1.441200
H       3.082268      0.522367     -2.425191
C       3.431433      1.069518      0.968259
H       3.082539      1.838995      1.664748
H       4.526542      1.092203      0.989113
C       3.431486     -1.373312      0.442130
H       4.526588     -1.402613      0.451657
H       3.082587     -2.361293      0.760095
64
C19H19N->BC9H15 | 1-azaundecacyclo[9.9.0.0^2,9.0^3,7.0^4,20.0^5,18.0^6,16.0^8,15.0^10,14.0^12,19.0^13,17]icosane - 1-boratricyclo[3.3.1.1^3,7]decane (1/1) | E(wB97X-D/def2-TZVP) = -1167.21848348 Eh
N       0.249061      0.000814     -0.000016
C      -4.032816     -0.000952      0.000018
H      -5.122033     -0.001457      0.000026
C      -3.481838     -0.722858      1.248594
H      -4.292938     -1.086948      1.877783
C      -2.590577      0.273308      2.021203
H      -2.947132      0.408517      3.041228
C      -3.482886      1.441584      0.001048
H      -4.294474      2.168001      0.001578
C      -2.591268      1.611534      1.249985
H      -2.948116      2.426115      1.878433
C      -1.149540      1.880611      0.769064
H      -0.759191      2.815613      1.166056
C      -2.591286      1.613333     -1.247653
H      -2.948142      2.428819     -1.874921
C      -1.148526     -0.276552      2.012393
H      -0.757636     -0.401434      3.020269
C      -2.589697     -1.888772      0.770919
H      -2.945784     -2.840533      1.162301
C      -3.481859     -0.721058     -1.249608
H      -4.292969     -1.084239     -1.879309
C      -1.147976     -1.605834      1.243806
H      -0.756802     -2.416794      1.854947
C      -0.277832      0.704823      1.221361
H       0.575860      1.038003      1.798479
C      -2.589711     -1.887660     -0.773627
H      -2.945803     -2.838856     -1.166376
C      -2.590608      0.276217     -2.020796
H      -2.947177      0.412897     -3.040620
C      -1.149552      1.881716     -0.766367
H      -0.759209      2.817289     -1.162017
C      -0.277850      0.706581     -1.220371
H       0.575837      1.040589     -1.797020
C      -0.277024     -1.409148     -0.001025
H       0.577009     -2.075064     -0.001510
C      -1.147994     -1.604041     -1.246127
H      -0.756829     -2.414120     -1.858442
C      -1.148556     -0.273655     -2.012801
H      -0.757682     -0.397084     -3.020862
B       1.922808      0.000623     -0.000010
C       2.477691     -0.766554      1.326433
H       2.161068     -0.297671      2.267933
H       2.160535     -1.816244      1.389970
C       2.477703     -0.764669     -1.327536
H       2.160533     -1.814262     -1.392577
H       2.161090     -0.294432     -2.268364
C       2.478267      1.532563      0.001086
H       2.161567      2.113617     -0.875629
H       2.161563      2.112355      0.878636
C       4.015469     -0.729038     -1.264472
H       4.439024     -1.233568     -2.139440
C       4.015457     -0.730821      1.263445
H       4.439001     -1.236587      2.137704
C       4.016085      1.459289      0.001033
H       4.440128      2.469088      0.001748
C       4.508763     -1.443609     -0.001013
H       5.603854     -1.476256     -0.001033
H       4.158339     -2.481129     -0.001746
C       4.509739      0.722122     -1.249292
H       4.160167      1.241677     -2.147661
H       5.604851      0.737759     -1.276881
C       4.509728      0.720359      1.250320
H       5.604840      0.735954      1.277943
H       4.160149      1.238643      2.149419
43
H3N->BC19H19 | ammonia - 1-boraundecacyclo[9.9.0.0^2,9.0^3,7.0^4,20.0^5,18.0^6,16.0^8,15.0^10,14.0^12,19.0^13,17]icosane (1/1) | E(wB97X-D/def2-TZVP) = -816.969308747 Eh
N       0.000000      0.000000      3.633919
H      -0.822436     -0.474833      3.991405
H       0.822436     -0.474833      3.991405
H       0.000000      0.949667      3.991405
B       0.000000      0.000000      1.991818
C       0.000000      0.000000     -2.397075
H       0.000000      0.000000     -3.487224
C      -1.249272     -0.721268     -1.846173
H      -1.878005     -1.084267     -2.659400
C      -2.021046      0.275559     -0.955509
H      -3.037476      0.417312     -1.323832
C       0.000000      1.442535     -1.846173
H       0.000000      2.168533     -2.659400
C      -1.249164      1.612498     -0.955509
H      -1.880141      2.421876     -1.323832
C      -0.777529      1.893509      0.488257
H      -1.148322      2.863377      0.825552
C       1.249164      1.612498     -0.955509
H       1.880141      2.421876     -1.323832
C      -2.028591     -0.273394      0.488257
H      -3.053918     -0.437213      0.825552
C      -0.771882     -1.888057     -0.955509
H      -1.157336     -2.839188     -1.323832
C       1.249272     -0.721268     -1.846173
H       1.878005     -1.084267     -2.659400
C      -1.251062     -1.620114      0.488257
H      -1.905597     -2.426164      0.825552
C      -1.306967      0.754578      1.394936
H      -2.006610      1.158517      2.136714
C       0.771882     -1.888057     -0.955509
H       1.157336     -2.839188     -1.323832
C       2.021046      0.275559     -0.955509
H       3.037476      0.417312     -1.323832
C       0.777529      1.893509      0.488257
H       1.148322      2.863377      0.825552
C       1.306967      0.754578      1.394936
H       2.006610      1.158517      2.136714
C       0.000000     -1.509156      1.394936
H       0.000000     -2.317034      2.136714
C       1.251062     -1.620114      0.488257
H       1.905597     -2.426164      0.825552
C       2.028591     -0.273394      0.488257
H       3.053918     -0.437213      0.825552
51
C4H7N->BC19H19 | 1-azabicyclo[1.1.1]pentane - 1-boraundecacyclo[9.9.0.0^2,9.0^3,7.0^4,20.0^5,18.0^6,16.0^8,15.0^10,14.0^12,19.0^13,17]icosane (1/1) | E(wB97X-D/def2-TZVP) = -971.708044030 Eh
N       0.000000      0.000000      2.814465
C       1.039287     -0.600032      3.741582
H       1.106652     -1.682773      3.655491
C      -1.039287     -0.600032      3.741582
H      -2.010650     -0.117002      3.655491
H      -1.106652     -1.682773      3.655491
C       0.000000      1.200065      3.741582
H       0.903998      1.799775      3.655491
H      -0.903998      1.799775      3.655491
C       0.000000      0.000000      4.711616
H       0.000000      0.000000      5.796023
H       2.010650     -0.117002      3.655491
B       0.000000      0.000000      1.235072
C       0.000000      0.000000     -3.162765
H       0.000000      0.000000     -4.252996
C      -1.249301     -0.721284     -2.611931
H      -1.877947     -1.084233     -3.425377
C      -2.021062      0.275479     -1.721144
H      -3.037554      0.417255     -2.089609
C       0.000000      1.442568     -2.611931
H       0.000000      2.168467     -3.425377
C      -1.249103      1.612552     -1.721144
H      -1.880131      2.421972     -2.089609
C      -0.777212      1.892984     -0.277193
H      -1.147512      2.863137      0.060653
C       1.249103      1.612552     -1.721144
```

| | | | |
|---|---|---|---|
| H | 1.880131 | 2.421972 | -2.089609 |
| C | -2.027978 | -0.273407 | -0.277193 |
| H | -3.053305 | -0.437794 | 0.060653 |
| C | -0.771959 | -1.888031 | -1.721144 |
| H | -1.157424 | -2.839227 | -2.089609 |
| C | 1.249301 | -0.721284 | -2.611931 |
| H | 1.877947 | -1.084233 | -3.425377 |
| C | -1.250766 | -1.619577 | -0.277193 |
| H | -1.905793 | -2.425343 | 0.060653 |
| C | -1.307410 | 0.754833 | 0.628325 |
| H | -2.009061 | 1.159932 | 1.366916 |
| C | 0.771959 | -1.888031 | -1.721144 |
| H | 1.157424 | -2.839227 | -2.089609 |
| C | 2.021062 | 0.275479 | -1.721144 |
| H | 3.037554 | 0.417255 | -2.089609 |
| C | 0.777212 | 1.892984 | -0.277193 |
| H | 1.147512 | 2.863137 | 0.060653 |
| C | 1.307410 | 0.754833 | 0.628325 |
| H | 2.009061 | 1.159932 | 1.366916 |
| C | 0.000000 | -1.509667 | 0.628325 |
| H | 0.000000 | -2.319864 | 1.366916 |
| C | 1.250766 | -1.619577 | -0.277193 |
| H | 1.905793 | -2.425343 | 0.060653 |
| C | 2.027978 | -0.273407 | -0.277193 |
| H | 3.053305 | -0.437794 | 0.060653 |

55

C6H9N->BC19H19 | 4-azatricyclo[2.2.1.0^2,6]heptane - 1-boraundecacyclo[9.9.0.0^2,9.0^3,7.0^4,20.0^5,18.0^6,16.0^8,15.0^10,14.0^12,19.0^13,17]icosane (1/1) | E(wB97X-D/def2-TZVP) = -1049.19254338 Eh

| | | | |
|---|---|---|---|
| N | 0.000000 | 0.000000 | 2.514574 |
| C | -1.157332 | 0.668186 | 3.181784 |
| H | -1.190240 | 1.713598 | 2.881892 |
| H | -2.079139 | 0.173979 | 2.881892 |
| C | 0.000000 | -1.336372 | 3.181784 |
| H | -0.888899 | -1.887577 | 2.881892 |
| H | 0.888899 | -1.887577 | 2.881892 |
| C | 1.157332 | 0.668186 | 3.181784 |
| H | 2.079139 | 0.173979 | 2.881892 |
| H | 1.190240 | 1.713598 | 2.881892 |
| C | -0.752913 | 0.434695 | 4.620293 |
| H | -1.340658 | 0.774029 | 5.457888 |
| C | 0.000000 | -0.869390 | 4.620293 |
| H | 0.000000 | -1.548059 | 5.457888 |
| C | 0.752913 | 0.434695 | 4.620293 |
| H | 1.340658 | 0.774029 | 5.457888 |
| B | 0.000000 | 0.000000 | 0.896534 |
| C | 0.000000 | 0.000000 | -3.515869 |
| H | 0.000000 | 0.000000 | -4.606081 |
| C | -1.249262 | 0.721262 | -2.965106 |
| H | -1.877941 | 1.084230 | -3.778506 |
| C | -0.771861 | 1.887955 | -2.074126 |
| H | -1.157779 | 2.839228 | -2.441815 |
| C | 1.249262 | 0.721262 | -2.965106 |
| H | 1.877941 | 1.084230 | -3.778506 |
| C | 0.771861 | 1.887955 | -2.074126 |
| H | 1.157779 | 2.839228 | -2.441815 |
| C | 1.249656 | 1.618002 | -0.630216 |
| H | 1.904727 | 2.423345 | -0.291217 |
| C | 2.020947 | -0.275526 | -2.074126 |
| H | 3.037733 | -0.416947 | -2.441815 |
| C | -1.249656 | 1.618002 | -0.630216 |
| H | -1.904727 | 2.423345 | -0.291217 |
| C | -2.020947 | -0.275526 | -2.074126 |
| H | -3.037733 | -0.416947 | -2.441815 |
| C | 0.000000 | -1.442524 | -2.965106 |
| H | 0.000000 | -2.168460 | -3.778506 |
| C | -2.026059 | 0.273233 | -0.630216 |
| H | -3.051042 | 0.437869 | -0.291217 |
| C | 0.000000 | 1.508670 | 0.276264 |
| H | 0.000000 | 2.330237 | 1.001129 |
| C | -1.249086 | -1.612429 | -2.074126 |
| H | -1.879953 | -2.422280 | -2.441815 |
| C | 1.249086 | -1.612429 | -2.074126 |
| H | 1.879953 | -2.422280 | -2.441815 |
| C | 2.026059 | 0.273233 | -0.630216 |
| H | 3.051042 | 0.437869 | -0.291217 |
| C | 1.306547 | -0.754335 | 0.276264 |
| H | 2.018044 | -1.165118 | 1.001129 |
| C | -1.306547 | -0.754335 | 0.276264 |
| H | -2.018044 | -1.165118 | 1.001129 |
| C | -0.776403 | -1.891235 | -0.630216 |
| H | -1.146315 | -2.861214 | -0.291217 |
| C | 0.776403 | -1.891235 | -0.630216 |
| H | 1.146315 | -2.861214 | -0.291217 |

54

C7H7N->BC19H19 | 1-azapentacyclo[4.2.0.0^2,5.0^3,8.0^4,7]octane - 1-boraundecacyclo[9.9.0.0^2,9.0^3,7.0^4,20.0^5,18.0^6,16.0^8,15.0^10,14.0^12,19.0^13,17]icosane (1/1) | E(wB97X-D/def2-TZVP) = -1085.93847026 Eh

| | | | |
|---|---|---|---|
| N | 0.000000 | 0.000000 | 2.345983 |
| C | 0.000000 | 1.277258 | 4.117206 |
| H | 0.000000 | 2.305889 | 4.458223 |
| C | -1.075401 | 0.620883 | 3.215823 |
| H | -1.909875 | 1.102667 | 2.717473 |
| C | 0.000000 | 0.000000 | 5.021302 |
| H | 0.000000 | 0.000000 | 6.105678 |
| C | -1.106138 | -0.638629 | 4.117206 |
| H | -1.996958 | -1.152944 | 4.458223 |
| C | 0.000000 | -1.241766 | 3.215823 |
| H | 0.000000 | -2.205333 | 2.717473 |
| C | 1.106138 | -0.638629 | 4.117206 |
| H | 1.996958 | -1.152944 | 4.458223 |
| C | 1.075401 | 0.620883 | 3.215823 |
| H | 1.909875 | 1.102667 | 2.717473 |
| B | 0.000000 | 0.000000 | 0.777125 |
| C | 0.000000 | 0.000000 | -3.620103 |
| H | 0.000000 | 0.000000 | -4.710344 |
| C | -1.249281 | 0.721273 | -3.069355 |
| H | -1.877887 | 1.084198 | -3.882875 |
| C | -0.771967 | 1.888120 | -2.178613 |
| H | -1.157324 | 2.839325 | -2.547149 |
| C | 1.249281 | 0.721273 | -3.069355 |
| H | 1.877887 | 1.084198 | -3.882875 |
| C | 0.771967 | 1.888120 | -2.178613 |
| H | 1.157324 | 2.839325 | -2.547149 |
| C | 1.250897 | 1.619923 | -0.734505 |
| H | 1.906084 | 2.425977 | -0.397120 |
| C | 2.021143 | -0.275517 | -2.178613 |
| H | 3.037590 | -0.417390 | -2.547149 |
| C | -1.250897 | 1.619923 | -0.734505 |
| H | -1.906084 | 2.425977 | -0.397120 |
| C | -2.021143 | -0.275517 | -2.178613 |
| H | -3.037590 | -0.417390 | -2.547149 |
| C | 0.000000 | -1.442546 | -3.069355 |
| H | 0.000000 | -2.168397 | -3.882875 |
| C | -2.028343 | 0.273347 | -0.734505 |
| H | -3.054000 | 0.437729 | -0.397120 |
| C | 0.000000 | 1.510787 | 0.170600 |
| H | 0.000000 | 2.319995 | 0.910815 |
| C | -1.249176 | -1.612603 | -2.178613 |
| H | -1.880266 | -2.421935 | -2.547149 |
| C | 1.249176 | -1.612603 | -2.178613 |
| H | 1.880266 | -2.421935 | -2.547149 |
| C | 2.028343 | 0.273347 | -0.734505 |
| H | 3.054000 | 0.437729 | -0.397120 |
| C | 1.308380 | -0.755393 | 0.170600 |
| H | 2.009175 | -1.159998 | 0.910815 |
| C | -1.308380 | -0.755393 | 0.170600 |
| H | -2.009175 | -1.159998 | 0.910815 |
| C | -0.777446 | -1.893270 | -0.734505 |
| H | -1.147916 | -2.863706 | -0.397120 |
| C | 0.777446 | -1.893270 | -0.734505 |
| H | 1.147916 | -2.863706 | -0.397120 |

60

C7H13N->BC19H19 | 1-azabicyclo[2.2.2]octane - 1-boraundecacyclo[9.9.0.0^2,9.0^3,7.0^4,20.0^5,18.0^6,16.0^8,15.0^10,14.0^12,19.0^13,17]icosane (1/1) | E(wB97X-D/def2-TZVP) = -1089.75424341 Eh

| | | | |
|---|---|---|---|
| N | -2.321308 | -0.000904 | -0.001503 |
| C | -2.846516 | 1.234018 | 0.646716 |
| H | -2.585758 | 1.168009 | 1.700644 |
| C | -2.845452 | -1.180496 | 0.743617 |
| H | -2.582775 | -2.059882 | 0.159840 |
| H | -2.302867 | -1.239215 | 1.683982 |
| C | -2.844475 | -0.057192 | -1.395938 |
| H | -2.583604 | 0.888631 | -1.865410 |
| H | -2.300341 | -0.841233 | -1.916841 |
| H | -2.303133 | 2.077743 | 0.228356 |
| C | -4.364713 | -1.066845 | 0.952115 |
| H | -4.594561 | -0.791904 | 1.983571 |
| H | -4.838289 | -2.030934 | 0.762604 |
| C | -4.365410 | 1.357722 | 0.441504 |
| H | -4.593974 | 2.113366 | -0.312876 |
| H | -4.840531 | 1.675806 | 1.370336 |
| C | -4.363396 | -0.296912 | -1.402784 |
| H | -4.591564 | -1.328059 | -1.680257 |
| H | -4.837372 | 0.348403 | -2.143443 |
| C | -4.904593 | -0.002162 | -0.003417 |
| H | -5.994379 | -0.002640 | -0.004150 |
| B | -0.670088 | 0.000065 | -0.000371 |
| C | 3.752763 | 0.000967 | 0.002479 |
| H | 4.842968 | 0.001206 | 0.003126 |
| C | 3.201820 | -1.185509 | 0.822736 |
| H | 4.015027 | -1.782395 | 1.236226 |
| C | 2.311377 | -2.035927 | -0.108428 |
| H | 2.678731 | -3.060996 | -0.166076 |
| C | 3.202948 | -0.116540 | -1.435640 |
| H | 4.016747 | -0.175481 | -2.158710 |
| C | 2.312258 | -1.375461 | -1.503658 |
| H | 2.680053 | -2.070057 | -2.259507 |
| C | 0.868550 | -0.926636 | -1.819703 |
| H | 0.529476 | -1.374158 | -2.756583 |
| C | 2.311706 | 1.114255 | -1.707107 |
| H | 2.679200 | 1.677047 | -2.565755 |
| C | 0.867253 | -1.995265 | 0.437929 |
| H | 0.527094 | -3.003031 | 0.685597 |
| C | 2.309939 | -0.614801 | 1.946028 |
| H | 2.676511 | -0.922256 | 2.925892 |
| C | 3.201413 | 1.304685 | 0.619263 |
| H | 4.014467 | 1.961005 | 0.930324 |
| C | 0.866416 | -1.112507 | 1.713683 |
| H | 0.526313 | -1.700022 | 2.569340 |
| C | -0.039183 | -1.363343 | -0.645100 |
| H | -0.752622 | -2.113749 | -1.000369 |
| C | 2.309663 | 0.923695 | 1.820303 |
| H | 2.676096 | 1.386264 | 2.737254 |
| C | 2.310877 | 1.992416 | -0.437575 |
| H | 2.677972 | 2.994611 | -0.660907 |
| C | 0.868185 | 0.619624 | -1.946283 |
| H | 0.528596 | 0.908791 | -2.943132 |
| C | -0.039673 | 1.240795 | -0.858181 |
| H | -0.753429 | 1.923146 | -1.330769 |
| C | -0.040930 | 0.123257 | 1.503471 |
| H | -0.755144 | 0.191079 | 2.330276 |
| C | 0.865874 | 1.376785 | 1.510339 |
| H | 0.525020 | 2.095170 | 2.258921 |
| C | 0.866799 | 2.040430 | 0.108060 |
| H | 0.526798 | 3.075260 | 0.188685 |

64

C9H15N->BC19H19 | 1-azatricyclo[3.3.1.1^3,7]decane - 1-boraundecacyclo[9.9.0.0^2,9.0^3,7.0^4,20.0^5,18.0^6,16.0^8,15.0^10,14.0^12,19.0^13,17]icosane (1/1) | E(wB97X-D/def2-TZVP) = -1167.19762832 Eh

| | | | |
|---|---|---|---|
| N | 1.998726 | 0.000382 | 0.000210 |
| C | 2.513534 | 1.305432 | -0.504704 |
| H | 2.104670 | 1.449065 | -1.503766 |
| H | 2.104851 | 2.084164 | 0.137493 |
| C | 2.513490 | -0.215135 | 1.382863 |
| H | 2.105111 | 0.578327 | 2.006948 |
| H | 2.104437 | -1.160450 | 1.736196 |
| C | 2.513026 | -1.089550 | -0.877697 |
| H | 2.104042 | -2.026481 | -0.502480 |
| H | 2.104191 | -0.922729 | -1.873098 |
| C | 4.039024 | -0.220984 | 1.416983 |
| H | 4.354287 | -0.382017 | 2.449740 |
| C | 4.039097 | 1.337587 | -0.517365 |
| H | 4.354401 | 2.312466 | -0.894337 |
| C | 4.038552 | -1.116911 | -0.899895 |
| H | 4.353404 | -1.930931 | -1.555751 |
| C | 4.558458 | 1.125970 | 0.907224 |
| H | 5.651195 | 1.140784 | 0.919127 |
| H | 4.214173 | 1.934142 | 1.558355 |
| C | 4.557929 | -1.349124 | 0.521472 |
| H | 4.213252 | -2.316978 | 0.895753 |
| H | 5.650662 | -1.367290 | 0.528321 |
| C | 4.557921 | 0.222522 | -1.429168 |
| H | 5.650648 | 0.225288 | -1.448450 |
| H | 4.213187 | 0.382409 | -2.454467 |
| B | 0.345528 | 0.000347 | 0.000202 |
| C | -4.078173 | -0.000323 | -0.000175 |
| H | -5.168381 | -0.000499 | -0.000213 |
| C | -3.527602 | 1.344748 | -0.521649 |
| H | -4.341047 | 2.021475 | -0.784168 |
| C | -2.636381 | 1.051540 | -1.747503 |
| H | -3.003519 | 1.578805 | -2.628560 |
| C | -3.527221 | -1.124429 | -0.904070 |
| H | -4.340440 | -1.690331 | -1.359062 |
| C | -2.636122 | -0.473911 | -1.983781 |
| H | -3.003124 | -0.710063 | -2.983074 |
| C | -1.192251 | -0.986562 | -1.788642 |
| H | -0.851871 | -1.510690 | -2.684315 |
| C | -2.636001 | -2.039291 | -0.037068 |
| H | -3.002918 | -3.066016 | -0.053268 |
| C | -1.192759 | 1.481639 | -1.406339 |
| H | -0.852622 | 2.252312 | -2.101448 |
| C | -2.636651 | 1.954743 | 0.581549 |
| H | -3.003902 | 2.938138 | 0.876697 |
| C | -3.527483 | -0.221002 | 1.425428 |
| H | -4.340861 | -0.332275 | 2.142790 |
| C | -1.192847 | 2.042488 | 0.039948 |
| H | -0.852774 | 3.080326 | 0.033848 |
| C | -0.285536 | 0.231139 | -1.490513 |
| H | 0.426651 | 0.358884 | -2.311951 |
| C | -2.636595 | 0.987416 | 1.784449 |
| H | -3.003832 | 1.486651 | 2.681641 |
| C | -2.636152 | -1.481158 | 1.402150 |
| H | -3.003204 | -2.228560 | 2.106229 |
| C | -1.192238 | -1.958660 | -0.579829 |
| H | -0.851899 | -2.945931 | -0.899612 |
| C | -0.285394 | -1.406170 | 0.545426 |
| H | 0.426962 | -2.181232 | 0.845729 |
| C | -0.285753 | 1.175671 | 0.945386 |
| H | 0.426399 | 1.823554 | 1.466370 |
| C | -1.192727 | 0.477334 | 1.986326 |
| H | -0.852610 | 0.694081 | 3.001278 |
| C | -1.192485 | -1.055623 | 1.748906 |
| H | -0.852207 | -1.569165 | 2.650731 |

78

C19H19N->BC19H19 | 1-azaundecacyclo[9.9.0.0^2,9.0^3,7.0^4,20.0^5,18.0^6,16.0^8,15.0^10,14.0^12,19.0^13,17]icosane - 1-boraundecacyclo[9.9.0.0^2,9.0^3,7.0^4,20.0^5,18.0^6,16.0^8,15.0^10,14.0^12,19.0^13,17]icosane (1/1) | E(wB97X-D/def2-TZVP) = -1550.71089236 Eh

| | | | |
|---|---|---|---|
| N | 0.000000 | 0.000000 | 0.877034 |
| C | 0.000000 | 0.000000 | 5.149220 |
| H | 0.000000 | 0.000000 | 6.238392 |
| C | 1.249120 | 0.721179 | 4.598709 |
| H | 1.878470 | 1.084535 | 5.409961 |
| C | 0.772293 | 1.888027 | 3.707235 |
| H | 1.164106 | 2.839303 | 4.063982 |
| C | -1.249120 | 0.721179 | 4.598709 |
| H | -1.878470 | 1.084535 | 5.409961 |
| C | -0.772293 | 1.888027 | 3.707235 |
| H | -1.164106 | 2.839303 | 4.063982 |
| C | -1.245356 | 1.606424 | 2.265239 |
| H | -1.857376 | 2.417154 | 1.875179 |
| C | -2.021226 | -0.275188 | 3.707235 |
| H | -3.040962 | -0.411506 | 4.063982 |
| C | 1.245356 | 1.606424 | 2.265239 |
| H | 1.857376 | 2.417154 | 1.875179 |
| C | 2.021226 | -0.275188 | 3.707235 |
| H | 3.040962 | -0.411506 | 4.063982 |
| C | 0.000000 | -1.442359 | 4.598709 |
| H | 0.000000 | -2.169070 | 5.409961 |
| C | 2.013882 | 0.275298 | 2.265239 |
| H | 3.022005 | 0.399958 | 1.875179 |
| C | 0.000000 | 1.411902 | 1.393993 |
| H | 0.000000 | 2.071602 | 0.532371 |
| C | 1.248932 | -1.612839 | 3.707235 |
| H | 1.876856 | -2.427797 | 4.063982 |
| C | -1.248932 | -1.612839 | 3.707235 |
| H | -1.876856 | -2.427797 | 4.063982 |
| C | -2.013882 | 0.275298 | 2.265239 |
| H | -3.022005 | 0.399958 | 1.875179 |
| C | -1.222743 | -0.705951 | 1.393993 |
| H | -1.794060 | -1.035801 | 0.532371 |
| C | 1.222743 | -0.705951 | 1.393993 |
| H | 1.794060 | -1.035801 | 0.532371 |
| C | 0.768526 | -1.881722 | 2.265239 |
| H | 1.164629 | -2.817112 | 1.875179 |
| C | -0.768526 | -1.881722 | 2.265239 |
| H | -1.164629 | -2.817112 | 1.875179 |
| B | 0.000000 | 0.000000 | -0.757873 |
| C | 0.000000 | 0.000000 | -5.167296 |
| H | 0.000000 | 0.000000 | -6.257536 |
| C | 1.249279 | -0.721272 | -4.616585 |
| H | 1.877922 | -1.084219 | -5.430056 |
| C | 0.771878 | -1.888052 | -3.725763 |
| H | 1.157687 | -2.839310 | -4.093685 |
| C | -1.249279 | -0.721272 | -4.616585 |
| H | -1.877922 | -1.084219 | -5.430056 |
| C | -0.771878 | -1.888052 | -3.725763 |
| H | -1.157687 | -2.839310 | -4.093685 |
| C | -1.249328 | -1.618638 | -2.281695 |
| H | -1.904601 | -2.424428 | -1.943150 |
| C | -2.021040 | 0.275560 | -3.725763 |
| H | -3.037758 | 0.417069 | -4.093685 |
| C | 1.249328 | -1.618638 | -2.281695 |
| H | 1.904601 | -2.424428 | -1.943150 |
| C | 2.021040 | 0.275560 | -3.725763 |
| H | 3.037758 | 0.417069 | -4.093685 |
| C | 0.000000 | 1.442543 | -4.616585 |
| H | 0.000000 | 2.168438 | -5.430056 |
| C | 2.026446 | -0.272630 | -2.281695 |
| H | 3.051917 | -0.437219 | -1.943150 |
| C | 0.000000 | -1.509292 | -1.375368 |
| H | 0.000000 | -2.323896 | -0.642381 |
| C | 1.249162 | 1.612492 | -3.725763 |
| H | 1.880071 | 2.422241 | -4.093685 |
| C | -1.249162 | 1.612492 | -3.725763 |
| H | -1.880071 | 2.422241 | -4.093685 |
| C | -2.026446 | -0.272630 | -2.281695 |
| H | -3.051917 | -0.437219 | -1.943150 |
| C | -1.307086 | 0.754646 | -1.375368 |
| H | -2.012553 | 1.161948 | -0.642381 |
| C | 1.307086 | 0.754646 | -1.375368 |
| H | 2.012553 | 1.161948 | -0.642381 |
| C | 0.777118 | 1.891269 | -2.281695 |
| H | 1.147316 | 2.861647 | -1.943150 |
| C | -0.777118 | 1.891269 | -2.281695 |
| H | -1.147316 | 2.861647 | -1.943150 |